\IfFileExists{revtex4-2.cls}{%
  \documentclass[aps,prd,reprint,onecolumn,notitlepage,nofootinbib]{revtex4-2}%
}{%
  \documentclass[aps,prd,reprint,onecolumn,notitlepage,nofootinbib]{revtex4-1}%
}

\usepackage{amsmath,amssymb,mathtools,amsthm,bm}
\theoremstyle{definition}
\newtheorem{lemma}{Lemma}
\newtheorem{theorem}{Theorem}
\newtheorem{definition}{Definition}
\newtheorem{proposition}{Proposition}
\usepackage{graphicx}
\usepackage{placeins}
\usepackage{hyperref}
\hypersetup{colorlinks=true,allcolors=blue}


\begin{document}

\title{Glueball bound state and mass gap at weak coupling in SU(2) lattice gauge theory\\ on $\mathbb R^2\times T^2$ with 't Hooft flux}

\author{Tatsuhiro Misumi}
\email{misumi@phys.kindai.ac.jp}
\affiliation{Department of Physics, Kindai University, Higashi-Osaka, Osaka 577-8502, Japan}

\begin{abstract}
We prove the existence of a glueball as a two-particle bound state at weak coupling in pure SU(2) Wilson lattice gauge theory on $\mathbb R^2\times T^2$ with one unit of magnetic 't Hooft flux, for a fixed number $N$ of sites in each compact direction. The torus size is $L=aN$, where $a$ is the lattice spacing. The flux removes all compact adjoint zero modes, giving a free gap $\omega_0$ in lattice units, where $\omega_0=2\operatorname{arcsinh}[\sin(\pi/(2N))]$. For every integer $N\geq2$ and sufficiently small bare coupling $g_0$, we construct an infinite-volume vacuum with both compact center symmetries unbroken, prove exponential clustering and an area-law upper bound for Wilson loops in the noncompact plane, and show that the mass gap in lattice units tends to $\omega_0$ as $g_0\to0$. The lightest excitations are torelons, which carry electric flux around the torus. The Yang--Mills interaction binds two torelons into a glueball of mass $m_{\rm gl}=2m_{\rm ch}-g_0^4 f/L+\mathcal O(g_0^5/L)$, where $m_{\rm ch}$ is the lowest torelon mass and the leading coefficient $f$ depends on the polarization mass splitting and has an explicit positive lower bound for every $N$. The glueball lies strictly below the interacting two-torelon threshold at zero total compact and noncompact spatial momentum, is the lightest center-neutral excitation and couples to magnetic plaquette operators. Whereas the free gap has a kinematical origin in the flux, the binding is a dynamical effect of the Yang--Mills interaction. The proof combines a global bound on the Wilson action, a convergent expansion that controls large fields, and a two-particle irreducible kernel analytic beyond the threshold. Readers interested primarily in the physics may read Secs.~I--III and X independently of the detailed mathematical proofs.
\end{abstract}

\maketitle

\tableofcontents
\newpage


\section{Introduction}
Compactification provides a way to study the mass gap in Yang--Mills theory at weak coupling. Asymptotic freedom motivates studying a torus whose inverse size is much larger than the dynamically generated scale. We consider pure SU(2) Wilson lattice gauge theory on $\mathbb R^2\times T^2$ with one unit of magnetic 't Hooft flux. We keep the number $N\geq2$ of sites in each compact direction fixed and take the bare coupling $g_0$ small. The torus has size $L=aN$, where the lattice spacing $a$ sets the unit of length, while Euclidean time and the remaining spatial direction become infinite. The infinite-volume lattice theory has two dimensionless parameters, $g_0$ and $N$. In the usual asymptotic-scaling interpretation, with $\Lambda_{\rm YM}$ denoting the dynamically generated scale, the limit $g_0\to0$ at fixed $N$ sends both $a\Lambda_{\rm YM}$ and $L\Lambda_{\rm YM}$ to zero, while $a/L=1/N$ remains fixed. This is not the continuum limit at fixed physical $L$, which requires $N\to\infty$.

The magnetic twist removes all compact adjoint zero modes and shifts the compact momenta by $\pi/N$ in at least one compact direction for each color (in lattice units). The lowest free excitation energy in lattice units is $\omega_0=2\operatorname{arcsinh}[\sin(\pi/(2N))]$, and the corresponding mass in units of $1/L$ is $N\omega_0$, which tends to $\pi$ as $N\to\infty$. This is a Kaluza--Klein type mass rather than a mass generated by the interaction. A gap in the free spectrum does not by itself prove that the full Wilson theory has a mass gap, since configurations far from the classical vacuum (the flat connection) and states with vanishing spectral weight in the free limit must be controlled. Our first result is a nonperturbative mass-gap estimate together with the limit $am_{\rm gap}\to\omega_0$ as $g_0\to0$.

\begin{figure}[!t]
\centering
\includegraphics[width=0.62\linewidth]{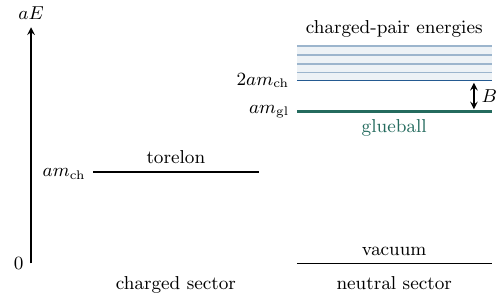}
\caption{Schematic spectrum at zero noncompact momentum. The neutral states shown have zero total compact momentum. The glueball lies below the interacting two-torelon threshold by $B=a(2m_{\rm ch}-m_{\rm gl})$. The binding is exaggerated. Shading denotes two-torelon scattering energies.}
\label{fig:binding}
\end{figure}

The lowest excitations are torelons, which carry electric flux winding around the torus and hence have nonzero charge under a compact center symmetry. Spatial Polyakov loops with or without a field-strength insertion create these states. At weak coupling a torelon is continuously connected to a single adjoint gauge-field mode with fractional compact momentum. Its mass is of order $1/L$, rather than the energy of a long confining flux tube, which grows linearly with its length. Glueballs created by contractible Wilson loops are center neutral, and the neutral gap in lattice units tends to the free two-torelon value $2\omega_0$ as $g_0\to0$. Our main result is that the Yang--Mills interaction binds two torelons into a glueball below the interacting two-torelon threshold (Fig.~\ref{fig:binding}). At sufficiently weak coupling, the mass is
\begin{equation}
 m_{\rm gl}=2m_{\rm ch}-\frac{g_0^4}{L}f(d)+\mathcal O(g_0^5/L),
 \label{intro:binding}
\end{equation}
where $m_{\rm ch}$ is the lowest interacting torelon mass. The function $f(d)>0$ depends on the mass difference $m_{\mathrm V}-m_{\mathrm S}$ between the vector and scalar torelons through $d=L(m_{\mathrm V}-m_{\mathrm S})/g_0^4$. The polarization masses can already split at order $g_0^2/L$, so this splitting must be included when locating the two-particle threshold. The leading binding coefficient is bounded below by the explicit positive constant $f(+\infty)$ for every $N$. When the scalar torelon is lighter than the vector torelon at one-loop order, this lower bound is attained at leading order.

The binding energy of order $g_0^4/L$ is a familiar consequence of weak short-range attraction of order $g_0^2$ in one noncompact spatial dimension \cite{SimonBinding}. The nontrivial task is to establish such an attraction in the lightest physical two-particle sector and to derive the two-particle description from the full Wilson theory. The existence of a bound state in an effective Hamiltonian alone does not establish the neutral mass gap of the gauge theory.

The existence of a mass gap in four-dimensional continuum Yang--Mills theory remains an open problem \cite{JaffeWitten}. The Wilson lattice formulation \cite{Wilson,CreutzBook,KogutReview,Rothe} allows rigorous control of confinement and clustering at strong coupling \cite{OsterwalderSeiler,ShenStrong}. Isolated glueball states and their masses have also been established in strong-coupling lattice gauge theory \cite{SchorGlueball,OCarrollBragaSchor}. In contrast to the leading plaquette excitations in strong-coupling expansions, the glueball studied here is a bound state below the interacting two-torelon threshold at weak coupling and fixed $N$. 

Magnetic and electric flux sectors on a torus were introduced in Refs.~\cite{HooftConfinement,HooftFlux,HooftAspects,HooftSelfdual,VanBaal}. The magnetic flux is a background for the center one-form symmetry \cite{GaiottoSym,KapustinSeiberg,GaiottoTheta,Cox}. The spectra of gauge theories in small spatial boxes have been studied in Refs.~\cite{LuscherTorus,KollerVanBaal,Coste,Hansson,GAKorthals,Daniel89,Daniel90}. In particular, the two-gluon interpretation of neutral excitations in twisted spatial boxes has been examined by perturbative calculations and Monte Carlo simulations \cite{StephensonTeper,KorthalsReview,Stephenson}. On a small twisted three-torus, tunneling between classical vacua can also produce exponentially small electric-flux energies \cite{GPSmall,Stephenson}. Thus the absence of adjoint zero modes alone does not determine the mass gap of the interacting theory. With the boundary conditions used here, the classical vacuum is unique up to gauge transformations (Sec.~\ref{sec:coerc}). There is no analogous tunneling between distinct classical vacua, but the gap of the interacting theory still has to be proved.

The geometry considered here is known as a twisted tube in lattice perturbation theory \cite{LuscherWeisz85,LuscherWeisz,Snippe}. L\"uscher and Weisz studied scattering between the lightest excitations and noted the possibility of poles just below the two-particle threshold in their discussion of the gluon propagator \cite{LuscherWeisz}. In a fully compact spatial box the interaction can shift discrete two-gluon levels at first order in the squared gauge coupling. Here one spatial direction remains infinite, so the relevant object is a bound-state pole below the interacting two-particle continuum, with binding energy of order $g_0^4/L$ rather than a first-order shift of a discrete level. We determine its binding energy and show that its mass gives the neutral gap. Related finite-volume spectra, including the two-gluon states of $(2+1)$-dimensional Yang--Mills theory, and studies of stability and running couplings can be found in Refs.~\cite{GPVolume,GPSpectrum,Chamizo,GPPert,Bribian,GPFlow}.

Bound states with glueball quantum numbers have been studied in anisotropic $(2+1)$-dimensional Yang--Mills theory, where the constituents are bound by a linear potential \cite{OrlandGlueball}. Weakly bound states have also been studied in gauge theories on $\mathbb R^3\times S^1$ \cite{AitkenSmallCircle,AnberPoppitzGlueball}. In contrast to the doubly exponential binding scale in the supersymmetric theory of Ref.~\cite{AnberPoppitzGlueball}, the present theory has a power-law binding scale because the constituent masses have a kinematical origin and the weak short-range attraction acts in one spatial dimension.

The broader motivation is confinement under compactification. Pure Yang--Mills theory on $\mathbb R^3\times S^1$ with a sufficiently small circle has broken center symmetry. Semiclassical descriptions of confinement on a small circle use adjoint fermions or center-stabilizing deformations and involve monopoles and magnetic bions \cite{UnsalDual,UnsalBion,UnsalYaffe,ShifmanUnsal,PoppitzContinuity,PoppitzReview}. Compactification on $T^2$ with magnetic flux offers a different route, since the twisted classical vacuum preserves both compact center symmetries and center vortices provide a semiclassical description of confinement \cite{TanizakiUnsal}. Connections between monopoles and center vortices and extensions of flux compactification have been explored in Refs.~\cite{PoppitzWandler,HayashiUnify,Guven,HayashiFlux,HayashiSUSY,TanizakiTwoIndex}. Fractional topological configurations have been studied on tori \cite{FordPawlowski2,AnberPoppitz2,Dasilva,Wandler,Montero98}, and recent simulations on $T^2\times\mathbb R^2$ investigate their relation to confinement \cite{Soler,Bergner}. These works complement the broader center-vortex picture of confinement \cite{Cornwall,NielsenOlesen,AmbjornOlesen,DelDebbio97,DelDebbio98,KovacsTomboulis,Engelhardt,Forcrand,ForcrandPepe,Greensite}.

Twisted boundary conditions of a different kind, imposed on the fields of two-dimensional $\mathbb{CP}^{N_c-1}$ sigma models (with $N_c$ the number of colors in the related Yang--Mills theory) and their quantum-mechanical reductions, have been used to study fractional instantons, bions and resurgence \cite{DunneUnsalCP,DunneUnsalContinuity,MisumiNittaSakaiBion,FujimoriComplexBion,FujimoriRenormalon}. The relation between four-dimensional SU($N_c$) Yang--Mills theory on a twisted three-torus and the two-dimensional $\mathbb{CP}^{N_c-1}$ model was studied in Ref.~\cite{YamazakiYonekura}. The preservation of 't Hooft anomalies under twisted compactification was investigated in sigma models and QCD-like theories \cite{TanizakiMisumiSakai,TanizakiKikuchiMisumiSakai}, and the relation between the anomalies of Yang--Mills theory and the $\mathbb{CP}^{N_c-1}$ model was studied in Ref.~\cite{Yamazaki}. Fractional instantons at weak coupling have been observed in numerical studies of SU(3) lattice gauge theory on a twisted spatial three-torus \cite{ItouFractional}. The relation between fractional instantons of the $\mathbb{CP}^{N_c-1}$ model and of Yang--Mills theory with two small compact directions has also been studied on tori with intersecting 't Hooft fluxes \cite{HayashiMisumiNittaOhashiTanizaki}.

The proof given here is independent of these semiclassical pictures. It assumes neither a distribution of center vortices nor a vortex-mediated potential. After gauge fixing on each compact torus, a residual $\mathbb Z_2$ center gauge field on the noncompact plane remains, and we sum over it exactly. The magnetic twist is essential to the global action bound that controls fluctuations throughout the group integration domain. We use this bound to construct a convergent expansion about the Gaussian theory. The setting differs from weak-coupling finite-group expansions \cite{AdhikariCao} and Abelian Coulomb phases \cite{FrohlichSpencer,Guth,GarbanSep,Driver4}. Relevant precedents are the Gaussian expansions in lattice Higgs theory \cite{BalabanH1,BalabanH2,BalabanH3,BalabanHiggs,FradkinShenker,BorgsNill,KennedyKing,Chatterjee,ChatterjeeYakir} and low-temperature and finite-temperature constructions \cite{BricmontKurodaLebowitz,BorgsSeiler}. In our case magnetic flux replaces the Higgs field in obtaining a massive quadratic reference. We use cluster and forest expansions \cite{GJS,GJBook,Brydges,Cammarota,SeilerBook,BFS,Simon,KP,FernandezProcacci,Bissacot,ForestAR,ForestBK} and reflection positivity \cite{LuscherTransfer,MenottiPelissetto,OS1,OS2}.

Constructive bound-state proofs using the Bethe--Salpeter equation \cite{SalpeterBethe} are known in two-dimensional scalar theory \cite{SpencerKernel,GlimmJaffeKernels,SpencerZirilli,Eckmann,KochKernels}. Related methods were developed for lattice scalar and stochastic models \cite{VeigaSpectral,VeigaInterband,VeigaStagger,VeigaTwoParticle} and for meson and baryon pairs at strong coupling \cite{VeigaMeson,VeigaBaryon,VeigaBaryonErr}. The main difficulty is to control the irreducible interaction beyond the two-particle threshold in the exact Wilson theory. The cubic vertices and configurations far from the flat connection must both be included. We use center symmetry to show that contributions with too few propagator lines between distant pairs cancel in the inverse pair correlation. These cancellations give the decay needed to continue the kernel beyond threshold. The on-shell tree interaction then gives the leading attraction, and the spectral representation identifies the bound state in the physical Hilbert space.

Related work on gauge-field renormalization \cite{BalabanGreen,BalabanUV3,BalabanLF1,BalabanLF2,Magnen}, two-dimensional gauge theory \cite{Driver2,Levy,Fine}, and large-color reduction \cite{EK,TEK1,TEK2,TEK2010,TEK2014,Kovtun,Teper,Azeyanagi} concerns different limits.

Sections~\ref{sec:model} and \ref{sec:strategy} state the results and explain the physical mechanism through the tree amplitude and a one-dimensional effective model. Section~\ref{sec:continuum} discusses the continuum limit and the relation between binding and confinement. These sections can be read without the detailed proofs, and Sec.~\ref{sec:proofstrategy} outlines their logical structure. Section~\ref{sec:coerc} derives the global action bound, and Sec.~\ref{sec:vacuum} constructs the vacuum and proves the gap limits. Section~\ref{main:kernel} controls the two-particle irreducible kernel, Sec.~\ref{sec:poles} identifies the physical torelon poles, Sec.~\ref{sec:tree} computes their interaction, and Sec.~\ref{sec:bubble} proves binding and identifies the neutral gap. Appendices~\ref{app:gauge}--\ref{app:spectraldetails} give technical proofs, Appendix~\ref{app:polsplit} computes the one-loop polarization splitting, Appendix~\ref{sec:excited} treats excited bound states, and Appendix~\ref{app:notation} lists notation and terminology.


\section{Model and main results}
\label{sec:model}
\subsection{Model and twist}

We use a four-dimensional hypercubic lattice with spacing $a$. Write a lattice site as $(\boldsymbol{x},\boldsymbol{y})$, where $\boldsymbol{x}=(x_1,x_2)$ and $\boldsymbol{y}=(y_3,y_4)$. Direction 1 is Euclidean time and direction 2 is the noncompact spatial direction. We first let $\boldsymbol{x}$ range over a finite rectangle $\Lambda_2\subset\mathbb Z^2$ with open boundaries. Directions 3 and 4 are periodic with $N\geq2$ sites each, so $\boldsymbol{y}\in T_N^2=(\mathbb Z/N\mathbb Z)^2$. The full lattice is $\Lambda=\Lambda_2\times T_N^2$ and the torus size is $L=aN$. We refer to $\Lambda_2$ as the base lattice (the $x_1,x_2$ plane). We use dimensionless integer coordinates and dimensionless lattice momenta. Boldface distinguishes coordinate and momentum vectors from their components. Physical masses and energies are in units with $\hbar=c=1$. Throughout, $N$ is a lattice size, not the number of colors.

The superscript $\mathrm{T}$ denotes transpose without complex conjugation, $\dagger$ denotes the adjoint, and a superscript $*$ on a scalar denotes complex conjugation.

The SU(2) matrix $U_\mu(\boldsymbol{x},\boldsymbol{y})$ is attached to the link starting at $(\boldsymbol{x},\boldsymbol{y})$ and pointing in the positive direction $\mu=1,2,3,4$. A link traversed backwards contributes the Hermitian conjugate of the corresponding positively oriented link. We retain only links with both endpoints in the lattice, including the periodic links from $y_\mu=N-1$ to $y_\mu=0$ for $\mu=3,4$, which we call seam links. At $N=2$ two distinct positive links can have the same unordered endpoints, but are still distinct integration variables. An elementary plaquette $p$ is an oriented unit square, and $U_p$ is the ordered product of its four links. Writing $\boldsymbol{z}=(\boldsymbol{x},\boldsymbol{y})$ for a full lattice site and $\hat\mu$ for a unit lattice step (restricted to the base or compact sublattice when appropriate), we use
\begin{equation*}
 U_{\mu\nu}(\boldsymbol{z})=U_\mu(\boldsymbol{z})U_\nu(\boldsymbol{z}+\hat\mu)U_\mu^\dagger(\boldsymbol{z}+\hat\nu)U_\nu^\dagger(\boldsymbol{z}).
\end{equation*}
A site gauge transformation $g(\boldsymbol{z})\in\mathrm{SU}(2)$ acts as
\begin{equation*}
 U_\mu(\boldsymbol{z})\longmapsto g(\boldsymbol{z})U_\mu(\boldsymbol{z})g^\dagger(\boldsymbol{z}+\hat\mu).
\end{equation*}

We implement one unit of magnetic 't Hooft flux with a fixed sign $b_p=\pm1$ on each plaquette. In the 34 plane take $b_{34}(\boldsymbol{x},\boldsymbol{y})=-1$ for $\boldsymbol{y}=(N-1,N-1)$ at every $\boldsymbol{x}$, and take $b_p=1$ on all other plaquettes. The sign product on each compact torus is $-1$, and the sign product around each elementary cube is $+1$. The signs are not integrated over. With $\beta=4/g_0^2$, where $g_0$ is the bare coupling, the Wilson action is
\begin{equation}
 S_{\rm W}[U]=\beta\sum_p\left(1-\tfrac12\operatorname{Tr}(b_p U_p)\right).
 \label{wilsonfull}
\end{equation}
For the estimates it is convenient to use the action without the overall factor $\beta$. The corresponding action $S_0$ and the expectation of a function $F$ of the links are
\begin{align}
 S_0(U)&=S_{\rm W}[U]/\beta,\label{wilson}\\
 \langle F\rangle_{\beta,\Lambda}&=\frac{1}{Z_{\beta,\Lambda}}\int \prod_{(\boldsymbol{x},\boldsymbol{y}),\mu}dU_\mu(\boldsymbol{x},\boldsymbol{y})\, F(U)e^{-\beta S_0(U)}.\label{measure}
\end{align}
Here $U$ denotes the full collection of link matrices. The sum in the Wilson action includes every elementary plaquette once. The product in Eq.~\eqref{measure} includes every existing positively oriented link once, with normalized SU(2) Haar measure. The partition function $Z_{\beta,\Lambda}$ is the same integral with $F=1$, before division by $Z_{\beta,\Lambda}$. The infinite-volume limit of this expectation as $\Lambda_2$ exhausts $\mathbb Z^2$ at fixed $N$ and $g_0$ is denoted by $\langle F\rangle$. We work at zero topological angle. For two observables $F,F'$ the connected correlation is $\langle FF'\rangle_c=\langle FF'\rangle-\langle F\rangle\langle F'\rangle$.

We call the periodic-link theory with fixed plaquette signs the plaquette-sign formulation, and its equivalent description with twisted boundary conditions the twisted formulation. In the latter formulation let $\Gamma_3=i\sigma_1$ and $\Gamma_4=i\sigma_3$ be constant transition matrices, where $\sigma_1,\sigma_2,\sigma_3$ are the Pauli matrices, so $\Gamma_3\Gamma_4=-\Gamma_4\Gamma_3$. Write $U_\mu^{\rm tw}$ for links in this formulation. Their boundary conditions are
\begin{equation}
 U_\mu^{\rm tw}(\boldsymbol{z}+N\hat\nu)=\Gamma_\nu U_\mu^{\rm tw}(\boldsymbol{z})\Gamma_\nu^\dagger,
 \qquad \nu=3,4.
 \label{twistedbc}
\end{equation}
On the fundamental cell the periodic links in Eq.~\eqref{wilsonfull} are
\begin{equation}
 U_\mu(\boldsymbol{z})=
 \begin{cases}
 U_\mu^{\rm tw}(\boldsymbol{z})\Gamma_\mu,&\mu=3,4,\ y_\mu=N-1,\\
 U_\mu^{\rm tw}(\boldsymbol{z}),&\text{otherwise}.
 \end{cases}
 \label{seamlinkmap}
\end{equation}
Haar measure is unchanged. In a plaquette crossing only one seam the transition matrices cancel against the conjugation of the translated link. In the plaquette crossing both compact seams their commutator is $-1$. The resulting Wilson action for periodic links is precisely Eq.~\eqref{wilsonfull}. Thus the fixed plaquette signs encode the magnetic flux without changing the gauge group to SO(3) or summing over flux sectors.

We call an observable local if it depends on finitely many links, including loops winding around the finite torus. It is gauge invariant if unchanged by all site gauge transformations. In Sec.~\ref{sec:mass} we construct the infinite-volume Hilbert space from such observables by reflection positivity. A local observable $F$ supported at nonnegative times defines a state $|F\rangle$. The corresponding vacuum-subtracted state is $|F-\langle F\rangle\rangle$. The positive transfer operator $T$ translates a state forward by one lattice time step. It satisfies $T|\Omega\rangle=|\Omega\rangle$, where $|\Omega\rangle$ is the normalized vacuum. Its Hamiltonian is $H=-a^{-1}\log T$, defined by spectral calculus on states orthogonal to the kernel of $T$ (zero transfer eigenvalues correspond formally to infinite energy). The lattice measure in Eq.~\eqref{measure} depends on $\Lambda_2$, $N$ and $g_0$ alone, not on $a$. The factor $a^{-1}$ in the Hamiltonian converts lattice energies into physical energies and masses. We use $m_{\rm gap}$ for the lower edge of the energy spectrum on the space orthogonal to the vacuum. This definition does not require an isolated eigenvalue.

There are two global $\mathbb Z_2$ center symmetries, which we call the compact center symmetries. Each multiplies the links crossing one compact seam by $-1$. A loop winding once around that direction changes sign, while a contractible Wilson loop is invariant. Both symmetries commute with time evolution. In the theory viewed from the noncompact plane, these are zero-form symmetries descending from the four-dimensional center one-form symmetry along the two compact cycles. The remaining center one-form symmetry acts on Wilson loops in the noncompact plane. We use $m_{\rm n}$ for the energy gap in the center-neutral sector (invariant under both symmetries), with the vacuum excluded. All physical states considered here are gauge invariant. Center charge is therefore distinct from a local gauge charge. We label the electric-flux sectors by $\boldsymbol e=(e_3,e_4)\in\mathbb Z_2^2$, with seam eigenvalues $(-1)^{e_3}$ and $(-1)^{e_4}$. Charged states (torelons in the winding channels) have $\boldsymbol e\ne(0,0)$, and the neutral sector has $\boldsymbol e=(0,0)$. 

\subsection{Torelons and sources}\label{sec:torelonfree}
\begin{figure}[!t]
\centering
\includegraphics[width=0.82\linewidth]{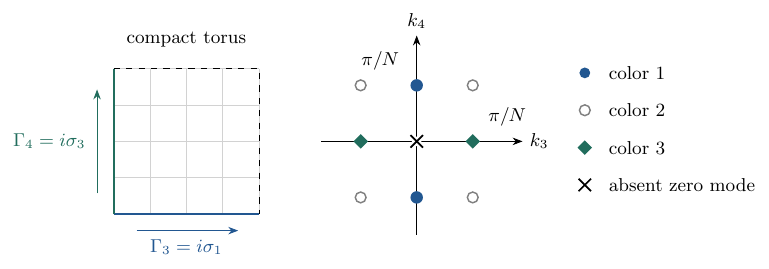}
\caption{Twisted boundary conditions and the lowest adjoint momenta. The dashed edges denote periodic identifications with transition matrices $\Gamma_3=i\sigma_1$ and $\Gamma_4=i\sigma_3$. Color 1 is antiperiodic in direction 4, color 3 in direction 3, and color 2 in both directions. The four filled points give the lowest compact momenta, with two physical polarizations at each point. No adjoint color has a zero compact momentum.}
\label{fig:twistedmodes}
\end{figure}

The twisted lattice Laplacian determines the free spectrum. Write $U_\mu^{\rm tw}=\exp(ig_0\sum_{c=1}^3 A_\mu^c\sigma_c/2)$ near the classical vacuum $U_\mu^{\rm tw}=\mathbf 1_2$, which we call the flat connection because every signed plaquette $b_pU_p$ in the plaquette-sign formulation equals the identity there. Here $A_\mu^c$ is the dimensionless canonical link field and $c$ labels its color component. Conjugation by $i\sigma_1$ leaves the first color component unchanged and reverses the other two. Conjugation by $i\sigma_3$ leaves the third component unchanged and reverses the first two. The allowed dimensionless compact momenta $\boldsymbol k=(k_3,k_4)$ in the three color directions are therefore
\begin{equation}
 \frac{2\pi}{N}(n_3,n_4+1/2),\quad
 \frac{2\pi}{N}(n_3+1/2,n_4+1/2),\quad
 \frac{2\pi}{N}(n_3+1/2,n_4),
 \label{compactmomenta}
\end{equation}
with integers $n_3,n_4$ modulo $N$. For a given compact momentum the free lattice dispersion at spatial momentum $p$ in direction 2 follows from the pole of the propagator of the quadratic Wilson action,
\begin{equation}
 4\sinh^2\!\bigl(\omega(p,\boldsymbol k)/2\bigr)
 =4\sin^2(p/2)+4\sum_{\nu=3,4}\sin^2(k_\nu/2).
 \label{freedispersion}
\end{equation}
The compact adjoint Laplacian has minimum eigenvalue $4\sin^2(\pi/(2N))$. Thus the minimum excitation energy at $p=0$ is $\omega_0=2\operatorname{arcsinh}\sqrt{s_N}$, where $s_N=\sin^2(\pi/(2N))$ (Fig.~\ref{fig:twistedmodes}).

The lowest charged free modes have two spatial polarizations. Viewed from the two noncompact dimensions the two modes are a massive vector (V) and a scalar (S). At rest the vector is polarized along direction 2 and the scalar within the compact torus. Both polarizations are transverse to the compact momentum. Under reflection of direction 2 the vector is odd and the scalar is even. In the plaquette-sign formulation define the untraced Polyakov loops by
\begin{equation}
 W_\mu(\boldsymbol{x},\boldsymbol{y})=\prod_{j=0}^{N-1}U_\mu(\boldsymbol{x},\boldsymbol{y}+j\hat\mu),\qquad \mu=3,4,
 \label{windingproduct}
\end{equation}
where the factors are ordered along the path, from left to right as $j$ increases. The ordinary winding trace along direction 3 couples linearly to the scalar polarization $A_3$ of the lowest color-1 mode. To couple to the vector polarization along direction 2 we insert the plaquette $U_{24}$ into the winding loop. The direction-4 sources are obtained in the same way. In the plaquette-sign formulation define
\begin{equation}
 \begin{aligned}
 P_\mu(\boldsymbol{x},\boldsymbol{y})&=\tfrac12\operatorname{Tr}W_\mu(\boldsymbol{x},\boldsymbol{y}),\qquad \mu=3,4,\\
 Q_3(\boldsymbol{x},\boldsymbol{y})&=\tfrac14\operatorname{Tr}\!\left[W_3(\boldsymbol{x},\boldsymbol{y})(U_{24}(\boldsymbol{x},\boldsymbol{y})-U_{24}^\dagger(\boldsymbol{x},\boldsymbol{y}))\right],\\
 Q_4(\boldsymbol{x},\boldsymbol{y})&=\tfrac14\operatorname{Tr}\!\left[W_4(\boldsymbol{x},\boldsymbol{y})(U_{23}(\boldsymbol{x},\boldsymbol{y})-U_{23}^\dagger(\boldsymbol{x},\boldsymbol{y}))\right].
\end{aligned}
 \label{windingsources}
\end{equation}
The momentum projections in Sec.~\ref{sec:poles} use translations in the twisted formulation, including the compensating seam transformations when expressed in periodic links.

A translation by $N$ steps in direction 3 or 4 multiplies a winding trace by its center-symmetry eigenvalue for the other direction, because the two transition matrices anticommute. Thus $e^{iNk_3}=(-1)^{e_4}$ and $e^{iNk_4}=(-1)^{e_3}$. In the linearized theory the three color components carry electric flux $\boldsymbol e=(1,0),(1,1),(0,1)$, respectively. Thus a pair of adjoint modes is center neutral precisely when its two colors coincide. The lowest color-2 mode has free energy $2\operatorname{arcsinh}[\sqrt{2}\sin(\pi/(2N))]>\omega_0$. It is not among the lowest external pair modes, but contributes to their interaction through exchange. We call $(1,0)$ and $(0,1)$ the two light flux sectors.

The operators $P_3,Q_3$ couple to the scalar and vector color-1 modes, respectively, after projection onto the corresponding compact momentum. The direction-4 sources create the color-3 modes. Section~\ref{sec:poles} constructs the corresponding interacting one-particle poles and shows that the rest masses take at most two distinct values, denoted by $m_{\mathrm V}$ and $m_{\mathrm S}$. We write $m_{\rm ch}=\min(m_{\mathrm V},m_{\mathrm S})$, where the subscript ch stands for center charged. Theorem~\ref{thm:poles} establishes that this is also the gap of the full theory.

We denote the dimensionless noncompact spatial momentum by $p$ for one particle and $P$ for a pair. We write $\mathcal E=aE$ for a lattice energy corresponding to the physical energy $E$. In particular $\mathcal E_{\rm gl}(P)$ is the glueball energy as a function of total momentum.

We use the following spatial magnetic plaquette operators to probe the neutral channel.
\begin{equation}
 \begin{aligned}
 \mathcal O_{\mathrm S}(\boldsymbol{x})&=g_0^{-2}\sum_{\boldsymbol{y}}\left[1-\tfrac12\operatorname{Tr}(b_{34}(\boldsymbol{x},\boldsymbol{y})U_{34}(\boldsymbol{x},\boldsymbol{y}))\right],\\
 \mathcal O_{\mathrm V}(\boldsymbol{x})&=g_0^{-2}\sum_{\boldsymbol{y},\nu=3,4}\left[1-\tfrac12\operatorname{Tr}U_{2\nu}(\boldsymbol{x},\boldsymbol{y})\right].
\end{aligned}
 \label{magneticsources}
\end{equation}
The factor $g_0^{-2}$ gives a finite quadratic operator at weak coupling. The subscripts refer to the scalar and vector torelon pairs to which the operators couple at leading order at threshold, not to the transformation properties of the operators themselves. Both operators are even under reflection of direction 2. The corresponding continuum operators are proportional to the compact integrals of $\operatorname{Tr}F_{34}^2$ and $\operatorname{Tr}(F_{23}^2+F_{24}^2)$, respectively. The winding sources divided by $g_0$ have linear Gaussian limits, whereas the normalized magnetic plaquette operators have quadratic limits, giving one- and two-particle free spectral weights, respectively.

\subsection{Main results}
All results below are for a fixed integer $N\geq2$, with $g_0>0$ sufficiently small. They concern dimensionless quantities such as $am$ and $Lm$. The value of $a>0$ is arbitrary as a choice of units. Unless stated otherwise, the limit $g_0\to0$ is taken at fixed $N$ and is not a continuum limit at fixed physical $L$. The coupling threshold is independent of the base volume. Positive constants $c,c'$ in estimates may change from line to line. Constants, including those implicit in $\mathcal O(\cdot)$ as $g_0\to0$, may depend on $N$, on fixed auxiliary parameters and, for local sources, on their fixed supports, unless uniformity is stated explicitly. No estimate uniform as $N\to\infty$ is claimed. The order of choices is specified in Sec.~\ref{sec:neutralcut}.

In physical terms, the constructed vacuum preserves both compact center symmetries, has exponentially decaying correlations and obeys an area-law bound for Wilson loops (Theorem~\ref{thm:vacuum}). The lightest states are torelons with energy $\omega_0+\mathcal O(g_0^2)$ in lattice units, and the lightest neutral states lie near $2\omega_0$ (Theorems~\ref{thm:gap} and \ref{thm:poles}). The irreducible neutral pair interaction is analytic beyond the two-torelon threshold and its leading term is the Wilson tree amplitude (Proposition~\ref{thm:kernel} and Sec.~\ref{sec:tree}). The attraction binds two torelons into a glueball, which gives the neutral gap (Theorems~\ref{thm:binding} and \ref{thm:dispersion}). Proposition~\ref{thm:kernel} and Theorem~\ref{thm:poles} give the main technical inputs to the binding proof.
The proofs use gauge-fixed propagators, whose poles need not describe gauge-invariant states. We therefore define physical poles in the reconstructed Hilbert space.

\begin{definition}[Physical pole]\label{def:physicalpole}
Fix the noncompact spatial momentum $P$, electric flux, compact momentum (with the twist included) and reflection parity whenever it is compatible with the momentum. Let $T_P$ be the positive transfer operator in this physical Hilbert space, with the vacuum excluded. A physical pole at a finite real lattice energy $\mathcal E_*=aE_*$ corresponds to an isolated eigenvalue of $T_P$,
\[
 T_P|\psi\rangle=e^{-\mathcal E_*}|\psi\rangle,\qquad |\psi\rangle\ne0.
\]
The multiplicity of the pole is the dimension of this eigenspace. The pole is simple if this dimension is one. A local observable has nonzero weight at the pole if its corresponding state has nonzero overlap with the eigenspace.
\end{definition}
For vacuum-subtracted states $|F_i;P\rangle$ created by local gauge-invariant sources in the chosen sector, write
\begin{equation}
 G^{\rm phys}_{ij}(n,P)=\langle F_i;P|T_P^n|F_j;P\rangle,\qquad n\geq0.
 \label{physicalcorrdef}
\end{equation} For an orthonormal basis $|\psi_\alpha\rangle$ of the eigenspace at $\mathcal E_*$, its contribution is $Z_{ij}e^{-n\mathcal E_*}$ with
\begin{equation}
 Z_{ij}=\sum_\alpha\langle F_i;P|\psi_\alpha\rangle\langle\psi_\alpha|F_j;P\rangle.
 \label{physicalweightdef}
\end{equation} The discrete Laplace transform of the correlation $\sum_{n\geq0}e^{n\mathcal E}G^{\rm phys}_{ij}(n,P)$ contains
\[
 \frac{Z_{ij}}{1-e^{\mathcal E-\mathcal E_*}}=\frac{Z_{ij}}{\mathcal E_*-\mathcal E}+\text{regular terms}.
\]
The regular terms are analytic at the pole, which is first order even for a degenerate eigenspace, and the rank of $Z$ counts the states detected by the chosen sources. Multiplicities add across symmetry sectors. Appendix~\ref{app:spectraldetails} constructs the fixed-momentum space and relates the spectral weights to the full eigenspace dimension.

For a closed oriented contour $C$ in the base at fixed compact site, write $U(C)$ for the ordered product of link matrices along the contour. A reversed link contributes its Hermitian conjugate. For a simple contour, $A(C)$ is the number of elementary base plaquettes enclosed by $C$.

\begin{theorem}[Vacuum and clustering]\label{thm:vacuum}
The open-rectangle limit defines a reflection-positive vacuum for local gauge-invariant observables, invariant under translations of the base. For local observables $F,F'$, let $F'_{\boldsymbol x}$ denote the translate of $F'$ by $\boldsymbol x$ in the base. Their connected correlation satisfies
\[
 |\langle FF'_{\boldsymbol x}\rangle_c|\leq c_{F,F',g_0}e^{-\mu_* (|x_1|+|x_2|)}
\]
with a positive rate $\mu_*$ independent of the base volume and of sufficiently small $g_0$. The prefactor may depend on the coupling and the two observables, but not on their relative translation. For a simple closed contour $C$ in the base at fixed compact site $\boldsymbol{y}$ enclosing $A(C)$ plaquettes, the fundamental Wilson loop obeys $|\langle \operatorname{Tr}U(C)/2\rangle|\leq[\tanh(\beta N^2)]^{A(C)}$ [Eq.~\eqref{areabound}].
\end{theorem}
The finite-volume measure is invariant under both compact center transformations, and this invariance passes to the open-rectangle limit. In particular, $\langle P_\mu\rangle=0$ for $\mu=3,4$, and charged correlations decay exponentially by Theorem~\ref{thm:vacuum}. The two compact center symmetries are thus unbroken in the constructed vacuum. The Wilson-loop bound gives a lower bound $-\log\tanh(\beta N^2)>0$ on the string tension in lattice units if the tension exists. This behaves as $2e^{-2\beta N^2}$ and follows from the exact sum over center signs in Sec.~\ref{sec:center}.
\begin{theorem}[Weak-coupling gap limits]\label{thm:gap}
In this vacuum representation the full and center-neutral gaps are positive and satisfy
\[
 \lim_{g_0\to0}am_{\rm gap}=\omega_0,\qquad
 \lim_{g_0\to0}am_{\rm n}=2\omega_0.
\]
\end{theorem}

\begin{theorem}[Physical charged poles]\label{thm:poles}
In a fixed neighborhood of zero noncompact spatial momentum, the eight lowest free charged modes continue to physical one-particle poles, counted with multiplicity, with nonzero weights in the appropriate compact-momentum projections of $P_3,Q_3,P_4,Q_4$. Label the eight branches by $j=1,\ldots,8$ (four lowest compact momenta, each with two polarizations). In lattice units their dispersion is $\mathcal E_j(p)=am_j+c_jp^2/2+\mathcal O(p^4)$, with $c_j=1/\sinh\omega_0+\mathcal O(g_0^2)$. There are at most two distinct rest masses $m_{\mathrm V},m_{\mathrm S}$ with $am_{\mathrm V}=\omega_0+\mathcal O(g_0^2)$ and $am_{\mathrm S}=\omega_0+\mathcal O(g_0^2)$. The full gap equals $m_{\rm ch}=\min(m_{\mathrm V},m_{\mathrm S})$, the lowest energy in the nonzero electric-flux sectors.
\end{theorem}

We consider neutral pairs of lowest torelons with opposite compact momenta. For each polarization $J=\mathrm V,\mathrm S$, let $|1;JJ\rangle$ and $|3;JJ\rangle$ denote the normalized pairs of free modes with color 1 and 3, respectively, and opposite lowest compact momenta. The corresponding electric fluxes of each constituent are $(1,0)$ and $(0,1)$. The two combinations that mix in the attractive flux-symmetric block are
\[
 |JJ;+\rangle=\frac{|1;JJ\rangle+|3;JJ\rangle}{\sqrt2},\qquad J=\mathrm V,\mathrm S.
\]
These vectors define the free channel basis. Let $b$ be the trial binding energy in units of $g_0^4/L$, and let $d=L(m_{\mathrm V}-m_{\mathrm S})/g_0^4$ be the scaled polarization mass difference. The plaquette signs are denoted separately by $b_p$. The two thresholds measured from $2m_{\rm ch}$, in units of $g_0^4/L$, are $|d|+d$ for the vector pair and $|d|-d$ for the scalar pair. Their square roots after adding $b$ enter the inverse pair propagator, as explained in Sec.~\ref{sec:thresholdpicture}. Define
\begin{equation}
 \gamma_N=\frac{1}{8(N\sinh\omega_0)^{3/2}}.
 \label{eq:thresholdconstants}
\end{equation}
In the basis $(\mathrm V,\mathrm V),(\mathrm S,\mathrm S)$ of these two flux-symmetric channels, the leading matrix near the two-torelon threshold is the sum of an inverse pair-propagator term and a constant term from the tree amplitude discussed in Sec.~\ref{sec:treepicture},
\begin{equation}
 M_+(b,d)=\begin{pmatrix}\sqrt{b+|d|+d}&0\\0&\sqrt{b+|d|-d}\end{pmatrix}
 -\gamma_N\begin{pmatrix}6+8s_N+12s_N^2&2\\2&6-8s_N+12s_N^2\end{pmatrix}.
 \label{overviewmatrix}
\end{equation}
Define $f(d)$ as the unique positive $b$ at which the smallest eigenvalue of $M_+(b,d)$ vanishes. Lemma~\ref{lem:thresholdmatrix} proves existence and uniqueness, and Theorem~\ref{thm:binding} relates this root to the binding energy. We leave the dependence of $f$ on $N$ implicit.

For degenerate polarization masses, the coefficient is
\begin{equation}
 f(0)=\gamma_N^2(6+12s_N^2+\sqrt{64s_N^2+4})^2.\label{eq:fzero}
\end{equation}
As $d\to+\infty$ only the $(\mathrm S,\mathrm S)$ pair remains light in this block, with limit $f(+\infty)=\gamma_N^2(6-8s_N+12s_N^2)^2$. As $d\to-\infty$ only the $(\mathrm V,\mathrm V)$ pair remains light, with limit $f(-\infty)=\gamma_N^2(6+8s_N+12s_N^2)^2$. These limits follow from Lemma~\ref{lem:thresholdmatrix}, which also shows $f(d)>f(+\infty)$ for every finite $d$. The limiting value as $d\to+\infty$ is therefore the sharp lower bound over the possible splittings.

\begin{theorem}[Physical bound state]\label{thm:binding}
At zero total compact and noncompact spatial momentum there is a simple physical glueball pole with nonzero magnetic plaquette weight and mass
\begin{equation}
 m_{\rm gl}=2m_{\rm ch}-\frac{g_0^4}{L}f(d)+\mathcal O(g_0^5/L),
 \qquad d=\frac{L(m_{\mathrm V}-m_{\mathrm S})}{g_0^4}.
 \label{main:mass}
\end{equation}
Here $f(d)$ is the root of Eq.~\eqref{overviewmatrix} defined above. It satisfies $f(d)>f(+\infty)>0$ for real $d$, and the error constant is uniform in the actual coupling-dependent splitting. At zero total compact and noncompact spatial momentum, the neutral spectrum also contains energy $2am_{\rm ch}$ in lattice units.
\end{theorem}
The binding energy therefore obeys $2m_{\rm ch}-m_{\rm gl}\geq g_0^4 f(+\infty)/L-c|g_0|^5/L$ for every $N$ in the stated regime. The polarization splitting can start at order $g_0^2/L$, whereas binding starts at order $g_0^4/L$. If the one-loop splitting is nonzero, $d$ diverges like $g_0^{-2}$ and its sign selects $f(+\infty)$ or $f(-\infty)$. The general function $f(d)$ is needed to cover possible vanishing splittings.

\begin{theorem}[Neutral gap and dispersion]\label{thm:dispersion}
The isolated pole continues to a neighborhood $|P|<c g_0^2$ of zero noncompact spatial momentum, with curvature $\mathcal E_{\rm gl}''(0)=1/(2\sinh\omega_0)+\mathcal O(g_0)>0$ in lattice units and a minimum at zero momentum. In the full center-neutral sector with the vacuum excluded, the spectrum of $H$ is bounded below by this rest energy, including all total compact and noncompact momenta. Hence $m_{\rm n}=m_{\rm gl}$.
\end{theorem}
The curvature is the inverse kinetic mass in lattice units, so at leading order the glueball kinetic mass is twice that of a torelon. The proof locations are listed in Sec.~\ref{sec:proofstrategy}. A pole at fixed momentum need not be an isolated eigenvalue of the full infinite-volume Hamiltonian.

\subsection{Polarization splitting and physical observables}
The binding theorem is independent of the sign of the polarization splitting. Define $\Delta_N^{(1)}=\lim_{g_0\to0}L(m_{\mathrm V}-m_{\mathrm S})/g_0^2$, whose existence and one-loop expression are established in Lemma~\ref{lem:polmatch}. If $\Delta_N^{(1)}>0$, the mass-shift matching in Lemma~\ref{lem:polmatch} gives $m_{\mathrm S}<m_{\mathrm V}$ and $d\to+\infty$. The scalar torelon is then lighter than the vector torelon and
\begin{equation}
 m_{\rm gl}=2m_{\rm ch}-\frac{g_0^4}{L}f(+\infty)+\mathcal O(g_0^5/L).
 \label{main:testedbinding}
\end{equation}
For $\Delta_N^{(1)}<0$ the corresponding coefficient is $f(-\infty)$. These implications follow analytically from the mass-shift matching and the threshold matrix. The interval evaluation in Appendix~\ref{app:polsplit} gives $\Delta_N^{(1)}>0$ at the sizes in Table~\ref{tab:polsplit}. Hence Eq.~\eqref{main:testedbinding} holds at each of these sizes, with $m_{\mathrm S}<m_{\mathrm V}$.

\begin{table}[!t]
\centering
\begin{tabular}{c c c}
\hline
$N$ & Interval for $\Delta_N^{(1)}$ & $f(+\infty)$\\
\hline
2 & $[0.114687,0.114688]$ & 0.00939698\\
3 & $[0.094365,0.094366]$ & 0.00934283\\
4 & $[0.075309,0.075310]$ & 0.01147405\\
6 & $[0.060398,0.060399]$ & 0.01440801\\
8 & $[0.056570,0.056571]$ & 0.01585377\\
12 & $[0.054465,0.054466]$ & 0.01705878\\
16 & $[0.053822,0.053823]$ & 0.01751870\\
\hline
\end{tabular}
\caption{Rigorous outward-rounded intervals for the one-loop coefficient $\Delta_N^{(1)}$ in $L(m_{\mathrm V}-m_{\mathrm S})=\Delta_N^{(1)}g_0^2+\mathcal O(g_0^3)$ and the binding coefficient $f(+\infty)$. At these sizes, positive splitting makes scalar torelons lighter than vector torelons for sufficiently weak coupling. See Appendix~\ref{app:polsplit} for numerical integration.}
\label{tab:polsplit}
\end{table}

The sums over compact sites in the magnetic operators select zero total compact momentum. As a consequence of Theorems~\ref{thm:binding} and \ref{thm:dispersion}, for at least one of $i=\mathrm V,\mathrm S$, the connected correlation projected to zero noncompact spatial momentum satisfies
\begin{equation}
 -\lim_{n\to\infty}\frac{1}{an}\log\sum_{x_2\in\mathbb Z}\langle \mathcal O_i((n,x_2))\mathcal O_i((0,0))\rangle_c=m_{\rm gl},
 \label{magneticgaplimit}
\end{equation}
where $n$ is the integer Euclidean time separation and $x_2$ is the spatial separation in lattice units.


Whenever $\Delta_N^{(1)}>0$, the scalar source $\mathcal O_{\mathrm S}$ has nonzero glueball weight by Eq.~\eqref{physicalresidue}, so the displayed limit holds for $i=\mathrm S$.

\paragraph*{Conjecture.}
The intervals in Table~\ref{tab:polsplit} decrease with $N$ over the evaluated sizes and the last two are close to $0.054$. Motivated by this numerical pattern, we conjecture that
\begin{equation}
 \Delta_N^{(1)}>0\qquad (N\geq2).
 \label{conj:polsign}
\end{equation}
If this conjecture holds, Eq.~\eqref{main:testedbinding} applies at every fixed $N\geq2$. The interval calculation establishes the sign only at the sizes in Table~\ref{tab:polsplit}. Neither the conjecture nor the one-loop calculation is an assumption of Theorems~\ref{thm:vacuum}--\ref{thm:dispersion}.

Table~\ref{tab:notation2} in Appendix~\ref{app:notation} summarizes the physical quantities and notation used throughout the paper.

\FloatBarrier

\section{Physical picture, strategy and outlook}\label{sec:strategy}
\subsection{Origin of the attraction}\label{sec:treepicture}
To see how the interaction changes the free torelon spectrum, we first examine the Wilson tree amplitude. In the canonical Wilson link convention $U_\mu^{\rm tw}=\exp(ig_0\sum_{c=1}^3 A_\mu^c\sigma_c/2)$, the tree interaction either preserves the constituent flux sector of a neutral pair or converts both constituents into the other light flux sector. The total electric flux remains zero. For each of the two light flux sectors, order the opposite-momentum pairs as $(\mathrm V,\mathrm V)$, $(\mathrm V,\mathrm S)$, $(\mathrm S,\mathrm V)$ and $(\mathrm S,\mathrm S)$, with the positive compact momentum first. There are eight such channels (two flux sectors and four polarization pairs). The same-sign pairs have two choices of flux, two choices of momentum sign, and three symmetric polarization combinations, giving twelve more channels. The twelve additional channels are needed to exclude a lighter neutral state at nonzero compact momentum. Let $\mathcal M$ denote the on-shell tree scattering matrix at threshold for the eight zero-total-compact-momentum channels, with $g_0^2/N^2$ and external pole factors removed. A negative eigenvalue means attraction. We obtain
\begin{equation}
\begin{gathered}
 \mathcal M=\begin{pmatrix}\mathcal M_{\rm diag}&\mathcal M_{\rm off}\\ \mathcal M_{\rm off}&\mathcal M_{\rm diag}\end{pmatrix},\\
 \mathcal M_{\rm diag}=\operatorname{diag}(-8s_N^2,0,0,-8s_N^2),\\
 \mathcal M_{\rm off}=\begin{pmatrix}
 -6-8s_N-4s_N^2&0&0&-2\\
 0&4(1-s_N)&-4(1-s_N)&0\\
 0&-4(1-s_N)&4(1-s_N)&0\\
 -2&0&0&-6+8s_N-4s_N^2
 \end{pmatrix}.
\end{gathered}
\label{eq:treeblocks}
\end{equation}
The remaining twelve channels are four copies of $\mathcal M_{\rm same}=\operatorname{diag}(-4s_N^2,0,-4s_N^2)$, in the order $(\mathrm V,\mathrm V)$, $(\mathrm V,\mathrm S)$, $(\mathrm S,\mathrm S)$. Hence $\mathcal M^{\rm full}=\mathcal M\oplus\mathcal M_{\rm same}^{\oplus4}$. Section~\ref{sec:tree} derives these blocks, including the special case $N=2$. Table~\ref{tab:exchange} separates representative flux-converting entries into contact and exchange terms, with the common factor $g_0^2/N^2$ and the external pole factors removed.

\begin{table}[!t]
\centering
\begin{tabular}{lrr}
\hline
Channel & Contact & Exchange\\
\hline
$(\mathrm V,\mathrm V)\to(\mathrm V,\mathrm V)$ & $-4s_N(1+s_N)$ & $-2(3+2s_N)$\\
$(\mathrm S,\mathrm S)\to(\mathrm S,\mathrm S)$ & $2-8s_N+4s_N^2$ & $-8(1-s_N)^2$\\
$(\mathrm V,\mathrm V)\to(\mathrm S,\mathrm S)$ & $2(1-2s_N)$ & $-4(1-s_N)$\\
$(\mathrm V,\mathrm S)\to(\mathrm V,\mathrm S)$ & $0$ & $4(1-s_N)$\\
\hline
\end{tabular}
\caption{Contact and exchange contributions to the tree amplitude converting color-1 pairs into color-3 pairs, with $g_0^2/N^2$ and external pole factors removed. Each row sums to the corresponding entry of $\mathcal M_{\rm off}$.}\label{tab:exchange}
\end{table}

\begin{figure}[!t]
\centering
\includegraphics[width=0.76\linewidth]{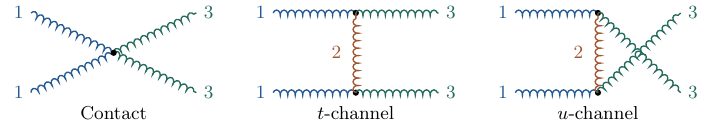}
\caption{Tree-level conversion of a color-1 pair into a color-3 pair. Besides the contact term, the nonvanishing $t$- and $u$-channel diagrams exchange color 2. Same-color cubic vertices vanish.}
\label{fig:treeexchange}
\end{figure}

In Fig.~\ref{fig:treeexchange} the exchanged gluon has color 2 and compact momentum $(\pm\pi/N,\pm\pi/N)$. Its free propagator denominator at threshold is $8s_N$. The cubic exchange diagrams give the main attraction between the equal-polarization pairs. At finite $N$ a contact term can also be negative. The separation into contact and exchange terms depends on the field parametrization. Attraction is determined by the eigenvalues of their on-shell sum in the normalized pair basis. The other blocks and their normalization are given in Sec.~\ref{sec:tree}.

\subsection{Threshold picture}\label{sec:thresholdpicture}
The leading interaction admits a simple one-dimensional description. In lattice units the free torelon kinetic mass is $\sinh\omega_0$, since $\omega(p)=\omega_0+p^2/(2\sinh\omega_0)+\mathcal O(p^4)$. Use the full tree matrix $\mathcal M^{\rm full}$ defined above, with negative eigenvalues corresponding to attraction. For constituent species $i,j$ (specified by flux sector, compact momentum sign and polarization), the sum of the two free kinetic energies at opposite noncompact momenta $p,-p$ is $p^2/\sinh\omega_0$ above their rest energies. With pair threshold differences $\Delta_{ij}=a(m_i+m_j-2m_{\rm ch})$, the leading relative Hamiltonian is
\begin{equation}
 -\frac{1}{\sinh\omega_0}\frac{d^2}{dr_2^2}
 +\operatorname{diag}_{ij}\Delta_{ij}
 +\frac{g_0^2\mathcal M^{\rm full}}{4N^2\sinh^2\omega_0}\delta(r_2).
 \label{relham}
\end{equation}
Here $r_2$ is measured in lattice units but treated as continuous in the threshold approximation. At a trial lattice energy $\mathcal E$ below threshold, define $B=2am_{\rm ch}-\mathcal E>0$ and $b=NB/g_0^4$. The relative energy is $-B$. The decaying channel wave is proportional to $\exp[-|r_2|\sqrt{(B+\Delta_{ij})\sinh\omega_0}]$. The light-channel decay length is of order $a/g_0^2$ in physical units at fixed $N$, which also sets the inverse length scale for the small total momentum used in the dispersion proof. Matching the derivative across the delta-function potential gives the threshold equation. For a single attractive channel with contact strength $-\lambda$ and $\lambda>0$, the result is $B=(\sinh\omega_0)\lambda^2/4$. In the coupled problem the jump condition is
\begin{equation}
 \det\left[\operatorname{diag}_{ij}\sqrt{B+\Delta_{ij}}+
 \frac{g_0^2}{8N^2(\sinh\omega_0)^{3/2}}\mathcal M^{\rm full}\right]=0.\label{eq:jump}
\end{equation}
Multiplying the matrix by $\sqrt N/g_0^2$ gives the normalization $\gamma_N$ in Eq.~\eqref{eq:thresholdconstants} and shows why the binding energy is of order $g_0^4/L$ in physical units. This effective model explains the result but is not an assumption in the proof.

In momentum space the threshold singularity of Eq.~\eqref{relham} is $\sqrt{\sinh\omega_0}/(2\sqrt{B+\Delta_{ij}})$. For a light pair this singularity compensates the factor $g_0^2$ in the interaction when $B$ is of order $g_0^4$. The pole therefore requires summing repeated pair propagation with interacting one-particle energies, not truncating the neutral correlation at finite perturbative order.

The inverse pair propagator supplies the diagonal square roots in Eq.~\eqref{overviewmatrix}, and the attractive flux-symmetric block of the tree amplitude supplies the constant matrix. Section~\ref{sec:physicalbinding} shows that no competing channel gives a deeper state.

\begin{figure}[!t]
\centering
\includegraphics[width=0.76\linewidth]{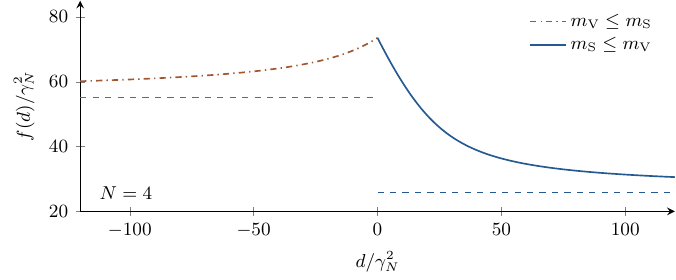}
\caption{Leading binding coefficient $f(d)$ for $N=4$. Both axes are divided by $\gamma_N^2$. The solid and dash-dotted branches denote $m_{\mathrm S}\leq m_{\mathrm V}$ and $m_{\mathrm V}\leq m_{\mathrm S}$, respectively. The cusp at $d=0$ comes from $|d|$ in the threshold shifts. Dashed lines show $f(\pm\infty)/\gamma_N^2$, approached with $\mathcal O(|d|^{-1/2})$ corrections at fixed $N$. Positive splitting (Table~\ref{tab:polsplit}) gives $d\to+\infty$ at weak coupling.}
\label{fig:bindingcoef}
\end{figure}

Figure~\ref{fig:bindingcoef} shows the dependence on the splitting for $N=4$. As a formal limit of the leading coefficients, $N\to\infty$ gives $f(0)\to1/\pi^3$ and $f(\pm\infty)\to9/(16\pi^3)$. These are not continuum mass-gap statements because the estimates are not uniform in $N$.

For $\Delta_N^{(1)}>0$, the leading spectrum of the six scalar-pair channels at zero noncompact momentum is given in Table~\ref{tab:lightspectrum}. The other fourteen channels have thresholds above the light threshold by order $g_0^2/L$. Their effect on the light matrix vanishes at leading order. Compact momenta in the table are in lattice units.

\begin{table}[!t]
\centering
\begin{tabular}{l@{\hspace{1.4em}}l@{\hspace{1.4em}}l}
\hline
Light channel & Compact momentum & Scaled binding $b$\\
\hline
Flux symmetric & $(0,0)$ & $f(+\infty)$\\
Flux antisymmetric & $(0,0)$ & Repulsive at tree level\\
Identical-species pairs (four) & $(0,\pm2\pi/N)$, & $16\gamma_N^2s_N^4$\\
 & $(\pm2\pi/N,0)$ & \\
\hline
\end{tabular}
\caption{Leading scalar-pair spectrum ($P=0$, $\Delta_N^{(1)}>0$).}\label{tab:lightspectrum}
\end{table}

The value $b=0$ corresponds to the threshold $2m_{\rm ch}$. The lowest pole and its physical weight are established in Sec.~\ref{sec:bubble}. The excited-pole statement, including the coincident compact momenta at $N=2$, is derived in Appendix~\ref{sec:excited}. The repulsive entry concerns the leading matrix only.

\subsection{Continuum outlook and relation to confinement}\label{sec:continuum}
The continuum limit at fixed physical $L$ requires $a\to0$, $N=L/a\to\infty$ and tuning of the bare coupling. When the renormalized coupling $g(L)$ at scale $1/L$ is held fixed, asymptotic freedom implies that $g_0^2$ decreases like $1/\log N$ at large $N$, in contrast to the limit $g_0\to0$ at fixed $N$ studied here. We conjecture a positive gap at $L\Lambda_{\rm YM}\ll1$, with $Lm_{\rm gap}\to\pi$ and $Lm_{\rm n}\to2\pi$ as $g(L)\to0$. Here $m_{\rm gap}$ is the gap of the full spectrum, including the electric-flux sectors.

A possible approach is a constructive renormalization group of the Ba\l aban type \cite{Balaban4DI,Balaban4DII,BalabanLF1,BalabanLF2}, stopping at a physical scale $\ell=L/N_*$ with fixed $N_*$. The endpoint action and transported observables would need estimates uniform in the fine-lattice size $N$ of the type proved in Secs.~\ref{sec:coerc}--\ref{main:kernel}, preserving the flux and center symmetries. Transport must include connected contributions from eliminated modes, preserve a dense set of physical states and, for winding observables, include Wilson-line renormalization. Matching the fine-theory free poles and physical overlaps is essential, since the free Wilson gap at finite $N_*$ does not equal $\pi/L$.

A uniform exponential bound on the correlations of the transported observables would pass to a convergent reflection-positive continuum limit and give the corresponding gap. The formal limits of the tree coefficients in Sec.~\ref{sec:thresholdpicture} suggest
\begin{equation}
 m_{\rm gl}=2m_{\rm ch}-\frac{9}{16\pi^3L}g(L)^4+o(g(L)^4/L).
 \label{continuumbinding}
\end{equation}
This prediction requires continuum matching of the irreducible interaction and a polarization splitting $|m_{\mathrm V}-m_{\mathrm S}|$ large compared with $g(L)^4/L$ as $g(L)\to0$. Either sign gives the same coefficient, since $f(+\infty)$ and $f(-\infty)$ have the same formal limit as $N\to\infty$. If the splitting is comparable to or smaller than the binding scale, both channels must be retained. The formal limit of the degenerate coefficient is $1/\pi^3$, as discussed in Sec.~\ref{sec:thresholdpicture}. The leading coefficient is unchanged by a perturbative change of coupling scheme with the same tree-level normalization. Such matching and the continuum gap are outside the fixed-$N$ results.

A recent natural-language outline \cite{YMInformal} describes the Lean-formalized construction of four-dimensional continuum Yang--Mills theory from Wilson lattice gauge theory \cite{YMLean}. The Yang--Mills group supports the existence result in its assessment of that construction, but neither a positive mass gap nor uniqueness of the infinite-volume limit is established there \cite{YMReview}. The spectral estimates proved here at fixed $N$ address a different problem and would need a separate extension uniform in $N$.

In the small-torus regime $L\Lambda_{\rm YM}\ll1$ there are two different dynamical questions, the formation of a neutral bound state and confinement of external fundamental charges in the noncompact plane. In the semiclassical continuum analysis of Ref.~\cite{TanizakiUnsal}, the two compact zero-form center symmetries are preserved by the twisted classical vacuum, whereas the Wilson loop in the noncompact plane has a perimeter law in perturbation theory. The proliferation of center vortices, described semiclassically by a dilute gas, produces an area law. These vortices wrap the torus, are localized in the noncompact Euclidean plane and carry fractional topological charge $\pm 1/2$ for SU(2). At zero topological angle the resulting semiclassical estimate for the fundamental string tension $\sigma$ has the scale
\[
 L^2\sigma\sim\exp[-4\pi^2/g(L)^2],
\]
up to coupling-dependent prefactors. This is a continuum semiclassical estimate, not the large-$N$ limit of the lattice lower bound on the string tension following from Theorem~\ref{thm:vacuum}. In physical units the latter is $-a^{-2}\log\tanh(\beta N^2)$, which vanishes along the continuum scaling at fixed $L$.

In contrast, the continuum matching discussed above would give a binding energy of order $g(L)^4/L$, whether the polarization splitting is large or small on this scale. The attraction is already present in the tree amplitude and the shallow bound state arises from repeated two-particle propagation in one spatial dimension. Its leading binding mechanism does not require a vortex-induced interaction. A torelon is a gauge-invariant state that carries a compact zero-form center charge but is neutral under the remaining center one-form symmetry. A fundamental Wilson line in the noncompact plane is charged under that one-form symmetry. The string tension for that loop therefore does not directly determine an interaction potential between the two torelons. In the proposed continuum small-torus regime, the glueball mass is of order $1/L$ and the binding energy is parametrically smaller, but still much larger than the semiclassical scale $\sqrt{\sigma}$. The effect of fractional instantons on the torelon masses and on the irreducible pair interaction is an open question. A calculation of their contributions to the binding energy $2m_{\rm ch}-m_{\rm gl}$, possibly using its dependence on the topological angle, could distinguish these effects from the perturbative attraction.

The adiabatic continuity conjecture of Ref.~\cite{TanizakiUnsal} concerns the connection of the small-torus vacuum to the confining regime on $\mathbb R^4$. Even if the vacuum evolves without a phase transition, an isolated particle pole can approach a multiparticle threshold or mix with other states of the same quantum numbers. Whether the bound state found here survives the continuum limit and then evolves into an ordinary four-dimensional glueball is therefore a separate spectral question.

\subsection{Strategy of the proof}\label{sec:proofstrategy}
The difficulty is to control the full compact gauge-field measure rather than only fluctuations near the twisted flat connection, and then to identify a pole of the exact neutral correlation as a physical state below the interacting threshold.

We first fix the gauge by a maximal tree and a color frame on each compact torus. This gives a unique representative of the flat connection on each compact torus and leaves a local center gauge freedom on the base. The global action bound guarantees a positive quadratic term even for large fields, and the remaining $\mathbb Z_2$ center signs can be summed exactly (Sec.~\ref{sec:coerc}). Expanding the exact continuous measure around the resulting Gaussian reference, while retaining the exact potentials in large-field regions, yields a convergent forest and cluster expansion with distance weights. This constructs the infinite-volume vacuum and proves clustering, and reflection positivity gives a physical transfer operator (Sec.~\ref{sec:vacuum}). The decay estimates bound the full and neutral gaps from below by rates arbitrarily close to $\omega_0$ and $2\omega_0$ in lattice units, including states whose free spectral weights vanish. Winding correlators in the free limit give matching upper bounds (Sec.~\ref{main:gap}).

The binding proof requires more than these gap limits. Cuts in the Gaussian covariance count the propagator lines crossing a separation. Center selection and the cancellation of reducible terms in the inverse pair correlation improve the decay of the irreducible kernel in the pair-center time separation to a rate $3\kappa>2\omega_0$, where $\kappa<\omega_0$ is the decay rate of a single line. This yields analyticity beyond the two-torelon threshold and identifies the leading term of the exact kernel (Sec.~\ref{main:kernel}). Its on-shell value is computed from the Wilson tree amplitude in Sec.~\ref{sec:tree}. Ordinary and field-strength-inserted Polyakov loops identify the low poles of the gauge-fixed propagator with physical torelons. Their energies and residues determine the interacting two-particle threshold without assuming a polarization mass ordering (Sec.~\ref{sec:poles}).

\begin{figure}[!t]
\centering
\includegraphics[width=0.64\linewidth]{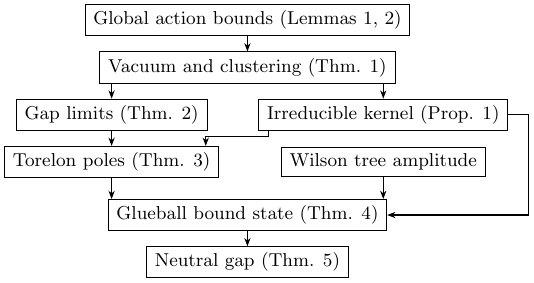}
\caption{Logical structure of the main results. The full and neutral weak-coupling gap limits follow from vacuum construction, decay bounds and free winding correlations. The bound-state proof additionally uses the irreducible kernel, physical one-particle poles and the Wilson tree amplitude of Sec.~\ref{sec:tree}.}
\label{fig:dependencies}
\end{figure}

Finally, the singular part of the two-particle propagator reduces the Bethe--Salpeter equation to a finite matrix, whose leading attractive block is Eq.~\eqref{overviewmatrix}. Rouch\'e's theorem gives a zero of order one of the exact determinant near the largest root of the leading matrix. The positive spectral representation and the rank bound identify the corresponding state as a physical pole of multiplicity one with nonzero plaquette weight. Spectral exclusion in all neutral channels then identifies its mass with the neutral gap (Secs.~\ref{sec:tree}--\ref{sec:bubble}). Figure~\ref{fig:dependencies} shows the dependencies between these results. The expansion estimates and cut identities are collected in Appendices~\ref{app:expdetails} and \ref{app:cutdetails}. The kinetic and threshold terms of Eq.~\eqref{relham} follow from the energy denominator in Eq.~\eqref{movingden}, and the contact interaction follows from the matching estimate \eqref{matching} and the normalization in Eq.~\eqref{eq:thresholdnorm}.

\FloatBarrier
\section{Gauge fixing and global action bounds}
\label{sec:coerc}

We first fix the compact gauge freedom and derive a global action bound valid over the entire link integration domain.

We use the unit-quaternion parametrization $U=u_0 \mathbf 1_2+i\sum_{c=1}^3u_{c}\sigma_{c}$, where $\sigma_{c}$ are the Pauli matrices and $u_0^2+\sum_{c=1}^3u_{c}^2=1$. The norm $|\cdot|$ on quaternion matrices is the Euclidean norm of their four real components, or equivalently $|M|^2=\tfrac12\operatorname{Tr}(M^\dagger M)$. We denote the two-dimensional identity matrix by $\mathbf 1_2$ and the identity on general coordinate spaces by $I$. In particular, $1-\tfrac12\operatorname{Tr}U=\tfrac12|\mathbf 1_2-U|^2$. 

\begin{figure}[!t]
\centering
\includegraphics[width=0.79\linewidth]{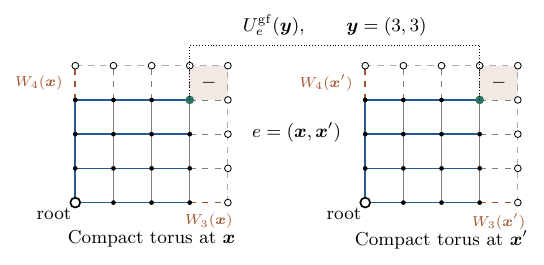}
\caption{Gauge fixing at neighboring base sites $\boldsymbol{x}$ and $\boldsymbol{x}'$, for $N=4$. Blue links form the maximal tree. Gray links are the remaining links. Dashed links close the torus through the open circles, which repeat the first row or column. Faint dashed links between open circles reproduce links on the identified edges. The shaded corner plaquette has $b_p=-1$. The highlighted closing links at the root row and column are the holonomies $W_3(\boldsymbol{x})$ and $W_4(\boldsymbol{x})$. The dotted line shows a representative link $U_e^{\rm gf}(\boldsymbol{y})$ across base edge $e$ joining equal compact coordinates on the two tori. From the $N^2$ links we extract a common center sign $\eta_e$.}
\label{fig:gaugegeometry}
\end{figure}

At each base site $\boldsymbol{x}$, the compact sites and links form a torus, which we call a fiber. When working on one torus we suppress the fixed $\boldsymbol{x}$ and write $U_\mu(i,j)$ for $U_\mu(\boldsymbol{x},(i,j))$, with $i=y_3$ and $j=y_4$. Choose the following maximal tree on the compact torus, i.e., a connected set of links containing every site and no closed loop (Fig.~\ref{fig:gaugegeometry}). Fix the gauge transformation at $\boldsymbol{y}=(0,0)$ to be the identity. The transformations at all other sites are then determined recursively so that $U_3(i,j)=\mathbf 1_2$ for $0\leq i<N-1$ and $U_4(0,j)=\mathbf 1_2$ for $0\leq j<N-1$. The site $(0,0)$ is the root of the tree. For the holonomies (untraced Polyakov loops) based at this root we use the abbreviation $W_\mu(\boldsymbol{x})=W_\mu(\boldsymbol{x},(0,0))$, $\mu=3,4$. The gauge fixing gives
\[
 W_3(\boldsymbol{x},(0,0))=U_3(\boldsymbol{x},(N-1,0)),\qquad 
 W_4(\boldsymbol{x},(0,0))=U_4(\boldsymbol{x},(0,N-1)).
\]
If all signed compact plaquettes $b_pU_p$ equal the identity, then
\begin{equation}
 W_3(\boldsymbol{x}) W_4(\boldsymbol{x})=-W_4(\boldsymbol{x}) W_3(\boldsymbol{x}).\label{anticommute}
\end{equation}
The two matrices are traceless and their Pauli vectors are orthogonal. The matrices can therefore be brought by simultaneous conjugation to $W_3^{(0)}=i\sigma_1$ and $W_4^{(0)}=i\sigma_3$. Only the center $\{\mathbf 1_2,-\mathbf 1_2\}$ leaves this ordered pair invariant. The superscript $(0)$ denotes quantities evaluated at the flat connection or in the free theory.

We can use the same gauge for almost every nonflat configuration. We align the vector of $W_3(\boldsymbol{x})$ with the first Pauli axis, and the component of the vector of $W_4(\boldsymbol{x})$ perpendicular to it with the third Pauli axis. The two holonomies take the form
\begin{align}
 W_3(\boldsymbol{x})&=\cos\alpha_3(\boldsymbol{x})\,\mathbf 1_2+i\sin\alpha_3(\boldsymbol{x})\,\sigma_1,\\
 W_4(\boldsymbol{x})&=\cos\alpha_4(\boldsymbol{x})\,\mathbf 1_2+i\sin\alpha_4(\boldsymbol{x})(\cos\theta(\boldsymbol{x})\,\sigma_1+\sin\theta(\boldsymbol{x})\,\sigma_3),
\end{align}
with angles in $[0,\pi]$. The reference links are $U_3^{(0)}(i,j)=\mathbf 1_2$ for $i<N-1$ and $U_3^{(0)}(N-1,j)=W_3^{(0)}$ on the direction-3 closing links. Likewise $U_4^{(0)}(i,j)=\mathbf 1_2$ for $j<N-1$ and $U_4^{(0)}(i,N-1)=W_4^{(0)}$ on the direction-4 closing links. All signed compact plaquettes $b_pU_p$ of the flat connection equal the identity. The anticommuting reference holonomies are the SU(2) twist-eater pair. The identities obtained by multiplying links along paths also show that the flat connection is unique in this gauge.

The coordinates $q_{\boldsymbol{x}}$ consist of $(\alpha_3(\boldsymbol{x})-\pi/2,\alpha_4(\boldsymbol{x})-\pi/2,\theta(\boldsymbol{x})-\pi/2)$ and the three real logarithmic coordinates of each non-tree link other than $W_3(\boldsymbol{x}),W_4(\boldsymbol{x})$, relative to its flat value. For an SU(2) link with flat value $U^{(0)}$ these coordinates are defined by $U(U^{(0)})^\dagger=\exp(i\boldsymbol\theta_{\rm link}\cdot\boldsymbol\sigma)$ on the principal branch. We use the Euclidean norm on the real coordinates. The origin $q_{\boldsymbol{x}}=0$ describes the flat connection on the compact torus at $\boldsymbol{x}$. Near the origin the measure has a smooth positive density.

At fixed base site, suppressing the argument $\boldsymbol{x}$, the normalized joint angular measure is
\begin{equation}
 \frac{2}{\pi^2}\sin^2\alpha_3\sin^2\alpha_4\sin\theta\,d\alpha_3\,d\alpha_4\,d\theta.
 \label{fiberangularmeasure}
\end{equation}
Conditioned on the holonomies and their common frame, the other non-tree links retain their independent normalized Haar measures. Appendix~\ref{app:gauge} derives this product measure, including the residual center ambiguity of the frame.

From now on $e=(\boldsymbol{x},\boldsymbol{x}')$ denotes a positively oriented edge of the two-dimensional base only. Its endpoints $\boldsymbol{x},\boldsymbol{x}'\in\Lambda_2$ are nearest neighbors, with $\boldsymbol{x}'=\boldsymbol{x}+\hat\mu$ for $\mu=1$ or 2, where $\hat\mu$ is the corresponding unit vector of the base lattice. The $N^2$ original links from $(\boldsymbol{x},\boldsymbol{y})$ to $(\boldsymbol{x}',\boldsymbol{y})$ lie above this same base edge. Write $U_e^{\rm gf}(\boldsymbol{y})$ for their matrices after fixing the gauge on the two fibers. When all signed compact plaquettes and all mixed plaquettes (those spanning one base and one compact direction) equal the identity, the $U_e^{\rm gf}(\boldsymbol{y})$ are constant in the frame of the flat connection and commute with both holonomies. Hence they equal a common sign times the identity. A common sign on the links above $e$ cancels in every mixed plaquette spanning directions $\mu=1,2$ and $\nu=3,4$. Thus even links near $-\mathbf 1_2$ may cost no mixed action, and the sign must be retained separately rather than expanded as a small fluctuation. For arbitrary fields we separate it by
\begin{align}
 \eta_e&=\operatorname{sgn}\left(\sum_{\boldsymbol{y}}\tfrac12\operatorname{Tr}U_e^{\rm gf}(\boldsymbol{y})\right),& V_e(\boldsymbol{y})&=\eta_e U_e^{\rm gf}(\boldsymbol{y}).\label{sign}
\end{align}
Configurations with zero summed trace have Haar measure zero and do not affect the integral. The three real coordinates of each $V_e(\boldsymbol{y})=\exp(i\boldsymbol\theta_{\rm link}\cdot\boldsymbol\sigma)$ are taken on the principal logarithm branch, as for the compact links. Collect all of them into $q_e$. Both $q_{\boldsymbol{x}}$ and $q_e$ have dimension $3N^2$. We call each such site or edge coordinate group a block in the expansion. It is not a coarse-grained renormalization-group variable. There are $N^2+1$ non-tree links on a fiber. The root frame removes three real coordinates, leaving $3N^2$, the same number as on a base edge. These coordinates are dimensionless angles rather than canonically normalized continuum gauge potentials.

The sum $\sum_{\boldsymbol{y}}|U_e^{\rm gf}(\boldsymbol{y})-s\mathbf 1_2|^2=2N^2-s\sum_{\boldsymbol{y}}\operatorname{Tr}U_e^{\rm gf}(\boldsymbol{y})$ is minimized over $s=\pm1$ by the sign in Eq.~\eqref{sign}. The signs $\eta_e$ are summed exactly in Sec.~\ref{sec:center}.

\subsection{Global action bounds}

Let $S_{\boldsymbol{x}}$ be the sum of the 34 plaquette terms of $S_0$ in Eqs.~\eqref{wilsonfull} and \eqref{wilson} at fixed $\boldsymbol{x}$. Let $S_e$ be the sum of plaquette terms in the $\mu3$ and $\mu4$ planes above the base edge $e=(\boldsymbol{x},\boldsymbol{x}')$, where $\boldsymbol{x}'=\boldsymbol{x}+\hat\mu$ for $\mu=1,2$. The remaining terms of $S_0$ are the plaquettes in the 12 plane. We now derive bounds on the continuous coordinates that hold throughout the compact integration domain, not only near the flat connection.

\begin{lemma}[Global energy bounds]\label{lem:global}
For the gauge-fixed coordinates defined above, there is a numerical constant $c$ independent of $N$ and the base rectangle such that
\begin{align}
 |q_{\boldsymbol{x}}|^2&\leq cN^3 S_{\boldsymbol{x}},\label{fibercoerc}\\
 |q_e|^2&\leq c[N^3 S_e+N^4(S_{\boldsymbol{x}}+S_{\boldsymbol{x}'})]\leq cN^4(S_e+S_{\boldsymbol{x}}+S_{\boldsymbol{x}'}),\label{edgecoerc}
\end{align}
where $e=(\boldsymbol{x},\boldsymbol{x}')$. The estimates hold on the full-measure coordinate domain, uniformly up to its excluded points.
\end{lemma}
Appendix~\ref{app:gauge} proves these estimates by summing plaquette deviations along paths. The compact corner plaquette controls the anticommutator of the two holonomies. The mixed plaquettes control the deviation of $U_e^{\rm gf}(\boldsymbol{y})$ from a common matrix, which must nearly commute with both reference holonomies and is therefore near a center element when the action is small. The example in the appendix shows why the global factor $N^4$ cannot be replaced by $N^2$ in these coordinates.


The global bounds allow us to extract a positive quadratic term on every block. We split the action into an explicit positive quadratic term and nonnegative local potentials. This is an exact identity, valid also for large fields.

Let $i$ run over the base sites and base edges, with $q_i$ the corresponding block of coordinates. For a positive parameter $\lambda_0$ define the following potentials. Let $d_{\boldsymbol{x}}$ be the number of base edges incident on $\boldsymbol{x}$, and set
\begin{align}
 \mathcal W_{\boldsymbol{x}}(q_{\boldsymbol{x}})&=(1-d_{\boldsymbol{x}}/8)S_{\boldsymbol{x}}-\tfrac12\lambda_0|q_{\boldsymbol{x}}|^2,\\
 \mathcal W_e(q_{\boldsymbol{x}},q_e,q_{\boldsymbol{x}'})&=S_e+\tfrac18(S_{\boldsymbol{x}}+S_{\boldsymbol{x}'})-\tfrac12\lambda_0|q_e|^2.
\end{align}

\begin{lemma}[Positive quadratic decomposition]\label{lem:split}
There is a numerical $c_*>0$ such that for $\lambda_0=c_*N^{-4}$ the action admits the splitting
\begin{equation}
 \sum_{\boldsymbol{x}} S_{\boldsymbol{x}}+\sum_eS_e=\tfrac12\lambda_0\sum_i |q_i|^2+\sum_{\boldsymbol{x}}\mathcal W_{\boldsymbol{x}}+\sum_e\mathcal W_e,\label{allocation}
\end{equation}
where $i$ runs over all base sites and all base edges. The functions $\mathcal W_{\boldsymbol{x}}(q_{\boldsymbol{x}})$ and $\mathcal W_e(q_{\boldsymbol{x}},q_e,q_{\boldsymbol{x}'})$ are nonnegative and vanish at the origin. This holds also at an open boundary.
\end{lemma}
\begin{proof}
Take $c\geq1$ to be a common numerical constant in Lemma~\ref{lem:global}, and choose $\lambda_0=(4cN^4)^{-1}$. The retained site energy is at least $S_{\boldsymbol{x}}/2\geq |q_{\boldsymbol{x}}|^2/(2cN^3)$ since $d_{\boldsymbol{x}}\leq4$. The retained edge energy is at least $(S_e+S_{\boldsymbol{x}}+S_{\boldsymbol{x}'})/8\geq |q_e|^2/(8cN^4)$. Both therefore dominate the subtracted quadratic term. Summing over sites and edges cancels the allocations of $S_{\boldsymbol{x}}$ exactly, also at open boundaries, and gives \eqref{allocation}.
\end{proof}


\subsection{Exact integration of the center field}\label{sec:center}
The decomposition \eqref{sign} leaves a local $\mathbb Z_2$ gauge freedom, $\eta_e\mapsto s_{\boldsymbol{x}}\eta_e s_{\boldsymbol{x}'}$ where $s_{\boldsymbol{x}}=\pm1$ is chosen at each base site. The matrices $V_e(\boldsymbol{y})$ and their coordinates are unchanged. The sign $\eta_e$ cancels from every mixed plaquette, since two of its links lie above the same base edge. It appears only in base plaquettes. In this subsection $p$ denotes a plaquette of the two-dimensional base. It represents the $N^2$ original 12 plaquettes above it. Define
\begin{equation}
 \eta_p=\prod_{e\in\partial p}\eta_e,\qquad
 h_p(q)=\sum_{\boldsymbol{y}\in T_{N}^2}\tfrac12\operatorname{Tr}V_p(\boldsymbol{y}),
\end{equation}
where $V_p(\boldsymbol{y})$ is the ordered product of the four $V_e(\boldsymbol{y})$ with appropriate orientations. Its contribution to the action, summed over $\boldsymbol{y}$, is $N^2-\eta_ph_p(q)$.

Haar measure on an edge block splits into a uniform sign and the normalized Haar measure restricted to positive average trace. With the fiber gauge fixing this yields continuous measures $d\nu_i(q_i)$ and uniform base-edge signs before the Boltzmann factor. On an open rectangle the map from base-edge signs to plaquette signs is surjective (one can set the signs of the horizontal edges and the leftmost vertical edges to one, then solve column by column), with the same number of preimages for every plaquette-sign configuration. These preimages are related by vertex center gauge transformations. The normalized sum is
\begin{equation}
 \sum_{\{\eta_e\}}\left(\prod_{e\text{ in base}}\frac12\right)
  e^{\beta\sum_p\eta_p h_p(q)}=\prod_p\cosh(\beta h_p(q)).\label{centersum}
\end{equation}
In particular, the plaquette signs conditioned on $q$ are independent, with conditional mean $\tanh(\beta h_p(q))$. A negative $\eta_p$ inserts a center flux through the base plaquette $p$ relative to the continuous link representatives. At $q=0$ it gives a thin center vortex wrapping the compact torus, with a relative Boltzmann weight $e^{-2\beta N^2}$ compared with the positive sign. Equation~\eqref{centersum} thus sums the signs associated with thin center vortices exactly at fixed continuous fields. After averaging over $q$ the signs need not be independent. These thin center vortices are not identified with the smooth fractional-instanton configurations of the continuum theory.

After removal of a field-independent factor, the base-plaquette potential is
\begin{equation}
 \mathcal V_{p,\beta}(q)=\log\cosh(\beta N^2)-\log\cosh(\beta h_p(q)).\label{cosh}
\end{equation}
It is nonnegative since $|h_p|\leq N^2$, and it vanishes at the reference field $q=0$. Using the positive quadratic decomposition of Lemma~\ref{lem:split}, Eq.~\eqref{allocation}, the continuous measure is exactly proportional to
\begin{equation}
 e^{-\beta\lambda_0\sum_i|q_i|^2/2}\prod_A e^{-\mathcal V_{A,\beta}(q)}\prod_i d\nu_i(q_i).\label{effective}
\end{equation}
The label $A$ specifies the type and position of a local potential (a base site, edge or plaquette). The potential $\mathcal V_{A,\beta}$ is $\beta\mathcal W_{\boldsymbol{x}}$, $\beta\mathcal W_e$, or the base-plaquette potential \eqref{cosh}, according to the type of term. All interactions are nonnegative and have finite range on the base. No center configurations have been dropped.

Let $C$ in this paragraph denote a simple closed path in the base at a fixed compact site $\boldsymbol{y}$, and $U(C)$ the ordered product of its original links. Let $A(C)$ count the elementary base plaquettes inside $C$. The product of the center signs around the path equals the product of $\eta_p$ over its interior. Let $V(C,\boldsymbol{y})$ denote the ordered product of the continuous edge matrices on $C$ at $\boldsymbol{y}$. At fixed $q$, denote the average over the center signs with their conditional Boltzmann weights by $\langle\cdot\rangle_\eta$. Then
\begin{equation}
 \left\langle\tfrac12\operatorname{Tr}U(C)\right\rangle_\eta
 =\tfrac12\operatorname{Tr}V(C,\boldsymbol{y})\prod_{p\text{ inside }C}\tanh(\beta h_p(q)).
\end{equation}
The continuous trace has absolute value at most one. Taking absolute values yields the area-law upper bound
\begin{equation}
 |\langle \tfrac12\operatorname{Tr}U(C)\rangle|\leq[\tanh(\beta N^2)]^{A(C)}.\label{areabound}
\end{equation}
The bound holds on every open rectangle containing $C$ and its interior and in the infinite-volume limit. The conditional center sum needs only the finite compact size, not the twist (one may separate the common sign of the links above each base edge before fixing compact holonomies). Section~\ref{sec:continuum} compares the resulting lower bound on the string tension with the semiclassical vortex scale. See also Ref.~\cite{ChatterjeeCenter} for a different rigorous relation between center symmetry and confinement.

\section{Construction of the vacuum and mass gap}
\label{sec:vacuum}

We now construct the interacting vacuum from the exact measure in Eq.~\eqref{effective}. In ordinary perturbation theory one expands the nonquadratic part of the action and contracts the fields with the free propagator. This gives the familiar Feynman diagrams but does not by itself bound the error or control arbitrarily large separations. Here we keep the original interaction wherever the field is too large for Taylor expansion. We organize the resulting Gaussian integrals into connected contributions and bound their absolute sum, uniformly in the base volume. The exponential decay of the free propagator will then give exponential decay of the interacting correlations.


For a bounded measurable local observable $F$, $\sup|F|$ denotes its supremum over link configurations (or over the specified domain for a function of the rescaled fields). Its support is the set of links on which it depends. We project these links onto the base, including the base sites at both ends of each link. For two such projected supports $X,Y$, $\operatorname{dist}(X,Y)$ is the minimum number of nearest-neighbor base steps between a site of $X$ and a site of $Y$. We use the same distance for sets of base sites. We will obtain the energy gap from bounds on the operator norm of $T$ on states orthogonal to the vacuum, after taking the infinite-volume limit.

\subsection{Gaussian reference and exact expansion}\label{sec:commonchoices}

We use temporal and spatial decay rates $\kappa,\zeta$ chosen in Sec.~\ref{sec:sharpcov}. The order of all parameter choices is given in Sec.~\ref{sec:neutralcut}.

Recall that $q_i$ denotes either the coordinates of a compact fiber or those of a base edge. Each such block has $3N^2$ real components. We assign an edge block to its initial base site. Write $\mathcal I_A$ for the blocks entering the potential $\mathcal V_{A,\beta}$ in Eq.~\eqref{effective}. Each potential depends on finitely many nearby blocks, and each block enters a bounded number of potentials. Choose $r_0\geq1$ larger than their diameters, including the length of a base edge. The functions $\mathcal W_{\boldsymbol{x}}$, $\mathcal W_e$ and $N^2-h_p$ are nonnegative, analytic near the origin and vanish there. For a base plaquette, $h_p\geq N^2/2$ near the origin, and
\begin{equation}
 \mathcal V_{p,\beta}=\beta(N^2-h_p)+\log(1+e^{-2\beta N^2})-\log(1+e^{-2\beta h_p}).
\end{equation}
Rescale the fields by $\phi_i=\sqrt\beta q_i$ and put $\varepsilon=\beta^{-1/2}=g_0/2$. The vector $\phi$ contains all real components of all blocks. Indices $u,v$ label individual real components, not lattice sites or whole blocks. Thus $\mathcal I_A$ is a set of blocks, while $S_\alpha$ below is a set of individual components, including those entering the selection conditions of factor $\alpha$. A block is called small if $|\phi_i|\leq r_\beta$, where $r_\beta^2$ is a sufficiently large fixed multiple of $\log\beta$. All other blocks are called large. This choice keeps $q_i=\varepsilon\phi_i$ small in the Taylor expansion and makes Gaussian tails smaller than any required fixed power of $g_0$. Each interaction on small blocks has the expansion
\begin{equation}
 \mathcal V_{A,\beta}(q)=\tfrac12\phi^{\mathrm{T}} Q_A\phi+R_A(\phi),\qquad
 |R_A|\leq c\beta^{-1/2}(1+r_\beta^3),\label{remainder}
\end{equation}
when every block in its support is in the small-field region. Here $Q_A$ is the Hessian at zero of $\mathcal W_{\boldsymbol{x}}$, $\mathcal W_e$, or $N^2-h_p$, according to the type of interaction. The matrix is extended by zero outside $\mathcal I_A$. All three functions have a minimum at the origin, so their first derivatives vanish and $Q_A$ is positive semidefinite. The difference between \eqref{cosh} and $\beta(N^2-h_p)$ is exponentially small in the small-field region. Thus the inverse Gaussian covariance
\begin{equation}
 K=\lambda_0 I+\sum_A Q_A\label{precision}
\end{equation}
satisfies $\lambda_0 I\leq K\leq\lambda_1 I$ and defines the free covariance $C=K^{-1}$, which is the free propagator of the gauge-fixed fields. The upper bound follows from bounded local Hessians and the fact that each block enters only a bounded number of potentials. Here $\lambda_1>\lambda_0$ is independent of the base volume and $\beta$ at fixed $N$. Matrix inequalities are in the sense of quadratic forms, and unqualified matrix norms are Euclidean operator norms.

To identify the free poles of the covariance $C$, we compare its quadratic form with the usual free Wilson action. The quadratic action before linear gauge fixing in the twisted formulation is
\begin{equation}
 \frac12\sum_{\boldsymbol{x},\boldsymbol{y}}\sum_{\mu<\nu}|\nabla_\mu\boldsymbol A_\nu-\nabla_\nu\boldsymbol A_\mu|^2,\label{freeaction}
\end{equation}
where $\boldsymbol A_\mu=(A_\mu^1,A_\mu^2,A_\mu^3)$ is the canonically normalized dimensionless link field in $U_\mu^{\rm tw}=\exp(ig_0\boldsymbol A_\mu\cdot\boldsymbol\sigma/2)$ about the flat connection in the twisted formulation. The forward lattice difference $\nabla_\mu$ uses the adjoint twisted boundary condition when crossing a compact seam. This is the action corresponding to $K$ on the linearized gauge slice, the surface selected by the linear gauge fixing. 

For a set $\mathcal D$ of large-field blocks we retain the exact potentials whose supports intersect $\mathcal D$, rather than Taylor expanding them. This requires undoing their Gaussian quadratic terms. The matrix of these terms is $Q_{\mathcal D}=\sum_{A:\mathcal I_A\cap\mathcal D\ne\varnothing}Q_A$. Since all $Q_A$ are positive semidefinite,
\begin{equation}
 K-Q_{\mathcal D}\geq\lambda_0 I.
 \label{quadraticmargin}
\end{equation}
Thus a strictly positive quadratic energy remains even if every interaction involves a large-field block. This is the reason the global action bound of Sec.~\ref{sec:coerc} is needed.


We now turn the small- and large-field decomposition into an exact expansion. Let $J_i$ be the Haar density in the rescaled coordinates divided by its value at zero, extended by zero outside the coordinate domain of the group variables. We partition the integration according to the set $\mathcal D$ of blocks outside the small-field region. Define the cutoff indicator
\begin{equation}
 \chi_i(\phi_i)=\begin{cases} 1,& |\phi_i|\leq r_\beta,\\ 0,& |\phi_i|>r_\beta.\end{cases}
\end{equation}
The coefficient of $\log\beta$ in $r_\beta^2$ can be increased for any specified finite asymptotic order. On the complement of $\mathcal D$ the small-field factors are expanded around one. More explicitly, for a fixed $\mathcal D$ the integrand relative to the free Gaussian is
\begin{equation}
 \prod_{i\in\mathcal D}(1-\chi_i)J_i
 \prod_{i\notin\mathcal D}\chi_i J_i 
 \,\prod_{A:\mathcal I_A\cap\mathcal D\ne\varnothing}
 e^{\phi^{\mathrm{T}}Q_A\phi/2-\mathcal V_{A,\beta}}
 \prod_{A:\mathcal I_A\cap\mathcal D=\varnothing}e^{-R_A}.
 \label{fixedDdensity}
\end{equation}
The first two products select the large- and small-field blocks and include their Haar densities. The third restores the exact potentials involving large fields by undoing their Gaussian quadratic contributions. The last contains the exponential of minus the Taylor remainder for each potential involving only small fields. Summing Eq.~\eqref{fixedDdensity} over $\mathcal D$ gives the exact density, up to the constant Gaussian normalization. Join two large blocks if they belong to a common potential support. The contribution associated with a connected component $\mathcal C$ of large-field blocks is
\begin{equation}
 f_{\mathcal C}=\prod_{i\in\mathcal C}(1-\chi_i)J_i
 \prod_{A:\mathcal I_A\cap\mathcal C\ne\varnothing}
 \exp\left(\frac12\phi^{\mathrm{T}}Q_A\phi-\mathcal V_{A,\beta}(q)\right).
 \label{large}
\end{equation}
No potential support intersects two distinct large-field components. Thus each exact potential involving a large-field block is assigned to precisely one component. The Gaussian reference measure is defined on the full real coordinate space, whereas the gauge-fixed coordinates are bounded. For integrals outside the coordinate domain of the group variables, set out-of-domain blocks to zero in the exact potentials, but keep the quadratic compensation in the original variables. This preserves positivity of the potentials and center symmetry, while the original density still vanishes there by its Haar factors.

We expand the factors on small blocks by writing $\chi_i J_i=1+(\chi_i-1)+\chi_i(J_i-1)$. The two nonconstant terms are the cutoff and Haar factors at $i$, respectively. The potential factor at $A$ is
\[
 (e^{-R_A}-1)\prod_{i\in\mathcal I_A}\chi_i .
\]
It vanishes if any block in $\mathcal I_A$ is large, and the Haar factor vanishes when block $i$ is large. The four types of elementary factors are therefore
\begin{equation}
 \chi_i-1,\qquad \chi_i(J_i-1),\qquad
 (e^{-R_A}-1)\prod_{i\in\mathcal I_A}\chi_i,\qquad f_{\mathcal C}.
 \label{elementaryfactors}
\end{equation}

The Haar and potential factors give corrections in the small-field region. The cutoff factor cancels the reference contribution from a large block not included in a selected large-field component, while $f_{\mathcal C}$ restores the exact large-field contribution associated with $\mathcal C$. To organize products of the four types of factors, we give each factor a label $\alpha$ specifying its type and position (or the component $\mathcal C$). Its full support consists of all field components on which the factor or its selection conditions depend. We retain this support throughout the expansion, even when an individual Taylor term depends on fewer components. In terms of blocks, these supports are $\{i\}$ for the cutoff and Haar factors at $i$ and $\mathcal I_A$ for the potential factor at $A$. For the large-field component factor the support is
\[
 \mathcal C\cup\bigcup_{A:\mathcal I_A\cap\mathcal C\ne\varnothing}\mathcal I_A.
\]
In other words, we include the large-field blocks in $\mathcal C$ and all blocks entering any potential that depends on at least one block in $\mathcal C$.

A subset of labels is allowed if it satisfies the following restrictions. The selected large-field components are disjoint, and no potential support intersects two of them. If $\mathcal D$ is their union, the cutoff and Haar labels are allowed only at $i\notin\mathcal D$, and the potential labels only when $\mathcal I_A\cap\mathcal D=\varnothing$. A source insertion (called a mark in the expansion), defined below, has no such exclusion. Each original label can occur at most once in the selection. All conflicts between distinct labels therefore involve intersecting full supports. The same full supports are used after Taylor expansion, even for pieces that depend on fewer coordinates.

The sum over allowed selections reproduces the exact density relative to the Gaussian measure pointwise, as verified in Appendix~\ref{app:expdetails}. Multiplying each factor $f_\alpha$ by a variable $z_\alpha$ defines the labeled expansion, with the original density recovered at $z_\alpha=1$.

To use normalized Gaussian expectations we divide $Z_{\beta,\Lambda}$ by the rescaled Haar densities at zero (one for each block) and the field-independent factor
\begin{equation}
 \prod_{p\ {\rm in\ base}}[e^{-\beta N^2}\cosh(\beta N^2)]\,(2\pi)^{\dim K/2}(\det K)^{-1/2}.
\end{equation}
The determinant factor is the integral of $e^{-\phi^{\mathrm{T}}K\phi/2}$ over the $\dim K$ real coordinates. We denote the resulting normalized partition function by $\mathcal Z$ and write $\langle F\rangle_C=\int d\mu_C(\phi)\,F(\phi)$ for the Gaussian average. Here $d\mu_C$ is the normalized Gaussian measure with mean zero and covariance $C$. In the absence of marks the resulting identity is
\begin{equation}
 \mathcal Z=\sum_{I\ {\rm allowed}}\left\langle\prod_{\alpha\in I} f_\alpha\right\rangle_C.
 \label{exactlabelsum}
\end{equation}
Here $I$ denotes a subset of elementary-factor labels satisfying the selection conditions above. The empty selection has weight one. Unlike an expansion of the action to finite order, this is an exact sum of integrals.

To calculate correlations of functions of the continuous fields we insert $1+j_F F$ for each such function $F$, with a separate external source $j_F$ even for observables of the same form. A factor $j_F F$ is called a marked factor, or simply a mark. Its full support includes all blocks needed to evaluate $F$, including any conditional center average described below. For the decay estimates we include all field components in the enclosing rectangle of the base lattice in the support of each source. This convention is kept even if $F$ is later replaced by a polynomial with a smaller support. If $F$ has definite electric flux, extend it outside the coordinate domain of the group variables in a way that preserves its center transformation (for example by zero). At zero sources, one derivative of $\log\mathcal Z$ gives $\langle F\rangle$ and two derivatives in distinct sources give $\langle FF'\rangle_c$. For a physical observable depending on the residual signs, the inserted function is its conditional mean. The physical two-source correlation then also contains the local correction derived in Sec.~\ref{sec:mass}.

Large-field and cutoff factors are controlled by the Gaussian tail inequality
\begin{equation}
 1-\chi_i\leq e^{-c r_\beta^2}e^{c|\phi_i|^2}.
\end{equation}
For a finite set $S$, we use $|S|$ to denote the number of its elements. For factor $\alpha$ with full support $S_\alpha$, let $w_\alpha$ be its positive weight in the absolute Gaussian-integral estimates. The weights, which include the large-field tail and Haar-density estimates, are constructed in Appendix~\ref{app:expdetails}. Lemma~\ref{lem:interpolated} bounds their products and proves that, for any fixed $h\geq0$,
\begin{equation}
 \sup_u\sum_{\alpha:u\in S_\alpha}w_\alpha e^{h|S_\alpha|}\leq c_h\varepsilon.
 \label{elementary}
\end{equation}
This bound is for unmarked factors. It bounds the sum over interactions containing a given field component, uniformly in the volume. The tail estimate follows from the cutoff choice above.

The following symmetry property will be used in the cut identities. It must hold for the exact factors, including those containing large fields.
\begin{lemma}[Center symmetry of the integration coordinates]\label{lem:centercharacters}
Each real field component transforms by a sign under each of the two compact center transformations, and at least one sign is negative. We call the pair of signs its center character, which specifies the electric flux carried by the component. The covariance vanishes between components with different center characters. Every unmarked elementary factor, including its support and selection conditions, is invariant under both transformations.
\end{lemma}
For example, the root angle displacements $\alpha_3-\pi/2$ and $\alpha_4-\pi/2$ carry the characters $(-,+)$ and $(+,-)$, respectively. Their signs distinguish the two light flux sectors. The proof for all the coordinates and factors is given in Appendix~\ref{app:expdetails}.

\subsection{Covariance decay and convergence}\label{sec:sharpcov}

A lighter state with vanishing weight at $g_0=0$ cannot be excluded by convergence at fixed separation. We need bounds uniform in separation. Let $\boldsymbol{x}(u)=(x_1(u),x_2(u))$ be the base position of the block containing coordinate $u$, using the initial site for an edge block. Weight the time separation exponentially and sum over all spatial positions. For any $0<\kappa<\omega_0$, define
\begin{equation}
 \|C\|_\kappa=\sup_{\Lambda_2}\sup_u
 \sum_v e^{\kappa |x_1(u)-x_1(v)|}|C_{uv}| .\label{covweight}
\end{equation}
The supremum is over all finite open base rectangles. This is an absolute row sum, not an operator norm. 

For the free action \eqref{freeaction}, let $d_0$ be the twisted lattice difference from sites to links and $d_1$ the curl from links to plaquettes. Thus the infinitesimal gauge variation of the link field is in the range of $d_0$, and $d_1$ gives the linear field strength, with $d_1d_0=0$. The lattice inner products for these adjoints are given by sums over positively oriented cells. The link Laplacian is
\begin{equation}
 \Delta_1=d_1^\dagger d_1+d_0d_0^\dagger .
\end{equation}
Let $L_{\rm gf}$ be the linear map from link fluctuations to gauge-fixed coordinates, so that $\phi=L_{\rm gf} A$ for the linear link field $A$ (all link and color components collected into one vector). It has finite base range at fixed $N$. The exact Gaussian covariance is
\begin{equation}
 K^{-1}=L_{\rm gf}\Delta_1^{-1}L_{\rm gf}^{\mathrm{T}}.\label{exactcovrep}
\end{equation}
The operator $\Delta_1^{-1}$ is the free link propagator in Feynman gauge, obtained by adding the quadratic gauge-fixing term. The map $L_{\rm gf}$ converts the link fields into the independent gauge-fixed coordinates and annihilates infinitesimal gauge variations.
\begin{lemma}[Decay of the quadratic covariance]\label{lem:covariance}
For $0<\kappa<\omega_0$,
\begin{equation}
 \|C\|_\kappa\leq\frac{c}{2(\cosh\omega_0-\cosh\kappa)}.\label{covratedenom}
\end{equation}
Here the numerator constant is independent of $\kappa$ and of the base rectangle.
\end{lemma}
The covariance identity and the lemma are proved in Appendix~\ref{app:expdetails}.

\begin{figure}[!t]
\centering
\includegraphics[width=0.75\linewidth]{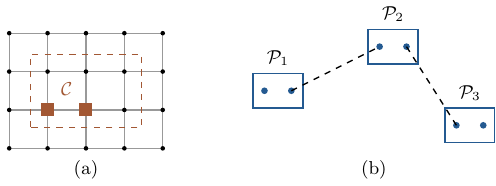}
\caption{Schematic organization of the expansion. In (a), the large-field component $\mathcal C$ consists of large blocks (red squares). Its full support (dashed boundary) includes all blocks in potential supports intersecting $\mathcal C$. In (b), factors with overlapping full supports are grouped into components $\mathcal P_j$ with disjoint supports. Covariance derivatives join components along a forest, not by renormalization-group blocking.}
\label{fig:expansion}
\end{figure}

With the covariance decay estimate in hand, we organize the expansion in three steps. First group overlapping factors, then join disjoint components by forest edges to form polymers, and finally expand the logarithm in connected families of polymers. Join the selected labels whose full supports intersect. Each overlap component $\mathcal P$ has full field support $S_{\mathcal P}$ and integrand $F_{\mathcal P}$, the product of its factors. The selection conditions of Sec.~\ref{sec:commonchoices} have conflicts only between intersecting full supports. Thus the partition function sums over disjoint allowed components with weight
\begin{equation}
 \left\langle\prod_{j=1}^k F_{{\mathcal P}_j}(\phi)\right\rangle_C.\label{overlapgaussian}
\end{equation}
Figure~\ref{fig:expansion} illustrates the relation between large-field components, full supports and forest lines.

Set $S=\bigcup_j S_{{\mathcal P}_j}$ and restrict the covariance to these field components. The resulting matrix $C_S=(C_{uv})_{u,v\in S}$ is the principal submatrix of $C$ on $S$. For $j\ne l$, introduce a symmetric interpolation variable $s_{jl}$ which multiplies the entire block of $C_S$ between $S_{{\mathcal P}_j}$ and $S_{{\mathcal P}_l}$. Keep the diagonal blocks of $C_S$ unchanged and call the resulting matrix $C_s$. Write $\mathcal G(s)=\langle\prod_j F_{{\mathcal P}_j}\rangle_{C_s}$, where $s$ denotes the collection of interpolation variables. Each derivative with respect to $s_{jl}$ inserts a free covariance line connecting the components. For polynomial factors this is the usual Gaussian contraction rule, but the following identity does not require polynomial factors. It is the forest interpolation identity (Ref.~\cite{ForestAR}, Theorem III.1, and Ref.~\cite{ForestBK}),
\begin{equation}
 \left.\mathcal G(s)\right|_{s_{jl}=1}=
 \sum_{\mathcal F}\int_{[0,1]^{\mathcal F}}\prod_{(j,l)\in\mathcal F}dt_{jl}\,
 (\partial_{\mathcal F}\mathcal G)(s^{\mathcal F}(t)).\label{forestidentity}
\end{equation}
The sum includes all forests (graphs without cycles) on $1,\ldots,k$. The integral is over one parameter $t_{jl}\in[0,1]$ for each edge of the forest $\mathcal F$. Here $\partial_{\mathcal F}=\prod_{(j,l)\in\mathcal F}\partial_{s_{jl}}$, and $s^{\mathcal F}_{jl}$ is the minimum edge parameter on the forest path from $j$ to $l$, or zero if no path exists. For example, if the forest contains the path $1-2-3$, then $s^{\mathcal F}_{13}=\min(t_{12},t_{23})$. The empty forest gives independent component integrals. The identity is exact. All remaining Wick contractions are included in the Gaussian expectation.

The covariance at a forest point is a convex combination of block-diagonal covariances. For each $t\in[0,1]$ retain the forest edges $(j,l)$ with $t_{jl}\geq t$, and set cross covariances between the resulting groups to zero. Integration over $t$ gives $C_s\big|_{s=s^{\mathcal F}(t)}$. Each matrix in this average is a direct sum of principal submatrices of $C$. Hence
\begin{equation}
 \lambda_1^{-1}I\leq C_s\leq\lambda_0^{-1}I .\label{interpbound}
\end{equation}
The forest prescription thus preserves the uniform positive lower bound on the covariance, which need not hold for arbitrary independent changes of the interpolation variables. The forest identity needs smooth Gaussian integrals only near the forest points, as justified in Appendix~\ref{app:complexcuts}.

Let $g_{C_s}$ be the centered Gaussian density on $S$. Its derivative with respect to an interpolation parameter is
\begin{equation}
 \partial_{s_{jl}}g_{C_s}(\phi)=
 \sum_{u\in S_{{\mathcal P}_j},\,v\in S_{{\mathcal P}_l}} C_{uv}\,\partial_{\phi_u}\partial_{\phi_v}g_{C_s}(\phi).
 \label{covderiv}
\end{equation}
Fourier transformation of the density proves this identity. The factor $1/2$ cancels since both symmetric entries change. Each forest edge has one endpoint field component in each of the two overlap components that it joins. If $k_u$ endpoints are assigned to coordinate $u$, the term contains $\prod_{(u,v)}C_{uv}$ and $\prod_{u\in S}\partial_{\phi_u}^{k_u}g_{C_s}$. Integration by parts would give the usual Wick contraction for polynomial factors. We retain the derivatives on the density to allow cutoff indicators and bounded measurable observables.


The factor $f_{\mathcal C}$ restores the exact potential and removes its quadratic approximation. The global bound guarantees integrability before interpolation. We must show that it still guarantees integrability for the interpolated covariance, even after taking many covariance derivatives. The next lemma supplies this estimate.

\begin{lemma}[Interpolated integral bound]\label{lem:interpolated}
For each allowed selection and its overlap components defined above, each forest point and each assignment of endpoint components, the differentiated integral obeys
\begin{equation}
 \left|\prod_{(u,v)}C_{uv}\int d\phi_S\,\prod_{\alpha\ {\rm selected}} f_\alpha
 \left(\prod_{u\in S}\partial_{\phi_u}^{k_u}\right)g_{C_s}(\phi_S)\right| 
 \leq c_{\rm G}^{|S|}\prod_{\alpha\ {\rm selected}}w_\alpha
 \prod_{(u,v)} |C_{uv}|\prod_{u\in S}k_u!.
 \label{forestmajorant}
\end{equation}
Here $\phi_S$ denotes the vector of field components in $S$, and $d\phi_S=\prod_{u\in S}d\phi_u$. The product over $(u,v)$ includes one factor for each forest edge with its assigned endpoints. The $w_\alpha$ are the elementary absolute bounds introduced in Sec.~\ref{sec:commonchoices} and estimated in Appendix~\ref{app:expdetails}. For sufficiently large $\beta$, the constants are uniform in volume, selection and forest parameters.
\end{lemma}
The proof is combined with Lemma~\ref{lem:complexcuts} in Appendix~\ref{app:expdetails}.

The factorial $k_u!$ in Eq.~\eqref{forestmajorant} depends on the number of assigned edge endpoints at coordinate $u$. This coordinate-wise structure, rather than a factorial for an entire overlap component, is essential for the tree sum in Appendix~\ref{app:sharpcount}.


To obtain decay of correlations, we sum the expansion with exponential weights in the two base directions. The heat-kernel proof of Lemma~\ref{lem:covariance} applies to both base directions. If
\begin{equation}
 \cosh\kappa+\cosh\zeta<1+\cosh\omega_0,
 \label{rates}
\end{equation}
then $\sup_u\sum_v |C_{uv}|e^{\kappa|x_1(u)-x_1(v)|+\zeta|x_2(u)-x_2(v)|}$ is finite uniformly in the rectangle. Choose two larger pairs $(\kappa',\zeta')$ and $(\kappa'',\zeta'')$, with each component strictly increasing and satisfying the same condition. The choice $3\kappa>2\omega_0$ is possible with $\zeta>0$. For the ordinary gap bounds it is sufficient to take $\kappa$ arbitrarily close to $\omega_0$. A common choice for the binding proof is
\begin{equation}
 (\kappa,\zeta)=(4/5,1/10)\omega_0,\quad
 (\kappa',\zeta')=(17/20,3/20)\omega_0,\quad
 (\kappa'',\zeta'')=(9/10,1/5)\omega_0 .
\end{equation}
The largest pair satisfies Eq.~\eqref{rates} by the power series of $\cosh$, since $(9/10)^{2j}+(1/5)^{2j}<1$ for $j\geq1$.
For the full support $S_\alpha$ of factor $\alpha$, define the weighted sum of its two coordinate spans,
\begin{equation}
 \ell_\alpha=\kappa\left[\max_{u\in S_\alpha}x_1(u)-\min_{u\in S_\alpha}x_1(u)\right]+\zeta\left[\max_{u\in S_\alpha}x_2(u)-\min_{u\in S_\alpha}x_2(u)\right].
\end{equation}
For a large-field component $\mathcal C$ this is at most $c|\mathcal C|$ by the bounded range of the interaction graph. For the other factors it is bounded by a constant depending only on their support shapes. For an overlap component ${\mathcal P}$ set
\begin{equation}
 w_0({\mathcal P})=\prod_{\alpha\in {\mathcal P}}\left[w_\alpha\exp\{(\log c_{\rm G}+2)|S_\alpha|+\ell_\alpha\}\right].\label{overlapweight}
\end{equation}
The factor $c_{\rm G}^{|S_\alpha|}$ bounds the Gaussian integral, and the remaining exponential factor controls the subsequent sum over connected polymers. The connected-family estimate in Appendix~\ref{app:trees} gives a small bound
\begin{equation}
 \delta_{\rm cl}=\sup_u\sum_{{\mathcal P}:u\in S_{\mathcal P}}w_0({\mathcal P})e^{|S_{\mathcal P}|}
 \label{overlapepsilon}
\end{equation}
from Eq.~\eqref{elementary}, using one additional unit in the exponent of the support size. Thus $\delta_{\rm cl}$ is arbitrarily small at sufficiently large $\beta$, with $N,\kappa$ fixed. The contributions from sources can also be made arbitrarily small by restricting the absolute values of their parameters.

At a forest point the density and its derivatives factor between the trees. Each tree, together with its disjoint overlap components and the assigned endpoint components of its edges, is called a polymer ${\mathcal R}$. Its activity $w_{\mathcal R}$ is the differentiated Gaussian integral, including covariance elements and tree-parameter integrals. The case of a single component has no edge. The forest sum is over unordered sets of components, distinguished by their labels. Write $S_{\mathcal R}$ for their union of supports in field components and $E(\mathcal R)$ for the list of assigned endpoint pairs $(u,v)$ of the tree edges, counted with their multiplicities. Define the weighted length
\begin{equation}
 \ell_{\mathcal R}=\sum_{{\mathcal P}\in {\mathcal R}}\sum_{\alpha\in {\mathcal P}}\ell_\alpha+
 \sum_{(u,v)\in E({\mathcal R})}\big[\kappa |x_1(u)-x_1(v)|+\zeta |x_2(u)-x_2(v)|\big].\label{polylength}
\end{equation}
Two polymers are compatible if their supports in field components are disjoint. Their union reconstructs the original selection, forest and endpoint assignments. Hence $\mathcal Z=\sum_{\{{\mathcal R}_j\}\ {\rm compatible}}\prod_j w_{{\mathcal R}_j}$, including the empty collection. On either axis, overlapping factors have intersecting coordinate intervals, and tree edges join the intervals of their endpoint components. The weighted span of their connected union is at most $\ell_{\mathcal R}$. Compatibility is defined using supports in field components rather than coordinate intervals.

Use a common nonnegative bound on the weighted matrix elements, valid in all rectangles and on the infinite base,
\begin{equation}
 \begin{aligned}
 |C_{uv}|e^{\kappa|x_1(u)-x_1(v)|+\zeta|x_2(u)-x_2(v)|}&\leq C^{\rm w}_{uv},\\
 C^{\rm w}_{uv}&=c e^{-(\kappa''-\kappa)|x_1(u)-x_1(v)|-(\zeta''-\zeta)|x_2(u)-x_2(v)|}.
 \end{aligned}\label{edgeweight}
\end{equation}
The constant is chosen using the covariance row sum at $(\kappa'',\zeta'')$. Write $\|C^{\rm w}\|_{\rm row}=\sup_u\sum_v C^{\rm w}_{uv}<\infty$. The latter sums over the infinite lattice with its finitely many real field component types per base site. The same bound applies to every restricted covariance.
By \eqref{forestmajorant} and \eqref{overlapweight},
\begin{equation}
 |w_{\mathcal R}|e^{2|S_{\mathcal R}|+\ell_{\mathcal R}}\leq
 \prod_{{\mathcal P}\in {\mathcal R}} w_0({\mathcal P})\prod_{(u,v)\in E({\mathcal R})}C^{\rm w}_{uv}\prod_{u\in S_{\mathcal R}}k_u! .\label{weightedtree}
\end{equation}
\begin{lemma}[Weighted polymer bound]\label{lem:weighted}
With $\delta_{\rm cl}$ defined by \eqref{overlapepsilon}, if $\|C^{\rm w}\|_{\rm row}\delta_{\rm cl}\leq1/4$, then
\begin{equation}
 \sup_u\sum_{{\mathcal R}:u\in S_{\mathcal R}}|w_{\mathcal R}|e^{2|S_{\mathcal R}|+\ell_{\mathcal R}}\leq\delta_{\rm cl}.\label{sharppolynorm}
\end{equation}
The estimate holds uniformly in the base rectangle.
\end{lemma}
The proof is given in Appendix~\ref{app:sharpcount}. The quantity $\delta_{\rm cl}$ controls the weighted sum over overlap components containing a specified coordinate. The product $\|C^{\rm w}\|_{\rm row}\delta_{\rm cl}$ bounds the sum for attaching another component through a covariance line, with its descendant trees included under the inductive bound of Appendix~\ref{app:sharpcount}. Its smallness controls the sum over trees of arbitrary size.

Using Appendix~\ref{app:sharpcount}, first choose $\beta$ so that the unmarked sum is below $1/16$ and $1/(8\|C^{\rm w}\|_{\rm row})$. Then choose the bounds on the source parameters to fit the remaining margin. The weak-coupling threshold thus does not depend on the observables. Lemma~\ref{lem:weighted} now gives the convergence condition of Appendix~\ref{app:trees} for weights $|w_{\mathcal R}|e^{\ell_{\mathcal R}}$. The Gaussian integrals now factorize between polymers. The only remaining interaction between polymers is their exclusion when their supports overlap. Expanding the exclusion of overlapping polymers and taking the logarithm selects connected graphs of overlapping supports. The role of the logarithm is analogous to that in the usual connected Feynman-diagram expansion. Here, however, the connections between polymers are overlaps of their supports rather than propagator lines. The resulting connected-cluster expansion (the Mayer expansion) is
\begin{equation}
 \log\mathcal Z=\sum_{k\geq1}\frac1{k!}\sum_{{\mathcal R}_1,\ldots,{\mathcal R}_k}\Phi_{\rm conn}({\mathcal R}_1,\ldots,{\mathcal R}_k)\prod_j w_{{\mathcal R}_j},\label{logcluster}
\end{equation}
where $\Phi_{\rm conn}$ is the alternating sum over connected spanning subgraphs of the incompatibility graph on the $k$ occurrences. Each such subgraph with $m$ edges contributes the sign $(-1)^m$. Repeated polymer labels are allowed among the $k$ occurrences. The tree estimate in Appendix~\ref{app:trees} gives
\begin{equation}
 \sum_{k\geq1}\frac1{k!}\sum_{\mathcal R_1,\ldots,\mathcal R_k}^{\prime}
 |\Phi_{\rm conn}({\mathcal R}_1,\ldots,{\mathcal R}_k)|\prod_{j=1}^k |w_{{\mathcal R}_j}|e^{\ell_{{\mathcal R}_j}}\leq1.
 \label{sharpclusterbound}
\end{equation}
Here the prime restricts the sum to tuples whose union of supports contains the fixed coordinate $u$.

The mixed source derivative selects clusters containing both marks. The graph of overlapping polymer supports is connected, so a path joins the two marks by local factors and free covariance lines. Its total time length, counted in Eq.~\eqref{polylength}, is at least the time separation of the two supports multiplied by $\kappa$. All coordinates of the first mark belong to the cluster. We may therefore fix one of them in Eq.~\eqref{sharpclusterbound} and extract the exponential decay. Cauchy differentiation in the two source variables gives
\begin{equation}
 |\langle F F'\rangle_{c,\Lambda}|
 \leq c_{F,F'}\,
 \exp\left[-\min_{\boldsymbol{x}\in X,\,\boldsymbol{x}'\in Y}\kappa |x_1-x'_1|\right]\label{sharpclustering}
\end{equation}
where $X,Y$ are the base supports of the two observables, and their shapes are fixed. The constant $c_{F,F'}$ depends on the observables but the exponent does not. Enlarging the supports to restore the center dependence, as in Sec.~\ref{sec:mass}, changes only the constant for fixed observables. In particular for time translations of two fixed gauge-invariant observables the exponent is at least $\kappa n-\mathcal O(1)$ at separation $n$ lattice time steps. The bound is uniform in the open rectangles, so it passes to the volume limit below.

The same span estimate in direction 2 gives exponential decay in base distance with a positive rate $\mu_*$ independent of $\beta$ at weak coupling. Using the uniform covariance bound \eqref{edgeweight} in the rooted-tree estimates gives a summable bound on the infinite base, not merely a uniform bound on the norm in finite rectangles.


\subsection{Infinite-volume vacuum and reflection positivity}\label{sec:mass}
The expansion so far concerns the continuous fields. We now recover correlations of the physical observables, including those depending on the center signs, take the infinite-volume limit and reconstruct the physical Hilbert space.


The gauge-fixing transformations for a local observable $F$ use only the compact fibers over its base support. Choose a finite enclosing rectangle $R_F$. In the gauge-fixed variables the dependence of $F$ on the residual base-edge signs is through the plaquette products in $R_F$. Indeed, two sign configurations with the same plaquette products differ by a vertex center gauge transformation on this simply connected rectangle, extendible to the full base. By Eq.~\eqref{centersum} the conditional mean of $F$ depends only on the continuous blocks of this rectangle and its plaquette supports. Taking the conditional mean cannot increase the supremum norm. It also preserves the center character of the observable. The global center transformation is a bijection between the corresponding conditional sign distributions, with the same Boltzmann weights. Thus a neutral observable gives a neutral mark in the continuous coordinates.

Write $F_{\rm av}(q)=\langle F(q,\eta)\rangle_\eta$ for this conditional mean, with the plaquette signs distributed as in Sec.~\ref{sec:center}. The exact relation between the physical correlation and the continuous-field correlation is
\begin{equation}
 \langle FF'\rangle_c=\langle F_{\rm av}F'_{\rm av}\rangle_c+R^\eta_{FF'},\qquad 
 R^\eta_{FF'}=\left\langle\langle FF'\rangle_\eta-F_{\rm av}F'_{\rm av}\right\rangle .
 \label{signcorrection}
\end{equation}
The outer average defining $R^\eta_{FF'}$ uses the continuous measure in Eq.~\eqref{effective}. The conditional distributions on disjoint rectangles are independent, so $R^\eta_{FF'}=0$ there. In fact disjoint sets of plaquette signs suffice. The correction also vanishes if either observable is independent of the signs. For fixed source shapes, only finitely many relative base translations give overlapping rectangles. The correction thus has finite support in their relative displacement and its Fourier and Laplace transforms are entire. Its infinite-volume limit follows from that of a single local insertion in the continuous measure.

For bounded sources, both the physical connected correlation and the correction are bounded in absolute value by $2(\sup|F|)(\sup|F'|)$. Enlarging a fixed translated support to its rectangle changes the distance by at most a constant. The clustering prefactor need not be uniform in the size of a Wilson loop. Appendix~\ref{app:cutdetails} gives the weak-coupling bound for the correction when the sources are polynomially bounded.

For the volume limit we use the polynomial expansion of the exact covariance,
\begin{equation}
 K^{-1}=\lambda_1^{-1}\sum_{k\geq0}(I-K/\lambda_1)^k.
\end{equation}
The matrix $K$ has finite range $r_0$, and its entries at interior coordinates do not depend on the rectangle. Hence the term of order $k$ agrees with its infinite-volume value on every support whose distance from the boundary exceeds $kr_0$. The series tail from order $k$ is bounded by $\lambda_0^{-1}(1-\lambda_0/\lambda_1)^k$, so every covariance entry converges along any increasing sequence of rectangles exhausting $\mathbb Z^2$, and the limit does not depend on the sequence. The local factors of an interior label are the same in all rectangles containing it. For a fixed label family the Gaussian distribution on its support therefore converges, with covariance eigenvalues in $[\lambda_1^{-1},\lambda_0^{-1}]$, and the bounds on Gaussian integrals with quadratic compensation (Appendix~\ref{app:complexcuts}) give convergence of each forest integral and of its density derivatives. Label families that reach the boundary obey the same tree bound. Since that bound is uniform in the rectangle and summable over the connected families containing a fixed mark, their total contribution to a fixed local expectation tends to zero as the boundary recedes, and the connected expansion converges term by term. The convergence is uniform for $\sup|F|\leq1$ on a fixed original support by $L^1$ convergence of the densities including the quadratic compensation. Haar averaging treats gauge-variant observables. The limits of all local expectations define a positive normalized linear functional on local continuous functions of the links, and hence a probability measure on the compact product space. Independence of the exhausting sequence gives translation invariance. This measure is not necessarily the limit of other boundary conditions. In particular,
\begin{equation}
 |\langle FF'\rangle_c|\leq c_{F,F'}e^{-\mu_*\operatorname{dist}(X,Y)}.\label{clustering}
\end{equation}


Let $\Theta_0$ and $\Theta_{1/2}$ be reflections in the planes $x_1=0$ and $x_1=1/2$, followed by complex conjugation. All plaquettes with $b_p=-1$ are spatial. They therefore belong to a reflected half or to the positive weight on the site-reflection slice, and do not occur in the crossing kernels for link reflection. In the usual Wilson-action link-reflection argument we gauge away the crossing temporal links, leaving the gauge-invariant observables unchanged. The crossing plaquettes give the kernel
\begin{equation}
 e^{(\beta/2)\operatorname{Tr}(UV^\dagger)}
 =\sum_{j=0,\,1/2,\ldots} c_j(\beta)\sum_{m,n=-j}^{j}D^j_{mn}(U)\big(D^j_{mn}(V)\big)^*,\label{positivekernel}
\end{equation}
with $c_j(\beta)\geq0$ and $D^j$ the unitary spin-$j$ representation of SU(2). The standard positive character expansion and reflection argument for the Wilson action apply without change \cite{OsterwalderSeiler,MenottiPelissetto,LuscherTransfer}. Site and link reflection positivity pass to the infinite-volume state by local convergence along symmetric rectangles.

For gauge-invariant functions on the nonnegative-time half of the lattice, define the inner product $\langle F|F'\rangle=\langle(\Theta_0F)F'\rangle$. The ket $|F\rangle$ denotes the equivalence class of $F$ modulo functions of zero norm. Functions with zero norm represent the zero state, and completing the resulting inner-product space defines the Hilbert space. Write $\tau_n$ for translation forward by $n$ lattice time steps. The shift $T|F\rangle=|\tau_1 F\rangle$ is symmetric and contractive. Cauchy--Schwarz gives $\big\|\,|\tau_k F\rangle\,\big\|^2\leq\big\|\,|F\rangle\,\big\|\,\big\|\,|\tau_{2k}F\rangle\,\big\|$, with the last norm bounded by $\sup|F|$. Iteration gives contractivity and preservation of the null space. Link reflection gives $\langle F|T|F\rangle\geq0$. The state of the constant function one is the vacuum $|\Omega\rangle$. This is the lattice reflection reconstruction \cite{OS1,OS2}.

The mean-subtracted time-slice plaquette trace has positive variance because its finite link marginal is bounded below by $e^{-2\beta n_{\rm loc}}$ times product Haar measure (from the conditional Wilson action, with $n_{\rm loc}$ the number of plaquettes containing a link in the chosen finite link set). Thus the vacuum-orthogonal space contains nonzero vectors. For a bounded positive-time $F$, the state $|\psi_F\rangle=|F-\langle F\rangle\rangle$ obeys
\begin{equation}
 0\leq\langle\psi_F|T^n|\psi_F\rangle=\int_{[0,1]}t^n\,d\rho_F(t)\leq c_F e^{-\mu_*n}.\label{timecorr}
\end{equation}
Here $d\rho_F(t)$ is the positive spectral measure of $T$ in the state $|\psi_F\rangle$, and the last inequality is clustering of $\Theta_0F$ and $\tau_n F$. For $t_0>e^{-\mu_*}$, it implies $t_0^n\rho_F([t_0,1])\leq c_Fe^{-\mu_*n}$ and hence zero weight in that interval. The vacuum-subtracted local states are dense in the subspace orthogonal to $|\Omega\rangle$, and the common exponent is independent of the mark. Thus $\|T|\psi\rangle\|\leq e^{-\mu_*}\|\,|\psi\rangle\,\|$ for every state satisfying $\langle\Omega|\psi\rangle=0$. The gap is therefore positive. The argument on a dense set of states excludes continuous as well as discrete spectrum below the bound.
This proves Theorem~\ref{thm:vacuum}.

\subsection{Cut estimates and weak-coupling bounds}\label{sec:neutralcut}

The ordinary cluster bound controls a correlation by the decay of a single free propagator. A neutral source cannot, however, couple to a single field, because every field carries nonzero electric flux (Lemma~\ref{lem:centercharacters}). The neutral correlation across a large time separation must therefore involve at least two propagator lines. We shall turn this selection rule into a decay bound with rate $2\kappa$.

The same method will be used in Sec.~\ref{main:kernel} for the self-energy and the irreducible two-particle interaction. In those quantities the subtraction of reducible propagation gives additional cancellations. The crucial point is to establish the cancellations in the exact Wilson measure before taking absolute values in the expansion.

Consider first a single cut separating two sets of field coordinates. Multiplying every free covariance across it by $\vartheta$ counts the number of lines that cross it in a Wick expansion. For example, let $C_{\vartheta}$ denote the covariance after multiplying the entries across this cut, between two separated local supports. For several cuts, $\vartheta$ in the subscript stands for the whole collection of cut variables. For real cut values for which the covariance is positive, Wick contraction of two coordinates on opposite sides gives
\[
 \left\langle \tfrac12\phi_u^2\,\tfrac12\phi_v^2\right\rangle_{C_{\vartheta}}
 -\left\langle\tfrac12\phi_u^2\right\rangle_{C_{\vartheta}}\left\langle\tfrac12\phi_v^2\right\rangle_{C_{\vartheta}}
 =\tfrac12 \vartheta^2 C_{uv}^2.
\]
The two crossing lines give two powers of $\vartheta$. A zero of order two at $\vartheta=0$ will yield two factors of the exponential decay across the cut. This argument also applies to nonpolynomial interactions, provided that the integrals remain analytic for complex $\vartheta$.

Recall the label variables $z_\alpha$ of Sec.~\ref{sec:commonchoices}, with the original theory at $z_\alpha=1$. They allow us to implement the cancellations before taking absolute values. The power series is absolutely convergent by the estimates below. Consider the coefficient of $z^{\boldsymbol n}=\prod_\alpha z_\alpha^{n_\alpha}$, where $n_\alpha$ counts the occurrences of label $\alpha$ in the logarithm or inverse expansions. The support $S$ of this coefficient is the union of the full supports of its factors. Put $n_{\rm supp}=\sum_\alpha n_\alpha|S_\alpha|$. Unlike $|S|$, $n_{\rm supp}$ counts overlapping and repeated supports with multiplicity. For sources include all real field components in their enclosing base rectangles and count these enlarged supports in $n_{\rm supp}$. In each base direction order the coordinate positions in $S$. For a gap of length $\ell>\ell_0$ between consecutive positions, multiply every covariance entry crossing it by a parameter $\vartheta$, with $|\vartheta|\leq e^{\kappa\ell}$ for time gaps and $|\vartheta|\leq e^{\zeta\ell}$ for spatial gaps. The original covariance has $\vartheta=1$. For a time gap, the maximum modulus principle bounds the absolute value at $\vartheta=1$ by the maximum absolute value on the disc times $e^{-\nu\kappa\ell}$, provided the coefficient is holomorphic and vanishes to order at least $\nu$ at $\vartheta=0$. At $\vartheta=0$ the two sides of that cut have zero cross covariance. Choose $\ell_0>r_0$. A large-field component is connected by finite-range adjacency, so no elementary factor straddles a long gap. A source support enlarged to its enclosing rectangle cannot straddle such a gap either. 

For each pair of coordinates $u,v$, the product below runs over all cuts $j$ separating them and equals one if there is no such cut. The covariance deformation is
\[
 C_{uv}\longrightarrow C_{uv}\prod_j\vartheta_j .
\]

The additional support weight $e^{hn_{\rm supp}}$ is reserved to compensate for omitted short gaps and polynomial factors arising in the subsequent estimates. We allow mean derivatives of Gaussian integrals, and need a positive quadratic bound for their convergence on a neighborhood of the closed cut discs. The source radii bound the complex parameters multiplying the external sources.

We first fix $N$ and the three pairs of decay rates, then choose the long-gap distance $\ell_0$ and a support exponent $h>(3\kappa+\zeta)\ell_0$ with additional room for the mean derivatives and cluster sums. Choose intermediate decay rates between the first and second pairs for the complex Gaussian estimate. After fixing the positive quadratic bounds for the Gaussian integrals and the coefficient of the cutoff, choose the weight-rescaling parameter $\rho_{\rm w}>0$ sufficiently small for the increased interaction weights in Appendix~\ref{app:cutdetails}. Finally choose a lower bound on $\beta$ and then the source radii for each fixed support shape. For arbitrary bounded sources, the enclosing rectangles have no internal long gap, and factors depending on their support sizes are absorbed by this last choice.

The following estimate ensures that the complex deformation used to count crossing lines does not destroy the Gaussian convergence. The forest and long-cut multipliers commute entry by entry. Write $C_{\rm cut}$ for the real covariance with all long crossings removed, and $C_{\vartheta}$ for the complex covariance with the crossings restored. For every coefficient of $z^{\boldsymbol n}$, all products contributing to it use the cuts determined by the full support of that coefficient, including products whose own support is smaller. The uniform perturbation bound \eqref{perturb} and the simultaneous compensation argument are established in Appendix~\ref{app:expdetails}.
We introduce a slightly larger real covariance to obtain a Gaussian bound on the complex density and its derivatives. This auxiliary covariance is used only for the estimates.
\begin{lemma}[Gaussian bound with complex cuts]\label{lem:complexcuts}
For sufficiently large $\ell_0$, uniformly in the volume, selected supports, forest points and complex cut parameters, the enlarged real covariance $C'_{\rm cut}=C_{\rm cut}+\lambda_0 I/(2\lambda_1^2)$ satisfies
\begin{equation}
 \operatorname{Re}C_{\vartheta}^{-1}\geq(C'_{\rm cut})^{-1}+cI,
 \qquad (C'_{\rm cut})^{-1}-Q_{\mathcal D}\geq c_0 I.
 \label{complexmargin}
\end{equation}
Here $c,c_0$ are positive constants independent of the base volume, the selected supports and the cut values. The first inequality is for real vectors. For the Gaussian density with the branch of $(\det C_{\vartheta})^{-1/2}$ continued from its positive real value at $C_{\rm cut}$, and a complex mean $\bar\phi$ in fixed-radius discs about zero, we also have
\begin{equation}
 \left|\prod_{u\in S}\partial_{\phi_u}^{k_u}g_{C_{\vartheta}}(\phi-\bar\phi)\right|
 \leq c_2^{|S|}c_3^{\sum k_u}\prod_{u\in S}k_u!\;g_{C'_{\rm cut}}(\phi).
 \label{density}
\end{equation}
Here $c_2,c_3$ are positive constants with the same uniformity.
\end{lemma}
The first inequality in Eq.~\eqref{complexmargin} controls the quadratic decay of the complex Gaussian density relative to the auxiliary real Gaussian. The second guarantees that a positive quadratic bound remains after including the large-field compensation factors. The proof is given in Appendix~\ref{app:complexcuts}. The Gaussian bounds also hold for every Gaussian marginal of a coefficient with the cuts of the full coefficient retained.


Analyticity of an individual Gaussian integral is not sufficient for the infinite-volume argument, since cuts are chosen separately for each coefficient. Appendix~\ref{app:expdetails} constructs common tree bounds [Eq.~\eqref{treebound}] using the common bound $C^{\rm w}$ of Eq.~\eqref{edgeweight}. A sufficient condition for the overlap, forest and Mayer sums, with reserved support exponent $h$, is
\begin{equation}
 \sup_u\sum_{\alpha:u\in S_\alpha} w_\alpha
 e^{(h+\log c_2+8)|S_\alpha|+\ell_\alpha}
 <\min\left\{\frac14,\frac1{4c_3^2\|C^{\rm w}\|_{\rm row}}\right\}.
 \label{rootcriterion}
\end{equation}
Appendix~\ref{app:expdetails} derives this condition from the overlap, forest and connected-graph estimates. The stronger decay from the cuts will be extracted from the collected coefficients by the maximum modulus principle.

\begin{lemma}[Absolute coefficient estimates]\label{lem:absolutecoeff}
Fix the decay rates, the long-gap distance and a finite support exponent $h\geq0$. For the expansion of $\log\mathcal Z$ in $z^{\boldsymbol n}$, let $a_{\boldsymbol n}$ be the sum of positive bounds on the contributions to that coefficient, uniform on the cut discs of its full support $S(\boldsymbol n)$. In each Mayer product the alternating connected-graph sum is first taken as a single coefficient $\Phi_{\rm conn}$. We then bound its absolute value by the spanning-tree estimate in Appendix~\ref{app:trees}, and each polymer integral by its absolute forest majorant (a positive upper bound). Include the source variables in the labels when sources are present. Denote the number of unmarked occurrences, including repetitions, by $n_{\rm int}$. At sufficiently small $g_0$, without sources,
\begin{equation}
 \sup_u\sum_{\boldsymbol n:u\in S(\boldsymbol n)}
 e^{hn_{\rm supp}}a_{\boldsymbol n}=\mathcal O(|\varepsilon|).
 \label{absoluteunmarkedbound}
\end{equation}
For a fixed finite list of source shapes, including all translates, the same sum with sources is $\mathcal O(1)$ after choosing sufficiently small fixed source radii. In both sums the part restricted to $n_{\rm int}\geq k$ is $\mathcal O(|\varepsilon|^k)$ for any fixed $k\geq1$. The source bound of this order also holds after extracting any specified finite number of source coefficients, summing their positions with one coordinate fixed. All these bounds are uniform in the base rectangle.
\end{lemma}
The proof is given in Appendix~\ref{app:expdetails}.

The coefficient bounds also control correlations with external propagator lines removed. To see this, let $\mathcal Z(C,\bar\phi;\{z_\alpha\})$ be the preceding normalized partition function with the Gaussian mean shifted from zero to $\bar\phi$ and with the label factors $z_\alpha$ inserted. When all $z_\alpha=1$, abbreviate this partition function by $\mathcal Z(C,\bar\phi)$. We continue to use its connected-cluster expansion. The shift is useful because a linear source $J$ for the fields can be absorbed into the Gaussian mean. In finite volume,
\begin{equation}
 \log\langle e^{J^{\mathrm{T}}\phi}\rangle
 =\tfrac12 J^{\mathrm{T}}CJ+\log\mathcal Z(C,CJ)-\log\mathcal Z(C,0).
 \label{meanshift}
\end{equation}
Since $\bar\phi=CJ$, the chain rule on the shifted partition function gives
\[
 \frac{\partial}{\partial J_u}=\sum_v C_{vu}\frac{\partial}{\partial\bar\phi_v}.
\]
Each derivative with respect to $J$ thus attaches one free external propagator to a mean derivative. Derivatives of $\log\mathcal Z$ with respect to $\bar\phi$ give the interaction contributions to connected field correlations with these free external propagators removed. The free two-point contribution is supplied separately by $J^{\mathrm{T}}CJ/2$. Equation~\eqref{meanshift} holds with the labels inserted. For a specified label monomial set the other labels to zero. Every integrand then depends only on the union of the selected full supports. Integrating out the complement gives the restriction of $C$ and of the mean, not the inverse of the restriction of $K$. This remains true when the cuts of the full coefficient are inserted. A mean derivative of the coefficient thus vanishes outside this support.

The inverse correlations constructed in Sec.~\ref{main:kernel} will contain connected tensors, with free lines joining their indices and identities identifying them, preserving the full support of each label monomial. This localization also applies to the marked products. Thus the coefficient obtained by summing all contributions to a given label monomial can be evaluated on the finite marginal even though $C^{-1}$ itself is not preserved by restriction.

For $k\leq4$, Cauchy's formula for the mean bounds the derivative of a Mayer product by $k!r^{-k}$ times its product of absolute bounds, where $r$ is the common mean-disc radius. The sum over $k-1$ derivative indices gives at most $n_{\rm supp}^{k-1}$, controlled by an extra support exponent. Group the bounds on the absolute values of the Mayer coefficients, multiplied by the forest majorants of the polymer integrals, by their label monomials as in Appendix~\ref{app:expdetails}. Let $a^{(k)}_{\boldsymbol n}(u_1,\ldots,u_k)$ denote the resulting absolute majorant of the coefficient of $z^{\boldsymbol n}$ after $k$ mean derivatives. This gives
\begin{equation}
 \sup_{u_1}\sum_{u_2,\ldots,u_k}\sum_{\boldsymbol n\ne0}
 a^{(k)}_{\boldsymbol n}(u_1,\ldots,u_k)e^{h n_{\rm supp}}\leq c_{h,k}\varepsilon .
 \label{coeffsum}
\end{equation}
In this equation the sources are set to zero before taking the mean derivatives. One external coordinate is held fixed and all the others are summed. This avoids the unrestricted sum over the overall position and allows a bound independent of the base volume. With one or two source derivatives the corresponding bound is $\mathcal O(1)$, and its part with at least one unmarked occurrence is $\mathcal O(|\varepsilon|)$ by Lemma~\ref{lem:absolutecoeff}. These bounds hold on the complex cut discs of the full coefficient support.

The polynomial source bounds are proved in Appendix~\ref{app:expdetails}, with the order of choices given above.




Consider one separating cut at fixed finite support. Use $L,R$ only in cut subscripts to denote its two sides. The covariance before applying this cut has blocks $C_{LL},C_{LR},C_{RL},C_{RR}$. Put $\Xi=C_{LL}^{-1}C_{LR}C_{RR}^{-1}$. This is the coefficient of the cross term in the exponent of the Gaussian density at first order in the cut parameter $\vartheta$. The interaction factors and large-field indicators are kept unchanged. For a fixed finite support, use $\langle\cdot\rangle_{\rm fac}$ for expectation in the factorized measure at the cut, and write the density relative to it in the form
\begin{equation}
 \frac{e^{\vartheta\phi_L^{\mathrm{T}}\Xi\phi_R+\vartheta^2(Y_L+Y_R)+\mathcal O(\vartheta^3)}}{\langle e^{\vartheta\phi_L^{\mathrm{T}}\Xi\phi_R+\vartheta^2(Y_L+Y_R)+\mathcal O(\vartheta^3)}\rangle_{\rm fac}}.
 \label{cutdensity}
\end{equation}
Constants in the exponent have no effect. The formula applies to the normalized Gaussian density times the sum over allowed selections at fixed label variables. This sum factorizes across the cut and is independent of $\vartheta$. The second-order terms $Y_L,Y_R$ are separate quadratic forms. In the inverse expansion about the block diagonal covariance every first-order perturbation is off-diagonal and the product of two such perturbations is diagonal.

The Gaussian determinant contributes only a field-independent term. On either side all linear coordinates have zero expectation by center symmetry. For a neutral left observable $F$ and a neutral right observable $F'$, set $F_0=F-\langle F\rangle_L$, $F'_0=F'-\langle F'\rangle_R$. The constant coefficient of their connected correlation is zero by independence. Its linear coefficient is $\sum_{u,v}\Xi_{uv}\langle F_0\phi_{L,u}\rangle_L\langle F'_0\phi_{R,v}\rangle_R$, which vanishes because a neutral mark times a single field component has nontrivial center character. Use the subscript $\vartheta,c$ for the connected correlation at cut parameter $\vartheta$. The subscripts $L,c$ and $R,c$ refer to the connected correlations on the separated sides at $\vartheta=0$. The notation $[\vartheta^2]$ means the coefficient of $\vartheta^2$. The quadratic coefficient is exactly
\begin{equation}
 [\vartheta^2]\langle FF'\rangle_{\vartheta,c}
 =\frac12\sum_{u,v,u',v'}\Xi_{uv}\Xi_{u'v'}
 \langle F_0 \phi_{L,u}\phi_{L,u'}\rangle_L\langle F'_0 \phi_{R,v}\phi_{R,v'}\rangle_R .
 \label{neutralcutsecond}
\end{equation}
The $Y_L,Y_R$ and normalization terms multiply a centered mean on the other side. The first derivatives of both means vanish. No assumption of vanishing cubic moments is needed.

For each label monomial, use the union of the supports of all its factors. No elementary factor crosses a long cut, and compatibility restrictions cannot couple disjoint full supports. At zero cut the labeled partition function therefore factors into its two sides. The preceding Taylor calculation is valid for label variables near zero and other cut variables near zero, where the finite Gaussian integrals are regular. Its identities extend to the cut discs of the full coefficient by holomorphy. This establishes the vanishing constant and linear coefficients for neutral marks coefficient by coefficient, not just after summing all labels.

For a gap of length $\ell$, the maximum modulus bound gives a factor $e^{-\nu\kappa\ell}$ at $\vartheta=1$ for a vanishing order of at least $\nu$ (with $\kappa$ replaced by $\zeta$ for a spatial gap). Between neutral marks the connected correlation coefficients vanish at least quadratically in each long temporal cut parameter. Omitted short gaps have total length at most $\ell_0n_{\rm supp}$. The resulting loss of decay is compensated by the additional support weight $e^{2\kappa\ell_0n_{\rm supp}}$ in Lemma~\ref{lem:absolutecoeff}. The connected correlation therefore decays as $e^{-2\kappa n}$ at time separation $n$, up to a constant for fixed marks. The source radii are chosen after the unmarked threshold. This suffices for the neutral gap limit, without inverse correlations. For the original physical observables the correction of Sec.~\ref{sec:mass} vanishes once their enlarged source supports are separated, so the same time decay holds.


\subsection{Weak-coupling gap limits}\label{main:gap}
We now prove the two gap limits stated in Sec.~\ref{sec:model}, without using a bound-state approximation. The exponential decay estimates give the lower bounds. The free limits of selected winding correlations give the upper bounds.

\begin{lemma}[Local Gaussian limit]\label{lem:gaussian}
For a bounded measurable function $F$ of a fixed finite set of rescaled gauge-fixed blocks (the same coordinates in both measures),
\begin{equation}
 \left|\langle F(\sqrt\beta q)\rangle_{\beta,\Lambda}-\langle F(\phi)\rangle_C\right|\leq c\beta^{-1/2}\sup|F|.\label{localgaussianerror}
\end{equation}
The constant depends on the support shape but not on the function or the base volume.
\end{lemma}
\begin{proof}
Use Lemma~\ref{lem:absolutecoeff} with one bounded mark normalized by its supremum norm. With all unmarked label variables set to zero, the source coefficient is the free Gaussian expectation. The difference has at least one unmarked occurrence, so the absolute sum is bounded by $c\varepsilon\,\sup|F|$. Use the same bounded extension for the Gaussian expectation. Any two such extensions agreeing on the coordinate domain of the group variables differ only outside a fixed small-field support, where the Gaussian tail is $\mathcal O(\varepsilon)$. The estimate therefore also holds for coupling-dependent functions with a common norm bound.
\end{proof}
Taking the volume limit gives $\langle F(\sqrt\beta q)\rangle-\langle F(\phi)\rangle_C\to0$ as $\beta\to\infty$.


For this subsection set $P_3(\boldsymbol{x})=P_3(\boldsymbol{x},(0,0))$. The fundamental winding loop $P_3(\boldsymbol{x})=\operatorname{Tr}W_3(\boldsymbol{x})/2=\cos\alpha_3(\boldsymbol{x})$ is gauge invariant and center odd. Lemma~\ref{lem:gaussian} applies to bounded functions of the rescaled fields, whereas $\sqrt\beta P_3$ is not bounded uniformly in $\beta$. We therefore fix $\xi\ne0$ and use the bounded time-slice observable $\sin(\xi\sqrt\beta P_3)$. In the Gaussian limit it tends to $\sin(-\xi\sum_{i=0}^{N-1}A_3^1(\boldsymbol{x},(i,0)))$, as follows by linearizing the loop about $\alpha_3(\boldsymbol{x})=\pi/2$. Lemma~\ref{lem:gaussian} applies at each fixed separation, also for the coupling-dependent bounded sine. The Gaussian error from replacing $\sqrt\beta\sin(t/\sqrt\beta)$ by $t$ is bounded using $|t|^3/(6\beta)$ and the third absolute moment.

The linear functional annihilates infinitesimal gauge variations, so its Gaussian covariance follows from Eq.~\eqref{exactcovrep} in the twisted formulation. One can also use a periodic base in the free calculation, since the polynomial expansion of $K^{-1}$ gives the same interior covariance limit under either boundary condition. The loop selects $k_3=0$ and the color-1 component $A_3^1$ is transverse to the full momentum. The loop sum cancels the factor $1/N$ of a normalized compact plane wave. At time separation $n\geq0$ and zero spatial separation the covariance is (here $p$ is the momentum in direction 2)
\begin{gather}
 G_{\rm wind}^{(0)}(n)=\sum_{j=0}^{N-1}\int_{-\pi}^{\pi}\frac{dp}{2\pi}
 \frac{e^{-n\omega_j(p)}}{2\sinh\omega_j(p)},\label{freecorr}\\
 \omega_j(p)=2\operatorname{arcsinh}\sqrt{\sin^2(p/2)+\sin^2[\pi(j+1/2)/N]}.
\end{gather}
All terms are positive, and every neighborhood of the minimum energy $\omega_0$ has positive measure. Hence the limiting decay rate is $\omega_0$, namely
\[ -n^{-1}\log G_{\rm wind}^{(0)}(n)\to\omega_0. \]
 The sine has zero Gaussian expectation, and its Gaussian correlation has the same decay exponent because it is
\[
 e^{-\xi^2G_{\rm wind}^{(0)}(0)}\sinh[\xi^2G_{\rm wind}^{(0)}(n)].
\]

For either sector, let $G_F(n)=\langle F(n,0)F(0,0)\rangle_c$ be the autocorrelation of a real time-slice source $F$ at the given coupling. Positivity of $T$ gives
\begin{equation}
 0\leq G_F(n)\leq e^{-na m}G_F(0),\label{gapuppercorr}
\end{equation}
where $m$ is the sector gap (or the full gap). If the weak-coupling limit $G_F^{(0)}(n)$ is positive with decay exponent $\omega$, first taking $\beta\to\infty$ at fixed $n$ gives $\limsup am\leq -n^{-1}\log[G_F^{(0)}(n)/G_F^{(0)}(0)]$. Then $n\to\infty$ gives $\limsup am\leq\omega$, without an exchange of limits. The sine source has $\omega=\omega_0$ and nonzero finite-energy weight at sufficiently large $\beta$ since $G_F^{(0)}(1)>0$.

For the lower bound, Eq.~\eqref{sharpclustering} applied to local vacuum-subtracted states gives $\|T|\psi\rangle\|\leq e^{-\kappa}\|\,|\psi\rangle\,\|$ for all states orthogonal to the vacuum, for any fixed $\kappa<\omega_0$ at sufficiently large $\beta$. The threshold is independent of the observables by the order of choices in Sec.~\ref{sec:neutralcut}. Taking $\beta\to\infty$ and then $\kappa\uparrow\omega_0$ gives
\begin{equation}
 \lim_{g_0\to0}am_{\rm gap}=\omega_0.\label{freeequal}
\end{equation}


For the neutral sector, Sec.~\ref{sec:neutralcut} gives time decay with exponent $2\kappa$ for neutral local sources. Conditional center averaging preserves neutrality and changes only correlations at overlapping supports. Applying the spectral argument of Sec.~\ref{sec:mass} to the dense set of vacuum-subtracted neutral local states gives $am_{\rm n}\geq2\kappa$ for every fixed $\kappa<\omega_0$ at sufficiently weak coupling.

The upper bound follows from the neutral source $\cos(\xi\sqrt\beta P_3)$, with connected Gaussian correlation
\[
 e^{-\xi^2G_{\rm wind}^{(0)}(0)}\{\cosh[\xi^2G_{\rm wind}^{(0)}(n)]-1\}.
\]
Its decay exponent is $2\omega_0$. Applying Eq.~\eqref{gapuppercorr} at fixed separation and then taking $n\to\infty$ gives
\begin{equation}
 \lim_{g_0\to0}am_{\rm n}=2\omega_0.\label{neutralgap}
\end{equation}
This proves Theorem~\ref{thm:gap}.

Neither limit by itself implies binding at nonzero coupling.

\section{The irreducible neutral pair kernel}\label{main:kernel}
A physical two-torelon bound state can be detected through an isolated pole of a gauge-invariant correlation below the two-torelon threshold. The pair of dressed propagators becomes singular at threshold, so we separate repeated pair propagation from the irreducible interaction, which will be analytic across the threshold region. The gap limits alone do not fix the binding energy. We use the real gauge-fixed coordinates constructed by the maximal-tree gauge fixing and the choice of root frame of Sec.~\ref{sec:coerc}. We now construct the exact interaction in the Bethe--Salpeter equation. Write $G_{uv}=\langle\phi_u\phi_v\rangle$, or $G=\langle\phi\phi^{\mathrm{T}}\rangle$, for the full propagator, whose free counterpart is $C=K^{-1}$. The one-point function of every real field component is zero by Lemma~\ref{lem:centercharacters}. The self-energy is $\Sigma=G^{-1}-K$, with the opposite sign to the convention $G^{-1}=C^{-1}-\Sigma_{\rm usual}$. The calligraphic $\mathcal K$ below denotes the two-particle irreducible interaction and is distinct from $K$. The pair kernel removes iterations through two dressed propagators.

A product of two real field components is center neutral precisely when their center characters coincide. The corresponding two-particle correlation in components is
\begin{equation}
 G^{(4)}_{uv,u'v'}={}\langle\phi_u\phi_v\phi_{u'}\phi_{v'}\rangle 
 -\langle\phi_u\phi_v\rangle\langle\phi_{u'}\phi_{v'}\rangle.
 \label{paircorrcomponents}
\end{equation}
In the free theory this includes the two Wick pairings between the incoming and outgoing pairs. To describe linear combinations of the pairs without double counting their two orders, let $X$ be a real symmetric matrix with $X_{uv}=0$ for distinct center characters, and define the centered quadratic observable
\begin{equation}
 O_X=\tfrac12(\phi^{\mathrm{T}}X\phi-\langle\phi^{\mathrm{T}}X\phi\rangle).
 \label{pairquadraticsource}
\end{equation}
Such a symmetric matrix specifies a linear combination of neutral two-field operators. The four-index correlation function can then be viewed as a linear operator on the space of these matrices, with a pair of field indices playing the role of a single index. For two such matrices use the inner product $(X,Y)=\operatorname{Tr}(X^{\mathrm{T}}Y)/2$. We call this the symmetric-pair convention. Define the full pair correlation $\mathcal H$ by
\begin{equation}
 (X,\mathcal H Y)=\langle O_XO_Y\rangle
 =\tfrac14\sum_{u,v,u',v'}X_{uv}G^{(4)}_{uv,u'v'}Y_{u'v'}.
 \label{paircorrdef}
\end{equation}
With the factor $1/2$ in the pair inner product, the two pairings between the external pairs in the moment-cumulant identity give the single operator $D(X)=GXG$ for the product of two full propagators. Its free counterpart is $D_0(X)=CXC$. The irreducible interaction $\mathcal K$ is defined to satisfy the neutral Bethe--Salpeter equation
\begin{equation}
 \mathcal H=D-D\mathcal K\mathcal H.\label{eq:BS}
\end{equation}
Our kernel is the negative of the kernel in the convention $\mathcal H=D+D K_{\rm BS}\mathcal H$. This sign makes the leading on-shell kernel the interaction potential in the threshold equation, with negative eigenvalues corresponding to attraction. If both correlations are invertible this is equivalent to $\mathcal K=\mathcal H^{-1}-D^{-1}$. We do not assume invertibility at this stage. We construct $\mathcal K$ from an absolutely convergent series in Sec.~\ref{sec:inverse}.

\begin{figure}[!t]
\centering
\includegraphics[width=0.68\linewidth]{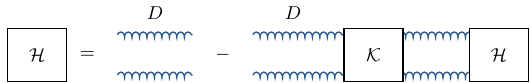}
\caption{Bethe--Salpeter equation \eqref{eq:BS}. Each pair of lines represents the product $D$ of two dressed propagators. The irreducible kernel is defined with the minus sign shown.}
\label{fig:BS}
\end{figure}

In the free theory Wick's theorem gives $\mathcal H=D_0$ and hence $\mathcal K=0$. Iterating the exact equation $\mathcal H=D-D\mathcal K\mathcal H$ gives the formal series
\[
 \mathcal H=D-D\mathcal KD+D\mathcal KD\mathcal KD-\cdots .
\]
Figure~\ref{fig:BS} depicts the exact equation. This formal series need not converge at threshold. We estimate the kernel itself and solve the inverse equation instead.

\subsection{Inverse correlations and cut identities}
\label{sec:inverse}
We use the Gaussian mean-shift identity of Sec.~\ref{sec:neutralcut} to remove free external propagators from connected correlations. Define the two-index tensor
\begin{equation}
 (\mathcal U_2)_{uv}=\left.\frac{\partial^2\log\mathcal Z}{\partial\bar\phi_u\partial\bar\phi_v}\right|_{\bar\phi=0}.
 \label{u2def}
\end{equation}
Here and below the derivatives are taken at zero external observable sources. The label variables are retained when estimating the expansion coefficients and set to one to recover the original correlation. The Gaussian term $J^{\mathrm{T}}CJ/2$ in the mean-shift identity gives the free propagator, while the second derivative of $\log\mathcal Z$ gives the interaction correction. Thus $G=C+C\mathcal U_2 C$ and
\begin{equation}
 \Sigma=G^{-1}-K=-\mathcal U_2(I+C\mathcal U_2)^{-1}.
 \label{sigma}
\end{equation}
The absolute coefficient estimate \eqref{coeffsum} and the bound \eqref{inversemajorant} below justify this Neumann series, also for the rescaled unmarked weights of Lemma~\ref{lem:absolutecoeff}. The Gaussian marginal and the cuts of the full coefficient are defined in Sec.~\ref{sec:neutralcut}.

The exact moment-cumulant identity splits the four-point function into products of full two-point functions and a connected fourth cumulant. Subtracting the means of the quadratic operators removes the pairing within each external pair. The two remaining pairings give $D$ in the symmetric-pair convention. The connected fourth cumulant has four free external propagators by the same identity. Define the corresponding four-index tensor as a map $\mathcal U_4$ on the symmetric neutral pair space. With its inner product defined above, this gives
\begin{equation}
 \mathcal H=D+D_0\mathcal U_4 D_0,\qquad
 (X,\mathcal U_4 Y)=\tfrac14\sum_{u,v,u',v'}X_{uv}Y_{u'v'}\left.\frac{\partial^4\log\mathcal Z}{\partial\bar\phi_u\partial\bar\phi_v\partial\bar\phi_{u'}\partial\bar\phi_{v'}}\right|_{\bar\phi=0}.
\end{equation}
In the absence of interactions both $\mathcal U_2$ and $\mathcal U_4$ vanish and $G=C$. In the convergent single-particle series, $G^{-1}C=(I+\mathcal U_2 C)^{-1}$ and $CG^{-1}=(I+C\mathcal U_2)^{-1}$. These series define the two-leg maps denoted by $D^{-1}D_0$ and $D_0D^{-1}$. In particular the first acts on a pair matrix $X$ as $(I+\mathcal U_2 C)^{-1}X(I+C\mathcal U_2)^{-1}$. To pass from free external lines to full external lines in the pair inverse, use the partially amputated map $D_{\rm a}=D_0D^{-1}D_0$. It has one additional $C$ on each leg of $D^{-1}D_0$. We define the pair kernel by
\begin{equation}
 \mathcal K=-D^{-1}D_0\mathcal U_4(I+D_{\rm a}\mathcal U_4)^{-1}D_0D^{-1}.
 \label{kernel}
\end{equation}
The factors on the two ends of Eq.~\eqref{kernel} convert the normalization with free external propagators to that with full propagators. The middle inverse implements the subtraction of repeated two-particle propagation in $\mathcal H^{-1}-D^{-1}$. For a two-index tensor use $\|\cdot\|_{h,2}$ for the maximum absolute row and column sums of its coefficient majorants with support weight $e^{hn_{\rm supp}}$. For a four-index tensor use $\|\cdot\|_{h,4}$ for the maximum over the four choices of a fixed leg, summing all other indices and coefficient majorants with the same weight. These are bounds on coefficients, including their cut discs of the full coefficient, rather than norms of the sum at a single covariance. The convolution estimates in Appendix~\ref{app:cutdetails} show that connected four-leg tensors can be composed and multiplied on their individual legs. A product of two independent one-leg propagators is not itself required to have a finite four-leg norm. For such a product, fixing one external coordinate does not constrain the overall position of the second propagator. The connected tensors estimated here instead have a summable dependence on this separation.

By (\ref{coeffsum}), $\|\mathcal U_2\|_{h,2}$ and $\|\mathcal U_4\|_{h,4}$ are $\mathcal O(\varepsilon)$. The Neumann series for $(I+\mathcal U_2C)^{-1}$ has single-particle matrix norm of the absolute coefficient bounds at most $(1-\|C^{\rm w}\|_{\rm row}\|\mathcal U_2\|_{h,2})^{-1}$. The two-leg product $D^{-1}D_0$ consists of two such single-particle matrices, and $D_{\rm a}=D_0D^{-1}D_0$ consists of two single-particle matrices with one additional $C$ on each leg. Thus, for small enough $\varepsilon$, the series in (\ref{kernel}) has a four-leg bound of
\begin{equation}
 \frac{(1-\|C^{\rm w}\|_{\rm row}\|\mathcal U_2\|_{h,2})^{-4}\|\mathcal U_4\|_{h,4}}
 {1-\|C^{\rm w}\|_{\rm row}^2(1-\|C^{\rm w}\|_{\rm row}\|\mathcal U_2\|_{h,2})^{-2}\|\mathcal U_4\|_{h,4}}.
 \label{inversemajorant}
\end{equation}
For the self-energy use the single-particle series in Eq.~\eqref{sigma}. No four-leg sum is required. 

\begin{lemma}[Inverse correlations at Euclidean frequency]\label{lem:inversecorrelations}
Fix $N$ and choose the parameters in the order specified in Sec.~\ref{sec:neutralcut}. The absolute coefficient estimates of Lemma~\ref{lem:absolutecoeff} imply that for sufficiently small $g_0$, the series in Eqs.~\eqref{sigma} and \eqref{kernel} converge. With all label and cut variables set to one (the original covariance), $G$ and $\mathcal H$ have bounded inverses on the square-summable coordinate space and its symmetric neutral pair space, respectively. The kernel constructed by Eq.~\eqref{kernel} satisfies $\mathcal K=\mathcal H^{-1}-D^{-1}$ on that space.
\end{lemma}
The proof is given in Appendix~\ref{app:cutdetails}.

\begin{lemma}[Cut cancellation for inverse correlations]\label{lem:cutinverse}
Consider the finite-support theory with a covariance cut between two sides $L,R$. A pair of indices is of type $LL$, $LR$ or $RR$ when both lie on the left, one on each side, or both on the right, respectively. Assume the local factors do not cross the cut, that they preserve the two center transformations and that no real field component is center neutral. Near zero label variables the inverse correlations satisfy $\Sigma_{LR}=\mathcal O(\vartheta^2)$ and
\begin{equation}
 \mathcal K_{LL,RR}=\mathcal O(\vartheta^3),\quad
 \mathcal K_{LL,LR}=\mathcal O(\vartheta^2),\quad
 \mathcal K_{LR,LR}=\mathcal O(\vartheta).
 \label{cuts}
\end{equation}
The identities hold coefficient by coefficient in the label variables, also in the presence of other cuts in the support of the full coefficient. The three pair placements are illustrated in Fig.~\ref{fig:cuts}.
\end{lemma}
The proof is given in Appendix~\ref{app:cutdetails}.

\begin{figure}[!t]
\centering
\includegraphics[width=0.73\linewidth]{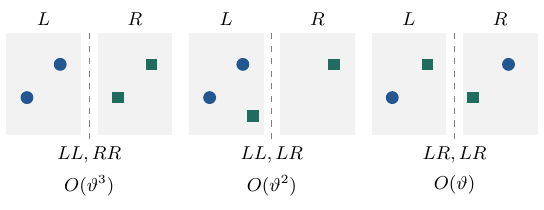}
\caption{Three placements of the external pairs relative to a covariance cut. Blue circles and green squares denote incoming and outgoing legs, respectively. The dashed line separates the left and right supports. The exponents of $\vartheta$ give lower bounds on the vanishing order of $\mathcal K$ [Eq.~\eqref{cuts}].}
\label{fig:cuts}
\end{figure}

The first estimate in Eq.~\eqref{cuts} for the pair kernel is the one needed when both incoming legs precede both outgoing legs. In that geometry the two-line propagation has been subtracted and the kernel decays with at least three powers of the free covariance across the cut. This cancellation is the counterpart, in the exact correlation functions, of removing two-particle reducible diagrams in perturbation theory. When a cut separates the legs of an individual pair, fewer powers can be proved. Unlike the field-sign symmetry of scalar $\phi^4$ theory (see Ref.~\cite{SpencerKernel} for the scalar kernel estimate), center symmetry permits cubic moments. The first-order mixed-pair cut bound in Lemma~\ref{lem:cutinverse} is in general sharp, as shown by the finite-dimensional example in Appendix~\ref{app:cutdetails}.

In the marked identities below, and in their coefficient expansions in Appendix~\ref{app:cutdetails}, the sources are functions of the continuous fields. For a gauge-invariant observable with residual sign dependence, use its conditional mean as the mark. Correlations with coordinate fields or their pair operators require no correction since the latter are independent of the signs. A two-source physical correlation requires the additional $R^\eta$ of Sec.~\ref{sec:mass}, evaluated on the original observables. It is added to the subtracted correlation, not to the vertex or the pair propagator.

For neutral local observables $F,F'$, define $C_{F,2}(X)=\langle FO_X\rangle_c$ and the free-amputated vertex $\widetilde \Gamma_F^{(2)}=C_{F,2}D_0^{-1}$ by the mean and source derivatives $\partial_{j_F}\partial_{\bar\phi}^2\log\mathcal Z|_0$, in the symmetric-pair convention. The definition uses these derivatives, not an unbounded inverse. Define the fully amputated vertex and the remainder by
\begin{align}
 \Gamma_F^{(2)}=C_{F,2}\mathcal H^{-1}&=\widetilde \Gamma_F^{(2)}(I+D_{\rm a}\mathcal U_4)^{-1}D_0D^{-1},\\
 R_{FF'}=\langle FF'\rangle_c-C_{F,2}\mathcal H^{-1}C_{F',2}^{\mathrm{T}}
 &=\langle FF'\rangle_c-\widetilde \Gamma_F^{(2)}(I+D_{\rm a}\mathcal U_4)^{-1}D_{\rm a} \big(\widetilde\Gamma_{F'}^{(2)}\big)^{\mathrm{T}}.
 \label{marked}
\end{align}
Equivalently, $\langle FF'\rangle_c=\Gamma_F^{(2)}\mathcal H \big(\Gamma_{F'}^{(2)}\big)^{\mathrm{T}}+R_{FF'}$. The exact finite-volume identity separates propagation through the pair from the remainder $R_{FF'}$, whose analyticity in the threshold region will follow from the cut bounds. Once the analyticity of the remainder and vertices is established, any physical pole visible in these sources in the threshold region must come from the pair correlation and its coupling to the sources. The marked identities above use bilinear connected correlations. A complex-conjugated insertion is obtained by replacing the corresponding observable by its complex conjugate, not by changing a transpose into an adjoint.
Lemma~\ref{lem:absolutecoeff} bounds the sum over all legs at a fixed source, and also the sum over translated sources and other legs at a fixed external coordinate. These bounds are of order one, not of order $g_0$, because the free source vertices need not vanish. For two sources use distinct families of labels, retaining degree one in each family as in the proof of the lemma. The single-particle row sums and four-leg sums with one coordinate fixed in Eq.~\eqref{inversemajorant} then bound the contractions in Eq.~\eqref{marked}. The free terms still carry the source supports. This prevents an unrestricted sum over the relative coordinate or pair center. 

The corresponding one-particle source vertex is $\Gamma_F^{(1)}=\langle F\phi^{\mathrm{T}}\rangle_cG^{-1}$. Subtracting propagation through the full one-particle line gives $\langle FF'\rangle_c=\Gamma_F^{(1)}G\big(\Gamma_{F'}^{(1)}\big)^{\mathrm{T}}+R^{(1)}_{FF'}$. This decomposition will identify coordinate poles with physical torelon states. Unlike the two-particle decomposition it applies to sources of any center charge.
To record the precise absolute bounds needed for the spectral argument, set $\widetilde \Gamma_F^{(1)}=\partial_{j_F}\partial_{\bar\phi}\log\mathcal Z|_0$ as the source vertex with its free external line removed. Gaussian shifting gives
\begin{align}
 \Gamma_F^{(1)}&=\widetilde \Gamma_F^{(1)}(I+C\mathcal U_2)^{-1},\\
 R^{(1)}_{FF'}&=\langle FF'\rangle_c-\widetilde \Gamma_F^{(1)}C(I+\mathcal U_2C)^{-1}(\widetilde \Gamma_{F'}^{(1)})^{\mathrm{T}}.
 \label{singlemarked}
\end{align}
\begin{lemma}[Cut cancellation for source vertices and residual correlations]\label{lem:cutsource}
Use the hypotheses of Lemma~\ref{lem:cutinverse}, with sources in the continuous fields as defined above. A source $F$ is supported on the left and a source $F'$ on the right. For neutral sources the pair vertex and the residual correlation satisfy
\begin{equation}
 \Gamma_{F,LR}^{(2)}=\mathcal O(\vartheta^2),\quad \Gamma_{F,RR}^{(2)}=\mathcal O(\vartheta^3),\quad R_{FF'}=\mathcal O(\vartheta^3).
 \label{pairmarkedcuts}
\end{equation}
The single-particle vertex and residual, defined for a source of any center charge, satisfy
\begin{equation}
 \Gamma_{F,R}^{(1)}=\mathcal O(\vartheta^2),\qquad R^{(1)}_{FF'}=\mathcal O(\vartheta^2).
 \label{singlemarkedcuts}
\end{equation}
The same statements hold after exchanging the two sides. These are coefficient identities before the absolute sum.
\end{lemma}
The proof is given in Appendix~\ref{app:cutdetails}.

\subsection{Weighted kernel estimates and weak-coupling matching}\label{sec:weighted}

We now convert the powers of the cut parameter into bounds on propagation over a large separation. For a temporal gap of length $\ell$, a zero of order $j$ at $\vartheta=0$ gives a factor $e^{-j\kappa\ell}$ at the original value $\vartheta=1$, by the maximum modulus principle on the disc $|\vartheta|\leq e^{\kappa\ell}$. The orders in Lemmas~\ref{lem:cutinverse} and \ref{lem:cutsource} therefore control the decay of the self-energy, pair kernel and physical source vertices, including configurations in which the two fields of a pair are separated in time. For the two pairs $(u,v)$ and $(u',v')$ define the relative base coordinates $\boldsymbol r=\boldsymbol{x}(u)-\boldsymbol{x}(v)$ and $\boldsymbol r'=\boldsymbol{x}(u')-\boldsymbol{x}(v')$. Thus $\boldsymbol r=(r_1,r_2)$ and $\boldsymbol r'=(r'_1,r'_2)$, with component 1 in the time direction and component 2 in the noncompact spatial direction. Their center coordinates are
\[
 \boldsymbol X=\frac{\boldsymbol{x}(u)+\boldsymbol{x}(v)}2,\qquad
 \boldsymbol X'=\frac{\boldsymbol{x}(u')+\boldsymbol{x}(v')}2 .
\]
The original coordinates are $\boldsymbol X\pm\boldsymbol r/2$ and $\boldsymbol X'\pm\boldsymbol r'/2$. At fixed relative coordinate each center component lies on an integer lattice shifted by half that relative component. The center-time difference is $\tau=X_1-X'_1$. Summing the decay factors from the cuts first gives the bounds below with right-hand sides $c|\varepsilon|$. The Taylor cancellation established below improves both bounds to the following final form
\begin{gather}
 \sup_u\sum_v |\Sigma_{uv}|e^{2\kappa|x_1(u)-x_1(v)|+\zeta|x_2(u)-x_2(v)|}\leq c g_0^2,\label{sigbound}\\
 \sup_u\sum_{v,u',v'}|\mathcal K_{uv,u'v'}|\exp\big[3\kappa|\tau|+\kappa(|r_1|+|r'_1|)/2 
 +\zeta\operatorname{span}(x_2(u),x_2(v),x_2(u'),x_2(v'))\big]\leq c g_0^2.\label{kerbound}
\end{gather}
Here $\operatorname{span}$ means the largest minus the smallest of the indicated positions. For a fixed local source $F$ let $\boldsymbol{x}_F$ be a reference point in its enlarged support on the base lattice. The pair vertex has the weight
\begin{equation}
 \exp\left[3\kappa\left|x_{F,1}-\frac{x_1(u)+x_1(v)}2\right|
 +\frac{\kappa}{2}|x_1(u)-x_1(v)|
 +\zeta\operatorname{span}(x_{F,2},x_2(u),x_2(v))\right].\label{pairsourceweight}
\end{equation}
The one-particle vertex has weight $\exp[2\kappa|x_{F,1}-x_1(u)|+\zeta|x_{F,2}-x_2(u)|]$. The subtracted two-source correlations $R_{FF'}$ and $R^{(1)}_{FF'}$ have time weights $e^{3\kappa|x_{F,1}-x_{F',1}|}$ and $e^{2\kappa|x_{F,1}-x_{F',1}|}$, respectively, and spatial weight $e^{\zeta|x_{F,2}-x_{F',2}|}$. For these bounds fix one external leg or one source reference point and sum all remaining indices and translated source positions of fixed shapes. Their norms are of order one. The proofs, including the same estimates for Taylor remainders, are given below and in Appendix~\ref{app:cutdetails}. For physical two-source correlations the added $R^\eta$ obeys these distance-weighted bounds by its finite support (Sec.~\ref{sec:mass}), and its transforms are entire.

\begin{figure}[!t]
\centering
\includegraphics[width=0.77\linewidth]{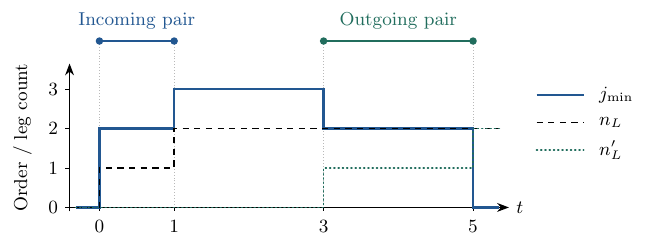}
\caption{Example of the temporal cut count. The step functions $n_L$ and $n'_L$ count incoming and outgoing legs to the left of the cut. The solid curve $j_{\min}$ gives the lower bound on the vanishing order in Eq.~\eqref{cutcountmain}. Coincident step segments represent equal values. For incoming times $0,1$ and outgoing times $3,5$, the integral of $j_{\min}$ is $12=3|\tau|+(|r_1|+|r'_1|)/2$. For interleaved times the integral can exceed this expression. The additional support weight accounts for short gaps.}
\label{fig:cutcount}
\end{figure}

In particular, the rate $3\kappa$ in the pair-center time is larger than the free pair energy $2\omega_0$ for our choice of $\kappa$. This is the reason that the kernel can be continued analytically through the lowest pair threshold, even though the pair propagator itself is singular there. The cut orders integrate to the exponent in \eqref{kerbound}. If $n_L,n'_L$ count the incoming and outgoing legs on the left, the cut vanishing order $j$ obeys
\begin{equation}
 j\geq\frac32|n_L-n'_L|+\frac12(\delta_{n_L,1}+\delta_{n'_L,1}).
 \label{cutcountmain}
\end{equation}
Each Kronecker delta equals one precisely when the cut separates the two legs of the corresponding pair. The time integral of the right-hand side of Eq.~\eqref{cutcountmain}, multiplied by $\kappa$, is at least $3\kappa|\tau|+\kappa(|r_1|+|r'_1|)/2$. Appendix~\ref{app:cutdetails} gives the integration and the bound associated with the short gaps. Figure~\ref{fig:cutcount} summarizes this structure.

\begin{lemma}[Vanishing orders at the cuts and Taylor remainders]\label{lem:cutremainder}
Fix a label monomial with exponents $\boldsymbol n$ and the external indices. Let $f_{\boldsymbol n}(\boldsymbol\vartheta;\varepsilon)$ be its full coefficient, including all contributions, on the product of cut discs defined by $|\vartheta_j|\leq R_j$ for every cut $j$, with $R_j\geq1$. Assume holomorphy on a neighborhood of this domain and vanishing to order $\nu_j$ at $\vartheta_j=0$ for each $j$, with the other variables fixed. Suppose that on this same domain
\begin{equation}
 f_{\boldsymbol n}=\sum_{k=0}^2\varepsilon^k a_{\boldsymbol n,k}+r_{\boldsymbol n},\qquad
 \sup_{\boldsymbol\vartheta}|r_{\boldsymbol n}|\leq |\varepsilon|^3 A_{\boldsymbol n}.
 \label{coefficientremainder}
\end{equation}
Here $a_{\boldsymbol n,k}$ are independent of $\varepsilon$, and the estimate holds for all sufficiently small positive $\varepsilon$ with $A_{\boldsymbol n}\geq0$ independent of $\varepsilon$ and the cut values. Each coefficient and the remainder vanish to order $\geq\nu_j$ at $\vartheta_j=0$. In particular,
\begin{equation}
 \left.|r_{\boldsymbol n}(\boldsymbol\vartheta;\varepsilon)|\right|_{\vartheta_j=1}\leq |\varepsilon|^3 A_{\boldsymbol n}\prod_j R_j^{-\nu_j}.
\end{equation}
If the $A_{\boldsymbol n}$ are absolutely summable with the reserved support weight and with one external coordinate fixed (summing the other external indices and translated marks), the corresponding distance-weighted remainder sum is $\mathcal O(|\varepsilon|^3)$. The support and all cut discs are fixed by the original monomial, not by a Taylor piece.
\end{lemma}
The proof is given in Appendix~\ref{app:cutdetails}.

The volume limit follows by dominated convergence for the sums over rooted label families and inverse products, using the common covariance bound \eqref{edgeweight} and the absolute bounds in Lemma~\ref{lem:absolutecoeff} and \eqref{inversemajorant}. Each fixed support lies in the interior eventually, and its local covariance converges as in Sec.~\ref{sec:mass}. The strictly positive quadratic lower bound in Lemma~\ref{lem:complexcuts} gives convergence of the finite-support integrals, including mean derivatives on smaller discs. The vanishing orders at the cuts and distance-weighted absolute sums therefore pass to the limit.


Appendix~\ref{app:cutdetails} proves the local Taylor error bound \eqref{polynomialerror} and its summation through the connected and inverse expansions. The required vanishing orders of the collected remainder follow from Lemma~\ref{lem:cutremainder}.

The first two orders are now an ordinary Wick calculation. Sum the local Taylor polynomials to obtain the cubic and quartic action coefficients $S_3$ and $S_4$ in the $\varepsilon$ expansion. At finite volume the terms of order $\varepsilon$ and $\varepsilon^2$ in $\log\mathcal Z$ at shifted mean are
\[
 -\varepsilon\langle S_3(\phi+\bar\phi)\rangle_C
 +\varepsilon^2\left[-\langle S_4(\phi+\bar\phi)\rangle_C
 +\tfrac12\langle S_3(\phi+\bar\phi)^2\rangle_C
 -\tfrac12\langle S_3(\phi+\bar\phi)\rangle_C^2\right],
\]
plus the quadratic Haar correction. A cubic Gaussian expectation is odd in the mean, so its second and fourth derivatives vanish at zero. The quadratic Haar term contributes only to the two-point coefficient.

The fourth derivative at order two is $-V^{(4)}+\sum_{\rm pairings}V^{(3)}CV^{(3)}$, with $V^{(3)},V^{(4)}$ the derivatives of the cubic and quartic action coefficients in the $\varepsilon$ convention. The two cubics are joined by one covariance. The disconnected product is subtracted by the square of the mean. Direct annihilation of a neutral pair into one center-charged field vanishes. The symmetric-pair bilinear form has the ordered contraction factor $1/4$.

For each individual interaction label the order-one term of both $\mathcal U_2$ and $\mathcal U_4$ vanishes by the odd Gaussian mean polynomial. The Haar and tail labels have no order-one term. Thus both tensors start at order $\varepsilon^2$ in the norms of the coefficients summed over all contributions to each monomial, uniformly on the cut discs of the full coefficient. Equation~\eqref{kernel} gives $\mathcal K=-\mathcal U_4+\mathcal O(\varepsilon^4)$ before cut weights. Changing from $\varepsilon^2$ to $g_0^2$ divides the coefficient by four. The distance weights are applied to the Taylor remainder of each full coefficient of the kernel. This proves the quadratic bounds \eqref{sigbound} and \eqref{kerbound}, as well as
\begin{equation}
 \|\mathcal K-g_0^2\mathcal K_{\rm tree}\|_{\rm weighted}
 \leq c |g_0|^3 .
 \label{matching}
\end{equation}
Here $\mathcal K_{\rm tree}$ denotes the coefficient of $g_0^2$ obtained in the Wick calculation above, and the norm is the weighted sum in Eq.~\eqref{kerbound}.

\begin{proposition}[Irreducible interaction and source estimates]\label{thm:kernel}
Fix $N\geq2$ and decay rates $\kappa,\zeta>0$ satisfying Eq.~\eqref{rates} with $3\kappa>2\omega_0$. With the choices in Sec.~\ref{sec:neutralcut} and sufficiently small $g_0$, the series in Eqs.~\eqref{sigma} and \eqref{kernel} converge absolutely, and the self-energy and neutral pair kernel satisfy Eqs.~\eqref{sigbound} and \eqref{kerbound} with right-hand sides of order $g_0^2$. Their expansions through order two in $g_0$ have absolute weighted remainders of order $|g_0|^3$, in particular Eq.~\eqref{matching}.

The marked vertices and subtracted correlations obey the corresponding one- and two-source bounds given in and immediately after Eq.~\eqref{pairsourceweight}. For the normalized spatial winding and plaquette sources their errors from the free expressions are of order $|g_0|$ in these weights.

For the Taylor estimate, if a normalized source admits its local expansion through order two with an error bounded on the small-field domain by $c|g_0|^3$ times a fixed polynomial in the fields, and is bounded on the full integration domain by a fixed polynomial in the fields on its support, with coefficients independent of $g_0$, the marked remainder through that order is also $\mathcal O(|g_0|^3)$. For a physical source depending on the residual signs, a sufficient condition is the same uniform polynomial bound for all sign configurations and the local expansion on the configuration with positive plaquette signs. Under these conditions its conditional mean has the same Taylor coefficients through order two. For a pair of such physical sources the added correction is $\mathcal O(|g_0|^4)$ in the stated distance weights.
\end{proposition}
\begin{proof}
Lemma~\ref{lem:absolutecoeff} and Eq.~\eqref{inversemajorant} give the convergent coefficient series. The order-weighted estimate in Appendix~\ref{app:cutdetails} bounds all terms of total order at least three, including marked Taylor errors, by $c|\varepsilon|^3$. The cut identities and Lemma~\ref{lem:cutremainder} give the distance weights for the collected remainder. The Wick calculation identifies the leading kernel and self-energy. The first-order marked difference is bounded by the same argument, retaining the original mark support. The local sign correction and its Taylor bound are proved in Appendix~\ref{app:cutdetails}. The uniform summable bound justifies the infinite-volume limit.
\end{proof}

For the rest of the binding proof we use the common choice of rates in Sec.~\ref{sec:sharpcov}, in particular $\kappa=4\omega_0/5$. The relative coordinate is unbounded. To obtain a compact operator, we multiply $D$ on both sides by a decaying weight, which makes it Hilbert--Schmidt below threshold (Sec.~\ref{sec:globalminimum}). The decay of $\mathcal K$ absorbs the inverse weights. Define the relative-coordinate weight $w_{\rm rel}(\boldsymbol r)=e^{-\kappa|r_1|/4-\zeta|r_2|/8}$. We also write $w_{\rm rel}$ for multiplication by this function in the pair space. In the relative-coordinate representation, define the rescaled kernel by $\mathcal K=g_0^2w_{\rm rel}\mathcal K_{\rm rel} w_{\rm rel}$, or equivalently by dividing each matrix element of $\mathcal K/g_0^2$ by the two weights. The weight controls the infinite sums over the relative coordinate and is compensated by the inverse weights in the kernel. It does not modify the physical interaction. To obtain $\mathcal K_{{\rm rel},\rm tree}$, we Fourier transform $\mathcal K_{\rm tree}$ in the pair-center displacement and divide its matrix elements by the two relative-coordinate weights. Let $\mathcal E$ be the energy in lattice units and $P$ the total noncompact momentum. After division by both weights, Eq.~\eqref{kerbound} gives analyticity for $|\operatorname{Re}\mathcal E|\leq11\omega_0/5<3\kappa$ and $|\operatorname{Im}P|\leq\zeta/4$. The sum of relative spatial separations is at most twice the spatial span, which also bounds the center displacement, so $\zeta/4+|\operatorname{Im}P|<\zeta$. Marked vertices have the same margins up to fixed mark-dependent factors. 

\begin{figure}[!t]
\centering
\includegraphics[width=0.88\linewidth]{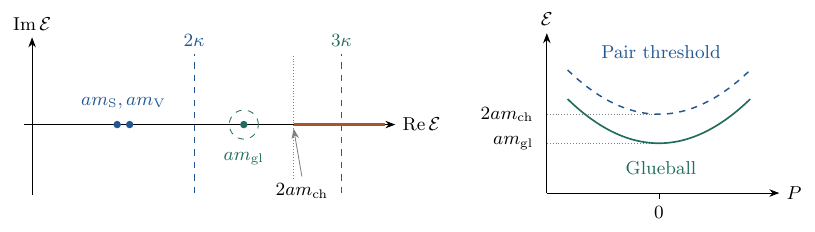}
\caption{Analytic domains and low-energy spectrum (schematic). On the left, the self-energy and irreducible pair kernel have different energy strips, and the bound-state contour stays below the pair threshold. The blue and green dashed lines mark the positive-energy strip edges for $\Sigma$ and $\mathcal K$, respectively. The vertical dotted line marks the two-torelon threshold, the orange segment denotes pair energies, and the dashed circle marks the bound-state contour. The right panel shows the glueball branch near $P=0$ (solid) and the leading two-torelon threshold (dashed). The binding and the range of momenta are exaggerated.}
\label{fig:energydisp}
\end{figure}

The self-energy and the one-particle source remainders are analytic in the energy strip $|\operatorname{Re}\mathcal E|<2\kappa$. This includes the contour around the lowest one-particle poles, chosen below the next free energy. At weak coupling $2am_{\rm ch}<11\omega_0/5$. The kernel therefore covers the below-threshold and moving-threshold contours, including complex momentum of order $g_0^2$. The pair bubble itself has a narrower energy domain. Figure~\ref{fig:energydisp} summarizes this structure.

\section{Physical one-particle poles and their normalization}
\label{sec:poles}
The charged one-particle poles constructed here are the torelons introduced in Sec.~\ref{sec:torelonfree}. The gap estimates of Sec.~\ref{main:gap} determine the limiting lowest energies but do not identify individual particles. To locate the interacting pair threshold we need isolated charged poles, their dispersions and their residues in $G$. The lowest free physical pole vectors are the plane waves of Sec.~\ref{sec:torelonfree} expressed in the linear gauge-fixed coordinates. We first count the free poles and then identify the corresponding interacting poles using gauge-invariant winding sources. This distinction is necessary because the coordinate propagator is not itself a positive physical autocorrelation. The weighted self-energy and source estimates in Sec.~\ref{main:kernel} control both steps.

\subsection{Free poles and physical sources}\label{sec:freepoles}
For a translation-invariant base correlation, with its other indices suppressed and $G((n,x_2))$ denoting the correlation at displacement $(n,x_2)$, use
\begin{equation}
 G(n,p)=\sum_{x_2\in\mathbb Z} e^{-ipx_2}G((n,x_2)),\qquad 
 G(\mathcal E,p)=\sum_{n\in\mathbb Z}e^{n\mathcal E}G(n,p).
 \label{fourierlaplace}
\end{equation}
The second expression is the continuation of the temporal Fourier transform with phase $e^{-ip_1n}$ to $p_1=i\mathcal E$. It is first defined in the strip of absolute convergence. The pole convention is that of Definition~\ref{def:physicalpole}. We use Fourier phases at the midpoints of the oriented links. Let $\boldsymbol p=(p_1,p_2,p_3,p_4)$ denote the four-dimensional lattice momentum. Continue the Euclidean time component to $p_1=i\mathcal E$, where $\mathcal E$ is energy in lattice units. The remaining momenta are $p_2$ in the noncompact direction and $p_3=k_3$, $p_4=k_4$ on the torus. In the dispersion and pair formulas below, the unbolded variable $p$ denotes only the direction-2 momentum $p_2$. The lattice derivative has symbol $i\hat p_\mu$, where $\hat p_\mu=2\sin(p_\mu/2)$ are the components of the four-vector $\hat{\boldsymbol p}$. The free pole is given by $\sum_\mu \hat p_\mu^2=0$. For the lowest color-1 mode $(k_3,k_4)=(0,k)$, $k=\pm\pi/N$, the free energy is $\omega(p_2)=2\operatorname{arcsinh}\sqrt{\sin^2(p_2/2)+s_N}$. At $p_1=i\omega(p_2)$ the gauge direction is proportional to $\hat{\boldsymbol p}$ and $\hat{\boldsymbol p}^{\mathrm{T}}\hat{\boldsymbol p}=0$. Choose spatial polarizations
\begin{equation}
 \boldsymbol\epsilon_{\mathrm V}=\operatorname{sgn}(k)\frac{(0,\hat p_4,0,-\hat p_2)^{\mathrm{T}}}{\sqrt{\hat p_4^2+\hat p_2^2}},\qquad \boldsymbol\epsilon_{\mathrm S}=(0,0,1,0)^{\mathrm{T}}.
\end{equation}
The factor $\operatorname{sgn}(k)$ fixes the threshold $\mathrm V$ polarization to the positive direction-2 unit vector for both compact signs, as in the scattering matrix of Sec.~\ref{sec:tree}. The square root is continued from its positive real value. This convention fixes the relative signs of the threshold source amplitudes. The same argument applies to color 3 with directions 3 and 4 interchanged. Plane waves on the compact torus have norm one with a factor $1/N$ per wave.

With Fourier phases at the initial base site of each block, the linear slice map $L_{\rm gf}(p_1,p_2)$ removes the gauge directions. Its exact expression \eqref{slicemap} and the proof of the complex-energy covariance identity are given in Appendix~\ref{app:spectraldetails}. The residue at the lowest free pole has rank eight, with the temporal factor $1/(2\sinh\omega_0)$ at rest, and contains no additional slice metric factor. The rank counts four lowest compact momenta, each with two physical polarizations.

With this Fourier convention, the free inverse covariance $K(p_1,p_2)$ is a finite matrix of Laurent polynomials in the base Fourier variables. We now use this count to control the number of interacting poles, before assigning them to physical sources. The determinant of $K$ has a zero of order eight at the positive-energy free pole. Without assuming a real matrix, invertible analytic row and column operations reduce the matrix locally to diagonal powers of the energy difference from the pole. Because the inverse has at most a simple pole, each positive exponent is one, and their number equals the residue rank. 

Choose a small fixed neighborhood of $p_2=0$ and an energy contour about this group of eight zeros, strictly below the next free energy and inside $|\operatorname{Im}p_1|<2\kappa$. On the contour the small self-energy in (\ref{sigbound}) gives $\|C\Sigma\|<1$. For $0\leq t\leq1$, $K+t\Sigma=K(I+tC\Sigma)$ is invertible on the contour. By the argument principle, the determinant of $K+\Sigma$ has the same total zero count as that of $K$, uniformly for real $p_2$ in this neighborhood and for a sufficiently small complex neighborhood of zero. There are no additional zeros at lower positive energy, since $C=K^{-1}$ is uniformly bounded on closed sets away from its poles and $\Sigma$ is small there. One can also choose a fixed lower energy cutoff for the complement of the small real momentum interval, below the minimum of the free dispersion there.


To identify the free pole directions with physical states, we use their symmetry quantum numbers. These are given by the compact translations lifted to the flux background and by spatial reflection. In the twisted formulation an $N$-step translation conjugates the links by $\Gamma_\mu$. Because $\Gamma_3\Gamma_4=-\Gamma_4\Gamma_3$, it multiplies winding traces around the other direction by $-1$, but leaves contractible traces invariant. The two translations commute on gauge-invariant functions and have order $2N$. In the plaquette-sign formulation they include compensating seam transformations.

Use the spatial winding sources $P_3,Q_3$ defined in Sec.~\ref{sec:torelonfree}. In the twisted formulation the winding product is
\[
 W_\mu^{\rm tw}(\boldsymbol{x},\boldsymbol{y})=\left[\prod_{j=0}^{N-1}U_\mu^{\rm tw}(\boldsymbol{x},\boldsymbol{y}+j\hat\mu)\right]\Gamma_\mu.
\]
The product is evaluated on the lattice extended by the twisted boundary conditions (the covering lattice). For a starting site in the fundamental cell the seam-link change of variables gives the same winding product, and the plaquettes in the inserted sources transform by the corresponding change of variables. Reflection of direction 3 sends the winding product to $-W_3^{{\rm tw}\dagger}$ evaluated at the reflected starting site. The minus sign follows from $\Gamma_3^{-1}=-\Gamma_3$. The plaquette in $Q_3$ is reflected in position but not in orientation. We use this reflection with its compensating seam transformation in the plaquette-sign formulation. Since $\operatorname{Tr}(W^\dagger X)=-\operatorname{Tr}(WX)$ for traceless $X$, $P_3$ is odd and $Q_3$ even. The magnetic $\mathbb Z_2$ flux is unchanged. These parities commute with translations at $k_3=0$. For $\boldsymbol k=(0,k_4)$ with $k_4=\pm\pi/N$, define
\begin{equation}
 \widetilde P_3(\boldsymbol{x},\boldsymbol k)=N^{-2}\sum_{\boldsymbol{y}} e^{-i\boldsymbol k\cdot \boldsymbol{y}}P_3(\boldsymbol{x},\boldsymbol{y}),\qquad 
 \widetilde Q_3(\boldsymbol{x},\boldsymbol k)=N^{-1}\sum_{\boldsymbol{y}} e^{-i\boldsymbol k\cdot \boldsymbol{y}}Q_3(\boldsymbol{x},\boldsymbol{y}).
 \label{projectedwindingsources}
\end{equation}
The trace of the uninserted loop is independent of its starting coordinate $y_3$ along the winding direction, so the first sum equals $N^{-1}\sum_{y_4}e^{-ik_4y_4}P_3(\boldsymbol{x},(0,y_4))$. The insertion requires the sum over both coordinates. Define $\widetilde P_4$ and $\widetilde Q_4$ by exchanging directions 3 and 4 and taking $\boldsymbol k=(k_3,0)$ with $k_3=\pm\pi/N$. These projected sources give eight orthogonal sectors, listed in Table~\ref{tab:species}.

\begin{table}[!t]
\centering
\begin{tabular}{ccccccc}
\hline
Color & Flux $\boldsymbol e$ & $(k_3,k_4)$ & Reflection & Parity & Source & Mass\\
\hline
1 & $(1,0)$ & $(0,\pm\pi/N)$ & 3 & $-$ & $\widetilde P_3$ & $m_{\mathrm S}$\\
1 & $(1,0)$ & $(0,\pm\pi/N)$ & 3 & $+$ & $\widetilde Q_3$ & $m_{\mathrm V}$\\
3 & $(0,1)$ & $(\pm\pi/N,0)$ & 4 & $-$ & $\widetilde P_4$ & $m_{\mathrm S}$\\
3 & $(0,1)$ & $(\pm\pi/N,0)$ & 4 & $+$ & $\widetilde Q_4$ & $m_{\mathrm V}$\\
\hline
\end{tabular}
\caption{The eight lowest one-particle sectors. Each row contains two compact momentum signs. The parity refers to the indicated compact reflection, with its compensating twist transformation. The sources $\widetilde P_\mu$ and $\widetilde Q_\mu$ select scalar and vector torelons, respectively. This compact reflection parity differs from the direction-2 reflection parity at rest.}\label{tab:species}
\end{table}
Noncompact reflection sends $p_2$ to $-p_2$ within each sector. Compact reflection relates the momentum signs and the interchange of the torus axes relates the two light flux sectors. Thus the rest masses take at most two distinct values.

Use the projected spatial time-slice sources $2\widetilde P_\mu/g_0$ and $2\widetilde Q_\mu/g_0$ ($\mu=3,4$), or any fixed nonzero multiples of them. Their Gaussian limits are linear in the physical polarizations, and their one-particle weights are nonzero in a fixed neighborhood of $p_2=0$.
For example, in color 1 the linear limit of $2P_3/g_0$ is minus the sum of the color-1 link field in direction 3 around the loop. With a normalized compact plane wave and the Fourier projection $N^{-1}\sum_{y_4}e^{-iky_4}$ at fixed starting $y_3$, the matrix element on $\boldsymbol\epsilon_{\mathrm S}$ is $-1$ and that on $\boldsymbol\epsilon_{\mathrm V}$ is zero.

For the inserted winding source the normalization $2Q_3/g_0$ gives the linear limit $-f_{24}^1$, where $f_{24}^1$ is the color-1 component of the linear lattice field strength $\nabla_2\boldsymbol A_4-\nabla_4\boldsymbol A_2$. Projecting with $N^{-1}\sum_{\boldsymbol{y}} e^{-iky_4}$ gives zero on $\boldsymbol\epsilon_{\mathrm S}$ and a nonzero amplitude on $\boldsymbol\epsilon_{\mathrm V}$ of magnitude $\sqrt{\hat p_2^2+\hat p_4^2}$ for real $p_2$.

The inserted source has the plaquette-center phase $e^{i(p_2+k)/2}$ relative to its starting site, and its vector overlap is $i\,\operatorname{sgn}(k)e^{i(p_2+k)/2}\sqrt{\hat p_2^2+\hat p_4^2}$. Both overlaps are analytic and nonzero for their respective polarizations near $p_2=0$. These projections select the two compact signs independently. The color-3 calculation follows by exchanging the compact axes.

The normalization of the winding sources cancels when reconstructing the coordinate-propagator residue from the mixed correlations in formula \eqref{polevec}. The bounds on these winding sources by $c(1+\sum|\phi_u|)$ on a fixed block support follow from the smooth expansion near the flat connection and compactness away from it. The marked estimates in Secs.~\ref{sec:neutralcut} and \ref{sec:weighted} give uniform contour convergence to their Gaussian correlators. The polynomial growth of the sources is controlled by the remaining positive Gaussian quadratic bound. The difference from the linear source is $\mathcal O(g_0|\phi|^2)$ on the small-field domain and its tail is controlled as in the marked estimate.

The gauge-fixed fields depend on a finite number of time slices. To use spectral reconstruction for their correlations we need the following extension of the time-slice formula. For a real local observable $F$ supported in the time interval $[0,d_F]$, the separated correlation with another such observable $F'$ satisfies, for $n\geq d_F$,
\begin{equation}
 \langle F\tau_n F'\rangle_c
 =\langle\Theta_0\tau_{-d_F}\widetilde F|T^{n-d_F}|\widetilde{F'}\rangle.
 \label{crossspectral}
\end{equation}
Here $\widetilde F=F-\langle F\rangle$ and $\widetilde{F'}=F'-\langle F'\rangle$, and the kets are the reconstructed states of Sec.~\ref{sec:mass}. For a correlation with the earlier source conjugated, replace $F$ by $F^*$ on both sides of Eq.~\eqref{crossspectral}. The reflection $\Theta_0$ already includes complex conjugation. The correlator therefore has a spectral representation between two possibly different states. Its individual spectral weights need not be positive, unlike those of a physical autocorrelation. The bounded gauge-fixed coordinates at fixed $g_0$ are allowed as such marks. The finite missing time separations add an analytic function. For physical marks involving residual center signs use the conditional means and add $R^\eta$ as in Sec.~\ref{sec:mass}. This finite-support correction is entire after transformation and cannot change any pole. For a coordinate mark the conditional averaging is already trivial.

Spatial translation commutes with the transfer operator. The absolutely summable spatial correlations define continuous fixed-momentum moments. Appendix~\ref{app:spectraldetails} constructs the positive matrix-valued moment measures and the associated Hilbert space at every momentum, including zero. States of zero global norm also have zero norm at every fixed momentum.

We record two consequences of the positive spectral representation before identifying the poles. They will also be used for the neutral bound states.

An isolated nonzero spectral weight at finite energy produces a pole of the transformed correlation. By Stieltjes inversion, a continuation of the spectral transform that agrees with it on both sides of a real energy interval and is analytic across that interval excludes spectral weight there.
\begin{lemma}[Spectral exclusion and pole weights]\label{lem:spectralexclusion}
Let $T$ be the positive contraction in the fixed-momentum construction of Appendix~\ref{app:spectraldetails}, restricted to vacuum-subtracted states. Suppose their transfer spectrum is bounded above by a number strictly less than one. For a finite family of these states, consider the positive-time transform of the physical correlation matrix of Sec.~\ref{sec:model}, $\sum_{n\geq0}e^{n\mathcal E}G^{\rm phys}_{ij}(n,P)$, where $P$ here denotes the chosen fixed momentum (also written $p$ for a single particle). The spectral upper bound ensures convergence near zero. Suppose this matrix has a meromorphic continuation from a neighborhood of $\mathcal E=0$ to a strip of positive real energies in lattice units, with $|\operatorname{Im}\mathcal E|<\pi$, adjoining that neighborhood. Terms analytic throughout this strip and near the initial neighborhood, such as the negative-time tail or finitely many time separations, may be included. On any open real interval in this strip the spectral measure is supported on the real poles. A pole of a physical correlation is first order, with minus its residue in $\mathcal E$ equal to the positive matrix of spectral weights. A nonreal pole of this correlation is removable.
\end{lemma}
The proof is given in Appendix~\ref{app:spectraldetails}.

For the fixed-momentum spaces, with moment matrices defined in Appendix~\ref{app:spectraldetails}, the required transfer bound follows from Eq.~\eqref{timecorr} and the global bound on $T$ on the vacuum-orthogonal space. Indeed, the spectral theorem implies $M_{ii}^{(n)}(p)\leq e^{-\mu_*n}M_{ii}^{(0)}(p)$ after integration against any nonnegative momentum test function. The moment functions are continuous, so this inequality holds at every momentum. The moment measure is therefore supported in $[0,e^{-\mu_*}]$. The same argument applies to linear combinations of the local states. The finite time shifts for general marks are handled by Eq.~\eqref{crossspectral}.

The order of a determinant zero bounds the total orders of singular factors in the local diagonal reduction of the inverse matrix. The physical spectral representation is needed to turn this algebraic count into a bound on the multiplicity of physical states.
\begin{lemma}[Physical multiplicity and determinant zeros]\label{lem:physicalrank}
Suppose that on an energy disc the transformed physical correlation matrix for every finite family of local states has the form
\[
 G^{\rm phys}(\mathcal E)=A_L(\mathcal E)M_{\rm red}(\mathcal E)^{-1}A_R(\mathcal E)+R(\mathcal E).
\]
Here $G^{\rm phys}(\mathcal E)$ denotes the transformed correlation at the chosen fixed momentum. The matrix $M_{\rm red}$ is the same finite square analytic matrix for all families, with determinant not identically zero. The factors $A_L,A_R,R$ are analytic on the disc and may depend on the family. Assume the physical spectral representation of Lemma~\ref{lem:spectralexclusion}. Then the multiplicity of a physical energy is at most the order of the corresponding determinant zero. For a finite set of energies, the total multiplicity is at most the sum of these orders. A matrix of contour-integrated physical weights of rank equal to that sum proves equality.
\end{lemma}
The proof is given in Appendix~\ref{app:spectraldetails}.

\subsection{Interacting physical poles and their residues}\label{sec:visibility}

We now show that the eight coordinate poles are exactly the eight physical poles created by the projected winding sources. The determinant count alone does not establish this correspondence. A pole in a gauge-fixed correlation could in principle have zero residue in every physical source. We exclude that possibility by projecting the inverse coordinate matrix onto its eight-dimensional nearly singular part. Consider $G^{-1}=K+\Sigma$ and fix a sufficiently small product neighborhood of $(\omega_0,0)$. At the free point the nullity of $K$ is eight and its inverse has a simple pole of rank eight. Choose constant invertible row and column bases in which the complementary block $(G^{-1})_{22}$, outside the eight-dimensional singular part, is invertible at the free point. It stays invertible in a smaller fixed neighborhood and at small coupling. In the following, $(G^{-1})_{ij}$ denote blocks in these transformed bases, in the arrangement
\[
 \begin{pmatrix}(G^{-1})_{11}&(G^{-1})_{12}\\
 (G^{-1})_{21}&(G^{-1})_{22}\end{pmatrix}.
\]
The upper-left block has dimension eight. Row and column transformations need not be adjoints of each other at complex energy. The Schur complement is
\begin{equation}
 S_8=(G^{-1})_{11}-(G^{-1})_{12}(G^{-1})_{22}^{-1}(G^{-1})_{21}.
\end{equation}
The matrix $S_8$ is the effective inverse propagator for the eight low-energy modes obtained by algebraically eliminating the nonsingular complementary block. In the original row and column bases the block inverse takes the form
\begin{equation}
 G=L_8 S_8^{-1}R_8+G_{\rm r}.
 \label{visibleinverse}
\end{equation}
In the transformed bases $L_8=\begin{pmatrix}I\\-(G^{-1})_{22}^{-1}(G^{-1})_{21}\end{pmatrix}$, $R_8=(I,-(G^{-1})_{12}(G^{-1})_{22}^{-1})$, and $G_{\rm r}=\operatorname{diag}(0,(G^{-1})_{22}^{-1})$. Constant basis maps are included on the left and right in the original coordinates. These factors are holomorphic, and $L_8,R_8$ have full column and row rank respectively. The free matrix $S_8$ vanishes and has an invertible first derivative at $\mathcal E=\omega_0,p=0$, as follows from the first-order pole of the free inverse.

For the eight projected winding sources $F_1,\ldots,F_8$, let $G_{\rm wind}$ be their connected correlation matrix in momentum space, with the earlier insertion conjugated. The source identity gives
\begin{equation}
 G_{\rm wind}=A_L S_8^{-1}A_R+G_{\rm wind,r},\qquad
 A_L=\Gamma_L^{(1)} L_8,\quad A_R=R_8 \Gamma_R^{(1)},
 \label{visibility}
\end{equation}
where $\Gamma_L^{(1)}$ collects the one-particle source rows of Eq.~\eqref{singlemarked} and $\Gamma_R^{(1)}$ collects the corresponding columns. The right vertex is transposed at opposite Fourier momentum, with the earlier physical source conjugated and the time shifts included as required. These are analytic factors, not Hermitian conjugates at complex momentum. The analytic part $G_{\rm wind,r}$ includes the subtracted correlation and $\Gamma_L^{(1)} G_{\rm r} \Gamma_R^{(1)}$. At the free pole the residue of $G_{\rm wind}$ is an invertible eight by eight matrix by the nonzero polarization couplings. Since the residue of $S_8^{-1}$ is invertible, both $A_L$ and $A_R$ are invertible at the free point. The uniform marked and self-energy estimates imply that they remain invertible throughout a smaller fixed neighborhood, with uniformly bounded holomorphic inverses. In particular
\begin{equation}
 S_8^{-1}=A_L^{-1}(G_{\rm wind}-G_{\rm wind,r})A_R^{-1}.
 \label{visibilityback}
\end{equation}
For real $p$, the matrix of winding-source correlations is diagonal in the eight symmetry sectors. Its positive spectral measures give only real first-order poles, with negative energy residues, in the meromorphic neighborhood. By Eq.~\eqref{visibilityback}, these are also the only poles of the coordinate inverse. The rank of each residue equals the number of sources with nonzero weight at that energy, since the analytic maps in Eqs.~\eqref{visibleinverse} and \eqref{visibilityback} have full rank. By the same analytic diagonal reduction used for the free propagator, the order of each zero of the inverse-propagator determinant equals the rank of the corresponding residue. Each source has at least one pole by the nonzero free contour weight, and the total zero count is eight. Thus each source has precisely one pole, including possible coincidences. The construction of the fixed-momentum Hilbert space in Appendix~\ref{app:spectraldetails} also gives this conclusion at $p=0$.

To make the physical multiplicity statement for arbitrary local states precise, let $F_i$ be any finite family of positive-time gauge-invariant local functions with their vacuum means removed, and set $|f_i\rangle=|F_i\rangle$. The matrix of positive-time correlations of these states has entries $\langle(\Theta_0 F_i)\tau_n F_j\rangle$. Equation~\eqref{singlemarked}, applied to the conditional means, expresses this matrix as a product through $G$ plus a remainder analytic in the pole neighborhood. The additional $R^\eta$ of Sec.~\ref{sec:mass} is entire and does not change the poles or their residues. The neutral marked identity uses the same correction. Write $\rho_{ij,p}$ for the measures giving the fixed-momentum moments, $G^{\rm phys}_{ij}(n,p)=\int_{[0,1]}t^n\,d\rho_{ij,p}(t)$. At a pole of $G$ at lattice energy $\mathcal E$, the matrix of physical pole weights (the weight matrix of Definition~\ref{def:physicalpole}) factors as
\begin{equation}
 [\rho_{ij,p}(\{e^{-\mathcal E}\})]_{ij}=\Gamma_L^{(1)}(\mathcal E,p)Z(\mathcal E,p)\Gamma_R^{(1)}(\mathcal E,p),
 \label{gramrank}
\end{equation}
where $\rho_{ij,p}$ is the fixed-momentum matrix-valued spectral measure of $T$ constructed in Appendix~\ref{app:spectraldetails}, $Z$ is the negative of the residue of $G$ in $\mathcal E$, and $\Gamma_L^{(1)},\Gamma_R^{(1)}$ include the amputated vertices and fixed time shifts. Even if $\Gamma_R^{(1)}\ne (\Gamma_L^{(1)})^\dagger$, the matrix on the left is positive by the moment construction. Its rank is at most $\operatorname{rank}Z$ for any finite family of local states. The winding sources with nonzero weights give the matching number of independent states. This establishes the physical multiplicity in the Hilbert space generated by local states at fixed momentum and almost everywhere in the direct integral. The coupling threshold is independent of the local functions because bounds on the source parameters are chosen after the unmarked activity bound. No linear compact translation action on the nonlinear slice is assumed.


Having identified the physical poles, we determine their individual residues. The pair propagator will contain products of the one-particle pole residues. The two polarization masses can approach one another, so the individual residues must be constructed without dividing by the difference of their energies. For a winding source $F_j$ in one of the eight sectors, write $Z_{F_jF_j}$ for its positive spectral weight (minus the residue). The first entry in this notation is at the later time, and the second is complex conjugated at the earlier time.

For real $p$, let $\mathcal C_{\rm pole}$ be the common energy contour around the lowest pole group, enclosing the single pole in the $j$th winding-source sector. The energy of this pole is given by the ratio
\[
 \mathcal E_j(p)=\frac{\displaystyle\oint_{\mathcal C_{\rm pole}}d\mathcal E\,\mathcal E\,[G_{\rm wind}(\mathcal E,p)]_{jj}}{\displaystyle\oint_{\mathcal C_{\rm pole}}d\mathcal E\,[G_{\rm wind}(\mathcal E,p)]_{jj}}.
\] Since $Z_{F_jF_j}$ has a nonzero free limit, both energy and residue continue analytically in a fixed complex spatial momentum neighborhood, with convergence of all fixed derivatives by Cauchy's estimate.

With $\mathcal E_j(p)$ the one-particle energy in lattice units and $am_j$ its rest energy, we have
\begin{equation}
 \mathcal E_j(p)=am_j+\tfrac12 c_j p^2+\mathcal O(p^4),\qquad
 c_j=1/\sinh\omega_0+\mathcal O(g_0^2)>0.
 \label{curvature}
\end{equation}
The curvature $c_j$ is the inverse kinetic mass in lattice units.

To obtain the pole vectors in gauge-fixed coordinates, we use the mixed residues $Z_{\phi F_j}$ and $Z_{F_j\phi}$. Equation~\eqref{crossspectral} and the rank-one spectral projection in that sector imply that its contribution to the coordinate pole matrix is exactly
\begin{equation}
 Z_j= Z_{\phi F_j} Z_{F_j\phi}/Z_{F_j F_j}.
 \label{polevec}
\end{equation}
This identity reconstructs the rank-one pole matrix in the gauge-fixed coordinates by dividing out the spectral weight of the physical winding source. Indeed, let $\mathbf e_j$ denote the $j$th unit vector of the eight-dimensional source index space. Keeping only source $F_j$ gives the diagonal residue $\mathbf e_j\mathbf e_j^{\mathrm{T}} Z_{F_jF_j}$. Its coordinate contribution from Eq.~\eqref{visibilityback} is $L_8 A_L^{-1}\mathbf e_j\mathbf e_j^{\mathrm{T}} Z_{F_jF_j} A_R^{-1}R_8$. The mixed residues are the corresponding column $L_8 A_L^{-1}\mathbf e_j Z_{F_jF_j}$ and row $Z_{F_jF_j} \mathbf e_j^{\mathrm{T}} A_R^{-1}R_8$. Their product divided by $Z_{F_jF_j}$ gives the same result even at coincident poles. For a mark with time extent $d_F$, Eq.~\eqref{crossspectral} assigns the factor $e^{d_F \mathcal E_j}$ to the earlier insertion. The factor for the earlier coordinate insertion is already included in the corresponding mixed residue. The mixed-residue product divided by the winding-source weight in Eq.~\eqref{polevec} thus reproduces the time shift of the coordinate pole matrix without an extra normalization.

The convergence of the source correlations and Cauchy's formula give convergence of each $Z_j$ and its fixed momentum derivatives. The matrix $Z_j$ has rank one. Write it as $\psi_j^{\rm L}(\psi_j^{\rm R})^{\mathrm{T}}$, where the column $\psi_j^{\rm L}$ and row $(\psi_j^{\rm R})^{\mathrm{T}}$ are obtained from the mixed residues in Eq.~\eqref{polevec} by dividing by the square root of the nonzero source weight and applying reciprocal nonzero analytic rescalings.

In the Gaussian limit the positive-time coefficient is
\begin{equation}
 Z_j^{(0)}(p)=\frac{L_{\rm gf}(i\omega(p),p)\boldsymbol u_j(p)\boldsymbol u_{\bar j}(-p)^{\mathrm{T}}L_{\rm gf}(-i\omega(p),-p)^{\mathrm{T}}}{2\sinh\omega(p)}.
 \label{freevectors}
\end{equation}
Here $\boldsymbol u_j(p)$ is the polarization wave and includes the normalized compact plane wave and the midpoint phase $e^{ip_\mu/2}$ on link direction $\mu$. The compact plane wave is $N^{-1}e^{i(k_3y_3+k_4y_4)}$. The label $\bar j$ reverses compact momentum, preserving color and polarization. At real spatial momentum the opposite-momentum wave is the conjugate wave (the physical polarizations have no time component). Its transpose, not a Hermitian adjoint at complex momentum, gives the analytic residue by Eq.~\eqref{slicemap}. The canonically normalized link field maps to the rescaled slice coordinates through $L_{\rm gf}$, since $\sqrt\beta\,g_0/2=1$. We fix these rescalings using the nonzero analytic free source overlaps so that the free pole factors are precisely the slice-transformed polarization waves in Eq.~\eqref{freevectors}, each divided by $\sqrt{2\sinh\omega(p)}$.

The weighted self-energy and source estimates of Proposition~\ref{thm:kernel} also give quantitative contour errors. In a fixed complex momentum neighborhood the free Schur complement is $(\mathcal E-\omega(p))$ times an analytic matrix with bounded inverse, and the interacting Schur complement differs from it by $\mathcal O(g_0^2)$ by (\ref{sigbound}). At a zero, applying the free inverse bound gives $|\mathcal E-\omega(p)|\leq cg_0^2$. This holds for complex momenta as well, by the common contour zero count and the holomorphic pole functions. Cauchy's formula bounds their fixed derivatives on a smaller neighborhood by the same order. The contour integrals for the mixed residues have error $\mathcal O(|g_0|)$ from the marked estimate and the self-energy bound. Their source denominators have a nonzero free limit. Therefore the factors in (\ref{polevec}), their fixed derivatives, and the weighted threshold pole factors have error $\mathcal O(|g_0|)$.

A contour shift of the coordinate propagator past the lowest group of poles bounds its remaining time coefficients by $c e^{-(am_{\rm ch}+\delta)|n|}$ for real momenta near zero, with a fixed $\delta>0$. On the complement of the chosen small momentum interval choose a contour below the lowest free energy there. The same bound holds with no pole term. This follows from uniform invertibility on the contour and the free limit of $\Sigma$. It gives the needed uniform remainder estimates for the coordinate propagator. The two time directions can have different pole matrices. The negative-time coefficients follow by transposition and momentum reversal. They need not be positive autocorrelations.

\subsection{Identification of the full gap}
Write $d_{\rm BZ}(p)=\min_{n\in\mathbb Z}|p-2\pi n|$, equal to $|p|$ on $[-\pi,\pi]$.
The pole separation and the uniform curvature estimate (\ref{curvature}) imply, for all real $p$ and both time directions,
\begin{equation}
 \|G(n,p)\|\leq c\exp[-(am_{\rm ch}+c' d_{\rm BZ}(p)^2)|n|].
\label{globalone}
\end{equation}
Here $c'>0$ can be chosen independently of sufficiently small coupling. Near zero use the eight pole terms and their uniform remainder, with $\mathcal E_j(p)\geq am_j+c'p^2$. On the complement of this neighborhood use a fixed contour below the free energy there. Decrease $c'$ if necessary. The bound includes $n=0$ by the uniform covariance estimate. It also identifies $am_{\rm ch}$ with the gap in the full vacuum representation, including the nonzero electric-flux sectors. Indeed for every fixed real $p$ the coordinate Fourier series is analytic at real energies below $am_{\rm ch}+c' d_{\rm BZ}(p)^2$. For center-charged local operators the one-particle source decomposition and its analytic remainder exclude spectral weight below $am_{\rm ch}$ by Lemma~\ref{lem:spectralexclusion}. For center-neutral operators the lower bound $am_{\rm n}\geq 2\kappa$ from Sec.~\ref{main:gap} suffices. Choose $\omega_0/2<\kappa<\omega_0$ and then take $g_0$ small enough that $am_{\rm ch}<2\kappa$. The charged and neutral sectors exhaust the physical Hilbert space. The winding source of the lighter branch has nonzero weight on an open momentum interval and its dispersion approaches $am_{\rm ch}$ at zero momentum. This gives the matching upper bound on the full gap. In particular no assumption about the absence of a lighter charged composite excitation is needed in the definition of $m_{\rm ch}$.

This proves Theorem~\ref{thm:poles}.

\section{Interaction of the lightest torelons}
\label{sec:tree}
We next determine the sign and strength of the interaction between the lightest torelons. This is a tree calculation, but the matching estimate in Sec.~\ref{main:kernel} allows it to determine the leading term of the exact irreducible kernel at the physical threshold. Use the canonically normalized link field $A_\mu^c$ in $U_\mu^{\rm tw}=\exp(ig_0\sum_{c=1}^3 A_\mu^c\sigma_c/2)$ in the twisted formulation. Then the two light flux sectors have compact momenta $(0,\pm\pi/N)$ and $(\pm\pi/N,0)$. Use the two polarizations $\mathrm V,\mathrm S$ defined in Sec.~\ref{sec:model}. Both are transverse to the particle momentum. In each light flux sector use the ordered pair $((\mathrm V,\mathrm V),(\mathrm V,\mathrm S),(\mathrm S,\mathrm V),(\mathrm S,\mathrm S))$ with the positive compact momentum first. Interchanging the compact directions exchanges the two light flux sectors. The diagonal block describes scattering within one light flux sector, and the off-diagonal block describes conversion into a neutral pair of the other light flux sector. Removing the overall factor $g_0^2/N^2$ from the four-leg amplitude, Eq.~\eqref{eq:treeblocks} gives the resulting blocks.
The calculation uses the quartic contact term and the three possible cubic exchange terms. The nonzero exchange denominators are $8s_N>0$. The plaquette expansion below gives the tree amplitude and establishes its on-shell equivalence to the kernel in the gauge-fixed coordinates. The flux-symmetric and flux-antisymmetric combinations diagonalize the displayed flux blocks into $\mathcal M_{\rm diag}+\mathcal M_{\rm off}$ and $\mathcal M_{\rm diag}-\mathcal M_{\rm off}$. In the symmetric combination the $(\mathrm V,\mathrm V),(\mathrm S,\mathrm S)$ block is the negative of the constant matrix multiplying $-\gamma_N$ in Eq.~\eqref{overviewmatrix}. Both of its eigenvalues are negative. The mixed-polarization and flux-antisymmetric channels must still be retained to decide which state gives the lowest neutral energy.


The lowest neutral threshold involves two particles with equal nontrivial center character. At tree level the compact momenta separate their scattering channels, but the nonlinear gauge-fixed coordinates need not transform linearly under compact translations. We therefore retain all such pairs of lowest poles in the finite-dimensional reduction and use the tree-level separation only after matching the exact kernel. For each of the two light flux sectors the lowest species are $(+\mathrm V,+\mathrm S,-\mathrm V,-\mathrm S)$, where the sign denotes the compact momentum. In each light flux sector, the four species give four identical-species pairs and six distinct-species pairs, making ten unordered pairs in total. Eight of the resulting twenty pair channels have zero total compact momentum, and the remaining twelve have nonzero total compact momentum (Table~\ref{tab:pairchannels}).

\begin{table}[!t]
\centering
\begin{tabular}{l@{\hspace{1.4em}}c@{\hspace{1.4em}}c@{\hspace{1.4em}}c}
\hline
Pair polarizations & Opposite signs & Same signs & Scaled shift\\
\hline
$(\mathrm V,\mathrm V)$ & 2 & 4 & $|d|+d$\\
$(\mathrm S,\mathrm S)$ & 2 & 4 & $|d|-d$\\
Mixed & 4 & 4 & $|d|$\\
\hline
Total & 8 & 12 & \\
\hline
\end{tabular}
\caption{Twenty lowest neutral pair channels by polarization. Opposite compact momentum signs give zero total compact momentum. Equal signs give $(0,\pm2\pi/N)$ in color 1 or $(\pm2\pi/N,0)$ in color 3, modulo $2\pi$. The mixed opposite-sign row counts both polarization orderings. The opposite-sign and same-sign tree blocks are $\mathcal M$ and $\mathcal M_{\rm same}$, respectively. The scaled threshold shift from $2m_{\rm ch}$ is $N\Delta_{ij}/g_0^4$.}\label{tab:pairchannels}
\end{table}

In the normalized free species basis, the symmetric tensor for two distinct species has entries one at $(i,j)$ and $(j,i)$ and is zero elsewhere. For identical species it has a single entry $\sqrt2$ at $(i,i)$. Both tensors have norm one in the symmetric-pair inner product of Sec.~\ref{main:kernel}. In the complex plane-wave basis the corresponding opposite-momentum dual vectors are used in the contraction. Thus the four-leg tensor must be multiplied by $1/\sqrt2$ at each identical-species end. This convention also follows by using the full relative momentum integration with even wave functions for identical species. No extra factor of two is to be inserted for opposite compact momenta.

For same-sign compact pairs, the only allowed tree amplitude is within one color. Their total momentum distinguishes the two colors and distinguishes the signs unless $N=2$. Cubic exchange vanishes within one color. In this Abelian restriction the Wilson action through quartic order is $\sum_p[f_p^2/2-g_0^2 f_p^4/96]$, where the sum runs over plaquettes and $f_p$ is the linear lattice curl of the canonically normalized link field on plaquette $p$. The four-leg amplitude is $-\tfrac14$ times the product of the four curls, with the common factor $g_0^2/N^2$ removed. At the threshold each nonzero curl has magnitude $2\sqrt{s_N}$, and each polarization has two nonzero plaquette components, one containing the temporal direction and one containing the compact momentum direction. For four equal-polarization legs their products both equal $16s_N^2$. Mixed-polarization legs have no common nonzero plaquette component. Therefore the ordered same-sign block $((\mathrm V,\mathrm V),(\mathrm V,\mathrm S),(\mathrm S,\mathrm S))$, after the identical-species factors, is
\begin{equation}
 \mathcal M_{\rm same}=\operatorname{diag}(-4s_N^2,0,-4s_N^2).
 \label{sameblock}
\end{equation}
At $N=2$ the opposite same-sign pair has the same total compact momentum modulo $2\pi$. For this amplitude the two plaquette-center phases differ by a minus sign and the products of curls are equal, so the amplitude vanishes. Hence the complete twenty-channel tree matrix is $\mathcal M^{\rm full}=\mathcal M\oplus \mathcal M_{\rm same}^{\oplus4}$, including $N=2$.


To derive the tree matrix, expand the Wilson plaquette in the canonically normalized link field. The link orientations and positions fix the relative signs and phases of the contact and exchange terms. On a plaquette in the $\mu\nu$ plane the four factors in the ordered product have directions $(\mu,\nu,\mu,\nu)$, orientations $(s_1,s_2,s_3,s_4)=(1,1,-1,-1)$, and four-dimensional link midpoints relative to the plaquette starting site
\begin{equation}
 \boldsymbol\delta_1=\tfrac12 \hat\mu,\quad \boldsymbol\delta_2=\hat\mu+\tfrac12 \hat\nu,\quad
 \boldsymbol\delta_3=\hat\nu+\tfrac12 \hat\mu,\quad \boldsymbol\delta_4=\tfrac12 \hat\nu.
\end{equation}
Here $\hat\mu$ is the four-dimensional lattice unit vector in direction $\mu$. For $n$ external link waves, all momenta taken incoming, let $c_i$, $\mu_i$ and $\boldsymbol p_i$ denote color, link direction and four-dimensional momentum of wave $i$. Introduce a scalar amplitude $t_i$ for each external wave, used only to extract the term linear in every wave. The function $\mu(j)$ in the product below is the direction of plaquette link $j$, in the order specified above. For each plaquette form the product of four exponentials
\begin{equation}
 \prod_{j=1}^4\exp\left[is_j\sum_{i:\mu_i=\mu(j)}t_i\frac{\sigma_{c_i}}2 e^{i\boldsymbol p_i\cdot\boldsymbol\delta_j}\right].
\end{equation}
The coefficient of $t_1\cdots t_n$ in minus twice the trace, summed over $\mu<\nu$, is the vertex with $g_0^{n-2}$ and the compact plane-wave normalization removed. Equivalently, assign every wave to one of the links of matching direction. If a link is assigned $r$ waves, its matrix factor is the sum of the products of the $r$ generators $i\sigma_c/2$ over all permutations, divided by $r!$, multiplied by its orientation to power $r$ and its Fourier phase. Sum over all assignments and take the ordered plaquette trace. This gives both vertices by finite sums. For the cubic exchanges the intermediate color is the third color different from the two external colors. Its propagator denominator is $8s_N$. Sum the quartic vertex minus the three cubic-exchange contractions. Same-color cubic currents vanish. These contractions give the matrix entries in Eq.~\eqref{eq:treeblocks}, together with the amplitudes for pairs with equal compact momentum signs.

The tree matrix can also be verified by exact polynomial arithmetic. Set $X=e^{i\pi/(2N)}$ and $Y=e^{\omega_0/2}$, so all link-midpoint phases are Laurent monomials in $X,Y$. The on-shell condition gives
\[
 X^2Y^4+(X^4-4X^2+1)Y^2+X^2=0.
\]
The supplementary exact-arithmetic calculation verifies the 100 ordinarily momentum-conserving entries (64 in the opposite-sign block and 36 in the same-sign blocks) of the $20\times20$ matrix modulo the on-shell polynomial, with nonzero exchange denominator $8s_N$. At $N=2$ the 36 additional allowed numerators vanish modulo $X^4+1$ and $Y^4-4Y^2+1$, and all other entries are excluded by momentum conservation. The equivalent link-start convention in the code uses $X^2,Y^2$, since external link-midpoint phases equal one and the internal phases cancel. 

The convergent expansion uses nonlinear slice coordinates, so its off-shell vertices are not the link vertices. Only their on-shell combination is needed. Let $v$ be a sum of external free solutions, $Kv=0$, and let $J=\nabla S_3(v)$ in the $g_0$ convention. Under a coordinate change $\phi\mapsto\phi+g_0 f_2(\phi)+g_0^2 f_3(\phi)$ the cubic current becomes $J+Kf_2(v)$ and the quartic coefficient changes by $(J,f_2)+(f_2,Kf_2)/2$. The change of the exchange term is
\[
 -\tfrac12(J+Kf_2,K^{-1}(J+Kf_2))+\tfrac12(J,K^{-1}J)
 =-(J,f_2)-\tfrac12(f_2,Kf_2).
\]
The two changes cancel. In these bilinear products the Fourier transpose pairs opposite momenta. The inverse is taken at the exchanged momentum on the space of link fields modulo infinitesimal gauge transformations. Center symmetry forbids a cubic current from a same-color neutral pair, and the remaining exchange denominators at threshold are $8s_N>0$.

In link variables $K_{\rm link}=d_1^\dagger d_1$ before restriction to the slice. The order-$g_0$ gauge identity and the free equations of motion make the cubic current transverse. Solve $K_{\rm link}v^{(1)}=-J$ at the exchanged momenta. The fourth-order action coefficient is
\begin{equation}
 S_4(v)+(J,v^{(1)})+\tfrac12(v^{(1)},K_{\rm link}v^{(1)})
 =S_4(v)-\tfrac12(J,K_{\rm link}^{-1}J).
 \label{classicaltree}
\end{equation}
The quartic term gives the contact interaction, while the term involving $K_{\rm link}^{-1}$ generates the cubic exchange contributions through the solution of the classical field equation for the intermediate field. A gauge transformation sends $v$ to $v+d_0\xi_{\rm g}$ and $v^{(1)}$ to its transformed quadratic correction. Gauge covariance of the field equation preserves the equation for the correction. Terms from the next order of the field transformation multiply $K_{\rm link}v=0$ in the transformed representative. Exact gauge invariance therefore preserves \eqref{classicaltree}. The exchange term involving $K_{\rm link}^{-1}$ may equally be evaluated in Feynman gauge since the longitudinal part contracts to zero. These finite-degree identities apply to the complex on-shell waves and require no inverse at an external pole. They identify the slice tree kernel contracted with physical waves with the Wilson amplitude, completing the on-shell matching used in Proposition~\ref{thm:kernel}.

\section{Bound states, dispersion and spectral exclusion}
\label{sec:bubble}
We use the interacting one-particle poles to reduce the pair equation, retaining all twenty lowest neutral pair channels. We first restrict the possible subthreshold spectrum to a small energy-momentum region, then analyze the finite matrix there. The same reduction applies at rest and at nonzero total momentum.

\subsection{Bethe--Salpeter equation and the pair threshold}\label{sec:globalminimum}
To identify the rest pole with the neutral gap, we must exclude lower energies at every momentum. All twenty lowest neutral pair channels are retained. Here $P$ is the total noncompact momentum modulo $2\pi$.
For the physical interpretation of the threshold, one must construct two charged states with prescribed total momentum. The following lemma gives the fixed-momentum statement.

\begin{lemma}[Two-torelon threshold at fixed momentum]\label{lem:fixedpairthreshold}
Fix $N\geq2$ and take $g_0$ sufficiently small as in Secs.~\ref{sec:sharpcov}, \ref{sec:neutralcut} and \ref{sec:poles}. Then the spectrum of $aH$ in the center-neutral sector at zero total compact and noncompact momentum, with the vacuum excluded, contains $2am_{\rm ch}$ and an interval immediately above it. Every spectral projection onto an open neighborhood of a point in this interval has infinite rank.
\end{lemma}
The proof is given in Appendix~\ref{app:spectraldetails}.

The pair threshold is in the essential spectrum at fixed momentum, in the sense that every neighborhood of it has an infinite-dimensional spectral projection. At the end of this subsection we show that, with the vacuum excluded, the neutral spectrum at energies lower than $2am_{\rm ch}$ in each fixed-momentum space consists of isolated eigenvalues of finite multiplicity. We claim neither absolute continuity nor scattering completeness.

We use the weight $w_{\rm rel}(\boldsymbol r)$ and the rescaled kernel $\mathcal K_{\rm rel}$ defined in Sec.~\ref{sec:weighted}. Translation invariance and the absolute sums in \eqref{kerbound} control both absolute row and column sums of $\mathcal K_{\rm rel}$ in the relative-coordinate representation. In particular $\kappa/4<\kappa/2$ and $\zeta/4+|\operatorname{Im}P|<\zeta$ ensure convergence after division by the relative-coordinate weights and continuation to complex momentum. The integer and half-integer center-time lattices both have unit spacing at fixed relative time. The same estimates apply to the matching error and to marked rows $\Gamma_F^{(2)}w_{\rm rel}^{-1}$. The weighted equation at Euclidean frequency is
\begin{equation}
 w_{\rm rel}\mathcal H w_{\rm rel}=w_{\rm rel} Dw_{\rm rel}-g_0^2(w_{\rm rel} Dw_{\rm rel})\mathcal K_{\rm rel}(w_{\rm rel}\mathcal H w_{\rm rel}).\label{eq:weightedBS}
\end{equation}
It follows by absolute convolution, without an unbounded inverse weight acting on the pair space.

The row and column bounds on $G=C+C\mathcal U_2C$ and the four-leg bounds on $\mathcal U_4$ justify these identities for the original Euclidean correlations. Joint base translations commute with the pair operators. Fourier transforming in one reference coordinate gives the relative-coordinate representation with no volume factor, with unit-modulus changes of phase in the center convention.

At fixed real total momentum, $w_{\rm rel} Dw_{\rm rel}$ is holomorphic and Hilbert--Schmidt (its squared absolute matrix elements summed over both relative-coordinate indices are finite) for $|\operatorname{Re}\mathcal E|<2am_{\rm ch}$. Indeed, the uniform dispersion and contour remainder estimates of Sec.~\ref{sec:poles} imply $\|G(n,p)\|\leq c e^{-am_{\rm ch}|n|}$ for every real $p$. For the direct contraction the two times are $\tau\pm(r_1-r'_1)/2$. The exchange contraction is obtained by replacing $\boldsymbol r'$ with $-\boldsymbol r'$. In the direct case the sum of their absolute values is $2\max(|\tau|,|r_1-r'_1|/2)$. Between the two points where the signs of these time separations change the transformed product is bounded by a constant. Outside that interval it is bounded by a geometric exponential with rate at least $2am_{\rm ch}-|\operatorname{Re}\mathcal E|$. The time sum, followed by integration over the real relative momentum, is therefore bounded by a constant times
\[
 1+|r_1-r'_1|+(2am_{\rm ch}-|\operatorname{Re}\mathcal E|)^{-1}.
\]
The fixed exponential weights make the square of this bound summable. The series and finite-relative-coordinate approximations converge locally uniformly in Hilbert--Schmidt norm. Thus $w_{\rm rel}Dw_{\rm rel}$ is compact and holomorphic in the strip $|\operatorname{Re}\mathcal E|<2am_{\rm ch}$. Since $\mathcal K_{\rm rel}$ is bounded and holomorphic there by Eq.~\eqref{kerbound}, the product $g_0^2(w_{\rm rel}Dw_{\rm rel})\mathcal K_{\rm rel}$ is compact and holomorphic on the same strip. At $\mathcal E=0$ its norm is smaller than one for sufficiently small $g_0$, by the uniform bounds on the two factors.

The analytic Fredholm theorem (an analytic compact perturbation of the identity that is invertible at one point has a meromorphic inverse on the connected domain) therefore gives a meromorphic inverse of $I+g_0^2(w_{\rm rel}Dw_{\rm rel})\mathcal K_{\rm rel}$ in the connected strip. In particular the weighted solution is
\begin{equation}
 w_{\rm rel}\mathcal H w_{\rm rel}=[I+g_0^2(w_{\rm rel}Dw_{\rm rel})\mathcal K_{\rm rel}]^{-1}w_{\rm rel}Dw_{\rm rel}.
 \label{weightedpairinverse}
\end{equation}
The solution agrees with the original Euclidean correlations near $\mathcal E=0$ by Eq.~\eqref{eq:weightedBS}. In the open strip it has only isolated poles with finite-rank negative-power Laurent coefficients. The physical source correlation is obtained by contracting this solution with the holomorphic weighted source rows $\Gamma_F^{(2)}w_{\rm rel}^{-1}$ and their corresponding right factors, then adding the holomorphic remainder of Eq.~\eqref{marked} and, for the original physical sources, the entire local correction $R^\eta$ of Sec.~\ref{sec:mass}. No unbounded inverse of $w_{\rm rel}$ or inverse of the unweighted pair propagator at the threshold is used.

The negative-time tail of a local-state correlation converges near positive energies by clustering. Missing time separations contribute finite sums analytic in energy. Applying Lemma~\ref{lem:spectralexclusion} to the Fredholm continuation thus excludes both eigenvalues and continuous spectral weight wherever the inverse is regular. The residue of the physical correlation at a pole of Eq.~\eqref{weightedpairinverse} is therefore a finite sum of products through the finite-rank negative Laurent coefficients and finitely many Taylor coefficients of the analytic source vertices. Its rank is bounded independently of the chosen finite source family. The spectral representation and the density argument of Appendix~\ref{app:spectraldetails} then imply finite physical multiplicity. Thus, with the vacuum excluded, the neutral spectrum at energies lower than $2am_{\rm ch}$ in each fixed-momentum space consists of isolated eigenvalues of finite multiplicity.

\subsection{Spectral exclusion and threshold reduction}
Put $B=2am_{\rm ch}-\mathcal E>0$ and consider $0\leq\mathcal E<2am_{\rm ch}$. For the direct contraction write $\delta\tau=(r_1-r'_1)/2$ for the half-difference of relative times, using the two line times given above. In the central interval $|\tau|\leq |\delta\tau|$ the product with the energy transform factor is bounded by $c$ using (\ref{globalone}). In the forward tail $\tau\geq |\delta\tau|$ it is bounded by
\begin{equation}
 c e^{-B|\delta\tau|}\exp\{- [B+c'(d_{\rm BZ}(p')^2+d_{\rm BZ}(P-p')^2)](\tau-|\delta\tau|)\}.
\end{equation}
The backward tail has at least as much decay. The lattice time offsets, including half-integer center-time offsets, change only the constant in the resulting bound. By the triangle inequality on the momentum circle,
\begin{equation}
 d_{\rm BZ}(p')^2+d_{\rm BZ}(P-p')^2\geq
 \tfrac12 d_{\rm BZ}(p')^2+\tfrac14 d_{\rm BZ}(P)^2 .
\end{equation}
Thus the momentum integral of the time sum is bounded by a constant times $1+|\delta\tau|+(B+c'' d_{\rm BZ}(P)^2)^{-1/2}$. The same bound applies to the exchange term. With the relative-coordinate weight $w_{\rm rel}$ in Eq.~\eqref{eq:weightedBS}, the polynomial in $\delta\tau$ is square summable after multiplication by $w_{\rm rel}$ on both sides. Hence
\begin{equation}
 \|w_{\rm rel} D(\mathcal E,P)w_{\rm rel}\|\leq c\left(1+\frac{1}{\sqrt{B+c'' d_{\rm BZ}(P)^2}}\right).
 \label{globalbubble}
\end{equation}
The bound is uniform in $P$ and $B>0$ in this energy range. The same time summation gives analyticity in a complex energy neighborhood of every such real point.

The bound (\ref{kerbound}) and the matching (\ref{matching}) apply at every real $P$, since the Fourier factor has modulus one. They give $\mathcal K(\mathcal E,P)=g_0^2w_{\rm rel} \mathcal K_{\rm rel}(\mathcal E,P)w_{\rm rel}$ with $\|\mathcal K_{\rm rel}\|\leq c$. Equation~\eqref{globalbubble} and the Neumann series then give a regular inverse whenever $B+c''d_{\rm BZ}(P)^2$ exceeds a sufficiently large fixed multiple of $g_0^4$. The marked remainder is analytic there as well. These identities continue from real Euclidean frequency on the below-threshold domain, and Stieltjes inversion, which recovers spectral weight from the discontinuity across the real energy axis, at each fixed momentum excludes physical neutral spectral weight in this region. In particular any subthreshold pole must have $B=\mathcal O(g_0^4)$ and $P=\mathcal O(g_0^2)$.


These scales also follow from the quadratic one-particle dispersion and the binding energy. In this threshold analysis only, use the scaled momentum $Q$ and write
\begin{equation}
 P=g_0^2 Q,\qquad B=\frac{g_0^4}{N}b.
\end{equation}
Fix compact real intervals of $b>0$ and $Q$, and allow sufficiently small fixed complex neighborhoods of them. All bounds below are uniform on these neighborhoods and for every actual polarization splitting. 
For species $i,j$ put $\Delta_{ij}=a(m_i+m_j-2m_{\rm ch})$. In the full threshold reduction the pair index $ij$ runs over all twenty normalized light channels of Sec.~\ref{sec:tree}. Compact momentum labels the physical sources, and the separation of the matrix into compact-momentum blocks is used only at leading order. The singular part is a product of two one-particle residues. We isolate it before reducing the Bethe--Salpeter equation to a finite matrix. Use the relative coordinates $\boldsymbol r,\boldsymbol r'$ and center-time difference $\tau$ of Sec.~\ref{sec:weighted}. The left and right one-particle pole factors $\psi_j^{\rm L},\psi_j^{\rm R}$ are those of Eq.~\eqref{polevec}. At fixed total momentum the singular forward-pole integrand is
\begin{equation}
 \frac{e^{ip(r_2-r'_2)}e^{-[\mathcal E_i(P/2+p)-\mathcal E_j(P/2-p)](r_1-r'_1)/2}}
 {\mathcal E_i(P/2+p)+\mathcal E_j(P/2-p)-\mathcal E}
 \big(\psi_i^{\rm L}(P/2+p)\otimes\psi_j^{\rm L}(P/2-p)\big)
 \big(\psi_i^{\rm R}(P/2+p)\otimes\psi_j^{\rm R}(P/2-p)\big)^{\mathrm{T}}.
 \label{bubbleterm}
\end{equation}
The exchange term is included by the symmetric-pair convention. This formula uses the center Fourier phase. At real momentum it follows by summing the forward geometric series and taking its singular part. The denominator is
\begin{equation}
 \mathcal E_i(P/2+p)+\mathcal E_j(P/2-p)-\mathcal E 
 =B+\Delta_{ij}+\frac{p^2+P^2/4}{\sinh\omega_0}
 +\mathcal O\big(g_0^2(p^2+|P|^2)+p^4+|P|^4\big).
 \label{movingden}
\end{equation}
This follows from the even analytic dispersions and the curvature error in \eqref{curvature}. In a small fixed real relative-momentum interval $|p|\leq p_*$, the denominator and its displayed quadratic approximation both have real part at least
\begin{equation}
 c(g_0^4+\Delta_{ij}+p^2).
 \label{complexmoving}
\end{equation}
The lower bound follows from the curvature estimate and the reality of the dispersions on the real axis. Appendix~\ref{app:movingestimate} controls the contour shift and estimates the numerator and denominator errors as $\mathcal O(g_0)$ and $\mathcal O(g_0^2)$, respectively, in the scaled pair propagator.

Define $D_L^{(0)}$ as the matrix whose columns are the symmetrized products of the free left pole vectors at zero noncompact momentum, multiplied by the relative weight and by $(\sinh\omega_0)^{1/4}/\sqrt2$. Define $D_R^{(0)}$ as the corresponding matrix of rows formed from the free right pole vectors with the same normalization. Each column or row corresponds to one of the twenty light pair channels. The relative-time factors tend to one because the free rest energies coincide. Their difference at nonzero coupling is controlled by the reserved time weight.

These estimates prove in Hilbert--Schmidt norm
\begin{equation}
 g_0^2 w_{\rm rel} D(\mathcal E,P)w_{\rm rel}=\sqrt N D_L^{(0)}\operatorname{diag}_{ij}
 \left(b+N\Delta_{ij}/g_0^4+\frac{NQ^2}{4\sinh\omega_0}\right)^{-1/2}D_R^{(0)}+\mathcal O(g_0).
 \label{movingbubble}
\end{equation}
The constants are independent of $\Delta_{ij}/g_0^4$, which may diverge. The error is holomorphic on the stated complex neighborhoods. This supplies the uniform estimate needed for curvature by Cauchy's formula, without differentiating at a threshold.

Write $b_P=b+NQ^2/(4\sinh\omega_0)$ and $D_d(b_P)=\operatorname{diag}_{ij}(b_P+N\Delta_{ij}/g_0^4)^{-1/2}$ with principal square roots. The exact scaled bubble has the decomposition
\begin{equation}
 g_0^2w_{\rm rel} Dw_{\rm rel}=R_{\rm reg}+\sqrt N D_L^{(0)}D_d(b_P)D_R^{(0)},\qquad \|R_{\rm reg}\|=\mathcal O(g_0).
 \label{fullbubble}
\end{equation}
The displayed threshold term has rank at most twenty because it is constructed from the twenty lowest pair channels. The remaining part of the exact scaled pair propagator is retained in $R_{\rm reg}$. By \eqref{matching}, $\mathcal K_{\rm rel}(\mathcal E,P)=\mathcal K_{{\rm rel},\rm tree}(2\omega_0,0)+\mathcal O(g_0)$ in norm on these contours. Since $I+\mathcal K_{\rm rel} R_{\rm reg}$ is invertible, the Woodbury identity (inversion after a finite-rank update) isolates the singular part and gives the exact finite inverse matrix
\begin{equation}
 D_d(b_P)^{-1}+\sqrt N D_R^{(0)}(I+\mathcal K_{\rm rel} R_{\rm reg})^{-1}\mathcal K_{\rm rel} D_L^{(0)}.
 \label{finite}
\end{equation}
The reduction is therefore an exact finite-dimensional description of the possible singularities in this threshold region, rather than a truncation of the pair space. We now evaluate the leading contraction in Eq.~\eqref{finite}, in lattice units. The expansion in the slice coordinates uses $\varepsilon=g_0/2$. Its conversion to the canonical Wilson vertex is included in the on-shell comparison of Sec.~\ref{sec:tree}. The normalized pair basis of Sec.~\ref{sec:tree} accounts for the ordered-contraction factor $1/4$, so the matrix $\mathcal M^{\rm full}$ requires no additional identical-particle multiplier.

The free pole residues in Eq.~\eqref{freevectors} supply the four external-leg factors $[2\sinh\omega_0]^{-2}$ in total, while the normalized compact plane waves give $N^{-2}$. The temporal phases are $e^{\omega_0[x_1(u)+x_1(v)-x_1(u')-x_1(v')]}$, and the spatial phases evaluate the vertex at zero relative momentum. The relative momentum integral in Eq.~\eqref{movingbubble} supplies the remaining factor $\sqrt{\sinh\omega_0}/2$. Combining these factors with the Wilson coupling $g_0^2$ and the threshold rescaling $\sqrt N/g_0^2$ yields
\begin{equation}
 \frac{\sqrt N}{g_0^2}\frac{g_0^2}{N^2}\frac{1}{4\sinh^2\omega_0}\frac{\sqrt{\sinh\omega_0}}2=\gamma_N.\label{eq:thresholdnorm}
\end{equation}

The exact matrix \eqref{finite} therefore has the following leading form.
\begin{equation}
 \operatorname{diag}_{ij}\sqrt{b_P+N\Delta_{ij}/g_0^4}
 +\gamma_N\mathcal M^{\rm full}+\mathcal O(g_0).
 \label{movingmatrix}
\end{equation}
Some diagonal entries of $D_d(b_P)^{-1}$ can diverge when the corresponding thresholds lie far above the binding scale. To estimate the inverse uniformly in the actual splitting, use the equivalent form
\begin{equation}
 [D_d(b_P)^{-1}+\gamma_N\mathcal M^{\rm full}]^{-1}
 =[I+D_d(b_P)\gamma_N\mathcal M^{\rm full}]^{-1}D_d(b_P).
 \label{boundedmatrix}
\end{equation}
The reciprocal diagonal is bounded on compact subsets of $\operatorname{Re}b_P>0$. Multiplying \eqref{finite} by $D_d(b_P)$ on the left gives a bounded matrix with uniform error $\mathcal O(g_0)$ from $I+D_d(b_P)\gamma_N\mathcal M^{\rm full}$. In the limits $d\to\pm\infty$ the rows corresponding to higher thresholds tend to the corresponding rows of the identity matrix. We use this bounded matrix in the determinant and inverse estimates below.

\subsection{Glueball binding and dispersion}\label{sec:physicalbinding}

The leading matrix is block diagonal in the compact momentum channels. In the zero-total-compact-momentum sector it separates further into the flux-symmetric and flux-antisymmetric blocks $\mathcal M_{\rm diag}\pm \mathcal M_{\rm off}$. Using $m_{\rm ch}=\min(m_{\mathrm V},m_{\mathrm S})$ in the definition of $\Delta_{ij}$, the scaled threshold shifts are
\[
 \frac{N}{g_0^4}\Delta_{(\mathrm V,\mathrm V)}=|d|+d,\qquad
 \frac{N}{g_0^4}\Delta_{(\mathrm S,\mathrm S)}=|d|-d,\qquad
 \frac{N}{g_0^4}\Delta_{(\mathrm V,\mathrm S)}=|d|.
\]
The flux-symmetric block for the pairs $(\mathrm V,\mathrm V)$ and $(\mathrm S,\mathrm S)$ is $M_+(b_P,d)$ from Eq.~\eqref{overviewmatrix}, with $s_N=\sin^2(\pi/(2N))$ and $\gamma_N=[8(N\sinh\omega_0)^{3/2}]^{-1}$. The same-sign compact pairs have the tree block $\mathcal M_{\rm same}$ of Eq.~\eqref{sameblock}. We show that all competing blocks are positive at the largest root of $M_+$. This excludes a deeper state in any of the twenty channels.

\begin{lemma}[Threshold matrix]\label{lem:thresholdmatrix}
Fix $N\geq2$. For real $d$ let the full leading threshold matrix be $D_d(b)^{-1}+\gamma_N\mathcal M^{\rm full}$, with the shifts defined above and $b>0$. Then
\begin{enumerate}
\item The smallest eigenvalue of $M_+(b,d)$ has a unique positive zero $b=f(d)$. The values at $d=0$ and $d\to\pm\infty$ are those in Sec.~\ref{sec:model}. For finite $d$, $f(d)>f(+\infty)>0$, and $f(+\infty)$ is the infimum over $d$.
\item The full matrix at $f(d)$ has exactly one zero eigenvalue. Its other nineteen eigenvalues are positive, with a uniform lower bound at fixed $N$. There is no larger positive root.
\item For a normalized null vector $v_*$ of $M_+$, $v_*^{\mathrm{T}}(\partial_bM_+)(f(d),d)v_*$ has a strictly positive lower bound independent of $d$. The vector $v_*$ has components in the $(\mathrm V,\mathrm V)$ and $(\mathrm S,\mathrm S)$ flux-symmetric channels. Its component in the lighter channel (scalar for $d>0$, vector for $d<0$) has norm bounded below uniformly in $d$. At $d=0$ both components obey a positive lower bound.
\end{enumerate}
\end{lemma}
\begin{proof}
At $b=0$ the light diagonal is negative, the matrix increases strictly with $b$ and becomes positive definite for large $b$. Its off-diagonal entry is nonzero. Its smallest eigenvalue therefore has a unique zero $f(d)>0$. Let $\lambda_{\max}$ denote the largest eigenvalue of the attractive two by two matrix without $\gamma_N$. At this root $M_+(f(d),d)$ is positive semidefinite, and its nonzero off-diagonal entry forces both diagonal entries to be strictly positive. For $d\geq0$ the light diagonal gives $\sqrt{f(d)}>\gamma_N(6-8s_N+12s_N^2)$. For $d\leq0$ it gives $\sqrt{f(d)}>\gamma_N(6+8s_N+12s_N^2)$, which is no smaller. At $d=0$, diagonalizing the constant two by two matrix gives Eq.~\eqref{eq:fzero}. For $d\to+\infty$, eliminating the vector-pair channel with the higher threshold gives $\sqrt{f(d)}-\gamma_N(6-8s_N+12s_N^2)=4\gamma_N^2/[\sqrt{f(d)+2d}-\gamma_N(6+8s_N+12s_N^2)]$. The denominator tends to infinity since $f(d)>0$. For $d\to-\infty$ the same argument interchanges the two polarizations. Thus the stated limits hold, $f(d)>f(+\infty)$ for finite $d$, and the positive-splitting limit is the sharp lower bound. This implies the coarser uniform estimate $f(d)\geq \gamma_N^2(14/3)^2$, while the equation for the null vector gives $f(d)\leq \gamma_N^2 \lambda_{\max}^2$. 

At $f(d)$ the matrix in (\ref{overviewmatrix}) is positive semidefinite. Its expectation in $(1,1)/\sqrt2$ and concavity of the square root imply $\sqrt{f(d)+|d|}\geq \gamma_N(8+12s_N^2)$. The smallest eigenvalue of the mixed-polarization tree blocks is $-8(1-s_N)$ before multiplication by $\gamma_N$, so their threshold eigenvalues are at least $\gamma_N(8s_N+12s_N^2)$. 

The antisymmetric $(\mathrm V,\mathrm V),(\mathrm S,\mathrm S)$ interaction block has diagonal entries $6\pm8s_N-4s_N^2$ and off-diagonal entry $2$. Since the threshold diagonal is positive, this block is bounded below by $\gamma_N(6-4s_N^2-\sqrt{64s_N^2+4})\geq \gamma_N(5-\sqrt{20})>0$. Each same-sign block is bounded below by $\sqrt{f(d)}-4\gamma_Ns_N^2\geq 11\gamma_N/3$. The other eigenvalue of (\ref{overviewmatrix}) is at least $4\gamma_N$, by its off-diagonal entry. In particular every other eigenvalue of the full threshold matrix at $f(d)$ is at least
\begin{equation}
 \gamma_N\min\{8s_N+12s_N^2,\,5-\sqrt{20},\,11/3,\,4\}>0.
 \label{uniformtreegap}
\end{equation}

All these bounds are uniform in the splitting. Let $v_*$ be a normalized zero eigenvector of $M_+(f(d),d)$, with $v_L$ its component in the lighter channel. The light diagonal entry of the attractive constant matrix (without $\gamma_N$) is at least $14/3$. The equation for the lighter component of the null vector and $\sqrt{f(d)}\leq \gamma_N\lambda_{\max}$ thus give $|v_L|^2\geq[1+(\lambda_{\max}-14/3)^2/4]^{-1}$. Hence the expectation $v_*^{\mathrm{T}}(\partial_b M_+)(f(d),d)v_*$ is bounded below by $|v_L|^2/(2\sqrt{f(d)})$, uniformly away from zero. The decoupled light limit has the same strict separation. This proves the required simplicity and separation, without estimating the difference of two nearly degenerate threshold roots.
The full leading matrix is strictly increasing for real positive $b$, so its positivity at any $b>f(d)$ excludes a deeper root.
\end{proof}

For nonreal $b_P$ in the right half-plane the imaginary parts of all square roots have the same strict sign, excluding a null vector of the leading matrix. The same argument holds on the light subspace in the infinite-splitting limits. The bounded determinant is continuous in $d\in[-\infty,\infty]$ and holomorphic in $b_P$. Simplicity, the uniform derivative lower bound and \eqref{uniformtreegap} permit a fixed-radius disc about $b_P=f(d)$, contained in the right half-plane and excluding all other roots. Its analytic factor after division by $b_P-f(d)$ is bounded away from zero on the disc. Choose a fixed complex neighborhood of $Q=0$ such that the corresponding $b$ discs remain in the domain of \eqref{movingbubble}.
The uniform error in the bounded matrix of \eqref{movingmatrix} gives a determinant error $\mathcal O(g_0)$ on and inside this contour. Rouch\'e's theorem states that two functions holomorphic on and inside a simple closed contour have the same number of zeros inside it, counted with multiplicity, if the absolute value of their difference is smaller than that of the reference function everywhere on the contour. The exact determinant therefore has one simple zero, which is holomorphic in $Q$ by uniqueness and the analytic implicit function theorem. The nonvanishing analytic factor of the tree determinant bounds the displacement of the zero by $c g_0$ throughout the $Q$ disc. Thus Cauchy's estimate on a smaller disc yields
\begin{equation}
 b_{\rm gl}(Q)=f(d)-\frac{NQ^2}{4\sinh\omega_0}+\mathcal O(g_0),
 \qquad b_{\rm gl}''(Q)=-\frac{N}{2\sinh\omega_0}+\mathcal O(g_0).
 \label{movingroot}
\end{equation}
The estimate holds for the exact root.

\subsection{Physical residue and the neutral gap}
The quadratic parts of $\mathcal O_{\mathrm S}$ and $\mathcal O_{\mathrm V}$ in Sec.~\ref{sec:model} are $\sum_{\boldsymbol{y}}\boldsymbol f_{34}^{\mathrm{T}}\boldsymbol f_{34}/8$ and $\sum_{\boldsymbol{y},\nu=3,4}\boldsymbol f_{2\nu}^{\mathrm{T}}\boldsymbol f_{2\nu}/8$, respectively, where $\boldsymbol f_{\mu\nu}=\nabla_\mu\boldsymbol A_\nu-\nabla_\nu\boldsymbol A_\mu$. These products are bilinear color contractions. At threshold they select the two same-polarization pairs, with equal coefficients for the two light flux sectors and zero overlap with the other channels.

The source normalization can be obtained directly from the free pole weights. In the Gaussian theory the threshold part of $\mathcal O_{\mathrm S}$ contains $s_N\,a_{\mathrm S,+}a_{\mathrm S,-}$ for each light flux sector, where $a_{\mathrm S,\pm}$ are the normalized Fourier coefficients of the spatial gauge field, not creation operators. The coefficient is $s_N$ because the two opposite momenta give the curl product $4s_N$ twice in $\sum_{\boldsymbol{y}}\boldsymbol f_{34}^{\mathrm{T}}\boldsymbol f_{34}/8$. The normalized plane waves contribute no remaining factor of $N$ in this sum over the compact torus.

The same holds for $\mathcal O_{\mathrm V}$ with the noncompact polarization and the two mixed spatial plaquette sums.

The product of the two one-particle pole factors in the source contraction is $1/(2\sinh\omega_0)$ on each end. The square root of the relative-momentum integral coefficient is $(\sinh\omega_0)^{1/4}/\sqrt2$. A distinct-species pair has unit normalization in the symmetric-pair metric. Taking the normalized symmetric sum of the two light flux sectors gives the source coefficient
\begin{equation}
 \frac{s_N}{2\sinh\omega_0}\,\frac{(\sinh\omega_0)^{1/4}}{\sqrt2}\,\sqrt2
     =\frac{s_N}{2(\sinh\omega_0)^{3/4}}.
 \label{sourcecoefficient}
\end{equation}
In the ordered $(\mathrm V,\mathrm V),(\mathrm S,\mathrm S)$ block the source vectors of $\mathcal O_{\mathrm V}$ and $\mathcal O_{\mathrm S}$ are proportional to $(1,0)$ and $(0,1)$, respectively, both with the coefficient in Eq.~\eqref{sourcecoefficient}. Their components in all other free threshold channels vanish. An independent check of the coefficient is given in Appendix~\ref{app:movingestimate}.

The marked identity (\ref{marked}) supplies the exact source vertex and an analytic residual correlation. Its relative-coordinate bounds permit multiplication by $w_{\rm rel}^{-1}$ at the vertex. The scaled weighted correlation $g_0^2w_{\rm rel}\mathcal H w_{\rm rel}$ has a regular term $R_{\rm reg}(I+\mathcal K_{\rm rel} R_{\rm reg})^{-1}$ and a finite-rank term
\begin{equation}
 \sqrt N(I+R_{\rm reg}\mathcal K_{\rm rel})^{-1}D_L^{(0)}
 [D_d(b_P)^{-1}+\sqrt N D_R^{(0)}(I+\mathcal K_{\rm rel} R_{\rm reg})^{-1}\mathcal K_{\rm rel} D_L^{(0)}]^{-1} 
 \, D_R^{(0)}(I+\mathcal K_{\rm rel} R_{\rm reg})^{-1}.
 \label{finiterankpairterm}
\end{equation}

By the marked identity \eqref{marked}, its analytic remainder and the free source coefficient \eqref{sourcecoefficient}, the two-plaquette correlation on the root contour is
\begin{equation}
 g_0^2[\langle \mathcal O_i \mathcal O_j\rangle_c(\mathcal E,P)]_{i,j=\mathrm V,\mathrm S}
 =\frac{\sqrt N\,s_N^2}{4(\sinh\omega_0)^{3/2}} M_+(b_P,d)^{-1}+\mathcal O(g_0).
 \label{scaledsourcematrix}
\end{equation}
The outer factors and the source vertices have their free threshold values up to $\mathcal O(g_0)$, uniformly on the complex contours. The regular scaled term is $\mathcal O(g_0)$ and the scaled marked remainder is $\mathcal O(g_0^2)$. The bounded matrix inverse controls all these products, including the light limits. Contour integration in $b_P$ with $d\mathcal E=-g_0^4 db_P/N$ gives the $2\times2$ physical weight matrix $Z_{\rm gl}(P)$ of the two magnetic operators at real $Q$,
\begin{equation}
 Z_{\rm gl}(P)=\frac{g_0^2s_N^2}{4\sqrt N(\sinh\omega_0)^{3/2}}
 \frac{v_*v_*^{\mathrm{T}}}{v_*^{\mathrm{T}}(\partial_bM_+)(f(d),d)v_*}+\mathcal O(g_0^3).
 \label{physicalresidue}
\end{equation}
If $\Delta_N^{(1)}>0$, then $d\to+\infty$, so $v_*$ approaches the scalar-pair direction up to sign and the derivative tends to $1/(2\sqrt{f(+\infty)})$. In particular the scalar diagonal of \eqref{physicalresidue} is strictly positive at sufficiently weak coupling.

The trace is bounded below by a positive constant times $g_0^2$, since $\partial_bM_+\leq I/(2\sqrt{f(d)})$. The derivative lower bound also controls it from above. Lemmas~\ref{lem:spectralexclusion} and \ref{lem:physicalrank} identify a single real physical pole with nonzero weight. Its coupling to the invariant magnetic plaquette sums gives zero compact momentum, and at rest it is even under noncompact spatial reflection. This pole is the glueball of Theorem~\ref{thm:binding}. Together with the pair threshold established above, this proves that theorem.

Uniqueness of the root and reflection give $b_{\rm gl}(Q)=b_{\rm gl}(-Q)$ for real $Q$. Strict concavity from \eqref{movingroot} puts its maximum at zero. With $\mathcal E_{\rm gl}(P)=2am_{\rm ch}-g_0^4b_{\rm gl}(P/g_0^2)/N$, we have
\begin{equation}
 \mathcal E_{\rm gl}''(0)=\frac1{2\sinh\omega_0}+\mathcal O(g_0).
 \label{glcurvature}
\end{equation}

For global exclusion, suppose a lower neutral energy exists. Equation~\eqref{globalbubble} restricts its $b,Q$ to fixed bounded intervals, and $b\geq b_{\rm gl}(0)\geq f(d)-c g_0$ keeps $b$ away from zero. For real $Q$ outside the smaller root interval, $b_P\geq f(d)+c'$ with a fixed $c'>0$ at sufficiently small coupling. The bounded tree matrix is uniformly invertible on this closed set by the largest-root property and compactness in $d$. The error in \eqref{movingmatrix} cannot create a zero there.

Inside the smaller interval, $b_P\geq f(d)-c g_0$ excludes the region below the fixed root disc, and the same invertibility argument excludes the region above it. The only possible pole is the unique root in that disc, whose strict concavity excludes $b_{\rm gl}(Q)>b_{\rm gl}(0)$.

Lemma~\ref{lem:spectralexclusion} excludes continuous spectral weight on the regular intervals for every local neutral state. Density of these states and their polynomial transfer translates excludes the corresponding spectral projections. This covers all compact momentum sectors because the reduction retains all twenty pair channels and the marked remainder is analytic for every neutral local source. No scattering completeness assumption is used.

In the ordinary direct integral the exclusion holds almost everywhere. In the infinite-volume Hilbert space, a single value of the noncompact momentum has zero measure in the direct integral. The positive spectral weight on a momentum interval approaching zero allows normalizable states with energies arbitrarily close to the rest energy and gives the matching upper bound on the lower edge. Thus, using $b_{\rm gl}(0)=f(d)+\mathcal O(g_0)$,
\begin{equation}
 am_{\rm n}=\mathcal E_{\rm gl}(0),\qquad
 m_{\rm n}=2m_{\rm ch}-\frac{g_0^4}{L}f(d)+\mathcal O(g_0^5/L).
 \label{globalneutral}
\end{equation}

This proves Theorem~\ref{thm:dispersion}.

\section{Summary and outlook}
We have proved the existence of two distinct mass gaps in pure SU(2) Wilson lattice gauge theory on $\mathbb R^2\times T^2$ with magnetic 't Hooft flux. The twist removes the compact adjoint zero modes and produces a Kaluza--Klein type energy scale. At fixed $N$, the nonperturbative gap is positive for sufficiently weak bare coupling, and $am_{\rm gap}$ tends to $\omega_0$ as $g_0\to0$. The lowest excitation is a torelon carrying nonzero electric flux. In the same limit, the neutral gap in lattice units approaches $2\omega_0$, but at nonzero weak coupling the neutral mass lies strictly below twice the interacting charged mass by the binding energy in Eq.~\eqref{main:mass}. The resulting glueball couples to magnetic plaquette operators and has its lowest energy at zero momentum. The binding, unlike the origin of the free gap, is a dynamical effect of the Yang--Mills interaction.

The singularity of the two-particle propagator in one spatial dimension turns the order-$g_0^2$ attraction into a binding energy of order $g_0^4/L$, with an explicit positive lower bound on the leading coefficient for every fixed $N$. The sign of the one-loop mass splitting selects the limiting coefficient when the one-loop coefficient is nonzero. While the weak-binding mechanism itself is familiar from quantum mechanics, we have established it directly in the Wilson gauge theory. We have controlled the irreducible kernel beyond the interacting two-particle threshold, identified the bound-state pole in gauge-invariant correlations, and excluded lower neutral energies at all momenta.

The constructed vacuum preserves both compact center symmetries, and fundamental Wilson loops in the noncompact plane obey an area-law bound that follows from the exact sum over the residual center signs. The leading attraction between torelons comes from the Yang--Mills tree interaction, and the proof of binding assumes no semiclassical vortex distribution. Thus the area-law bound and the leading attraction have different origins.

An important next step is to extend these results to the continuum at fixed physical torus size, where the bare coupling tends to zero while the renormalized coupling $g(L)$ is held fixed. As discussed in Sec.~\ref{sec:continuum}, this requires control of the ultraviolet limit and of the renormalized winding and plaquette correlations. The predicted binding energy of order $g(L)^4/L$ would be parametrically larger than the square root of the semiclassical string tension at weak renormalized coupling. The effect of center vortices on the binding remains to be determined. Whether the two-torelon bound state persists toward large volume and connects to an ordinary four-dimensional glueball is a further spectral question that adiabatic continuity of the vacuum does not settle.

Independent mathematical examination of the constructive arguments presented here and their formal verification in Lean would also be valuable directions for future work.

\begin{acknowledgments}
This work was partially supported by JSPS KAKENHI Grant No. 23K03425 and No. 22H05118.
The author thanks the graduate students in his research group at Kindai University for their participation in informal seminars on confinement and for many fruitful discussions.
\end{acknowledgments}

\section*{AI Use Disclosure}
The physical ideas, physical analysis and interpretation of the results in this work were developed by the author, while some of the mathematical proofs were developed with substantial assistance from OpenAI GPT-6.2 Astra. The author has reviewed all the arguments and takes full responsibility for the results and their mathematical justification. Independent verification by mathematicians and mathematical physicists, including formal verification in Lean, would be particularly welcome. AI tools were also used to prepare figures and polish the manuscript.

\section*{Data availability}
The supplementary files contain the exact rational Laurent-polynomial tree calculation, the one-loop interval quadrature with its error bounds, and finite-dimensional checks of the cut identities. The files also contain a script for evaluating the binding coefficients in Fig.~\ref{fig:bindingcoef} and Tables~\ref{tab:polsplit} and \ref{tab:lightspectrum}. The tree calculation includes the exceptional $N=2$ entries. The one-loop calculation provides the intervals used in Table~\ref{tab:polsplit}. It is not needed for the existence and mass formula of the glueball in Theorem~\ref{thm:binding}.

\appendix

\section{Gauge-fixed Haar measure and global bounds}\label{app:gauge}
We derive the Haar measure in the coordinates of Sec.~\ref{sec:coerc}. Null sets refer to product Haar measure, and also to the finite-volume Wilson measure, whose density is strictly positive and bounded.

On each compact spanning tree, take the root gauge transformation to be the identity and choose the other transformations recursively to set tree links to one. The change of variables from tree links to site frames is triangular, with each step a left or right Haar translation. Conditioned on the tree links, the change of the remaining compact links and the original links above the base edges is also a product of Haar translations. Thus integration of a gauge-invariant function reduces exactly to integration over the remaining links with independent normalized Haar measures. A root gauge transformation at each fiber remains.

With the base site fixed, abbreviate $W_\mu=W_\mu(\boldsymbol{x},(0,0))$ and write $W_3=a_0\mathbf 1_2+i\boldsymbol a\cdot\boldsymbol\sigma$, $W_4=b_0\mathbf 1_2+i\boldsymbol b\cdot\boldsymbol\sigma$. Except when $\boldsymbol a=0$ or $\boldsymbol b$ is parallel to $\boldsymbol a$, define
\begin{equation}
 \boldsymbol n_1=\boldsymbol a/|\boldsymbol a|,\quad
 \boldsymbol n_3=\frac{\boldsymbol b-(\boldsymbol b\cdot\boldsymbol n_1)\boldsymbol n_1}{|\boldsymbol b-(\boldsymbol b\cdot\boldsymbol n_1)\boldsymbol n_1|},\quad
 \boldsymbol n_2=\boldsymbol n_3\times\boldsymbol n_1.
\end{equation}
The rotation taking this right-handed frame to the standard one is measurable. Choose one of the two SU(2) matrices giving this rotation by a measurable rule, for example the one whose first nonzero quaternion component is positive. The excluded sets have Haar measure zero.

The pair of holonomies can be parametrized by the three angles and a rotation, whose distribution is Haar on SO(3) independently of the angles. In fact each holonomy has normalized radial angle density $(2/\pi)\sin^2\alpha$ and independent uniform axis, and the relative axis angle has density $\sin\theta/2$. Thus after the frame is removed the normalized angle measure is
\begin{equation}
 \frac{2}{\pi^2}\sin^2\alpha_3\sin^2\alpha_4\sin\theta\,d\alpha_3\,d\alpha_4\,d\theta.\label{anglemeasure}
\end{equation}
Conditioned on these holonomies and frames, all other links undergo left and right Haar translations (conjugation for compact links), so their joint measure is still a product. Gauge invariance removes the frame variables. Their choice of lift changes the residual signs at incident base edges by a center gauge transformation.

Use angle differences from $\pi/2$ and principal logarithms relative to the flat links for the remaining compact variables. The point $U=-\mathbf 1_2$, where the principal logarithm is ambiguous, has Haar measure zero. At the origin all these coordinates are smooth and the density is strictly positive. On an edge block define $\eta_e$ by \eqref{sign}. Simultaneous multiplication of all links in the block by $-1$ exchanges the two sign domains and preserves Haar. Hence the edge measure is the product of the uniform sign and normalized restricted Haar measure for $V_e$. For $q_e$ use the principal logarithms of $V_e(\boldsymbol{y})$. The origin is in the interior of the restricted domain. All coordinate blocks are bounded, and the logarithm norms satisfy $|\log U|\leq (\pi/2)|\mathbf 1_2-U|$ with our quaternion normalization.

In exponential coordinates $U=\exp(i\boldsymbol\theta_{\rm link}\cdot\boldsymbol\sigma)$, normalized Haar measure has density
\begin{equation}
 \frac{1}{2\pi^2}\left(\frac{\sin|\boldsymbol\theta_{\rm link}|}{|\boldsymbol\theta_{\rm link}|}\right)^2
\end{equation}
on $|\boldsymbol\theta_{\rm link}|<\pi$, with its continuous value at zero. Thus the density at the origin for a fiber is $(2/\pi^2)(2\pi^2)^{-(N^2-1)}$, and that for an edge is $2(2\pi^2)^{-N^2}$. The factor two on an edge accounts for the restriction to positive average trace. A fixed ball $|q_i|<1/4$ lies in the interior of both coordinate domains for every $N$. On this ball the logarithm of the density divided by its value at zero is bounded in absolute value by $c|q_i|^2$, with a numerical $c$. This follows by adding the bounds on $\log(\sin r/r)$ and the logarithms of the cosine factors in \eqref{anglemeasure}.

The changes of variables and all subsequent integral identities hold off the stated sets of Haar measure zero. The estimates in Sec.~\ref{sec:coerc} are uniform on this full-measure domain, even for configurations approaching its excluded points. Values on the null sets themselves do not affect any integral. In particular no uniform bound on derivatives of the gauge frame away from the flat connection is needed.


\begin{proof}[Proof of Lemma~\ref{lem:global}]
\textit{Compact fields.} On the fiber at $\boldsymbol{x}$, write $r_p=|\mathbf 1_2-b_pU_p|$, so $\sum_p r_p^2=2S_{\boldsymbol{x}}$. Suppress $\boldsymbol{x}$ on its link matrices and holonomies, writing $U_\mu(i,j)=U_\mu(\boldsymbol{x},(i,j))$ and $W_\mu(\boldsymbol{y})=W_\mu(\boldsymbol{x},\boldsymbol{y})$ for a specified compact starting site. Without a compact argument, $W_\mu$ denotes the root holonomy $W_\mu(\boldsymbol{x},(0,0))$. In tree gauge, for $i<N-1$ the compact plaquette is $U_{34}(i,j)=U_4(i+1,j)U_4(i,j)^\dagger$. By telescoping,
\begin{equation}
 |U_4(i,j)-U_4(0,j)|\leq\sum_{k<i}r_{34}(k,j).
\end{equation}
Here $U_4(0,j)=\mathbf 1_2$ for $j<N-1$ and $U_4(0,N-1)=W_4$. Write $W_3((0,j))=U_3(N-1,j)$. For $j<N-1$, the seam plaquette is $W_3((0,j)) W_3((0,j+1))^\dagger U_4(N-1,j)^\dagger$. Thus
\begin{equation}
 |W_3((0,j+1))-W_3((0,j))|\leq r_{34}(N-1,j)+|\mathbf 1_2-U_4(N-1,j)|,
\end{equation}
which implies $|W_3((0,j))-W_3|\leq\sum_p r_p$. The remaining corner plaquette has plaquette sign $b_p=-1$ and holonomy $W_3((0,N-1))W_4W_3^\dagger U_4(N-1,N-1)^\dagger$. Consequently
\begin{equation}
 |W_3W_4+W_4W_3|=|W_3W_4W_3^\dagger W_4^\dagger+\mathbf 1_2|\leq c\sum_p r_p\leq c N\sqrt{S_{\boldsymbol{x}}}.\label{commutatorbound}
\end{equation}
In this notation write $W_3=a_0\mathbf 1_2+i\boldsymbol a\cdot\boldsymbol\sigma$, $W_4=b_0\mathbf 1_2+i\boldsymbol b\cdot\boldsymbol\sigma$. Trace invariance applied to $W_3+W_4W_3W_4^\dagger$ and $W_4+W_3W_4W_3^\dagger$ gives $|a_0|+|b_0|\leq c|W_3W_4+W_4W_3|$. When $|W_3W_4+W_4W_3|$ is small, the scalar part of $W_3W_4+W_4W_3$ then gives $|\cos\theta|\leq c|W_3W_4+W_4W_3|$, since $|\boldsymbol a|,|\boldsymbol b|$ are bounded below.

The angle differences from $\pi/2$ are therefore bounded by $c|W_3W_4+W_4W_3|$. For larger $|W_3W_4+W_4W_3|$ the same inequality holds with a larger constant by boundedness of the angles.

In particular, if either Pauli vector has length at most $1/2$, then $|W_3W_4+W_4W_3|\geq\sqrt{3}$ by the trace bound $2|a_0|,2|b_0|\leq|W_3W_4+W_4W_3|$. If the two vectors are parallel, the holonomies commute and $|W_3W_4+W_4W_3|=2$. Thus the singular pairs cannot approach zero compact action at fixed $N$. More precisely, for a sufficiently small numerical $c>0$, $S_{\boldsymbol{x}}<c/N^2$ implies that both vectors have length bounded below and their relative angle is bounded away from $0$ and $\pi$. The estimates on the angles outside this region use only their bounded ranges, not derivatives of the root frame.

In the chosen frame the two basic holonomies and all seam links differ from their flat values by at most $cN\sqrt{S_{\boldsymbol{x}}}$. There are only $\mathcal O(N)$ seam links. For vertical links away from the seam, the first telescoping bound gives a smaller sum of squared errors. In each row $j<N-1$,
\begin{equation}
 \sum_i |U_4(i,j)-\mathbf 1_2|^2\leq N^2\sum_k r_{34}(k,j)^2 .
\end{equation}
The horizontal links away from their seam are tree links. Using the bound $|\log U|\leq(\pi/2)|\mathbf 1_2-U|$ for the principal logarithmic coordinates, and adding the squared angle deviations of $W_3,W_4$, we obtain \eqref{fibercoerc}.

\textit{Mixed fields.}
Let $e=(\boldsymbol{x},\boldsymbol{x}')$ be a base edge and $U_{\rm root}=U_e^{\rm gf}((0,0))$. The compact tree is the same on both fibers, and its links have been set to one. The mixed plaquette identity therefore bounds the difference of $U_e^{\rm gf}$ at the two ends of a compact tree link by the mixed plaquette chord at that link. The tree path from the root to any compact site $\boldsymbol{y}$ has at most $2(N-1)$ steps. Telescoping and using the Cauchy--Schwarz inequality along the path gives
\begin{equation}
 \sum_{\boldsymbol{y}} |U_e^{\rm gf}(\boldsymbol{y})-U_{\rm root}|^2\leq c N^3 S_e.\label{mixdiff}
\end{equation}
To bound $U_{\rm root}$ itself, use the two closed paths based at the root, one along each compact direction. The mixed plaquettes along these paths give
\begin{equation}
 |W_3(\boldsymbol{x}) U_{\rm root}-U_{\rm root} W_3(\boldsymbol{x}')|+|W_4(\boldsymbol{x}) U_{\rm root}-U_{\rm root} W_4(\boldsymbol{x}')|
 \leq c\sqrt{N S_e}.
\end{equation}
For example, along the first path, one transports $U_e^{\rm gf}$ with the compact links on both fibers. For a compact step $\boldsymbol y\to\boldsymbol y+\hat\nu$, the norm of the difference between the two products $U_\nu(\boldsymbol x,\boldsymbol y)U_e^{\rm gf}(\boldsymbol y+\hat\nu)$ and $U_e^{\rm gf}(\boldsymbol y)U_\nu(\boldsymbol x',\boldsymbol y)$ equals the norm of $\mathbf1_2-U_{\mu\nu}(\boldsymbol x,\boldsymbol y)$, where $\mu$ is the base edge direction (use the corresponding orientation for a reversed step). After one turn the accumulated error is the difference of the two holonomy transports. Multiplication by unit quaternions preserves the norm, so the same telescoping estimate applies on the whole path.

From the compact-field bounds above, $|W_3(\boldsymbol{x})-W_3^{(0)}|+|W_4(\boldsymbol{x})-W_4^{(0)}|\leq c N\sqrt{S_{\boldsymbol{x}}}$, and similarly at $\boldsymbol{x}'$. Hence
\begin{equation}
 |[W_3^{(0)},U_{\rm root}]|+|[W_4^{(0)},U_{\rm root}]|\leq c\left[\sqrt{N S_e}+N\sqrt{S_{\boldsymbol{x}}+S_{\boldsymbol{x}'}}\right].
\end{equation}
Write $U_{\rm root}=w_0 \mathbf 1_2+i\boldsymbol w\cdot\boldsymbol\sigma$. Since $W_3^{(0)}=i\sigma_1$ and $W_4^{(0)}=i\sigma_3$, the sum of the squares of the two commutator norms is at least $4|\boldsymbol w|^2$. Also
\begin{equation}
 \min_{s=\pm1}|U_{\rm root}-s \mathbf 1_2|^2=2(1-|w_0|)\leq2|\boldsymbol w|^2.
\end{equation}
Choose a sign that minimizes this root distance and use it at every compact site in \eqref{mixdiff}. The sign in \eqref{sign} minimizes the total squared distance, and can only improve the resulting bound. The logarithm bound and the triangle inequality give $|q_e|^2\leq c[\sum_{\boldsymbol{y}} |U_e^{\rm gf}(\boldsymbol{y})-U_{\rm root}|^2+N^2\min_{s=\pm1}|U_{\rm root}-s\mathbf 1_2|^2]$. Inserting the bounds above gives \eqref{edgecoerc}. The two root holonomies avoid the additional factor $N^2$ that would arise from estimating the errors in all compact links by a Poincar\'e inequality.
\end{proof}


The power $N^4$ in \eqref{edgecoerc} cannot in general be replaced by $N^2$ with a size-independent constant. To see this, consider identical Abelian connections on the two fibers at $\boldsymbol{x}$ and $\boldsymbol{x}'$ of the base edge $e=(\boldsymbol{x},\boldsymbol{x}')$. Choose fixed angles $\alpha_{3,0},\alpha_{4,0}$ in $(0,\pi)$. In tree gauge, writing $\boldsymbol y=(y_3,y_4)$ and suppressing the base coordinate, take
\begin{align}
 U_3(y_3,y_4)&=\mathbf 1_2\quad(y_3<N-1), & U_3(N-1,y_4)&=e^{i(\alpha_{3,0}-\pi y_4/N)\sigma_3},\\
 U_4(y_3,y_4)&=e^{i((\pi/N^2)y_3+\alpha_{4,0}\delta_{y_4,N-1})\sigma_3}.
\end{align}
Each signed compact plaquette $b_pU_p$ equals $e^{i\pi\sigma_3/N^2}$, including the corner with $b_p=-1$. Consequently
\begin{equation}
 S_{\boldsymbol{x}}=S_{\boldsymbol{x}'}=N^2[1-\cos(\pi/N^2)]\leq \frac{\pi^2}{2N^2}.
\end{equation}
Take $U_e^{\rm gf}(\boldsymbol{y})=e^{i\pi\sigma_3/3}$ for all $\boldsymbol{y}$. Every mixed plaquette is one because the two connections are identical and commute with $U_e^{\rm gf}$. The trace of $U_e^{\rm gf}$ is positive, so $|q_e|^2=N^2\pi^2/9$. These configurations have parallel holonomy axes, where the root frame is degenerate. They can be approached by identical fibers with nonparallel axes, for instance by changing $W_4$ slightly on both fibers. The action is continuous, and the common frame conjugation preserves $|q_e|$. At every fixed $N$ one can make the change arbitrarily small. Around the perturbed pair the frame and sign can be chosen continuously, so the obstruction is not confined to a set of measure zero.

The ratio of $|q_e|^2$ to $S_e+S_{\boldsymbol{x}}+S_{\boldsymbol{x}'}$ is thus of order $N^4$. The example can also be placed on an entire base rectangle by using identical fibers, the same $U_e^{\rm gf}$ on all edges in direction 1, and the identity on edges in direction 2. Then the base plaquette energy is zero. This example rules out a uniform $N^{-2}$ coefficient in the global quadratic splitting with these unweighted block coordinates. It does not contradict the free compact eigenvalue $4\sin^2(\pi/(2N))$ of order $N^{-2}$, which describes small fluctuations about the isolated flat connection. A stronger global estimate would require a different choice of variables, norm, or treatment of configurations with nearly commuting holonomies.

\section{Connected-family summation}
\label{app:trees}

We use the following rooted-tree bound for the overlap components and the connected polymer clusters. For this counting argument let each label $\mathcal P$ have a nonempty finite support $S_{\mathcal P}$ and a nonnegative weight $z(\mathcal P)$. The labels may represent elementary factors or polymers. Two labels overlap when their supports intersect. Suppose
\begin{equation}
 \sup_u\sum_{{\mathcal P}:u\in S_{\mathcal P}}z({\mathcal P})e^{|S_{\mathcal P}|}\leq1.\label{abstractrootnorm}
\end{equation}
Define the increasing sequence of rooted-tree sums, starting with a single root and adding up to $j$ generations of children,
\begin{equation}
 t_{\mathcal P}^{(0)}=z({\mathcal P}),\qquad
 t_{\mathcal P}^{(j+1)}=z({\mathcal P})\exp\left(\sum_{\mathcal P':S_{\mathcal P'}\cap S_{\mathcal P}\ne\varnothing}t_{\mathcal P'}^{(j)}\right).
 \label{rootrecursion}
\end{equation}
This sums rooted trees of depth at most $j+1$ with repeated labels allowed. For a tree with $k$ vertices and a fixed root label, the coefficient is $1/(k-1)!$ in the sum over labeled nonroot vertices. Indeed, partitioning the $k-1$ indices among the child subtrees gives the multinomial coefficient which, after division by $(k-1)!$, leaves the coefficients of the subtrees and the inverse factorial of the number of children. This is the exponential in \eqref{rootrecursion}. The induction bound $t_{\mathcal P}^{(j)}\leq z({\mathcal P})e^{|S_{\mathcal P}|}$ follows from \eqref{abstractrootnorm}, since the sum over $\mathcal P'$ in the exponent is at most $|S_{\mathcal P}|$. By monotone convergence, the same bound holds for the sum over all finite rooted trees.

First apply this result to connected families of distinct elementary labels $\alpha$, with nonempty supports $S_\alpha$ and weights $w_\alpha\geq0$. Write $S_{\mathcal P}=\bigcup_{\alpha\in {\mathcal P}}S_\alpha$. If $s\geq1$ and
\begin{equation}
 \sup_u\sum_{\alpha:u\in S_\alpha}e^{s|S_\alpha|}w_\alpha\leq1,
\end{equation}
then
\begin{equation}
 \sup_u\sum_{{\mathcal P}:u\in S_{\mathcal P}}e^{(s-1)|S_{\mathcal P}|}\prod_{\alpha\in {\mathcal P}}w_\alpha
 \leq\sup_u\sum_{\alpha:u\in S_\alpha}e^{s|S_\alpha|}w_\alpha.
 \label{generalfamily}
\end{equation}
To see this, set $z(\alpha)=e^{(s-1)|S_\alpha|}w_\alpha$ in \eqref{rootrecursion}. Every connected family admits a spanning tree, rooted at one of its labels containing $u$. Each tree on a fixed set of distinct labels with a fixed root is counted once, since its $(k-1)!$ assignments of nonroot indices cancel the coefficient. Repeated labels only increase the bound. Finally $|S_{\mathcal P}|\leq\sum_{\alpha\in {\mathcal P}}|S_\alpha|$. Summing over the roots gives \eqref{generalfamily}. Restrictions on the families can only reduce the sum. This applies to the supports in field components of the elementary factors.


Next consider the connected-graph coefficients in \eqref{logcluster}. Under the same hypothesis \eqref{abstractrootnorm},
\begin{equation}
 \sum_{k\geq1}\frac1{k!}\sum_{\mathcal P_1,\ldots,\mathcal P_k}^{\prime}
 |\Phi_{\rm conn}({\mathcal P}_1,\ldots,{\mathcal P}_k)|\prod_{j=1}^k z({\mathcal P}_j)\leq1.\label{abstractrootbound}
\end{equation}
As in Eq.~\eqref{sharpclusterbound}, the prime restricts the tuple to $u\in\bigcup_j S_{\mathcal P_j}$. This bound applies to polymers with intersecting supports forbidden in the partition function. The proof below keeps repeated occurrences of the same label in the logarithm.

For $k=1$ the coefficient is one. For $k>1$, order the edges of the incompatibility graph on the $k$ occurrences. A spanning tree connects all $k$ vertices without cycles. The edge ordering is auxiliary and serves only to select a unique minimum spanning tree for each connected subgraph. Assign each connected spanning subgraph to its minimum spanning tree in this ordering. For a given tree, its class consists of the tree together with any subset of the nontree edges that are higher in the ordering than every edge of the corresponding tree path. This follows directly from the minimum spanning tree algorithm. The alternating sum in each class is zero or has absolute value one. Hence $|\Phi_{\rm conn}|$ is bounded by the number of spanning trees. Repeated polymer labels cause no change, since the graph is on occurrences.

Marking an occurrence whose support contains $u$ bounds the sum in \eqref{abstractrootbound} by the rooted-tree sum with coefficient $1/(k-1)!$. By \eqref{rootrecursion} this is at most $\sum_{{\mathcal P}:u\in S_{\mathcal P}}z({\mathcal P})e^{|S_{\mathcal P}|}\leq1$. For \eqref{sharpclusterbound} take $S_{\mathcal R}$ and $z({\mathcal R})=|w_{\mathcal R}|e^{\ell_{\mathcal R}}$. The hypothesis follows from \eqref{sharppolynorm}.

The identity \eqref{logcluster} follows formally by expanding the pairwise compatibility factors and grouping the resulting graphs into connected components. To justify it, first use a finite set of polymers and multiply each activity by a common parameter $z$. The tree bound gives absolute convergence for $|z|\leq1$. Exponentiating the connected series reproduces the partition function near zero, and hence throughout the disc by analyticity and at its boundary by convergence. The absolute sums also permit the limit of increasing finite polymer sets. In a finite rectangle the total logarithm is bounded by summing \eqref{abstractrootbound} over its field coordinates, and the activities are absolutely summable. This justifies the logarithm branch and source differentiations of Sec.~\ref{sec:sharpcov}.

\section{Tree summation for the exact covariance}\label{app:sharpcount}
We prove \eqref{sharppolynorm}. The symbols ${\mathcal P},S_{\mathcal P},w_0({\mathcal P})$ and $C^{\rm w}_{uv}$ refer to Sec.~\ref{sec:sharpcov}. All weights in this proof are nonnegative. Fix a component ${\mathcal P}$ and root a tree of components at ${\mathcal P}$. The original tree has pairwise disjoint supports in field components. Each real field component in the tree belongs to exactly one component. After choosing a root, every other component has precisely one edge toward its parent (the incoming edge). The factorial of a derivative order at a single field component can consequently be assigned entirely to the vertex that contains that coordinate. For an upper bound allow repeated components and drop the disjointness restriction.

In this proof the quantities with symbol $T_{\mathcal P}$ are rooted tree sums, unrelated to the transfer operator. For trees of depth at most $j$, let $T_{\mathcal P}^{(j)}$ bound the sum of the weights on the right-hand side of \eqref{weightedtree}, including the root. Let $T_{{\mathcal P},v}^{(j)}$, for $v\in S_{\mathcal P}$, be the corresponding bound with one additional incoming edge ending at $v$. Its covariance factor is not included, but the factorial at $v$ counts the incoming end. Start both iterations at $w_0({\mathcal P})$ for $j=0$.

For a real field component $u\in S_{\mathcal P}$, the weighted sum over one child attached there is bounded by
\begin{equation}
 X_u^{(j)}=\sum_{v}C^{\rm w}_{uv}\sum_{{\mathcal P}':v\in S_{{\mathcal P}'}}T_{{\mathcal P}',v}^{(j)}.\label{childsum}
\end{equation}
Suppose there are $k$ children attached at $u$. At a coordinate other than the incoming endpoint, the derivative factorial is $k!$. For distinct children there are $k!$ orderings, so an unordered child set carrying the weight $k!$ has the same total weight as all ordered lists of those children with weight one. Allowing repetitions in the ordered lists then gives an upper bound. Thus the sum over the children at $u$ is bounded by $\sum_{k\geq0}(X_u^{(j)})^k=(1-X_u^{(j)})^{-1}$.

If there is one incoming end at $v$, the factorial at $v$ is $(k+1)!$, giving instead $\sum_{k\geq0}(k+1)(X_v^{(j)})^k=(1-X_v^{(j)})^{-2}$. This argument is made for each endpoint component, not for the whole support of the component at once. Every original rooted tree occurs with its correct weight in the resulting absolute bound before the disjointness restriction is dropped. We can therefore use the recursions
\begin{align}
 T_{\mathcal P}^{(j+1)}&=w_0({\mathcal P})\prod_{u\in S_{\mathcal P}}(1-X_u^{(j)})^{-1},\\
 T_{{\mathcal P},v}^{(j+1)}&=w_0({\mathcal P})(1-X_v^{(j)})^{-1}
 \prod_{u\in S_{\mathcal P}}(1-X_u^{(j)})^{-1}.\label{childrecursion}
\end{align}
If $T_{{\mathcal P},v}^{(j)}\leq w_0({\mathcal P})e^{|S_{\mathcal P}|}$ for all ${\mathcal P},v$, then \eqref{overlapepsilon} and \eqref{edgeweight} give $X_u^{(j)}\leq \|C^{\rm w}\|_{\rm row}\delta_{\rm cl}\leq1/4$.

Both expressions in \eqref{childrecursion} are then at most $w_0({\mathcal P})(4/3)^{|S_{\mathcal P}|+1}\leq w_0({\mathcal P})e^{|S_{\mathcal P}|}$, since $|S_{\mathcal P}|\geq1$. The initial values satisfy the bound, so it holds for every $j$. Monotone convergence bounds the sum of all finite rooted trees. A tree polymer containing a given real field component $u$ has a unique component containing $u$. Summing these possible roots gives at most $\sum_{{\mathcal P}:u\in S_{\mathcal P}}w_0({\mathcal P})e^{|S_{\mathcal P}|}\leq\delta_{\rm cl}$. Equation \eqref{weightedtree} now proves \eqref{sharppolynorm}.

For the estimate of \eqref{overlapepsilon}, apply \eqref{generalfamily} with $s=1$ to supports in field components and elementary weights
\[
 w_\alpha e^{(\log c_{\rm G}+3)|S_\alpha|+\ell_\alpha}.
\]
These weights already include the factor $e^{|S_{\mathcal P}|}$ since $|S_{\mathcal P}|\leq\sum_{\alpha\in {\mathcal P}}|S_\alpha|$. Equation \eqref{generalfamily} adds one more unit to the exponent, provided the elementary sum below is at most one. It gives
\begin{equation}
 \delta_{\rm cl}\leq\sup_u\sum_{\alpha:u\in S_\alpha}w_\alpha
 e^{(\log c_{\rm G}+4)|S_\alpha|+\ell_\alpha}.
\end{equation}
The elementary unmarked sum tends to zero at fixed $N$ by Eq.~\eqref{elementary}. The required smallness threshold also depends on the chosen covariance rates, whose row-sum bound is not uniform at $\kappa=\omega_0$. The marked contribution can be made arbitrarily small by reducing the bounds on the source parameters. This verifies the smallness assumptions in the tree summation without a separate restriction on the number of coordinates in a component.


\section{Technical estimates for the convergent expansion}\label{app:expdetails}
We prove the covariance and Gaussian integral estimates of Sec.~\ref{sec:vacuum} first. The last subsection establishes the common coefficient bounds of Lemma~\ref{lem:absolutecoeff} for the connected expansion and its source derivatives.

\subsection{Center symmetry and covariance decay}
\begin{proof}[Proof of Lemma~\ref{lem:centercharacters}]
Multiplication of the links crossing the 3 seam by $-1$ leaves the compact tree links unchanged. Conjugation by $W_4^{(0)}=i\sigma_3$ then restores the root frame. In the angle variables it sends $(\alpha_3(\boldsymbol{x}),\alpha_4(\boldsymbol{x}),\theta(\boldsymbol{x}))$ to $(\pi-\alpha_3(\boldsymbol{x}),\alpha_4(\boldsymbol{x}),\pi-\theta(\boldsymbol{x}))$. The 4 seam transformation followed by conjugation by $W_3^{(0)}=i\sigma_1$ sends the angles to $(\alpha_3(\boldsymbol{x}),\pi-\alpha_4(\boldsymbol{x}),\pi-\theta(\boldsymbol{x}))$. Hence all three angle displacements have nontrivial characters. For every other compact link the seam sign and the conjugation together leave its flat value $U^{(0)}$ invariant. The transformed relative matrix $U(U^{(0)})^\dagger$ is therefore just the conjugate of the original relative matrix by $W_4^{(0)}$ or $W_3^{(0)}$. Its principal logarithm transforms in the adjoint representation, whose three Pauli components have sign pairs $(-,+),(-,-),(+,-)$.

For a base edge the two endpoint frames are changed by the same conjugating matrix, up to their independent center lifts. The latter multiply every $U_e^{\rm gf}(\boldsymbol{y})$ by one common sign. This sign also multiplies $\eta_e$ in Eq.~\eqref{sign} and cancels in $V_e(\boldsymbol{y})$. The logarithms of the base-edge representatives consequently transform by the same adjoint rotations. The action terms in Eq.~\eqref{allocation}, the center-summed plaquette potential and the Haar densities are invariant. The norms of the blocks are unchanged, so the cutoff, the large-field components and all selection conditions are invariant separately. The Hessians at zero have the same symmetry, as does the covariance $C$. This proves the assertion, apart from the null sets of the coordinate construction, which have no effect on the integrals.
\end{proof}

\begin{proof}[Proof of Lemma~\ref{lem:covariance}]
For the operators and the linear map defined in Sec.~\ref{sec:sharpcov}, $d_1d_0=0$. The tree gauge uses only one compact fiber, and a base edge uses only its two adjacent fibers. Hence $L_{\rm gf}$ has bounded range and bounded absolute row and column sums at fixed $N$. Its kernel consists exactly of the infinitesimal gauge variations $d_0\xi$. Indeed, after the tree equations the only remaining gauge parameter is the root value on each fiber. Preserving the first holonomy axis forces this value along $\sigma_1$, and preserving the second holonomy plane forces it to vanish.

Conversely the tree equations followed by these three independent root conditions bring any linear field to the slice. Thus $L_{\rm gf}$ maps the subspace $d_0^\dagger A=0$ bijectively to $\phi$. On this subspace the free action is $(A,\Delta_1 A)/2$, which becomes $\phi^{\mathrm{T}}K\phi/2$. The constant Jacobian cancels in normalized Gaussian expectations. Since $\Delta_1$ preserves this subspace and $L_{\rm gf}d_0=0$, the covariance is Eq.~\eqref{exactcovrep}.

To prove the bound, use the heat-kernel representation $\Delta_1^{-1}=\int_0^\infty e^{-t\Delta_1}dt$. The link Laplacian is a sum of one-dimensional Laplacians, with the edge Laplacian in the link direction and the site Laplacian in the other directions. Indeed, the mixed terms in $d_1^\dagger d_1+d_0d_0^\dagger$ cancel because differences and their adjoints on distinct factors of the product lattice commute.

On an open base interval, the site Laplacian is the graph Laplacian with degree one at the endpoints. The edge Laplacian has diagonal entries two and off-diagonal entries minus one between adjacent edges. In each color, the two compact factors have scalar periodic or antiperiodic boundary conditions. The spectrum of their sum is bounded below by $4\sin^2(\pi/(2N))=2(\cosh\omega_0-1)$, for every link direction. This also proves invertibility of $\Delta_1$ as used in Eq.~\eqref{exactcovrep}.

The compact heat kernel has absolute row sums at most $c\exp[-2t(\cosh\omega_0-1)]$ by its finite-dimensional spectral bound and Cauchy--Schwarz. The base site and edge heat kernels describe, respectively, a reflecting walk and a walk killed at the exterior neighbors. Both are nonnegative with row sums at most one. For either kernel $p_t(i,j)$ in direction 1,
\begin{equation}
 \sum_j e^{\kappa|i-j|}p_t(i,j)\leq 2e^{2t(\cosh\kappa-1)}.\label{heatbound}
\end{equation}
Indeed the infinite-line walk generator multiplies $\cosh[\kappa(j-i)]$ by $2(\cosh\kappa-1)$. Reflection omits the nonnegative outward difference, and killing replaces a positive exterior value by zero. Thus the generator on either interval is bounded above by the infinite-line generator on this function, also on a single-site interval. Positivity and the resulting differential inequality bound its heat-kernel average at $i$ by $e^{2t(\cosh\kappa-1)}$. Now use $e^{\kappa|j-i|}\leq2\cosh[\kappa(j-i)]$.

Apply \eqref{heatbound} to both base directions with rates $\kappa,\zeta$ and multiply by the compact heat-kernel bound. The resulting time integral is bounded by
\[
 \frac{c}{2(1+\cosh\omega_0-\cosh\kappa-\cosh\zeta)}
\]
whenever the denominator is positive.

At $\zeta=0$ this gives the bound in \eqref{covratedenom}. Since $L_{\rm gf}$ in Eq.~\eqref{exactcovrep} has finite range, its weighted row and column sums are bounded uniformly for $0\leq\kappa\leq\omega_0$. This proves Eq.~\eqref{covratedenom}, including at the open boundaries.
\end{proof}

\subsection{Exact selection and forest interpolation}
The exact selection identity in Sec.~\ref{sec:commonchoices} can be checked directly. Write $f_\alpha$ for the factor of an original label. For fixed $\mathcal D$, its connected large-field components are uniquely determined by the interaction graph. In the sum over allowed selections with these components, each of the other allowed factors may be present or absent independently. Their sums restore $\chi_i J_i$ and $e^{-R_A}$ in the density for $\mathcal D$ in Sec.~\ref{sec:commonchoices}, since the factors $\chi_i$ restrict every required block. Conversely every allowed selection has exactly this union $\mathcal D$, with the chosen large-field components equal to its connected components. Hence the sum of $\prod_{\alpha\in I} f_\alpha$ over allowed selections $I$ equals the original density relative to the Gaussian measure pointwise, including outside the coordinate domain of the group variables. No potential is counted twice. This proves the selection identity before any Gaussian integration.

Not every point of the interpolation cube gives a positive covariance. The forest points form a compact set, including the all-one point. The strict bounds below give smooth Gaussian integrals in a neighborhood of that set. For a fixed selection, choose open neighborhoods of the compact set with closure inside the region of smooth Gaussian integration. A smooth function supported in the larger neighborhood and equal to one on the smaller one, multiplied by $\mathcal G$ and extended by zero, defines a smooth function on the cube. Its value with every $s_{jl}=1$ and all mixed derivatives at the forest points agree with those of $\mathcal G$. Applying the forest formula to this extension gives Eq.~\eqref{forestidentity}. No bound on covariances at other points of the cube is needed.

\subsection{Compensated Gaussian integrals and complex cuts}\label{app:complexcuts}
We prove Lemmas~\ref{lem:interpolated} and \ref{lem:complexcuts} together. All matrices in this proof act on the selected support in field components $S$, unless the full covariance is explicitly indicated. The removed Hessians are supported in $S$, each within one overlap component. By a Gaussian margin we mean a strictly positive lower bound on the quadratic form remaining in the exponent after the large-field compensation. This bound is needed for the integrals and their density derivatives. Since $K-Q_{\mathcal D}\geq\lambda_0 I$ and $K\leq\lambda_1 I$,
\begin{equation}
 \|Q_{\mathcal D}^{1/2} C_S Q_{\mathcal D}^{1/2}\|\leq 1-\lambda_0/\lambda_1 .\label{fullmargin}
\end{equation}
Indeed, $K^{-1/2}Q_{\mathcal D}K^{-1/2}\leq I-\lambda_0 K^{-1}$, and its nonzero eigenvalues agree with those of $Q_{\mathcal D}^{1/2} C_S Q_{\mathcal D}^{1/2}$. Consider a forest point and remove all long crossings of the full coefficient. At every height in the forest construction, the real covariance is a direct sum on the common refinement of the forest groups and long-cut regions.

Each removed Hessian, including those of large-field components, lies in one block of this partition. Its square root commutes with the block projections. Thus \eqref{fullmargin} holds for each restriction and for their average $C_{\rm cut}$. With no long cuts this is $C_s$ of Sec.~\ref{sec:sharpcov}. Also $\lambda_1^{-1} I\leq C_{\rm cut}\leq\lambda_0^{-1} I$ by the same restriction and averaging argument.

Enlarge $C_{\rm cut}$ to $C'_{\rm cut}=C_{\rm cut}+\lambda_0 I/(2\lambda_1^2)$. Because $\|Q_{\mathcal D}\|\leq\lambda_1$, we have
\begin{equation}
 \|Q_{\mathcal D}^{1/2}C'_{\rm cut} Q_{\mathcal D}^{1/2}\|\leq 1-\frac{\lambda_0}{2\lambda_1}.\label{inflatedmargin}
\end{equation}
The same bound holds with the square roots on $C'_{\rm cut}$, by equality of the nonzero eigenvalues. Since $C'_{\rm cut}\leq 2\lambda_0^{-1}I$, this proves $(C'_{\rm cut})^{-1}-Q_{\mathcal D}\geq c_0 I$ with $c_0=\lambda_0^2/(4\lambda_1)$. In particular, this margin does not deteriorate with the number of large blocks. No restriction of $K$ is inverted to obtain it.

Restore the complex long-cut parameters, retaining the forest multipliers, to obtain $C_{\vartheta}$. The operations commute entry by entry. A changed entry crosses at least one long gap. In either direction the sum of its crossed gap lengths does not exceed the separation in that direction. The forest multiplier is bounded by one. Using the covariance row sum at the larger rates $(\kappa',\zeta')$ gives
\begin{equation}
 \|C_{\vartheta}-C_{\rm cut}\|\leq \sup_u\sum_v |(C_{\vartheta}-C_{\rm cut})_{uv}|
 \leq c'\left(e^{-(\kappa'-\kappa)\ell_0}+e^{-(\zeta'-\zeta)\ell_0}\right).
 \label{perturb}
\end{equation}
The first inequality follows from the Schur bound, which estimates the operator norm by the geometric mean of the maximum absolute row and column sums. These two maxima coincide for a symmetric matrix. The perturbation bound in Eq.~\eqref{perturb} also holds on all marginals with the cuts of the full coefficient retained, without a factor counting the number of cuts. To obtain a neighborhood of the closed discs, use intermediate disc rates strictly between $(\kappa,\zeta)$ and $(\kappa',\zeta')$ in this estimate.

For the density derivative bound, spectral calculus gives
\[
 C_{\rm cut}^{-1}-(C'_{\rm cut})^{-1}\geq
 \frac{\lambda_0^3}{2\lambda_1^2+\lambda_0^2}I.
\]
Choose $\ell_0$ so that $\lambda_1\|C_{\vartheta}-C_{\rm cut}\|\leq1/2$ and $2\lambda_1^2\|C_{\vartheta}-C_{\rm cut}\|$ is less than half this positive constant. The inverse series gives
\[
 \operatorname{Re}C_{\vartheta}^{-1}\geq(C'_{\rm cut})^{-1}+cI,
 \qquad \|C_{\vartheta}^{-1}\|\leq2\lambda_1.
\]
This proves \eqref{complexmargin} on real vectors.

The trace-log series fixes the determinant branch since $\|C_{\rm cut}^{-1/2}C_{\vartheta}C_{\rm cut}^{-1/2}-I\|\leq1/2$. The determinant ratio is bounded by a constant to the power $|S|$, and both it and the density factor over disconnected forest trees.

For complex coordinate shifts in unit discs, including a bounded mean, the absolute density increases by at most $\exp(c\sqrt{|S|}\,|\phi|+c|S|)$. The positive inverse margin absorbs the linear term by Young's inequality with an additional factor $e^{c'|S|}$. Cauchy's formula then gives \eqref{density} for arbitrary derivative orders. Without long cuts it gives
\begin{equation}
 \left|\prod_{u\in S}\partial_{\phi_u}^{k_u}g_{C_s}(\phi)\right|
 \leq c_{\rm G}^{|S|}\prod_{u\in S}k_u!\;g_{C_s+\lambda_0 I/(2\lambda_1^2)}(\phi).
 \label{multideriv}
\end{equation}

The strict margins justify the smooth extension at the forest points constructed above. Holomorphy in the cut variables follows instead from the Gaussian integrals on the enlarged discs.

\textit{Product of local factors.} In an allowed elementary selection, the product of large-field factors contains the compensation $\exp(\phi^{\mathrm{T}}Q_{\mathcal D}\phi/2)$ exactly once for each removed Hessian. For a subproduct, $\mathcal D$ is the union of its selected large-field components. The exact potentials are nonnegative and the Haar ratios are bounded, including for the prescribed extension. Hence this exponential is the only quadratic growth from large-field factors before the cutoff tails are estimated. Every large block and every cutoff correction supplies the indicator of $|\phi_i|>r_\beta$. They occur on distinct blocks. Use $1-\chi_i\leq e^{-\delta r_\beta^2}e^{\delta|\phi_i|^2}$.

The small-field potential and Haar corrections are bounded by $c|\varepsilon|(1+|\phi_{\mathcal I_A}|^3)$ and $c\varepsilon^2(1+|\phi_i|^2)$ respectively, with the latter following from the even Haar density.

Their polynomial factors can be bounded by a constant times an arbitrarily small quadratic exponential on each support. Each coordinate lies in a bounded number of these supports, controlling the sum of the exponents. Thus, for any fixed $0<\delta<c_0/16$ (decreasing the individual polynomial exponents if needed), the product obeys a bound of the form
\begin{equation*}
 \left|\prod_{\alpha\ {\rm selected}} f_\alpha(\phi)\right|
 \leq e^{\phi^{\mathrm{T}}Q_{\mathcal D}\phi/2+4\delta|\phi|^2}
 \prod_{\alpha\ {\rm selected}} w_\alpha .
\end{equation*}
The four contributions to the exponent $4\delta|\phi|^2$ control the original cutoff tails, local polynomials, tails of Taylor errors and polynomial sources. The third is unused before Taylor expansion. Bounded sources require no quadratic exponent. Polynomial sources are treated in the next subsection.

The weights $w_\alpha$ can be chosen as $c|\varepsilon|$ for potential and Haar corrections, $ce^{-\delta r_\beta^2}$ for a cutoff correction, and $(ce^{-\delta r_\beta^2})^{|\mathcal C|}$ for a large-field component. A bounded marked factor $j_F F$ has weight $|j_F|\,\sup|F|$.

Since $8\delta<c_0/2$, the remaining inverse covariance in the integral against $g_{C'_{\rm cut}}$ is at least $c_0 I/2$. Direct integration of the quadratic upper bound gives at most
\[
 \left[\frac{2\lambda_1}{c_0}\right]^{|S|/2},
\]
using $(C'_{\rm cut})^{-1}\leq\lambda_1 I$. Together with the Cauchy estimate this gives \eqref{forestmajorant} for real forest points and its complex-cut version, after enlarging the per-coordinate constants.

The covariance derivatives insert the deformed covariance entries at their endpoints, each bounded by \eqref{edgeweight}. The determinant bound is included once per integral in the support exponent. This argument does not multiply separate Gaussian integrals for factors in the same component.

For a fixed coordinate $u$, there are at most $c^k$ connected sets of $k$ large blocks with full support containing $u$. Indeed a large block must lie a bounded distance from $u$, and a depth-first walk of length $2(k-1)$ in the bounded-degree interaction graph enumerates a spanning tree of each set. Their supports in field components have size at most $c k$, with $N$ fixed. The large-field part of \eqref{elementary} is therefore bounded by a geometric series in $c e^{-\delta r_\beta^2}$, with an additional fixed exponential support weight.

Increasing the coefficient of $\log\beta$ in $r_\beta^2$ makes this and the cutoff sum smaller than any specified fixed power of $|\varepsilon|$. Each coordinate lies in a bounded number of ordinary local label supports. These facts prove \eqref{elementary} and complete the simultaneous Gaussian and local-factor estimates.

\subsection{Source marks and absolute coefficient estimates}
We now sum the bounds obtained above with a common covariance bound, independent of the cuts chosen for each coefficient. The forest identity and the tree estimates for mutually disjoint polymers are used in the form derived in Sec.~\ref{sec:sharpcov} and Appendices~\ref{app:trees} and \ref{app:sharpcount} \cite{ForestAR,ForestBK,KP}. For each allowed overlap component ${\mathcal P}$ use the product of elementary bounds in (\ref{elementary}) with an additional arbitrary fixed support exponent. For each tree polymer ${\mathcal R}$ use the sum of the bounds
\begin{equation}
 \prod_{{\mathcal P}\in {\mathcal R}}\prod_{\alpha\in {\mathcal P}}w_\alpha e^{(h+\log c_2)|S_\alpha|}
 \prod_{(u,v)\in E({\mathcal R})}c_3^2 C^{\rm w}_{uv}\prod_{u\in S_{\mathcal R}}k_u! .
 \label{treebound}
\end{equation}
Use the uniform covariance bound $C^{\rm w}$ of \eqref{edgeweight} for free contractions and $c_3^2 C^{\rm w}$ for forest edges. Each tree bound depends only on its own labels and endpoints, not on the cuts of the full coefficient. The convergence condition for the tree sum uses $c_3^2\|C^{\rm w}\|_{\rm row}$. The corresponding common condition is Eq.~\eqref{rootcriterion}.

For a fixed finite list of source shapes, including all translates and separately labeled copies, let $n_{\rm src}$ bound the number of their enlarged source supports containing any real field component. A polynomial bound of fixed degree on the support of $F$ implies, for the reserved $\delta$,
\begin{equation}
 |j_F F(\phi)|\leq |j_F|c_{F,\delta}\exp\left(\frac{\delta}{n_{\rm src}}\sum_{u\in S_F}|\phi_u|^2\right).
\end{equation}
This also covers the global polynomial bounds of normalized winding and plaquette sources. The product of the selected source insertions is bounded by $\exp(\delta|\phi|^2)$ and the corresponding numerical weights $|j_F|c_{F,\delta}$. Each label appears once per integral.

An increase in the weight assigned to a fixed source support can always be offset by decreasing its source radius, after the unmarked coupling threshold is chosen. Repetitions in the logarithm or inverse products refer to separate integrals, so neither the quadratic compensation nor the number of source supports per coordinate increases in any one integral.

For a Taylor error outside its small-field domain, sum over the violated block cutoffs on its original support. Let $n_{\rm inc}$ bound the number of ordinary local labels whose full supports contain a given coordinate. Assign exponent $\delta/(2n_{\rm inc})$ to each such violation, using at most half of the third portion of the product bound. Each supplies the penalty $e^{-\delta r_\beta^2/(2n_{\rm inc})}$.

For the one- and two-source Taylor coefficients retain only terms of the specified source degrees before making the positive estimate. There are at most two source occurrences in any of their Gaussian integrals. Assign $\delta/4$ to each source cutoff violation, using the other half of the third portion. This gives the penalty $e^{-\delta r_\beta^2/4}$ independently of the number of translated source supports through a coordinate. Their polynomial growth is still controlled by the separate marked allocation $\delta/n_{\rm src}$.

The number of choices of violated blocks contributes only a support-dependent constant per error. These constants can be absorbed into the source radii. The positive counting sums can subsequently drop the restriction on the number of occurrences, since the product estimate has already been obtained for the terms of the desired source degree. Thus the cutoff coefficient needed for Taylor errors is fixed independently of the shapes of the one or two sources. For arbitrary bounded marks no source Taylor expansion is used.

\begin{proof}[Proof of Lemma~\ref{lem:absolutecoeff}]
For the proof use elementary weights $w_\alpha e^{(h+\log c_2+4)|S_\alpha|+\ell_\alpha}$. Equation~\eqref{generalfamily} with exponent two bounds the overlap sum with one unit of component support weight by the left side of \eqref{rootcriterion}. The rooted forest estimate then applies with edge bound $c_3^2 C^{\rm w}$, since its row sum times this overlap bound is below $1/4$. It bounds the sum of tree majorants with two units of support weight by the same elementary bound.

More explicitly, the four additional units in the elementary exponent supply the factors $e^{2|S_{\mathcal R}|}$ and $e^{2\sum_{\alpha\in\mathcal R}|S_\alpha|}$ in each tree majorant. The former suffices for the rooted Mayer estimate, and the latter multiplies over repeated occurrences in a cluster and bounds the required fixed-order mean derivatives using $\sup_{m\geq1}m^k e^{-m}<\infty$. The bound in Eq.~\eqref{rootcriterion} retains two additional units in the exponent of the support size.

Thus the sum of forest majorants multiplied by bounds on $|\Phi_{\rm conn}|$ is bounded independently of the cuts of the full coefficient. The alternating sum over connected graphs must be taken before the absolute value. The ordinary distance weights use $e^{\ell_\alpha}$ and the weighted covariance lines. The stronger cut weights are instead extracted from the collected coefficients by the maximum principle.

Use the common majorants \eqref{treebound} and the criterion \eqref{rootcriterion}. Retain the cuts of the full coefficient in every marginal. The elementary exponent includes the extra weight in the support size and the covariance bound is independent of the support of the full coefficient. This gives a positive bound $Z_{\mathcal R}$ on each tree-polymer integral, including endpoint assignments, with
\begin{equation}
 \sup_u\sum_{{\mathcal R}:u\in S_{\mathcal R}}Z_{\mathcal R}e^{2|S_{\mathcal R}|}\leq
 \begin{cases}c|\varepsilon| & \text{without sources},\\ c(|\varepsilon|+j_0) & \text{with source radii at most }j_0.\end{cases}
 \label{polybound}
\end{equation}
Here $j_0$ is a common source radius for the chosen shapes. The constant in the second line may depend on those shapes. Each coordinate lies in a bounded number of translated supports, allowing a volume-independent radius. Choose the elementary sums small enough for the tree and cluster estimates. Root the connected-graph bound at a polymer occurrence containing $u$. Choosing the root changes $1/k!$ to $1/(k-1)!$, and summing the descendants gives the exponential support factor on the right of
\begin{equation}
 \sum_{k\geq1}\frac1{k!}\sum_{\mathcal R_1,\ldots,\mathcal R_k}^{\prime}
 |\Phi_{\rm conn}({\mathcal R}_1,\ldots,{\mathcal R}_k)|\prod_i Z_{{\mathcal R}_i}
 \leq\sum_{{\mathcal R}:u\in S_{\mathcal R}}Z_{\mathcal R}e^{|S_{\mathcal R}|}.
 \label{mayer}
\end{equation}
The prime has the same meaning as in Eq.~\eqref{sharpclusterbound}. Repeated polymers are allowed, with separate Gaussian integrals. This absolute sum precedes the collection of terms with the same label monomial, but follows the alternating graph sum defining each $\Phi_{\rm conn}$.

For the assertion about interaction orders, multiply the unmarked weights by $\rho_{\rm w}/|\varepsilon|$, with $\rho_{\rm w}>0$ the fixed small rescaling parameter of Sec.~\ref{sec:neutralcut}. The same proof now gives a uniform constant instead of $c|\varepsilon|$ in the unmarked bound. Keep the source radii fixed and small enough for this increased bound. A term with $k$ unmarked occurrences acquires the factor $(\rho_{\rm w}/|\varepsilon|)^k$, counting repetitions. For terms with at least $k$ occurrences, returning to the original weights multiplies the increased bound by at most $(|\varepsilon|/\rho_{\rm w})^k$, for $|\varepsilon|\leq\rho_{\rm w}$. Source coefficients are selected in this positive sum and divided by the corresponding powers of the source radii, independently of the scaling of the unmarked weights. In particular the zero-interaction Gaussian source term is not assigned a factor of $\varepsilon$.
\end{proof}

\section{Inverse correlations, cut cancellations and Taylor bounds}\label{app:cutdetails}
This appendix justifies the inverse expansions and the cut cancellations of Sec.~\ref{main:kernel}. The final subsection controls the Taylor remainders and the local correction from conditional center averages, as used in Proposition~\ref{thm:kernel}.

\subsection{Inverse correlations and cut identities}
The inverse series require two facts. Each coefficient must be holomorphic on its own cut discs, and the sum of absolute bounds must converge uniformly in volume. We establish them in this order.

At zero unmarked labels, $\mathcal Z$ without sources is one for every Gaussian mean. Hence $\mathcal U_2=\mathcal U_4=0$ there. Every nonidentity term of the Neumann series containing these tensors uses at least one label occurrence. A coefficient of total label degree $m$ consequently involves only finitely many inverse factors and partitions of its labels. Its derivative indices belong to the selected full supports, and contracted indices either join these supports by free lines or are identified by identity maps. The coefficient is therefore a finite sum on the marginal of the full support. Lemma~\ref{lem:complexcuts} gives holomorphy on a neighborhood of its closed cut discs.

To bound the sum of these coefficients, use the positive majorants of Sec.~\ref{sec:neutralcut}. In an inverse product the support sizes, counted with label multiplicities, add even when the supports overlap. Thus the factor $e^{h n_{\rm supp}}$ is multiplicative. Bound free lines by Eq.~\eqref{edgeweight} and sum over every partition of the full monomial among the inverse factors. Dropping restrictions in this positive sum only enlarges the bound. No independence of the deformed covariances is needed.

For the resulting nonnegative coefficient sums the two-leg row and column norms are submultiplicative by summing the contracted index. For connected four-leg tensors $U,V$, the bound with the first leg fixed follows from
\[
 \sum_{v,a,b,r,s}|U_{uv,ab}V_{ab,rs}|
 \leq \|U\|_{0,4}\|V\|_{0,4}.
\]
Indeed the sum over $r,s$ at fixed $a,b$ is bounded by the four-leg norm of $V$, since one may also sum over $b$ in that norm. The same reasoning for the second leg and, in reverse order, for the last two legs proves the bound for every choice. For an individual single-particle matrix $A$ multiplying one leg of $U$, the estimate is $\|A\|_{0,2}\|U\|_{0,4}$.

If the fixed leg is the multiplied leg, first sum the other three tensor indices and then use the row or column bound of $A$. If it is not, sum the new index of $A$ first. These proofs apply to the weighted coefficient sums by the multiplication of the support weights just explained. The ordered symmetric-pair contractions have a factor at most one and do not increase these bounds.

In particular a disconnected pair map, acting as $X\mapsto AXB^{\mathrm{T}}$ for single-particle matrices $A,B$, increases the bound on a connected tensor by at most a factor $\|A\|_{h,2}\|B\|_{h,2}$ when applied to two of its legs. Its unrestricted four-leg norm would in general be infinite because the overall position of the second propagator remains unrestricted when one coordinate of the first propagator is fixed. This is why the two-leg factors in Eq.~\eqref{kernel} are estimated as separate single-particle matrices, not as connected tensors.

Every term contains at least one $\mathcal U_4$. Successive application of these bounds gives Eq.~\eqref{inversemajorant}, with the same bounds on every cut disc of the full coefficient. It also applies to marked products after extracting the source coefficients at their fixed radii, since the same sums, with one external leg or source reference point fixed, include all translated source supports. Thus the majorant remains summable when the cuts are chosen separately for each full monomial.

\begin{proof}[Proof of Lemma~\ref{lem:inversecorrelations}]
The row and column sums of $C\mathcal U_2$ and $\mathcal U_2C$ are small by Eq.~\eqref{coeffsum}. The Schur bound for the operator norm and the Neumann series give bounded inverses for $I+C\mathcal U_2$ and $I+\mathcal U_2C$. The local bounded matrix $K=C^{-1}$ then gives a bounded inverse for $G=C(I+\mathcal U_2C)$. The corresponding pair maps $D$ and $D^{-1}$ are bounded. The four-leg bound controls both pair row and column sums of $\mathcal U_4$, while $D_{\rm a}$ is a bounded product of one-leg maps. Therefore $I+D_{\rm a}\mathcal U_4$ has a bounded inverse. Direct multiplication of $\mathcal H=D+D_0\mathcal U_4 D_0$ by the series defining $D^{-1}+\mathcal K$ gives
\[
 (D^{-1}+\mathcal K)\mathcal H
 =I+D^{-1}D_0\mathcal U_4 D_0-D^{-1}D_0\mathcal U_4(I+D_{\rm a}\mathcal U_4)^{-1}(I+D_{\rm a}\mathcal U_4)D_0=I.
\]
Multiplication in the other order uses $(I+\mathcal U_4D_{\rm a})\mathcal U_4=\mathcal U_4(I+D_{\rm a}\mathcal U_4)$ and gives the same identity. This proves invertibility and the pair equation. The argument applies before Fourier continuation, not at the physical two-particle threshold.
\end{proof}

\begin{proof}[Proof of Lemma~\ref{lem:cutinverse}]
We use the covariance decoupling parameters of Sec.~\ref{sec:neutralcut}. At $\vartheta=0$ the covariance and every selected interaction factor separate across the cut. Write $\phi_L,\phi_R$ for the coordinate vectors on the two sides and $G_L,G_R$ for their full propagators at $\vartheta=0$. Here $L,R$ refer to the left and right sides only. Use the cut-density expansion \eqref{cutdensity} of Sec.~\ref{sec:neutralcut}. Its first-order coupling is $\vartheta\phi_L^{\mathrm{T}}\Xi\phi_R$ and its second-order terms are separate quadratic forms on the two sides. Since the means vanish by center symmetry, the term linear in $\vartheta$ gives $G'_{LR}(0)=G_L\Xi G_R$. Differentiating the inverse gives
\[
 (G^{-1})'_{LR}(0)=-G_L^{-1}G'_{LR}(0)G_R^{-1}=-\Xi=(C^{-1})'_{LR}(0).
\]
Thus the self-energy starts at order $\vartheta^2$ across the cut. A single crossing line in the full propagator has been removed by inversion. The calculation holds near zero label variables and hence for each coefficient separately.

For two-particle propagation, there are three ways to place a pair relative to the cut, $LL$, $LR$ or $RR$ (Fig.~\ref{fig:cuts}). At $\vartheta=0$ the pair matrix is block diagonal. Its entries are the full pair correlations on the left and right, $\mathcal H_L$ and $\mathcal H_R$, and the product $G_L\otimes G_R$ of the interacting two-point functions on opposite sides. Since no individual field coordinate is center neutral, the first-order $LL,RR$ block vanishes. Write $\mathcal H(\vartheta)=\sum_{j\geq0}\vartheta^j\mathcal H_j$, where $\mathcal H_j=\frac1{j!}\left.\partial_\vartheta^j\mathcal H(\vartheta)\right|_{\vartheta=0}$ is its Taylor coefficient at $\vartheta=0$. In particular $\mathcal H_0$ retains the interactions on the two separated sides and is not the free pair correlation. The terms needed for the subtraction, acting on pair matrices $X_L$ and $X_R$ supported on the corresponding sides, are
\begin{align}
 (\mathcal H_2)_{LL,RR}X_R&=\mathcal H_L[\Xi (\mathcal H_RX_R)\Xi^{\mathrm{T}}],\\
 (\mathcal H_1)_{LR,LL}X_L&=(\mathcal H_LX_L)\Xi G_R,\\
 (\mathcal H_1)_{LR,RR}X_R&=G_L\Xi (\mathcal H_RX_R).
\end{align}

These three blocks follow from the cut density \eqref{cutdensity} and the neutral-source formula \eqref{neutralcutsecond}.

In the pair metric $(X,Y)=\operatorname{Tr}(X^{\mathrm{T}}Y)/2$, let $J_{LR}(X_R)=\Xi X_R\Xi^{\mathrm{T}}$. At zero crossing,
\[
 \mathcal H_0=\operatorname{diag}(\mathcal H_L,D_{LR},\mathcal H_R),
 \qquad D_{LR}(Z)=G_LZG_R.
\]
The second-order inverse coefficient is
\[
 [\vartheta^2]\mathcal H^{-1}=
 \mathcal H_0^{-1}\mathcal H_1\mathcal H_0^{-1}\mathcal H_1\mathcal H_0^{-1}
 -\mathcal H_0^{-1}\mathcal H_2\mathcal H_0^{-1}.
\]
In its $LL,RR$ block, only $LR$ contributes as an intermediate block in the first term. The metric on the mixed pair, represented by its $LR$ block $Z$, is $\operatorname{Tr}(Z^{\mathrm{T}}Z')$, because the other block is $Z^{\mathrm{T}}$. The metric on each same-side pair has the factor $1/2$. Thus
\[
 (\mathcal H_1)_{LL,LR}Z=\mathcal H_L[ZG_R\Xi^{\mathrm{T}}+\Xi G_RZ^{\mathrm{T}}].
\]
Applying $D_{LR}^{-1}$ to $G_L\Xi X_R$ gives $\Xi X_RG_R^{-1}$. The first term of the inverse coefficient then acts on $X_R$ as $2J_{LR}(X_R)$ and the second as $-J_{LR}(X_R)$. Since $(G^{-1})_{LR}=-\vartheta\Xi+\mathcal O(\vartheta^2)$, the corresponding coefficient of $D^{-1}(X_R)=G^{-1}X_RG^{-1}$ is $J_{LR}(X_R)$. Consequently
\[
 [\vartheta^2](\mathcal H^{-1}-D^{-1})_{LL,RR}=0.
\]
At first order the $LR,LL$ blocks of both inverses act on $X_L$ as $-G_L^{-1}X_L\Xi$, giving the second cancellation. Independence at $\vartheta=0$ and center symmetry give the remaining lower-order zeros. This proves all orders in Eq.~\eqref{cuts}, with the correct symmetric-pair multiplicity.

The calculation is an identity near zero label variables and near zero values of any other cuts, where the finite marginal is regular. Holomorphy of each collected coefficient extends its zeros to the product of cut discs.

\end{proof}

\begin{proof}[Proof of Lemma~\ref{lem:cutsource}]
For a neutral left source $F$ and right source $F'$, define the rows $l_F(X_L)=\langle FO_{X_L}\rangle_{L,c}$ and $l_{F'}(X_R)=\langle F'O_{X_R}\rangle_{R,c}$ at $\vartheta=0$. In an orthonormal symmetric-pair basis, the two-crossing terms are
\begin{align*}
 [\vartheta^2]C_{F,2;RR}&=l_F J_{LR}\mathcal H_R,\\
 [\vartheta^2]C_{F',2;LL}&=l_{F'} J_{LR}^{\mathrm{T}}\mathcal H_L,\\
 [\vartheta^2]\langle FF'\rangle_c&=l_F J_{LR}l_{F'}^{\mathrm{T}}.
\end{align*}
At first order the single crossing gives
\[
 [\vartheta](C_{F,2})_{LR}=l_F\mathcal H_L^{-1}(\mathcal H_1)_{LL,LR}.
\]
Here $[\vartheta^j]$ extracts the indicated Taylor coefficient. Since $C_{F,2}=\Gamma_F^{(2)}\mathcal H$, the mixed vertex has no linear term and the right-pair vertex has no term through order two. Thus
\[
 \Gamma_{F,LR}^{(2)}=\mathcal O(\vartheta^2),\qquad
 \Gamma_{F,RR}^{(2)}=\mathcal O(\vartheta^3).
\]
The second-order term of $\Gamma_F^{(2)} C_{F',2}^{\mathrm{T}}$ is therefore $l_F\mathcal H_L^{-1}\mathcal H_L J_{LR}l_{F'}^{\mathrm{T}}$, exactly the second-order connected correlation above. The lower orders vanish separately. This proves the three pair-source cancellations without assuming invariance under simultaneous reversal of all fields.

For a left source the derivative of $\langle F\phi_R^{\mathrm{T}}\rangle_c$ is $\langle F\phi_L^{\mathrm{T}}\rangle_{L,c}\Xi G_R$. Since $G_{LR}'(0)=G_L\Xi G_R$, differentiating $\langle F\phi^{\mathrm{T}}\rangle_c=\Gamma_F^{(1)}G$ gives $\partial_\vartheta\Gamma_{F,R}^{(1)}(0)=0$.

For a right source $F'$ the derivative of $\langle FF'\rangle_c$ is $\langle F\phi_L^{\mathrm{T}}\rangle_{L,c}\Xi\langle\phi_R F'\rangle_{R,c}$. The derivative of the one-particle subtraction in Eq.~\eqref{singlemarked} equals this expression. The residual vanishes through first order. Center invariance ensures the basic coordinate means vanish at all label variables. These arguments work for the complex label measures because they are identities near zero labels. The sums with one coordinate fixed for (\ref{singlemarked}) follow from the one-leg Neumann absolute bound and the uniform bound on the number of source supports per coordinate. In particular the left and right marked factors in the spectral reduction are holomorphic across the lowest free pole and converge uniformly there for the normalized winding sources. This establishes the source estimates without identifying the gauge-fixed time-link coordinate with a time-slice state.

The identities extend to all other cut parameters by the same holomorphy argument as in Lemma~\ref{lem:cutinverse}.
\end{proof}

For a scalar theory invariant under reversal of the field sign, Ref.~\cite{SpencerKernel} gives a stronger decay estimate for the irreducible kernel. Such an estimate cannot be inferred by treating the neutral projection as a sign symmetry of all basic coordinates. In fact there is an obstruction already at first order for the mixed pair block. For example, take $\xi,\xi^{\prime}\in\{-1,0,1\}^3$ with uniform counting measure multiplied by $(3+\xi_1\xi_2\xi_3)(4-2\xi^{\prime}_1\xi^{\prime}_2\xi^{\prime}_3)$ and normalized. Assign the three distinct nontrivial center characters to the three coordinates. Their left and right cubic moments are $8/81$ and $-4/27$, respectively. Set $\Xi=\operatorname{diag}(\Xi_{11},\Xi_{22},\Xi_{33})$ and use the neutral mixed variables $\xi_i \xi^{\prime}_i$. At zero cross covariance the covariance matrix of these three mixed variables is $(4/9)I$, and the first derivative of the disconnected pair matrix in the mixed block is zero. For $i\ne j$ the derivative of the mixed covariance is
\begin{equation}
 (\mathcal H_1)_{\xi_i \xi^{\prime}_i,\xi_j \xi^{\prime}_j}=\Xi_{kk}\langle \xi_1\xi_2\xi_3\rangle_L\langle \xi^{\prime}_1\xi^{\prime}_2\xi^{\prime}_3\rangle_R,
 \qquad \{i,j,k\}=\{1,2,3\}.
\end{equation}
The inverse identity then gives $\mathcal K'_{\xi_i \xi^{\prime}_i,\xi_j \xi^{\prime}_j}(0)=2\Xi_{kk}/27$ for the stated weights. Thus the order $\mathcal O(\vartheta)$ in the mixed block of (\ref{cuts}) is in general sharp under our symmetry assumptions. This example does not establish sharpness of a particular decay bound in Wilson theory, but it rules out using center neutrality alone to import the four-particle scalar cancellation. The weaker decay derived here is nevertheless sufficient to reach the lowest two-particle threshold. The accompanying rational-arithmetic check verifies the finite-dimensional pair-block, self-energy and marked cut identities through second order in this model with a diagonal crossing matrix.

This is the neutral-sector version of the cut derivative method of Ref.~\cite{KochKernels} (Propositions 13--20 and Theorem 22). Unlike the scalar case, the center selection rule permits the cubic moments just exhibited.

\subsection{Distance-weighted estimates}
Fix a label monomial and its support. Let $n_L,n'_L\in\{0,1,2\}$ be the numbers of legs of the incoming and outgoing pairs on the left of a temporal cut. The cut order $j$ is at least
\begin{equation}
 j\geq\frac32|n_L-n'_L|+\frac12(\delta_{n_L,1}+\delta_{n'_L,1})
 \label{cutcount}
\end{equation}
by Eq.~\eqref{cuts}, with zero on the right if all four legs lie on one side. Moving the cut along the time axis, take the integration interval to contain all four external times. If its right endpoint is $t_{\rm end}$, then the integral of $n_L$ is $2t_{\rm end}-x_1(u)-x_1(v)$, and the same formula holds for $n'_L$ with the outgoing pair. Hence
\[
 \int(n_L-n'_L)\,dt=-x_1(u)-x_1(v)+x_1(u')+x_1(v')=-2\tau.
\]
The integral of $|n_L-n'_L|$ is at least $2|\tau|$. The integrals of the two indicators are $|r_1|$ and $|r'_1|$, because each indicator is one precisely between the two times in that pair. This gives the time weight in Eq.~\eqref{kerbound}.

Every spatial cut separating external legs contributes at least one power, giving the spatial span. A short gap has length at most $\ell_0$ and each direction has at most $n_{\rm supp}-1$ gaps. Thus the factor compensating for all omitted gaps is at most $e^{(3\kappa+\zeta)\ell_0 n_{\rm supp}}$. Choose the reserve $h$ in (\ref{coeffsum}) larger than $(3\kappa+\zeta)\ell_0$ before choosing the coupling threshold.

Dividing each coefficient by the product of its cut powers and applying the maximum principle one variable at a time gives (\ref{kerbound}). There is no sum over independent choices of cuts. They are determined by the support. 

For a marked pair vertex use a fictitious pair with both positions equal to $\boldsymbol{x}_F$ on the source side of the cut. This is only a counting convention, not an additional pair of fields. A long gap cannot split the enlarged source support. The three cut orders for a source and a pair are $0,2,3$ when respectively zero, one or two of the field legs lie on the opposite side from the source. By Lemma~\ref{lem:cutsource} they are precisely the lower bounds in \eqref{cutcount} with the fictitious pair. Integrating the first term gives $3\kappa|x_{F,1}-(x_1(u)+x_1(v))/2|$ and the indicator gives $\kappa|x_1(u)-x_1(v)|/2$. Each spatial gap separating source reference points or field legs contributes at least one power.

The same short-gap bound $e^{(3\kappa+\zeta)\ell_0n_{\rm supp}}$ suffices, since the source reference point belongs to the enlarged source support. This proves \eqref{pairsourceweight}.

The single-particle vertex has a second-order zero at every gap between its source and field. The two-source residuals have third- and second-order zeros for pair and single-particle subtraction, respectively. Integration gives their stated weights.

If the source supports overlap, the separation between the reference points along any axis with overlap is bounded by their fixed diameters. The finite number of omitted gaps is already covered by the additional support weight. The absolute source sums of Lemma~\ref{lem:absolutecoeff} and the inverse-product estimates apply with any one index or source fixed. Thus all these weights are obtained on the collected coefficients before the absolute sum, including their Taylor remainders.

After division by $w_{\rm rel}$ on the relative pair coordinate, a marked vertex is summable and holomorphic in the same energy and momentum domain as the kernel. The exponential bound in Eq.~\eqref{pairsourceweight} controls the Fourier--Laplace factors and the inverse relative weight, whose combined spatial exponent is strictly less than $\zeta$ in the stated momentum domain.

\subsection{Taylor expansion and remainder bounds}
\begin{proof}[Proof of Lemma~\ref{lem:cutremainder}]
Equation~\eqref{coefficientremainder} first gives the zeroth coefficient as a uniform limit of the exact coefficient. After subtracting it and dividing by $\varepsilon$, the same reasoning gives the first coefficient, and then the second. Cauchy's integral formula in each cut variable shows that all derivatives below the required order remain zero at each step, with the other variables fixed. Therefore the difference from the Taylor polynomial is divisible by the product of the required cut powers. Removing these zeros and applying the maximum principle one variable at a time gives the long-gap exponential factors for that remainder. The omitted short gaps are controlled by the support weight estimated above. Sum the absolute remainder bounds with that weight. This proves the claim without differentiating the cutoff or assuming analyticity in $g_0$.
\end{proof}

To obtain a summable Taylor remainder, we first expand each local factor. For a local interaction let $\phi_{\rm loc}$ denote the restriction of the rescaled field $\phi$ to all components of the blocks on which that interaction depends. On the small-field domain its remainder is
\begin{equation}
 R_A=\varepsilon S_{3,A}(\phi_{\rm loc})+\varepsilon^2S_{4,A}(\phi_{\rm loc})+\mathcal O(\varepsilon^3|\phi_{\rm loc}|^5)+\mathcal O(e^{-c'\beta}).
\end{equation}
Here $S_{3,A}$ and $S_{4,A}$ are the homogeneous cubic and quartic Taylor polynomials of the local potential before rescaling. The last term is the exponentially small center-sum correction. On the small-field domain, $|R_A|\leq c(|\varepsilon|(1+|\phi_{\rm loc}|^3))$ and $\sup |R_A|\leq c|\varepsilon|(1+r_\beta^3)\to0$. The second bound is used only to bound the exponential in the Taylor formula, not to estimate its polynomial prefactor. Consequently
\begin{align}
 |e^{-R_A}-1|&\leq c |\varepsilon|(1+|\phi_{\rm loc}|^3),\\
 \left|e^{-R_A}-1+\varepsilon S_{3,A}-\varepsilon^2(S_{3,A}^2/2-S_{4,A})\right|
 &\leq c |\varepsilon|^3(1+|\phi_{\rm loc}|^9).
 \label{polynomialerror}
\end{align}
For the Haar factor, $\phi_{\rm loc}=\phi_i$. The Haar correction $J_i-1$ starts with a homogeneous quadratic polynomial of order $\varepsilon^2$ and an error bounded by $c \varepsilon^4(1+|\phi_{\rm loc}|^4)$ on its small-field domain. This follows from the even sine ratios of the link Haar density and the even cosine ratios of the three root angles. Outside the small-field domains the corresponding exact factors are zero by their specified extensions. The polynomial difference there is supported on a violation of at least one block cutoff in the full support.

The simultaneous product estimate in Appendix~\ref{app:expdetails} applies to the Taylor polynomials and their errors on their original full supports. On a cutoff violation use the indicated tail allocation. Choose the coefficient of $\log\beta$ in $r_\beta^2$ so that the unmarked and one- or two-source tail penalties are at most $c|\varepsilon|^4$. This gives weights of order $|\varepsilon|$ for the leading polynomials, $\varepsilon^2$ for the quadratic terms and $|\varepsilon|^3$ for the errors in \eqref{polynomialerror}. Cutoff and large-field factors have zero Taylor polynomial. No power of $\log\beta$ is used in the numerical weights.

For a potential factor, write
\[
 f_\alpha=\varepsilon p_{\alpha,1}+\varepsilon^2p_{\alpha,2}+r_\alpha,
\qquad
 p_{\alpha,1}=-S_{3,A},\quad
 p_{\alpha,2}=S_{3,A}^2/2-S_{4,A}.
\]
Assign orders $1,2,3$ to these three terms. For a Haar factor the first polynomial is zero. A cutoff factor or large-field component has only a remainder term of order three, bounded respectively by $c|\varepsilon|^4$ or $(c|\varepsilon|^4)^{|\mathcal C|}$. Write the pieces, including their powers of $\varepsilon$, as $f_{\alpha,j}$. Each inherits the original full support, label variable and selection conditions. For an allowed selection $I$, the exact identity is
\begin{equation}
 \prod_{\alpha\in I} z_\alpha f_\alpha
 =\sum_{(j_\alpha)_{\alpha\in I}}\prod_{\alpha\in I} z_\alpha f_{\alpha,j_\alpha},
\end{equation}
where one piece is chosen for each label. Two pieces of a single label cannot occur in the same selection. Repetitions in a Mayer or inverse product belong to separate integrals. Thus $z_\alpha$ counts occurrences of the original label, whereas the Taylor order is the sum of their assigned orders. Free lines, identities and the leading marked factors have order zero. Each removed Hessian is still compensated only once per integral.

To sum the remainders, multiply each weight of order $j$ by $(\rho_{\rm w}/|\varepsilon|)^j$. For $|\varepsilon|\leq\rho_{\rm w}$ the resulting ordinary weights are bounded by $c\rho_{\rm w}^j$. The cutoff weight is bounded by $c\rho_{\rm w}^4$ and the weight of a large-field component by $(c\rho_{\rm w}^4)^{|\mathcal C|}$. Indeed, the latter had assigned order three and $4|\mathcal C|\geq4$. The exponential connected-set count of Appendix~\ref{app:expdetails} bounds the cutoff and large-field component sums by $c'\rho_{\rm w}^4$, even with the additional support weight.

The total increased elementary sum is therefore at most $c(\rho_{\rm w}+\rho_{\rm w}^2+\rho_{\rm w}^3+\rho_{\rm w}^4)$. The common Gaussian margin, common covariance bound and support weights are unchanged. Choose $\rho_{\rm w}$ small enough to satisfy the tree, Mayer and inverse smallness conditions and choose the source radii afterward. These positive counting estimates may include more than one piece per label as an upper bound. The exact integrals continue to obey the exclusion rule. The resulting summable bounds are independent of $\varepsilon$.

For total order $J\geq3$, returning to the original weights supplies a factor at most $(|\varepsilon|/\rho_{\rm w})^3$. Fix one external field index or one source position, denoted here by $u$. Let $\boldsymbol i$ denote all the remaining external indices and source positions. For fixed $\boldsymbol n,u,\boldsymbol i$, define $A_{\boldsymbol n}(u,\boldsymbol i)$ as $\rho_{\rm w}^{-3}$ times the sum of the fixed positive bounds over all contributions of order at least three to that coefficient. The sum includes endpoint assignments, forest majorants, bounds on the absolute values of the collected Mayer coefficients and inverse-product decompositions.

The uniform covariance bound makes this bound valid throughout the product of cut discs of that coefficient. The rooted tree and Mayer estimates, together with the tensor product bounds above, give
\begin{equation}
 \sup_u\sum_{\boldsymbol n,\boldsymbol i} e^{h n_{\rm supp}}
 A_{\boldsymbol n}(u,\boldsymbol i)<\infty .\label{remaindermajorant}
\end{equation}
The support size $n_{\rm supp}$ includes every label occurrence with its multiplicity. The fixed source radii and the additional support exponent control the source and mean derivatives. This is the summable majorant in Eq.~\eqref{coefficientremainder}. The terms of orders zero, one and two are the finite-order Gaussian polynomial calculation with the original selection conditions.

For each original label monomial sum all contributions before applying the cut cancellation identities. The terms through second order form its Taylor polynomial, since the bound proves uniform convergence to the successive Taylor coefficients on the full coefficient cut discs. The difference from the exact coefficient obeys the common absolute remainder bound and has the required vanishing orders by Lemma~\ref{lem:cutremainder}. Extract the exponential factors before summing over labels. This gives the weighted remainder of order $|\varepsilon|^3$ without differentiating a cutoff or assuming analyticity in $\varepsilon$.

For a source, $\phi_{\rm loc}$ denotes the field restricted to its full support. For the normalized winding and plaquette marks the free limits have degree at most two and their difference is bounded by $c|\varepsilon|(1+|\phi_{\rm loc}|^3)$ on the small-field domain. The global polynomial bound and the cutoff-violation indicator handle its complement as above.

The source difference itself can be treated as a new marked integrand on the same support, with numerical bound $\mathcal O(|\varepsilon|)$ and the same Gaussian margin. After dividing its source coefficient by the source radius, its bound follows by scaling the difference weight separately. The contribution with at least one unmarked occurrence is $\mathcal O(|\varepsilon|)$ by Lemma~\ref{lem:absolutecoeff}. Thus the marked first and second mean derivatives and the amputated source vertices converge to their free counterparts with error $\mathcal O(|g_0|)$ in their weighted sums. The subtracted correlation has the same error estimate, using the same covariance and Gaussian bounds.

For a normalized polynomially bounded mark used in the second-order matching, split its local expansion into orders zero, one and two and its error, keeping one original source label and full support. Its error has weight $\mathcal O(|\varepsilon|^3)$ times the source radius by the same cutoff-tail estimates and the bound on supports per coordinate.

Assign the four pieces orders zero, one, two and three and use the order rescaling above, while keeping the source radius fixed. Their increased weights have common bounds $c_{F,\delta}|j_F|\rho_{\rm w}^j$ for order $j=0,1,2,3$, so the construction of $A_{\boldsymbol n}$ in \eqref{remaindermajorant} also applies to these source coefficients.

The increased marked sum is bounded by a constant times that radius and $1+\rho_{\rm w}+\rho_{\rm w}^2+\rho_{\rm w}^3$. Dividing by the source radius extracts the desired coefficient independently of the coupling. Thus the terms of total order at least three in the marked inverse expansions have the same cubic remainder bound. For arbitrary bounded marks only finite fixed-coupling bounds, not convergence with a uniform constant over marks, are needed.

\paragraph{Local correction from the residual signs.}
We prove the additional bound needed for physical sources in Sec.~\ref{sec:weighted}. Assume that $F$ and $F'$ have fixed enlarged source supports and obey polynomial bounds in the rescaled fields on these supports, uniformly in the sign configurations and in $g_0$. Write $F_+(q)$ for the value of $F$ when all plaquette signs in its rectangle are positive. This is well defined by residual gauge invariance. For two sources use the union of their rectangles. On the small-field domain in that union, $q_i=\varepsilon\phi_i$ and $|\phi_i|\leq r_\beta$. Since $h_p(0)=N^2$ and $\varepsilon r_\beta\to0$, all plaquettes of the union satisfy $h_p(q)\geq N^2/2$ at sufficiently small coupling. This uses only the local, finite-range dependence of $h_p$.

Let $n_p$ be the number of these plaquettes. By the conditional distribution in Eq.~\eqref{centersum}, the probability of at least one negative plaquette sign is bounded by
\[
 \sum_p\frac{1}{1+e^{2\beta h_p(q)}}\leq n_p e^{-\beta N^2}.
\]
Let $P_F(\phi)$ and $P_{F'}(\phi)$ be the nonnegative polynomial bounds on the two sources, independent of the signs. If $p_-$ denotes the probability just estimated, then
\[
 |F_{\rm av}-F_+|\leq 2P_F p_-,\qquad 
 |\langle FF'\rangle_\eta-F_{\rm av}F'_{\rm av}|\leq 8P_FP_{F'}p_- .
\]
The second inequality follows by subtracting $F_+$ and $F'_+$ from the two insertions. The differences vanish on the all-positive sign configuration, and $p_-^2\leq p_-$. Off the small-field domain the second expression is bounded by $2P_FP_{F'}$ and the first by $2P_F$.

For the second expression use its integrand as one new marked function of the continuous fields on a rectangle containing both supports. The Gaussian estimates act on real field arguments and complex Gaussian densities, so no holomorphic extension of the conditional sign average in the field coordinates is needed. A one-source derivative of the logarithm gives its expectation. On the small-field domain the mark weight has the extra factor $n_p e^{-\beta N^2}$. On the complement sum over the violated block cutoffs, allocating $\delta/4$ to the tail as in Appendix~\ref{app:expdetails}. The polynomial $P_FP_{F'}$ is absorbed in the separate polynomial-source allocation there. The resulting numerical weight, after division by the auxiliary source radius, is bounded by
\[
 c_{F,F'}\bigl(e^{-\beta N^2}+e^{-\delta r_\beta^2/4}\bigr)
 =\mathcal O(|\varepsilon|^4).
\]
The choice of the cutoff coefficient made above already ensures this tail power. The single-mark absolute bound is uniform in volume. Only finitely many relative translations contribute to $R^\eta_{FF'}$, so any fixed exponential weight on the relative translation gives the same order, with a shape-dependent constant. Its coefficients through order two are zero. This establishes the bound directly for the local correction, without adding it to the two-source cut identities.

The first inequality for $F_{\rm av}-F_+$ shows that on the small-field domain the expansion of $F_+$ through second order is also that of the conditional mean. The conditional mean inherits the global polynomial bound. Its cutoff error is therefore controlled by the marked Taylor estimates above. This proves the sufficient condition on physical marks in Proposition~\ref{thm:kernel}. It does not assert a uniform Taylor expansion for arbitrary coupling-dependent observables. The winding and magnetic plaquette operators of Sec.~\ref{sec:torelonfree} are independent of the residual signs, so for them the correction is identically zero.

\section{Spectral reconstruction and separated states}\label{app:spectraldetails}
We construct the spectral representation at fixed momentum, then prove the exclusion and multiplicity statements of Sec.~\ref{sec:poles} and the pair threshold of Sec.~\ref{sec:bubble}. The last subsection collects the moving-threshold integral estimates used in the binding proof.

\subsection{Free residues and fixed-momentum spectral spaces}
To compute the free residues of the coordinate propagator in the slice of Sec.~\ref{sec:coerc}, Fourier transform only in the two base directions. The matrices in this transform depend on $(p_1,p_2)$. They still act on the compact site, link and color indices. In the original link variables the compact plane waves diagonalize the free twisted differences. The gauge-fixing map need not be diagonal in this compact momentum basis. Use the Fourier phase at the initial base site of each edge block (the base-site Fourier convention). The midpoint polarization vectors of Sec.~\ref{sec:poles} are converted to this convention by including the link midpoint phases.

Let $S$ insert the independent linear slice coordinates into the original link coordinates and let $T_0$ select the constrained coordinates. At the flat connection the tree links vanish, the two forbidden components of the first root holonomy are its 2 and 3 components, and the forbidden component of the second root holonomy is its 1 component. The linear root angle variations are precisely the remaining components, up to a permutation. Thus $S^{\mathrm{T}}S=I$. The compact tree equations determine the gauge parameter up to its root value, and the root equations fix that value. Consequently $T_0d_0(p_1,p_2)$ is invertible and depends only on the compact links. In the base-site Fourier convention the exact linear formulas are
\begin{equation}
 \begin{split}
 L_{\rm gf}(p_1,p_2)&=S^{\mathrm{T}}[I-d_0(p_1,p_2)(T_0d_0(p_1,p_2))^{-1}T_0],\\
 K(p_1,p_2)&=S^{\mathrm{T}} d_1(-p_1,-p_2)^{\mathrm{T}} d_1(p_1,p_2)S .
 \end{split}
 \label{slicemap}
\end{equation}
Here $d_0$ is the linear gauge-variation map and $d_1$ is the linear plaquette curl of Sec.~\ref{sec:sharpcov}. The operator in square brackets in Eq.~\eqref{slicemap} subtracts the infinitesimal gauge variation needed to satisfy the constraints selected by $T_0$. Suppressing the momentum arguments, it obeys
\[
 T_0[I-d_0(T_0d_0)^{-1}T_0]=0.
\]
The factor $S^{\mathrm{T}}$ then extracts the independent coordinates. In particular $L_{\rm gf}(p_1,p_2)S=I$ and $L_{\rm gf}(p_1,p_2)d_0(p_1,p_2)=0$.

Since $SL_{\rm gf}(p_1,p_2)$ differs from the identity by a gauge variation, $K(p_1,p_2)L_{\rm gf}(p_1,p_2)=S^{\mathrm{T}}d_1(-p_1,-p_2)^{\mathrm{T}}d_1(p_1,p_2)$. The identity $d_1d_0=0$ then gives $K(p_1,p_2)L_{\rm gf}(p_1,p_2)\Delta_1(p_1,p_2)^{-1}L_{\rm gf}(-p_1,-p_2)^{\mathrm{T}}=I$ away from the free poles. It extends meromorphically. This gives a direct complex-momentum verification of the covariance formula, without assuming a real orthogonal gauge slice at complex momentum.

At a lowest on-shell momentum, in the midpoint convention, let $\hat 1=(1,0,0,0)^{\mathrm{T}}$ and write $\hat{\boldsymbol p}=\ell(i\hat 1+\boldsymbol\epsilon_{\rm L})$ and $\hat{\boldsymbol p}'=\ell(-i\hat 1+\boldsymbol\epsilon_{\rm L})$, where $\ell^2=\hat p_2^2+\hat p_4^2$ for color 1 and $\boldsymbol\epsilon_{\rm L}$ is the normalized spatial longitudinal vector. The identity on the temporal-longitudinal plane is $[\hat{\boldsymbol p}(\hat{\boldsymbol p}')^{\mathrm{T}}+\hat{\boldsymbol p}'\hat{\boldsymbol p}^{\mathrm{T}}]/(2\ell^2)$.

The vector $\hat{\boldsymbol p}'$ in this identity is an auxiliary vector with the temporal component reversed only. In the midpoint convention the gauge direction at the opposite four-momentum is proportional to $-\hat{\boldsymbol p}$, not to the complex conjugate of $\hat{\boldsymbol p}$. Hence the factor $\hat{\boldsymbol p}$ in the first outer product is killed by the left slice map and in the second by the right slice map (with the compact wave reversed).

The remaining numerator is the sum of the two physical polarization outer products. The maps on these two directions are injective because the only null directions of $L_{\rm gf}$ are gauge directions. With four lowest compact plane waves the numerator has rank eight, including the opposite-momentum dual vectors. Temporal Fourier inversion gives the factor $1/(2\sinh\omega)$ with no additional slice metric factor.

We next construct the physical fixed-momentum spaces. Let $\tau_j^{\rm sp}$ translate an observable by $j$ steps in direction 2. The induced unitary operator $\tau_j^{\rm sp}|F\rangle=|\tau_j^{\rm sp}F\rangle$ commutes with $T$. The reflected correlations of vacuum-subtracted local states are spatially summable, so their momentum spectral measures have continuous densities. A countable dense family defines a direct integral over the Brillouin zone. The positive-time spectral transform at almost every momentum is a Stieltjes transform, as in Lemma~\ref{lem:spectralexclusion}. We need the same representation at every fixed momentum, including zero.

A single momentum has zero measure in the direct integral. For any finite family of vacuum-subtracted local states $|f_i\rangle$, define the fixed-momentum moments by
\begin{equation}
 M_{ij}^{(n)}(p)=\sum_{\ell\in\mathbb Z}e^{-ip\ell}\langle f_i|T^n\tau_\ell^{\rm sp}|f_j\rangle.
\end{equation}
At each fixed $n$, including $n=0$, the correlation decays exponentially in the spatial shift by Eq.~\eqref{clustering}. Hence the momentum sum is absolutely convergent. Thus its entries are continuous in $p$.

For a finite vector $c$ and a real polynomial $h(t)=\sum_n h_n t^n$ nonnegative on $[0,1]$, the continuous function $\sum_{i,j,n}c_i^* c_j h_n M_{ij}^{(n)}(p)$ is nonnegative. Indeed its integral against every nonnegative continuous momentum test function is nonnegative by the commuting spectral resolutions of spatial translations and the positive contraction $T$. Continuity removes the exceptional null set.

Apply the same argument to the nonnegative polynomials $\sup_{t\in[0,1]}|h(t)|\pm h(t)$. The absolute value of the functional is then bounded by
\[
 c^\dagger M^{(0)}(p)c\;\sup_{t\in[0,1]}|h(t)|.
\]

Polynomial approximation and the representation of positive functionals on $C([0,1])$ yield a finite positive measure for every $c$ and every fixed $p$. Polarization supplies a positive matrix-valued measure for each finite family. Positivity means that contracting the matrix measure with $c^\dagger$ and $c$, for any finite vector $c$ of the corresponding dimension, gives a nonnegative scalar measure. The moments of the matrix-valued measure are exactly $M_{ij}^{(n)}(p)$.
These measures are consistent under taking subfamilies and forming linear combinations, since a finite measure on $[0,1]$ is uniquely determined by its moments.

On finite sums of local states with polynomial coefficients in the transfer parameter use the inner product given by integration against this matrix measure. Its positivity holds for every such finite sum. Identify vectors of zero norm with the zero state and complete the resulting inner-product space. The transfer operator $T$ acts by multiplication by $t$. This constructs the space generated by all local states at each fixed $p$, including $p=0$.

A state of zero global norm has zero momentum norm at every $p$ because its continuous nonnegative zeroth-moment density integrates to zero. Thus local-state representatives of the same global state agree at every fixed momentum.
For almost-everywhere statements in the ordinary direct integral a countable dense family suffices, chosen from the local state algebra. The fixed-momentum construction instead uses the compatible measures for all finite local families.

The spectral inversion and rank argument apply to this space of states generated by local gauge-invariant operators. Denote its transfer operator at momentum $p$ by $T_p$. In the chosen symmetry sector let $\rho_{ij,p}$ be the matrix-valued spectral measure of a finite family of local states, so that
\begin{equation}
 M_{ij}^{(n)}(p)=\int_{[0,1]}t^n\,d\rho_{ij,p}(t).
 \label{spectralmoments}
\end{equation}
For an isolated eigenvalue $t_*=e^{-\mathcal E_*}>0$, let $\Pi_*$ denote the orthogonal projection onto its eigenspace. In the correlation formula following Definition~\ref{def:physicalpole}, the matrix $Z$ is the Gram matrix of the vectors $\Pi_*|F_i;p\rangle$, and $Z_{ij}=\rho_{ij,p}(\{t_*\})$. The rank of this matrix is the dimension of their linear span. Polynomial transfer translates give only scalar multiples of these projected vectors, since $T_p\Pi_*=t_*\Pi_*$. The local states and their polynomial transfer translates generate the fixed-momentum Hilbert space, so the projected local vectors span a dense subspace of the eigenspace. Consequently the multiplicity is the supremum of $\operatorname{rank}[\rho_{ij,p}(\{t_*\})]_{ij}$ over all finite families of local states in the sector (unbounded if the eigenspace is infinite-dimensional).

\subsection{Spectral exclusion and physical multiplicity}
\begin{proof}[Proof of Lemma~\ref{lem:spectralexclusion}]
For a diagonal entry with finite positive spectral measure $d\rho(t)$ of $T$, the positive-time transform is initially
\[
 \int_{[0,1]}\frac{d\rho(t)}{1-e^{\mathcal E}t}.
\]
With $z=e^{-\mathcal E}$ it is $z\int(z-t)^{-1}d\rho(t)$.

The upper and lower nonreal half-strips both meet the initial neighborhood, and the integral is holomorphic on each of them. The identity theorem for meromorphic functions gives agreement with the continuation on both sides, not only on one side of the real axis. Any included analytic term is subtracted before this comparison. On a closed real subinterval of regularity the two boundary values of the Stieltjes transform therefore agree. Stieltjes inversion implies zero measure there.

The poles are locally finite, so the remaining measure on the open interval is a sum of atoms. An atom at $t=e^{-\mathcal E_*}$ contributes its weight times $(1-e^{\mathcal E-\mathcal E_*})^{-1}$, with residue minus its weight. Removing this atom leaves a transform analytic near $\mathcal E_*$ since there is no other spectral support in a sufficiently small neighborhood. Polarization of the diagonal measures proves the matrix claim. Changing from $\mathcal E$ to $B=2am_{\rm ch}-\mathcal E$ reverses the residue sign. No positivity of the coordinate or bilocal inverse is required.
\end{proof}

\begin{proof}[Proof of Lemma~\ref{lem:physicalrank}]
Near a zero of $\det M_{\rm red}$ at $\mathcal E_*$, analytic invertible row and column operations reduce $M_{\rm red}$ to diagonal factors $(\mathcal E-\mathcal E_*)^{k_j}$ with integers $k_j\geq0$. Choose a pivot of smallest vanishing order and eliminate its other row and column entries using their analytic ratios to it. The pivot is a power times a nonvanishing analytic function, which can be absorbed into an invertible factor. Repeat on the remaining block. The sum of the orders $k_j$ equals the determinant order. After multiplication by the analytic factors for an arbitrary finite family of sources, the residue from a diagonal factor of order $k_j>0$ is a sum of at most $k_j$ outer products. The Taylor orders of the two analytic vectors must add to $k_j-1$. Thus its rank is at most $k_j$. The rank of the total residue is at most $\sum_j k_j$.
By positivity, the physical residue matrix with its sign reversed is the Gram matrix of the projected local states.

For polynomial transfer states the projected vector at energy $\mathcal E_*$ is the projection of the underlying local vector multiplied by the polynomial at $e^{-\mathcal E_*}$. Hence polynomial transfer translates do not enlarge the span of the projected local vectors. Their density in the fixed-momentum construction bounds the dimension of the eigenspace by the same integer.

On regular real intervals the zero diagonal spectral measures likewise give zero spectral projections on this dense space. The rank of a sum of weight matrices is no larger than the total dimension of their projected spaces. This proves the assertion for a contour containing several energies as well.
\end{proof}

\subsection{The pair threshold at fixed momentum}
\begin{proof}[Proof of Lemma~\ref{lem:fixedpairthreshold}]
We construct states containing two increasingly separated charged excitations. Their limiting spectral measures establish the presence of the pair threshold. We then use the weak convergence of these states to zero, together with their nonzero limiting spectral weight in neighborhoods of the threshold, to prove that the corresponding spectral projections have infinite rank.
Choose $F,F'$ to be time-slice sources of the lighter polarization, of the same center character and opposite lowest compact momenta. Write $\mathcal E_{\min}(p)$ for the dispersion of the lighter branch, and let $\tau_R^{\rm sp}$ be spatial translation by $R$ lattice steps in direction 2. Define the neutral state $|\psi_R\rangle=|F\tau_R^{\rm sp}F'-\langle F\tau_R^{\rm sp}F'\rangle\rangle$.

The compact momenta of $F$ and $F'$ are distinct for every $N\geq2$. Consequently the mixed two-point functions with one conjugated and the other unconjugated source vanish by compact translation symmetry. These particular winding sources do not depend on the remaining base-edge signs. The pure winding trace uses only compact links. In the inserted winding source each mixed spatial plaquette contains two links above the same base edge, and their signs cancel. Thus all four source insertions below can be treated in the continuous-coordinate expansion, even at overlapping supports.

Fix the time separation $n\geq0$. For four independent marks at spatial positions $0,R,\ell,\ell+R$ (the first two at time zero), the connected cluster coefficient satisfies
\[
 |\langle F^*(0)(F')^*(R)F(n,\ell)F'(n,\ell+R)\rangle_{\mathrm{cum}}|
 \leq c e^{-\zeta(R+|\ell|)},\qquad R\geq0.
\]
Indeed, the connected graph in Eq.~\eqref{sharpclusterbound} joins the four marked supports. The spatial span of their reference positions is $R+|\ell|$, up to a fixed support correction. Extract this weight before summing the absolute bounds. Each field component belongs to at most four of these fixed-shape source supports, even when the positions coincide, so a sufficiently small common source radius works for all $R,\ell$. The constant may depend on $n$ and $g_0$, but not on $R,\ell$. Only the ordinary connected expansion is used.

The four-point moment has three pair contractions in addition to this connected cumulant, since the charged one-point functions vanish. The contraction within the two equal-time groups is canceled by the vacuum subtraction in $|\psi_R\rangle$. The crossed contraction is zero by the distinct compact momenta. We obtain
\[
 \big|\langle\psi_R|T^n\tau_\ell^{\rm sp}|\psi_R\rangle
 -\langle F|T^n\tau_\ell^{\rm sp}|F\rangle\langle F'|T^n\tau_\ell^{\rm sp}|F'\rangle\big| 
 \leq c e^{-\zeta(R+|\ell|)}.
\]
Only fixed $n$ is used. Summing the error in $\ell$ gives a bound tending to zero, also at $n=0$. In the fixed-momentum space the moment of $|\psi_R\rangle$ therefore converges, at each $n$, to
\[
 \int_{-\pi}^{\pi}\frac{dp}{2\pi}
 M_{FF}^{(n)}(p) M_{F'F'}^{(n)}(P-p).
\]
This is the Fourier convolution of the two absolutely summable spatial correlations, with moment matrices defined above in the fixed-momentum construction. For each $p$, let $d\rho_{F,p}(t)$ and $d\rho_{F',p}(t')$ be the positive transfer measures in that construction.
These measures are weakly continuous in $p$ since all their moments, including their masses, are continuous and polynomials approximate continuous functions on $[0,1]$.

The limiting moments are exactly those of the positive measure obtained by integrating their product against $dp/(2\pi)$ and mapping $(t,t')$ to $tt'$. This is energy addition, since $e^{-\mathcal E_1}e^{-\mathcal E_2}=e^{-(\mathcal E_1+\mathcal E_2)}$. Convergence of all the moments, including $n=0$, implies weak convergence of the positive measures of $|\psi_R\rangle$ at the specified $P$.
Their limit is supported on the closed transfer spectrum of that same fixed-momentum space. Every approximating vector is neutral, has zero compact momentum and is orthogonal to the vacuum.

At $P=0$ the two light charged pole weights in the integrand are nonzero on an open interval about $p=0$. Their product measure maps to the energies $\mathcal E_{\min}(p)+\mathcal E_{\min}(-p)$. The pole dispersions are even, continuous and have positive curvature at zero. Every neighborhood of any energy in a sufficiently small interval starting at $2am_{\rm ch}$ therefore has positive weight in the limiting measure, including at the endpoint in the sense of support.

To prove the infinite-rank statement, the states $|\psi_R\rangle$ must also converge weakly to zero in the fixed-momentum space. Test them against a vacuum-subtracted local state at fixed momentum. Its inner product with the translated product of $F$ and $F'$ is the three-point connected cumulant, with the local test observable reflected as required by the physical inner product. This follows from the vacuum subtraction and the vanishing one-point functions of $F,F'$.
The conditional center average of the test observable is exact even for overlapping supports, since the two winding sources are independent of the residual signs.

The same connected expansion used for the four marks bounds this three-mark cumulant by
\[
 c\exp[-\zeta\operatorname{span}(0,R,\ell)]
 \leq c\exp[-\zeta(R+|\ell|)/2],
\]
where $\ell$ is the spatial displacement of the test observable. A fixed time extent or a fixed enlargement of its support changes only $c$. The spatial sum tends to zero as $R\to\infty$, uniformly in the Fourier phase. This holds also for each fixed polynomial transfer translate of a local state.
The norms of $|\psi_R\rangle$ in the fixed-momentum space stay bounded by the convergence of their zeroth moments, so density of these test states gives weak convergence to zero.

Now let a nonnegative continuous function of the transfer eigenvalue, bounded by one, have support in an open spectral neighborhood of a point in the stated pair interval and positive integral against the limiting measure. Weak convergence of the spectral measures gives a strictly positive lower limit for its expectation in $|\psi_R\rangle$. If the corresponding spectral projection had finite rank, weak convergence of the vectors would imply norm convergence of their projections to zero, a contradiction. Thus every such spectral projection has infinite rank. The threshold is in the essential spectrum of this fixed-momentum Hamiltonian. No interchange of a merely pointwise spatial limit and an infinite sum is used.
\end{proof}
\subsection{Moving-threshold estimates and source normalization}\label{app:movingestimate}
For the reduction in Sec.~\ref{sec:bubble}, we use the scaling of Eq.~\eqref{movingbubble} and the denominator bound \eqref{complexmoving}. The following estimates justify the uniform complex-momentum error in that equation.

For the lower bound \eqref{complexmoving} at real $P$, use the positive curvatures in Eq.~\eqref{curvature}. An imaginary shift of $P$ changes the real part of each energy by at most $c|\operatorname{Im}P|^2$, by reality on the real axis and the uniform second derivative bound. Take the complex neighborhoods sufficiently narrow compared with the lower endpoint of $b$. The quadratic approximation satisfies the same estimate directly.

For complex $P$, first shift the convolution contour from the momentum of one line $p'$ to $p'=P/2+p$ where the Euclidean time sum has a fixed convergence margin. The spatial strips of Sec.~\ref{sec:weighted} justify this shift and periodicity cancels the end segments. The relative-coordinate phases are then bounded by $e^{|\operatorname{Im}P|(|r_2|+|r'_2|)/2}$, which is absorbed by a fixed part of the relative weights. Equation~\eqref{complexmoving} continues the shifted expression to the required energy neighborhood without crossing a threshold pole. Outside $|p|\leq p_*$, the one-particle contours stay a fixed distance above the light rest energy at both momenta, so that part of the time sum is uniformly bounded. For the lowest forward poles inside this interval the geometric sum differs from the inverse energy denominator by at most $c(1+|r_1-r'_1|)$ times the relative-time exponential of \eqref{bubbleterm}.

In fact, for a complex denominator $\delta_{\rm E}$ near zero with $\operatorname{Re}\delta_{\rm E}>0$ and start time $n_0\geq0$, the difference between $e^{-n_0\delta_{\rm E}}/(1-e^{-\delta_{\rm E}})$ and $1/\delta_{\rm E}$ is bounded by $c+n_0$, using $|e^{-n_0\delta_{\rm E}}-1|\leq n_0|\delta_{\rm E}|$. In the middle interval the time sum is bounded by $c(1+|r_1-r'_1|)$ before relative weights. The backward tail has an energy denominator separated from zero, and a propagator remainder beyond the lowest pole group in either tail adds a fixed positive decay rate. The small imaginary shift of the line momenta lowers their real energies by at most $c|\operatorname{Im}P|^2$. The resulting factor in the middle interval is bounded by $e^{c g_0^4(|r_1|+|r'_1|)}$ and is absorbed by the weights. Such tails retain a fixed additional decay rate. Thus the regular terms before multiplication by $g_0^2$ have uniformly bounded Hilbert--Schmidt norm.

It remains to estimate the singular integral, not just its pointwise limit. With the weights included, the pole numerator in \eqref{bubbleterm} differs in Hilbert--Schmidt norm from its free value at $p=P=0$ by at most $c(g_0+|p|+|P|)$. This uses the residue estimate of Sec.~\ref{sec:poles} and the first momentum derivatives of the numerator. Derivatives of the spatial phases and relative-time exponentials introduce only polynomial relative-coordinate factors times a small exponential, which are summable with the fixed weights. The numerator itself has bounded norm. Dropping the nonnegative $\Delta_{ij}$ in the lower bounds on the denominators gives the following upper bounds on the two errors in the scaled integral. The numerator error is bounded by
\[
 c g_0^2\int_{-p_*}^{p_*}\frac{g_0+|p|+g_0^2}{g_0^4+p^2}\,dp
 \leq c'\big(g_0+g_0^2|\log g_0|\big)=\mathcal O(g_0).
\]
By subtracting the reciprocals and using \eqref{movingden}, the denominator error is bounded by
\[
 c g_0^2\int_{-p_*}^{p_*}
 \frac{g_0^2(p^2+g_0^4)+p^4+g_0^8}{(g_0^4+p^2)^2}\,dp
 =\mathcal O(g_0^2).
\]
For the second estimate the term with $p^4$ has bounded integral, and the other terms follow by $p=g_0^2 k$. Extending the quadratic integral to the real line also gives an error of $\mathcal O(g_0^2)$ after scaling.

The source coefficient in Eq.~\eqref{sourcecoefficient} can also be checked directly. The lowest-mode Gaussian correlator for $\mathcal O_{\mathrm S}$ at zero base spatial momentum has the bubble $2s_N^2\int dp\,D^{(0)}_{\rm bub}(\mathcal E,p)/(2\pi)$, where
\begin{equation}
 D^{(0)}_{\rm bub}(\mathcal E,p)=\frac{\sinh(2\omega(p))}{4\sinh^2\omega(p)[\cosh(2\omega(p))-\cosh\mathcal E]}.
\end{equation}
Its coefficient of $B^{-1/2}$ is $s_N^2/(4(\sinh\omega_0)^{3/2})$. For $\mathcal O_{\mathrm V}$ the curl coefficient is momentum dependent away from threshold, but is smooth and equal to $s_N$ at zero relative momentum. Its singular coefficient is therefore the same. This agrees with the square of the source coefficient in Eq.~\eqref{sourcecoefficient}.

\section{One-loop splitting of the physical polarization masses}\label{app:polsplit}
The bound-state result does not require a perturbative calculation of the charged masses. This appendix relates their leading splitting to the usual lattice self-energy. In particular, the coefficient in the binding formula can be evaluated at the appropriate large-$|d|$ limit whenever the splitting at one loop is nonzero. The argument below uses the uniform expansion estimates of Secs.~\ref{sec:neutralcut} and \ref{sec:weighted} and the physical pole identification of Sec.~\ref{sec:visibility}. It does not use the existence of a bound state.

\subsection{Matching the physical pole to a covariant-gauge calculation}
We use the constant transition matrices and the canonical field $U_\mu^{\rm tw}=\exp(ig_0 A_\mu^c\sigma_c/2)$ of Sec.~\ref{sec:tree}. Repeated color indices in this expression are summed. Let $\Sigma^{(1)}_{\rm cov}$ denote the coefficient of $g_0^2$ in the inverse link propagator in perturbative Feynman gauge, including the Haar and Faddeev--Popov terms. It is distinct from the self-energy in the nonlinear slice. For the color-1 mode set $\boldsymbol p=(i\omega_0,0,0,\pi/N)$. The indices 22 and 33 of $\Sigma^{(1)}_{\rm cov}$ below are link-direction indices at fixed color 1, for the vector and scalar polarizations at rest, respectively.
\begin{lemma}[Matching of the physical mass shift]\label{lem:polmatch}
Fix $N\geq2$. For sufficiently small $g_0$, the physical masses satisfy
\begin{equation}
 L(m_{\mathrm V}-m_{\mathrm S})=\frac{Ng_0^2}{2\sinh\omega_0}
 \left[\Sigma^{(1)}_{{\rm cov},22}(\boldsymbol p)-\Sigma^{(1)}_{{\rm cov},33}(\boldsymbol p)\right]+\mathcal O(g_0^3).
 \label{polsplit}
\end{equation}
The expansion of the physical pole is valid without assuming that the two polarizations remain degenerate at nonzero coupling. In particular,
\begin{equation*}
 \Delta_N^{(1)}=\frac{N}{2\sinh\omega_0}
 \left[\Sigma^{(1)}_{{\rm cov},22}(\boldsymbol p)-\Sigma^{(1)}_{{\rm cov},33}(\boldsymbol p)\right].
\end{equation*}
\end{lemma}
\begin{proof}
We first compare finite-volume coefficients of the same gauge-invariant source correlation in two gauges, then take their infinite-volume limits. This avoids assuming a global Faddeev--Popov gauge fixing on the full group integral.

\textit{Local gauge fixing at fixed volume.} The base rectangle is open. The zero-action configurations form the single gauge orbit of the flat connection. Indeed, Lemma~\ref{lem:global} fixes all continuous slice coordinates at zero, and the remaining center signs must have unit plaquette product. A flat center field on the simply connected base is a site gauge transformation. This orbit is represented by unit links in the twisted formulation. Its stabilizer consists of the common center. In particular, the adjoint site derivative $d_0$ has no kernel. The linearized gauge condition for the unscaled logarithm $g_0 A$ is $d_0^\dagger(g_0 A)=0$, with $d_0^\dagger$ the adjoint of the site-to-link difference operator. Its derivative along the gauge orbit is the positive matrix $d_0^\dagger d_0$.

The finite-dimensional inverse function theorem gives a smooth transverse slice and local coordinates on the gauge orbit in which the gauge condition itself is the orbit coordinate. The determinant of its derivative with respect to the invariant gauge-group frame is the Faddeev--Popov determinant. The finite stabilizer gives a constant factor independent of the source.

More explicitly, in a small fixed neighborhood of the flat representative, integrate along the local orbit with the determinant and the Gaussian weight
\[
 \exp[-\|d_0^\dagger(g_0 A)\|^2/(2g_0^2)].
\] Changing the integration variable to the gauge condition gives the integral of a Gaussian over a set containing a fixed ball about zero. The difference from the full Gaussian integral is exponentially small at fixed volume. The ball can be chosen uniformly on a smaller closed neighborhood in the transverse slice. Gauge invariance of the Wilson action and of both source insertions then shows that this local Feynman-gauge integral, divided by its integral without the sources, has the same asymptotic coefficients as the original group expectation.

Outside a neighborhood of the zero-action orbit the action has a positive minimum at fixed volume, by compactness. This region is exponentially suppressed relative to the Gaussian integral. The same remains true for the sources divided by $g_0$. These arguments prove equality of the asymptotic coefficients at each fixed volume. They do not give a volume-independent gauge chart or invoke the determinant outside the local patch.

\textit{Passage to infinite volume.} On the covariant-gauge side the free link and ghost operators are the discrete one-form and scalar Laplacians in the twisted adjoint bundle. With open base boundaries these are sums of the nonnegative base Laplacians and the compact Laplacian. Their lowest eigenvalues are bounded below by $4s_N>0$, and their largest eigenvalues have a fixed upper bound.

For either inverse, expand the resolvent as a geometric series of the finite-range matrix $I-\Delta/\lambda$ with $\lambda$ larger than the upper spectral bound. The norm of this matrix is at most $1-4s_N/\lambda$. A matrix element of $(I-\Delta/\lambda)^k$ between sites at distance $j$ vanishes when $k$ times the range of the matrix is less than $j$. This proves exponential summability uniformly in the base rectangle and convergence of fixed interior matrix elements. At any fixed perturbative order used here the connected diagrams have a finite number of local vertices. Their sums converge absolutely by bounding a spanning tree of their propagator lines by the absolute row sums and the remaining lines by their supremum. Thus their coefficients converge for fixed separated sources.

On the slice side the normalized winding sources are independent of the residual center signs. They have linear, quadratic and cubic terms at orders $1,g_0,g_0^2$, respectively.

The error is bounded on the small-field domain by $c|g_0|^3(1+|\phi|^4)$ and on its complement by the polynomial source bound and cutoff tail, with the original support retained. Proposition~\ref{thm:kernel} applies to these sources and the one-particle inverse series in Eq.~\eqref{singlemarked}. It gives the third-order remainder in the weights needed on the fixed contour of Sec.~\ref{sec:visibility}.

To make the order of limits explicit, for each fixed source separation let $c_{k,\Lambda}$ be the common finite-volume coefficients through order two in $g_0$. The slice estimate gives a remainder bounded by $c|g_0|^3$ uniformly in the rectangle (with a fixed support shape), and the diagram bounds give $c_{k,\Lambda}\to c_k$. Taking the open-rectangle limit at fixed $g_0$ therefore gives the expansion with coefficients $c_k$ and the same remainder bound.

For the amputated functions the summable weighted remainder of Proposition~\ref{thm:kernel} permits the Fourier sums and continuation on the one-particle contour. Multiplication by the free external propagators on that contour is bounded. Equality of the coefficients in the initial Fourier domain then implies equality on the contour by analytic continuation. Only the slice estimate needs a volume-uniform remainder. No volume-uniform covariant gauge chart is needed.

\textit{Extraction of the double pole.} For one projected winding source at zero noncompact spatial momentum, denote its autocorrelation by $G_F(\mathcal E)$ and its nonzero free spectral weight by $Z^{(0)}_{FF}$. Its leading singular part is $Z^{(0)}_{FF}/(\omega_0-\mathcal E)$. The contour formula in Sec.~\ref{sec:visibility} and the expansion on the contour give a mass expansion through order $g_0^2$. The linear term vanishes. All Wick expectations at order $g_0$ for two linear free sources are odd, including the quadratic correction to either source. If $am_j=\omega_0+g_0^2\delta m+\mathcal O(g_0^3)$ in lattice units, the coefficient of $(\omega_0-\mathcal E)^{-2}$ in the order-$g_0^2$ autocorrelation is $-Z^{(0)}_{FF}\delta m$.

In the Feynman-gauge calculation the linear part of the source selects link direction 3 for $P_3$ and direction 2 for the inserted winding $Q_3$, at the stated momentum. The nonzero linear overlap cancels from the ratio of the double-pole coefficient to the free weight.

The diagrams with a quadratic correction to each source have two propagators across the separation, with an analytic transform below their free threshold. A quadratic source and one cubic action vertex give at most one external free propagator times an analytic two-line integral. A cubic source and a linear source give a single line with a local contraction. Disconnected vacuum terms cancel in the normalized expectation. Thus the only double pole comes from the one-loop inverse-propagator insertion between two free propagators.

The internal bubble is analytic near $\mathcal E=\omega_0$, since both of its free energies are at least $\omega_0$. The free denominator there is $\sum_\mu \hat p_\mu^2=2\sinh\omega_0(\omega_0-\mathcal E)+\mathcal O((\omega_0-\mathcal E)^2)$. The order-$g_0^2$ propagator correction is minus the inverse-propagator coefficient between the two free propagators. Comparing the two double-pole coefficients gives $\delta m=\Sigma^{(1)}_{{\rm cov},\lambda\lambda}/(2\sinh\omega_0)$ for polarization $\lambda$. This extraction uses the diagonal free Feynman-gauge propagator and the single-direction linear source, without assuming transversality of $\Sigma^{(1)}_{\rm cov}$. The leading weights in the two sources are nonzero separately, so this argument never divides by a difference of pole positions. Taking the difference and multiplying by $N=L/a$ gives Eq.~\eqref{polsplit}.
\end{proof}

\subsection{One-loop integrals and their evaluation}\label{app:polintegrals}
\begin{figure}[!t]
\centering
\includegraphics[width=0.86\linewidth]{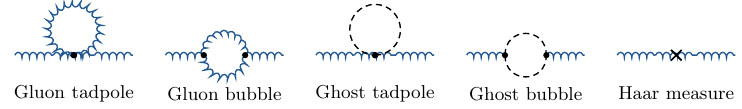}
\caption{One-loop contributions to the inverse gluon propagator. Curly lines are gluons, dashed ones are Faddeev--Popov ghosts, and the cross is the local Haar-measure insertion. Signs, symmetry factors and lattice vertices are specified by the equations in the text.}
\label{fig:oneloop}
\end{figure}

For the one-loop diagrams we use the Wilson vertices of Sec.~\ref{sec:tree}, with Fourier phases at the link starts instead of the midpoints. The phase $e^{ip_\mu/2}$ relating the field conventions cancels on contracted legs, and is one for the external polarizations ($p_\lambda=0$). Let $V^{(3)}$ and $V^{(4)}$ denote these link vertices with powers of $g_0$ and compact plane-wave normalizations removed. All momenta are incoming. In the loop let $\boldsymbol q'=-\boldsymbol p-\boldsymbol q$ and use $\hat{\boldsymbol q}^{\,2}=\sum_\mu 4\sin^2(q_\mu/2)$. For each internal color the integration $\int_{\boldsymbol q}$ means the sum of its $N^2$ allowed compact momenta divided by $N^2$, together with integration of the other two components over $[-\pi,\pi]^2$ divided by $(2\pi)^2$. The compact shifts in units of $2\pi/N$ are $(0,1/2),(1/2,1/2),(1/2,0)$ for colors 1, 2 and 3. The gluon tadpole and bubble contributions to the diagonal inverse-propagator coefficient are
\begin{equation}
 \begin{aligned}
 &\frac12\sum_{i=1}^3\int_{\boldsymbol q}\sum_\mu
 \frac{V^{(4),11ii}_{\lambda\lambda\mu\mu}(\boldsymbol p,-\boldsymbol p,\boldsymbol q,-\boldsymbol q)}{\hat{\boldsymbol q}^{\,2}},\\
 &-\frac12\sum_{(i,j)=(2,3),(3,2)}\int_{\boldsymbol q}\sum_{\mu,\nu}
 \frac{V^{(3),1ij}_{\lambda\mu\nu}(\boldsymbol p,\boldsymbol q,\boldsymbol q')
 V^{(3),1ij}_{\lambda\mu\nu}(-\boldsymbol p,-\boldsymbol q,-\boldsymbol q')}{\hat{\boldsymbol q}^{\,2}\hat{\boldsymbol q'}^{\,2}}.
\end{aligned}
 \label{oneloopgluonterms}
\end{equation}
The Faddeev--Popov terms follow by expanding the derivative of the logarithmic link under a site gauge transformation. Write $\mathcal A_\mu=i\sum_c A_\mu^c\sigma_c/2$ for the anti-Hermitian link field and $\xi_{\rm g}$ for an infinitesimal anti-Hermitian gauge parameter, with $g(\boldsymbol{z})=\exp[g_0\xi_{\rm g}(\boldsymbol{z})]$. To first order in $\xi_{\rm g}$ its expansion is
\begin{equation}
 \begin{aligned}
 \delta\mathcal A_\mu(\boldsymbol{z})={}&\xi_{\rm g}(\boldsymbol{z})-\xi_{\rm g}(\boldsymbol{z}+\hat\mu)\\
 &-\frac{g_0}{2}[\mathcal A_\mu,\xi_{\rm g}(\boldsymbol{z})+\xi_{\rm g}(\boldsymbol{z}+\hat\mu)]\\
 &+\frac{g_0^2}{12}[\mathcal A_\mu,[\mathcal A_\mu,\xi_{\rm g}(\boldsymbol{z})-\xi_{\rm g}(\boldsymbol{z}+\hat\mu)]]+\mathcal O(g_0^3).
\end{aligned}
 \label{gaugevariation}
\end{equation}
The field $\mathcal A_\mu$ in the commutators is evaluated at the link start. Apply the lattice divergence and expand minus the logarithm of the determinant through order two. If its operator is $M_{\rm FP}=M_{\rm FP}^{(0)}+g_0M_{\rm FP}^{(1)}+g_0^2M_{\rm FP}^{(2)}+\cdots$, the quadratic determinant coefficient is
\[
 -\operatorname{Tr}[(M_{\rm FP}^{(0)})^{-1}M_{\rm FP}^{(2)}]
 +\tfrac12\operatorname{Tr}[((M_{\rm FP}^{(0)})^{-1}M_{\rm FP}^{(1)})^2].
\]
Taking two external derivatives with $p_\lambda=0$ gives the ghost bubble and tadpole
\[
 -\sum_{i=2,3}\int_{\boldsymbol q}\frac{\sin q_\lambda\sin q'_\lambda}{\hat{\boldsymbol q}^{\,2}\hat{\boldsymbol q'}^{\,2}},\qquad
 \frac16\sum_{i=2,3}\int_{\boldsymbol q}\frac{4\sin^2(q_\lambda/2)}{\hat{\boldsymbol q}^{\,2}}.
\]
Finally the Haar density of one link is proportional to $[\sin(g_0|A|/2)/(g_0|A|/2)]^2$. Minus its logarithm contributes $g_0^2|A|^2/12$ to the action, or $1/6$ to the inverse-propagator coefficient. It cancels in the difference of the two polarizations. Figure~\ref{fig:oneloop} displays the five types of contributions.

In the temporal integral we continue the external momentum to $p_1=i\omega_0$ and move the internal contour to $\operatorname{Im}q_1=-\omega_0/2$ in the bubble. Neither internal line reaches a pole. Equivalently, for fixed spatial momentum of the internal lines and their free energies $\omega_1,\omega_2$ in lattice units, use the Fourier series of $[2(\cosh \omega_1-\cos q_1)]^{-1}$. The integral of the two propagators with a numerator monomial $e^{in q_1}$ is
\[
 \frac{1}{4\sinh \omega_1\sinh \omega_2}\sum_{j\in\mathbb Z} e^{-\omega_1|j+n|-\omega_2|j|+ij p_1}.
\]
The series is analytic for $|\operatorname{Im}p_1|<\omega_1+\omega_2$. Split it at $0,-n$ to evaluate the two geometric tails and a finite sum. The Wilson numerator is a finite Laurent polynomial and has integer coefficients in units of $1/96$ before the momentum phases. Consequently the temporal integral can be evaluated with exact rational vertex coefficients and interval values of the elementary functions.

We control two distinct sources of numerical error. The quadrature error is bounded using the exponential decay of the Fourier coefficients, and the arithmetic rounding error is controlled by outward interval rounding. The remaining spatial integral is periodic and analytic in $|\operatorname{Im}q_2|\leq\omega_0/2$. On the symmetric temporal contour the real parts of both denominators are at least
\[
 4s_N-8\sinh^2(\omega_0/4)>0.
\]
This follows by bounding the negative real contribution of the two complex noncompact momentum components separately. The tadpole on the real temporal contour has the same lower bound. Sum the absolute Laurent coefficients times the maximum modulus of their phases on this strip to bound the integrand. If this bound for the polarization difference, including the factor in Eq.~\eqref{polsplit}, is $c_{\rm quad}$, the error of an equally spaced periodic quadrature with $n$ points is at most $2c_{\rm quad}e^{-n\omega_0/2}/(1-e^{-n\omega_0/2})$, from the exponential bound on its Fourier coefficients. This estimate is independent of floating-point rounding. An interval implementation must evaluate both the quadrature and its bound with outward enclosures.

We use $32N$ spatial points at each size and generate the vertex Laurent coefficients by exact rational Pauli multiplication. With $t_1=e^{-\omega_1}$, $t_2=e^{-\omega_2}$ and $t_0=e^{-\omega_0}$, the temporal sums are evaluated as rational functions of $t_1,t_2,t_0$. For example, for $n\geq0$ the numerator of the two-line integral is
\[
 \frac{t_1^n}{1-t_1t_2t_0}+\frac{(t_2/t_0)^n}{1-t_1t_2/t_0}
 +\sum_{j=1}^{n-1}t_1^{n-j}(t_2/t_0)^j-\delta_{n,0}.
\]
For negative $n$ use $|n|$ and replace $t_0$ by $1/t_0$. The energy factors are obtained without logarithms from $e^{-\omega}=1/(\cosh\omega+\sqrt{\cosh^2\omega-1})$.

The interval implementation uses the IEEE~754 binary64 format with correctly rounded arithmetic and square roots. Each arithmetic endpoint is rounded outward by moving to the adjacent representable number. The cosines at rational multiples of $\pi$ are enclosed by the alternating Taylor series on $[0,\pi/2]$, after reflection and periodic reduction. The endpoints of $\pi$ are rational bounds obtained from Machin's formula using alternating arctangent series. Thus no floating-point trigonometric library or exponential function is needed. The coefficient in Eq.~\eqref{polsplit} is real, so the remaining spatial phases can be evaluated by their cosines when computing its real part. The quadrature is summed with outward rounding, and its analytic error is enclosed as follows.

Let $a_\alpha$ be an exact Laurent coefficient, with phase $\exp[i(\alpha_0 p_1+\alpha_1 p_4+\sum_{\mu=1}^4\alpha_{\mu+1}q_\mu)]$. Its modulus on the shifted contours is bounded by
\[
 |a_\alpha|t_0^{- |\alpha_0|-(|\alpha_2|+|\alpha_3|)/2}.
\]
Sum these bounds over the tadpole and bubble numerators and divide by one or two powers, respectively, of the common lower bound on the denominators given above. Multiply by $N/(2\sinh\omega_0)$, as required by Eq.~\eqref{polsplit}. This gives $c_{\rm quad}$ with all compact momentum averages included. The quadrature error is then enclosed using $e^{-n\omega_0/2}=t_0^{n/2}$. In the implementation the even number $n=32N$ makes this an integer power. All seven resulting intervals lie strictly above zero. Their widths are less than $9\times 10^{-13}$ before the outward rounding in Table~\ref{tab:polsplit}. The code and the full numerical enclosures accompany the paper.

Lemma~\ref{lem:polmatch} converts this sign into the ordering $m_{\mathrm S}<m_{\mathrm V}$ at sufficiently small coupling. With $s_N=\sin^2(\pi/(2N))$ and $\gamma_N=[8(N\sinh\omega_0)^{3/2}]^{-1}$, the large positive splitting limit follows by eliminating the heavy $(\mathrm V,\mathrm V)$ entry in Eq.~\eqref{overviewmatrix}. This gives
\[
 \sqrt{f(d)}-\gamma_N(6-8s_N+12s_N^2)=
 \frac{4\gamma_N^2}{\sqrt{f(d)+2d}-\gamma_N(6+8s_N+12s_N^2)}.
\]
The upper and lower bounds on $f(d)$ in Sec.~\ref{sec:physicalbinding} are independent of $d$. Expanding the right-hand side of the preceding equation therefore gives
\[
 f(d)=f(+\infty)+\frac{8\gamma_N^3(6-8s_N+12s_N^2)}{\sqrt{2d}}+\mathcal O(d^{-1}).
\]
If $\Delta_N^{(1)}>0$, $d$ is of order $g_0^{-2}$. Inserting only the limiting term into Eq.~\eqref{main:mass} gives
\begin{equation*}
 m_{\rm gl}=2m_{\rm ch}-\frac{\gamma_N^2(6-8s_N+12s_N^2)^2}{L}g_0^4+\mathcal O(g_0^5/L).
\end{equation*}
The displayed correction to $f(d)$ is of the same order as the bound-state error and does not determine the next mass coefficient. Equation~\eqref{main:testedbinding} follows whenever $\Delta_N^{(1)}>0$.

\section{Additional bound states at nonzero compact momentum}\label{sec:excited}
Suppose the scalar torelon is lighter than the vector torelon by a nonzero amount of order $g_0^2/L$. The six light directions in the large positive $d$ limit are scalar pairs. Each of the two light flux sectors gives one opposite-sign pair and two identical-species pairs (both compact momenta positive or both negative in that sector). Thus there are two opposite-sign pairs and four identical-species pairs, as in the basis of Sec.~\ref{sec:tree}. We derive the additional bound-state entries in Table~\ref{tab:lightspectrum}. The former have eigenvalues $-6+8s_N-12s_N^2$ and $6-8s_N-4s_N^2>0$ in the symmetric and antisymmetric flux combinations. Each of the latter has eigenvalue $-4s_N^2$. Besides the ground-state root there is consequently a fourfold root
\begin{equation}
 b_{\rm ex}=16\gamma_N^2s_N^4>0.
 \label{excitedroot}
\end{equation}
It is separated from zero and the ground-state root at fixed $N$. On a fixed small circle around $b_{\rm ex}$ in $\operatorname{Re}b>0$, the heavier-channel entries of $D_d(b)$ are $\mathcal O(g_0)$. The light Schur complement differs from the limiting six-dimensional matrix by $\mathcal O(g_0)$ on and inside the circle. The argument principle preserves the count of four zeros. The leading inverse is bounded by $c/|b-b_{\rm ex}|$, so Neumann inversion places all four zeros within $\mathcal O(g_0)$ of $b_{\rm ex}$.

For each of the four projected light winding sources $F_j$ of Sec.~\ref{sec:visibility}, normalize the free linear overlap at rest to one and use the neutral source $F_j^2$. If $F_j$ carries compact momentum $\boldsymbol k$, its square carries $2\boldsymbol k$ modulo the compact reciprocal lattice. Its identical-pair overlap is $\sqrt2$ in the symmetric-pair metric, giving a source coefficient $1/[2(\sinh\omega_0)^{3/4}]$ after pole and integral factors. The other threshold overlaps vanish. The marked bounds apply to these quadratic sources. Let $I_4$ denote the $4\times4$ identity matrix. Equation~\eqref{finite} at $P=0$ gives on the contour
\[
 g_0^2[\langle F_i^2(F_j^2)^*\rangle_c(\mathcal E,0)]_{ij}
 =\frac{\sqrt N}{4(\sinh\omega_0)^{3/2}}
 \frac{I_4}{\sqrt b-4\gamma_Ns_N^2}+\mathcal O(g_0).
\]
Here the correlation denotes the Fourier--Laplace transform, not a single-point product. Converting the contour measure to lattice energy gives total physical weight
\[
 \frac{g_0^2\sqrt{b_{\rm ex}}}{2\sqrt N(\sinh\omega_0)^{3/2}}I_4+\mathcal O(g_0^3).
\]
Its rank is four for sufficiently small coupling. Positivity and Lemmas~\ref{lem:spectralexclusion} and \ref{lem:physicalrank} identify four real physical states counted with multiplicities. Their energies are $2m_{\mathrm S}-g_0^4 b_{\rm ex}/L+\mathcal O(g_0^5/L)$ at zero noncompact momentum. For $N\geq3$ the exact source momenta $(0,\pm2\pi/N)$ and $(\pm2\pi/N,0)$ are distinct and square-torus symmetries relate the four energies. For $N=2$ there are two states counted with multiplicity in each of two momentum sectors. The exchange of compact axes gives the same pair of energies in both sectors, without implying degeneracy within either sector. These quantum numbers follow from the winding sources, not from linear compact translations of the nonlinear coordinates. Formally $b_{\rm ex}=\mathcal O(N^{-8})$ and this fixed-$N$ argument gives no continuum excited-state prediction.

\FloatBarrier
\section{Notation and terminology}\label{app:notation}
Table~\ref{tab:notation2} summarizes the physical quantities and the notation shared by the proofs. Table~\ref{tab:terminology} explains mathematical terms used in the proofs and numerical estimates. Symbols used only in a single section are defined locally where they appear. Subscripts $L,R$ on cut blocks denote the left and right sides of a cut.

\begin{table}[!h]
\centering\small
\begin{tabular}{ll}
\hline
Symbol & Meaning\\
\hline
$a,N,L=aN$ & Lattice spacing (unit of length), compact sites per direction, torus size\\
$g_0,\beta$ & Bare coupling and $4/g_0^2$\\
$\omega_0,\boldsymbol e$ & Lowest free lattice energy, compact electric flux\\
$m_{\mathrm V},m_{\mathrm S},m_{\rm ch}$ & Vector and scalar rest masses, their minimum\\
$m_{\rm gap},m_{\rm n},m_{\rm gl}$ & Full gap, neutral gap, glueball mass\\
$\boldsymbol{x},\boldsymbol{y},\boldsymbol{k},\boldsymbol r$ & Base, compact, compact momentum, relative base coordinate\\
$W_\mu,P_\mu,Q_\mu$ ($\mu=3,4$) & Untraced loops, ordinary and inserted winding sources\\
$A(C)$ & Number of base plaquettes enclosed by the contour $C$\\
$\mathcal O_{\mathrm V},\mathcal O_{\mathrm S}$ & Magnetic plaquette operators\\
$B,b,d,f(d)$ & Trial lattice binding energy, scaled binding and splitting, coefficient\\
$\Delta_N^{(1)}$ & One-loop coefficient in $L(m_{\mathrm V}-m_{\mathrm S})$\\
$b_P,Q$ & Shifted binding $b+NQ^2/(4\sinh\omega_0)$, momentum $P/g_0^2$\\
$\eta_e,\eta_p$ & Center signs of a base edge and plaquette\\
$F_{\rm av},R^\eta_{FF'}$ & Conditional mean and local sign correction to the correlation\\
$s_N,\gamma_N$ & Compact momentum factor and threshold normalization\\
$M_+,\mathcal M,\mathcal M^{\rm full}$ & Threshold matrix, opposite-sign and full tree matrices\\
$b_{\rm gl}(Q)$ & Scaled binding on the glueball dispersion branch\\
$\mathcal E,p,P$ & Lattice energy, one-particle and total noncompact momenta\\
$\boldsymbol X,\tau$ & Pair center coordinate and difference of center times\\
$G^{\rm phys}_{ij}(n,P)$ & Physical fixed-momentum correlation matrix\\
$q,\phi,\varepsilon$ & Gauge-fixed coordinates, rescaled field, $g_0/2$\\
$K,C,G$ & Free inverse covariance, free and full propagators\\
$\langle\cdot\rangle_C,\langle\cdot\rangle_{\rm fac}$ & Gaussian average, interacting average at a separating cut\\
$\lambda_0,\lambda_1$ & Lower and upper quadratic bounds\\
$\kappa,\zeta,\vartheta,\Xi$ & Decay rates, cut parameter, Gaussian exponent cross-term coefficient\\
$L_{\rm gf},\Delta_1$ & Linear gauge-fixing map, free link Laplacian\\
$\mathcal U_2,\mathcal U_4$ & Two- and four-point interaction tensors with free lines removed\\
$\Sigma$ & Self-energy\\
$\Gamma_F^{(1)},\Gamma_F^{(2)}$ & Amputated one- and two-particle source vertices\\
$D,\mathcal H,\mathcal K$ & Two dressed propagators, full pair correlation, irreducible pair kernel\\
$w_{\rm rel}(\boldsymbol r),\mathcal K_{\rm rel}$ & Relative-coordinate weight and rescaled weighted kernel\\
$H,T,|\Omega\rangle$ & Physical Hamiltonian, transfer operator and vacuum\\
$Z_j,\Delta_{ij}$ & One-particle pole matrix (minus the residue in $\mathcal E$), shift $a(m_i+m_j-2m_{\rm ch})$\\
$Z_{\rm gl}(P)$ & Spectral weight matrix of the two magnetic sources\\
$\rho_{\rm w}$ & Parameter for rescaling the expansion weights\\
$r_\beta,\ell_0$ & Small-field radius and minimum length for long cuts\\
$h,n_{\rm supp}$ & Reserved support exponent and size counted with repetitions\\
$w_\alpha,S_\alpha$ & Elementary factor bound and full field-component support\\
\hline
\end{tabular}
\caption{Physical quantities and notation shared by the proofs.}\label{tab:notation2}
\end{table}

\FloatBarrier

\newpage

\begin{table}[!h]
\centering\small
\renewcommand{\arraystretch}{1.40}
\begin{tabular}{@{}p{0.25\linewidth}p{0.60\linewidth}l@{}}
\hline
Term & Meaning in this paper & Sec./App.\\
\hline
Fiber & \raggedright The compact torus at a fixed base site. & \ref{sec:coerc}\\
Maximal tree & \raggedright A connected set of links containing all sites of a torus and no closed loop. & \ref{sec:coerc}\\
Block & \raggedright A group of gauge-fixed field coordinates associated with a base site or edge. & \ref{sec:coerc}\\
Full support & \raggedright All field components on which a factor or its selection conditions depend. & \ref{sec:commonchoices}\\
Mark & \raggedright A factor $j_F F$ representing the insertion of an observable $F$. & \ref{sec:commonchoices}\\
Center character & \raggedright The pair of signs specifying how a field transforms under the two compact center symmetries. & \ref{sec:commonchoices}\\
Overlap component & \raggedright A connected group of factors linked by intersections of their full supports. & \ref{sec:sharpcov}\\
Forest interpolation & \raggedright An exact expansion in covariance derivatives along forests (graphs without cycles) joining disjoint overlap components. & \ref{sec:sharpcov}\\
Polymer & \raggedright A tree of overlap components with specified field coordinates at the endpoints of its edges. & \ref{sec:sharpcov}\\
Polymer activity & \raggedright The differentiated Gaussian integral for a polymer, including covariance factors and tree-parameter integrals. & \ref{sec:sharpcov}\\
Mayer expansion & \raggedright An expansion of the logarithm of the partition function in connected clusters of polymers linked by overlapping supports. & \ref{sec:sharpcov}\\
Gaussian marginal & \raggedright The Gaussian distribution obtained by integrating out the fields outside a given support. & \ref{sec:neutralcut}\\
Covariance cut & \raggedright A deformation multiplying free covariance elements across a separation by a parameter $\vartheta$. & \ref{sec:neutralcut}\\
Majorant & \raggedright A positive upper bound on the absolute value of an expansion contribution. & \ref{sec:neutralcut}\\
Gaussian margin & \raggedright A strictly positive lower bound on the quadratic form remaining in the exponent after the large-field compensation. & \ref{app:complexcuts}\\
Vanishing order & \raggedright The smallest power with a nonzero coefficient in the Taylor expansion about a zero. & \ref{sec:weighted}\\
Schur complement & \raggedright The reduced matrix $A-BD^{-1}C$ obtained by eliminating an invertible block $D$ from a block matrix with rows $(A,B)$ and $(C,D)$. & \ref{sec:visibility}\\
Meromorphic continuation & \raggedright Analytic continuation that allows isolated poles. & \ref{sec:freepoles}\\
Hilbert--Schmidt operator & \raggedright An operator whose squared absolute matrix elements have a finite sum in an orthonormal basis. & \ref{sec:globalminimum}\\
Analytic Fredholm theorem & \raggedright An analytic compact perturbation of the identity on a connected domain has a meromorphic inverse if it is invertible at one point. & \ref{sec:globalminimum}\\
Outward rounding & \raggedright Rounding lower endpoints downward and upper endpoints upward to preserve a rigorous interval enclosure. & \ref{app:polintegrals}\\
\hline
\end{tabular}
\caption{Mathematical terminology used in the constructive expansion, spectral analysis and numerical estimates.}\label{tab:terminology}
\end{table}

\FloatBarrier


\end{document}